\documentclass[10pt,a4paper]{article}
\usepackage[cp1251]{inputenc}
    \usepackage[english]{babel}
    \usepackage{amsmath,amssymb,amsthm}
    \usepackage{algorithm}
\usepackage[noend]{algpseudocode}
\usepackage[table]{xcolor}
\usepackage{tabularray}
\usepackage{tabu}
\usepackage{bm}
\usepackage{enumitem}
\usepackage{tikz}
\usepackage{booktabs}
\usepackage{ifthen}
\usepackage{caption}
\usepackage[pdftex, bookmarks=true]{hyperref}
\usepackage{threeparttable}
\usetikzlibrary{positioning,shapes.gates.logic.US}
\usepackage{mathtools}

\usetikzlibrary{arrows}
\usetikzlibrary{graphs}

\usepackage{tikz-qtree}
\usetikzlibrary{math}
\usetikzlibrary{calc}
\usepackage{xypic}
\usetikzlibrary{shapes}
\usetikzlibrary{arrows.meta}
\DeclareMathOperator{\Clo}{Clo}

\DeclareMathOperator{\Image}{Im}
\DeclareMathOperator{\proj}{pr}

\DeclareMathOperator{\squeezer}{Squeezer}

\newcommand{\condexample}[1]{\par\smallskip
  \noindent\hspace*{-\leftmargin}%
  \parbox{\dimexpr\linewidth+\leftmargin\relax}{\small\color{black!55}#1}\par}

\newcommand{\absorbseq}{\trianglelefteq}

\DeclareMathOperator{\centers}{\mathcal C}

\DeclareMathOperator{\Sg}{Sg}

\DeclareMathOperator{\CSP}{CSP}

\DeclareMathOperator{\trace}{tr}

\DeclareMathOperator{\arity}{ar}

\newcommand{\TL}{
\mathcal{L}
}

\newcommand{\TD}{
\mathcal{D}
}

\newcommand{\TPC}{
\mathcal{PC}
}
\newcommand{\TS}{
\mathcal{S}
}
\newcommand{\TBA}{
\mathcal{BA}
}

\newcommand{\TC}{
\mathcal{C}
}

\newcommand{\dotr}[1]{\mathrel{\dot{#1}}}

\long\def\rr#1{\bgroup\color{red} #1\egroup}

\long\def\bb#1{\bgroup\color{blue!70!black} #1\egroup}

\newcommand{\gxy}[2]{
({\xs+(#1+(0.5*(#2)))*\celllength},{\ys+(\s*(#2))*\celllength})
} 
\newcommand{\longsim}[1]{
\overset{#1}{\mathrel{\scalebox{1.8}[1]{$\sim$}}}}

\theoremstyle{plain}
\newtheorem{thm}{Theorem}[section]

\newtheorem{definition}{Definition}

\newtheorem{question}{Open question}

\newtheorem{lem}[thm]{Lemma}

\newtheorem{remark}{Remark}[section]

\newtheorem{cor}[thm]{Corollary}

\newcommand{\densegrid}[1]{
\foreach \x in {0,...,\xsize}
{
    \draw [#1] \gxy{\x}{0}--\gxy{\x}{\ysize};
}
\foreach \y in {0,...,\ysize}
{
    \draw [#1] \gxy{0}{\y}--\gxy{\xsize}{\y};
}
\ifthenelse{\lengthtest{\xsize pt < \ysize pt}}{
    \foreach \y in {1,...,\xsize}
    {
        \draw [#1] \gxy{0}{\y}--\gxy{\y}{0};
    }
    \foreach \z in {\xsize,...,\ysize}
    {
        \pgfmathsetmacro{\y}{\z-\xsize}
        \draw [#1] \gxy{0}{\z}--\gxy{\xsize}{\y};
    }
    \foreach \x in {1,...,\xsize}
    {
        \pgfmathsetmacro{\y}{\ysize-\xsize+\x}    
        \draw [#1] \gxy{\x}{\ysize}--\gxy{\xsize}{\y};
    }
}{    
    \foreach \x in {1,...,\ysize}
    {
        \draw [#1] \gxy{\x}{0}--\gxy{0}{\x};
    }
    \foreach \z in {\ysize,...,\xsize}
    {
        \pgfmathsetmacro{\x}{\z-\ysize}
        \draw [#1] \gxy{\z}{0}--\gxy{\x}{\ysize};
    }
    \foreach \y in {1,...,\ysize}
    {
        \pgfmathsetmacro{\x}{\xsize-\ysize+\y}    
        \draw [#1] \gxy{\x}{\ysize}--\gxy{\xsize}{\y};
    }
}
}

\newcommand{\threegrid}{
\foreach \x in {-10,...,\xsize}
{
    \foreach \y in {0,...,\ysize}
    {
        \pgfmathsetmacro{\lx}{\x +0.5*\y+0.0001+0.5}
        \pgfmathsetmacro{\rx}{\x +0.5*\y+1-0.0001-0.5}
        \ifthenelse{\lengthtest{\lx pt > 0 pt} \AND \lengthtest{\rx pt< \xsize pt}}{
            \draw [line width=1pt,black] \gxy{\x}{\y}--\gxy{\x+1}{\y};
        }{}
        \pgfmathsetmacro{\lx}{\x +0.5*\y+0.0001+0.5}
        \pgfmathsetmacro{\rx}{\x +0.5*\y+0.5-0.0001-0.5}        
        \ifthenelse{\lengthtest{\lx pt > 0 pt} \AND \lengthtest{\rx pt< \xsize pt}
        \AND \lengthtest{\y pt< \ysize pt}}{
            \draw [line width=1pt,black] \gxy{\x}{\y}--\gxy{\x}{\y+1};
        }{}
        \pgfmathsetmacro{\lx}{\x +0.5*\y-0.5+0.0001+0.5}
        \pgfmathsetmacro{\rx}{\x +0.5*\y-0.0001-0.5}        
        \ifthenelse{\lengthtest{\lx pt > 0 pt} \AND \lengthtest{\rx pt< \xsize pt}
        \AND \lengthtest{\y pt< \ysize pt}}{
            \draw [line width=1pt,black] \gxy{\x}{\y}--\gxy{\x-1}{\y+1};
        }{}        
    }
}
}

\newcommand{\drawE}[5]{
        \pgfmathsetmacro{\xonel}{#1+#2*0.5+0.5}
        \pgfmathsetmacro{\xtwol}{#3+#4*0.5+0.5}        
        \pgfmathsetmacro{\xoner}{#1+#2*0.5-1}
        \pgfmathsetmacro{\xtwor}{#3+#4*0.5-1}
        \pgfmathsetmacro{\yoner}{#4-1}        
        \pgfmathsetmacro{\ytwor}{#4-1}
        \ifthenelse{\lengthtest{#2 pt > -0.01 pt} \AND \lengthtest{#4 pt > -0.01 pt} \AND
        \lengthtest{\yoner pt < \ysize pt} \AND \lengthtest{\ytwor pt < \ysize pt} \AND
        \lengthtest{\xonel pt > -0.001 pt} \AND \lengthtest{\xoner pt< \xsize pt}
        \AND \lengthtest{\xtwol pt > -0.001 pt} \AND \lengthtest{\xtwor pt< \xsize pt}}{
            \draw [#5] \gxy{#1}{#2}--\gxy{#3}{#4};
        }{}
}

\newcommand{\Singl}{\mathrm{Singl}}

\newcommand{\BLP}{\mathrm{BLP}}
\newcommand{\AIP}{\mathrm{AIP}}

\newcommand{\ArcCons}{\mathrm{AC}}
\newcommand{\ArcConsistency}{\mbox{\textsc{AC}}}

\title{Universal algorithms for the Constraint Satisfaction Problem}
\author{Dmitriy Zhuk\thanks{The author is funded by 
the Czech Science Foundation project 25-16324S 
and the European Union (ERC, POCOCOP, 101071674). Views and opinions expressed are however those of the author(s) only and do not necessarily reflect those of the European Union or the European Research Council Executive Agency. Neither the European Union nor the granting authority can be held responsible for them.}
}

\begin{document}

\maketitle

\begin{abstract}
We show that every tractable CSP over a fixed finite constraint language
can be solved by a combination of known universal algorithms.
More precisely, we show that
$\Singl(\ArcCons+\AIP^{k})$ solves
all tractable CSPs on domains of size at most $2k+1$,
$\Singl(\AIP^{k})$ solves
all Maltsev CSPs on domains of size at most $2k+1$, and
$\Singl(\ArcCons+\AIP\text{-}\mathbb Z_{2})$ solves
all tractable conservative CSPs,
where $\Singl$ stands for the singleton strengthening of an algorithm,
$\ArcCons$ for the arc-consistency algorithm, 
$\AIP^k$ for the $k$-th level of the affine integer programming hierarchy, and 
$\AIP\text{-}\mathbb Z_p$ for $\AIP$ with linear equations solved modulo $p$.
Moreover, $\AIP^{k}$ can be replaced by the conjunction of the
$k$-th levels of $\AIP\text{-}\mathbb Z_{p}$ over all primes $p$
not greater than the size of the domain.
We also observe that
the cohomological $(k+1)$-consistency algorithm is at least as strong as
$\Singl(\ArcCons+\AIP^{k})$ even if the consistency step is omitted.
Thus, it also solves all tractable CSPs on domains of size at most $2k+1$.
Our results give a new proof of the CSP Dichotomy Conjecture.
\end{abstract}



\paragraph{Circumstances of this note.}
About an hour before releasing the first version of this paper, I learned that Anthropic had published
a note announcing a simple algorithm for tractable CSPs%
\footnote{\url{https://github.com/anthropics/crypto-notes/tree/main/notes/000141-simple-tractable-csp-algorithm}}.
Although I was still polishing the presentation and had planned
to make this paper available in a couple of days,
I decided to release it immediately.
In preparing this paper, I used both ChatGPT and Anthropic's Claude
to polish the text and to help with some of the arguments.
I would like to emphasize that the main result of this paper
had already been obtained several months ago
and shared informally with many researchers.
As early as June 2026, I gave a seminar talk about the algorithm
at Charles University in Prague.
On September 15, 2026, I presented the algorithm and the main ideas
behind its proof at the CSP World Congress in Livigno, Italy%
\footnote{\url{https://cspworldcongress.org/2026/}.}.

\section{Introduction}

\subsection{Constraint Satisfaction Problem}

The \emph{Constraint Satisfaction Problem (CSP)} is the problem of deciding whether there is an assignment to a set of variables
subject to some specified constraints.
In general, the problem is NP-complete on finite domains
(and may even be undecidable on infinite domains), and one of the ways
to obtain tractable cases is to restrict the set of allowed constraints,
called \emph{the constraint language} or \emph{template}.
Thus, Horn-SAT, 2-SAT, systems of linear equations, and graph 2-coloring
are all examples of the CSP where the constraint language is fixed and the problem is tractable \cite{Schaefer,hell1990complexity}.
The result obtained independently by Bulatov and Zhuk
\cite{zhuk2020proof,ZhukFVConjecture,BulatovFVConjecture,BulatovProofCSP}
confirmed the CSP Dichotomy Conjecture \cite{FederVardi,CSPconjecture}:
for any fixed constraint language $\mathbb A$ on a finite domain the problem
$\CSP(\mathbb A)$ is either solvable in polynomial time or NP-complete.
Moreover, the tractable cases can be described in terms
of polymorphisms.
Namely, $\CSP(\mathbb A)$ is solvable in polynomial time
if $\mathbb A$ has
a \emph{weak near-unanimity (WNU)} polymorphism, i.e.,
a polymorphism $\mathfrak w$ of arity at least $2$ satisfying
$$
\mathfrak w(y,x,\dots,x)\approx
\mathfrak w(x,y,x,\dots,x)\approx\dots\approx
\mathfrak w(x,\dots,x,y),
$$
 and it is NP-complete otherwise
 (see Theorem~\ref{THMMinimalTaylorClassification}
 for other equivalent conditions).
Nevertheless, both algorithms (one by Bulatov and another by Zhuk)
are not universal in the sense that
they work only for a fixed structure $\mathbb A$.

At the same time, there are many
universal algorithms (or relaxations)
that have proved to be efficient in solving CSPs:
the arc-consistency (AC) algorithm,
Basic Linear Programming (BLP),
Affine Integer Programming (AIP),
their combinations such as $\BLP+\AIP$ \cite{BLPplusAIP},
their singleton strengthenings \cite{mysingletonpaper},
and their levels (hierarchies) \cite{TowardUniversal}.
Let us briefly recall what they do (see Section~\ref{SECTIONAlgorithms}
for formal definitions).
AC repeatedly removes from the domain of a variable every value that is not supported by some constraint;
this simple procedure already solves, for instance, Horn-SAT.
BLP writes the instance as a system of linear equations over $0/1$-variables
and relaxes it: instead of a single value, every variable (and every constraint) gets a probability distribution on its possible values.
Such a relaxed solution can be found in polynomial time by linear programming.
AIP looks for an integer solution of the same system, i.e., for an ``affine combination'' of assignments;
it solves, for instance, systems of linear equations over any finite abelian group.
For a prime $p$, the algorithm $\AIP\text{-}\mathbb Z_p$,
or $\mathcal Z_p$ for short, looks for a solution of the same
system of linear equations modulo $p$.
The combination $\BLP+\AIP$ first runs BLP and then runs AIP
on the instance restricted to the support of a BLP solution with maximal support,
which makes it strictly stronger than both BLP and AIP \cite{BLPplusAIP}.
The singleton version $\Singl\mathfrak A$ of an algorithm $\mathfrak A$
fixes a variable to a value, runs $\mathfrak A$,
and, if $\mathfrak A$ says ``no'', removes this value from the domain of the variable;
this is repeated until nothing changes \cite{mysingletonpaper}.

Finally, the $k$-th level of an algorithm
applies the same relaxation not to the values of single variables but to
partial assignments on sets of at most $k$ variables.
There are two ways to define the levels (see \cite[Section~6.2]{TowardUniversal}).
The difference is whether we count only variables or also constraints.
In the latter case we view every constraint as a variable
whose domain consists of the tuples of the corresponding relation,
thus obtaining the label cover instance.
Throughout this paper we use the latter definition,
i.e., when choosing up to $k$ variables of the label cover
instance, we do not distinguish between the original variables
and those corresponding to constraints.
We prefer this definition because, as explained in \cite{TowardUniversal},
label cover provides a particularly natural way of looking at the CSP,
especially when considering minion relaxations and polymorphisms.
Let us explain how to adjust the level when passing from one definition to the other.
Suppose $r$ is the maximum arity of the relations of $\mathbb A$.
For any minion relaxation that does not accept all instances,
level $rk$ on the original variables is at least as strong as
level $k$ on the label cover instance.
Conversely, level $k+1$ on the label cover instance is at least as strong as
level $k$ on the original variables \cite[Theorem~6.7]{TowardUniversal}.

The power of AC, BLP, AIP, their combinations, and their singleton versions
can be described by the existence of sufficiently symmetric polymorphisms;
we discuss this in Section~\ref{SUBSECTIONIntroCharacterization}.
For the levels, the situation is very different.
It is known that the power of the $k$-th level of an algorithm depends only on the polymorphisms of the template \cite{TowardUniversal},
but we still have no nice characterization of this power in terms of identities,
and, more generally, our understanding of the levels is still very limited.
Finding such a characterization is a big open question.

Another algorithm of this kind is the cohomological $k$-consistency algorithm
introduced by \'O~Conghaile \cite{CohomologicalAlgorithms}.
Roughly speaking, it first establishes $k$-consistency,
and then, for every partial solution on at most $k$ variables,
checks whether the affine integer relaxation of the instance
is still solvable when this partial solution is fixed;
partial solutions failing this test are removed, and the procedure is repeated.
In our terminology, the cohomological $k$-consistency algorithm is
$\ArcCons+\Singl\AIP$ applied to the $k$-th level of the instance.
Since in the original definition the level counts only variables
of the CSP instance, we need to adjust the level when passing
to our definition.
Lichter and Pago showed that $\BLP+\AIP$, as well as several other algorithms based on affine relaxations,
do not solve all tractable CSPs, not even all Maltsev CSPs,
whereas the cohomological algorithm solves their counterexample \cite{lichter2024limitations}.

\subsection{Universal algorithm for finite tractable CSPs}

It is known that $\BLP+\AIP$ solves all tractable Boolean CSPs \cite{BLPplusAIP},
but, as mentioned above, it does not solve all tractable CSPs \cite{lichter2024limitations}.
Earlier, it was shown that $\Singl(\BLP+\AIP)$ solves all tractable
CSPs on domains of size at most $7$ \cite{mysingletonpaper}.
However, this is no longer true for domain size $8$:
as observed by Michael Kompatscher,
the structure on $8$ elements whose relations are cosets of subgroups of finite powers of the dihedral group $\mathbf D_{4}$
(equivalently, the relations preserved by the operation $x\circ y^{-1}\circ z$)
cannot be solved by $\Singl(\BLP+\AIP)$ \cite{mysingletonpaper}.
On the other hand, this structure is already solved by the second level of $\AIP$ \cite{TowardUniversal}.

As it turned out, this was the last obstacle toward a universal algorithm for the CSP,
and a combination of these algorithms,
namely, $\Singl(\ArcCons+\AIP^{k})$, where $\AIP^{k}$ is the $k$-th level of $\AIP$,
solves all tractable CSPs on a finite domain $A$ for the level $k=\lfloor |A|/2\rfloor$.
Moreover, $\AIP^{k}$ can be replaced by the conjunction of
the algorithms $\mathcal Z_{p}^{k}$ over all primes $p\le |A|$,
where $\mathcal Z_{p}^{k}$ is the $k$-th level of $\mathcal Z_{p}$.
Thus, instead of solving systems of linear equations over $\mathbb Z$,
it is sufficient to solve them over the finite fields $\mathbb Z_{p}$.
\begin{thm}\label{THMMainUniversalAlgorithm}
Suppose $\mathbb A$ is a finite relational structure
having a WNU polymorphism, $k=\lfloor |A|/2\rfloor$.
Then 
\begin{align}
\Singl(\ArcCons+\AIP^{k})\text{ solves }\CSP(\mathbb A),
\end{align}
\begin{align}
\Singl(\ArcCons+\bigwedge\limits_{\text{prime }p\le |A|}\mathcal Z_{p}^{k})\text{ solves }\CSP(\mathbb A).
\end{align}
\end{thm}

Informally speaking, each component of the algorithm is there for a concrete purpose. 
The singleton part helps to handle disconnected templates (see \cite{mysingletonpaper}),
separates different kinds of linear equations (such as equations modulo $2$ and modulo $3$),
and makes arc consistency strong enough to solve all bounded width CSPs.
The levels of $\AIP$-relaxation (or $\mathcal Z_{p}$-relaxation) are needed to solve CSPs over nilpotent groups.
We want to emphasize that this ingredient of our result
is obtained in collaboration with
Michael Kompatscher, who first formulated Th\'erien's theorem as a minion, and 
Libor Barto, who was the first one to find an algorithm for nilpotent groups and shared many ideas about how to solve 
the Kompatscher minion.
Soon a different paper with a detailed study 
of the Kompatscher minion and how to solve it will appear \cite{futurePaperWIth}.

Unfortunately, the algorithm is not polynomial if the domain is not fixed,
as the level grows with the domain linearly.
Moreover, we can prove that
our approach doesn't allow to make the minimal level much better: 
in Section \ref{SUBSECTIONLowerBoundSL}
we show that we cannot get better than $\sqrt{|A|}/4$.

Nevertheless, in general it remains unclear which level is really needed, and we leave this as an open question.

\begin{question}
What is the minimal $k$ such that $\Singl(\ArcCons+\AIP^{k})$ solves 
$\CSP(\mathbb A)$ for every finite structure $\mathbb A$ of size at most $n$ having a WNU polymorphism?
\end{question}

Since the cohomological $k$-consistency algorithm is closely related to our algorithm,
it is natural to ask whether it also solves all finite tractable CSPs.
The main difference between our algorithm in Theorem~\ref{THMMainUniversalAlgorithm} and the cohomological algorithm
is that in the cohomological algorithm the consistency part is outside of the singleton part.
Nevertheless, it is not hard to notice that the cohomological
$(k+1)$-consistency algorithm
is at least as strong as $\Singl(\ArcCons+\AIP^k)$.
Notice, for example, that $\Singl$ applied to any nontrivial
minion relaxation is at least as strong as the arc consistency algorithm,
and $\Singl$ applied to the second level of the same relaxation
on the label cover instance is at least as strong as
$\Singl\ArcCons$.
In fact, we can derive a stronger claim.

\begin{lem}[in appendix]
$\Singl\AIP$ applied to the $(k+1)$-th level of the label cover instance
is at least as strong as
$\Singl(\ArcCons+\AIP^k)$.
\end{lem}

\begin{cor}
Suppose $\mathbb A$ is a finite relational structure
having a WNU polymorphism, 
and $k=\lfloor |A|/2\rfloor+1$.
Then the cohomological $k$-consistency algorithm
solves $\CSP(\mathbb A)$ even if the consistency step is omitted.
\end{cor}



Recently, Peng and Wu \cite{PengWuCohomological}  also 
announced that the cohomological $k$-consistency algorithm solves all finite tractable CSPs.
This announcement, together with those of Goel \cite{GoelCohomological} and Deli\'c and Syed \cite{DelicSyedMaltsev}, was one of the reasons why we decided to make our paper available earlier than we had planned.


\subsection{Universal algorithm for finite Maltsev CSPs}

Another important class of CSPs is the class of Maltsev CSPs,
that is, $\CSP(\mathbb A)$ where $\mathbb A$ has a Maltsev polymorphism $\mathfrak{m}$,
i.e., $\mathfrak{m}(x,x,y)=\mathfrak{m}(y,x,x)=y$.
Typical examples are systems of linear equations over finite fields and,
more generally, CSPs whose relations are cosets of subgroups of powers of a finite group.
Bulatov proved that every Maltsev CSP is solvable in polynomial time \cite{BulatovMaltsev},
and later Bulatov and Dalmau found a simple algorithm based on compact representations of relations \cite{BulatovDalmauMaltsev};
this approach was further extended to structures with few subpowers \cite{IdziakFewSubpowers}.
Nevertheless, these algorithms are not universal,
and even the precise complexity of Maltsev CSPs is still open.
Recently, Bodirsky and Moorhead showed that
if $\mathbb A$ has a conservative Maltsev polymorphism,
then $\CSP(\mathbb A)$ can be solved by a symmetric linear $\mathbb Z_{2}$-Datalog program,
and therefore belongs to $\oplus\mathrm{L}$ \cite{BodirskyMoorhead}.
Notice that the template coming from $\mathbf D_{4}$ has a Maltsev polymorphism,
hence $\Singl(\BLP+\AIP)$ does not solve all Maltsev CSPs.
We managed to prove that
all Maltsev CSPs on a finite domain $A$ can be solved by
$\Singl(\AIP^{k})$ for $k\ge\lfloor |A|/2\rfloor$, and again $\AIP^{k}$ can be replaced by the conjunction of
$\mathcal Z_{p}^{k}$ over all primes $p\le |A|$.
More precisely, we have the following theorem.

\begin{thm}\label{THMMainMaltsev}
Suppose $\mathbb A$ is a finite relational structure
having a Maltsev polymorphism,
$k=\lfloor |A|/2\rfloor$.
Then 
\begin{align}
\Singl(\AIP^{k})\text{ solves }\CSP(\mathbb A),
\end{align}
\begin{align}
\Singl(\bigwedge\limits_{\text{prime }p\le |A|}\mathcal Z_{p}^{k})\text{ solves }\CSP(\mathbb A).
\end{align}
\end{thm}

Thus, in the Maltsev case the arc-consistency part of the algorithm  in Theorem \ref{THMMainUniversalAlgorithm} can be omitted. 

Recently, Deli\'c and Syed \cite{DelicSyedMaltsev} announced a polynomial-time
algorithm for deciding whether a given finite relational structure
admits a Maltsev polymorphism.
It is possible that their approach will lead to another algorithm for Maltsev CSPs.
Indeed, if we can also find such a polymorphism in polynomial time,
then we can apply the algorithm of Bulatov and Dalmau \cite{BulatovDalmauMaltsev}
and solve the CSP in polynomial time even when the template is part of the input.

Another result related to Maltsev CSPs was recently announced by Goel
\cite{GoelCohomological}, who claims that the cohomological
$k$-consistency algorithm solves coset CSPs over finite solvable groups
for a suitable choice of $k$.
We would like to emphasize that by the time we learned of this announcement,
we had already proved a stronger result (Theorem~\ref{THMMainMaltsev}).
Indeed, coset CSPs over arbitrary finite groups are Maltsev CSPs,
and we show that the weaker algorithm $\Singl(\AIP^{k})$ solves
all finite Maltsev CSPs for $k=\lfloor |A|/2\rfloor$.
Besides omitting the arc-consistency part of the cohomological algorithm,
we apply the singleton strengthening only to the original variables.
That is, we fix the value of just one variable at a time,
whereas the cohomological algorithm fixes a partial solution
on a set of up to $k$ variables.

\subsection{Universal algorithm for conservative tractable CSPs}
Finally, we consider the conservative case,
that is, the case when $\mathbb A$ contains all unary relations.
The dichotomy for conservative CSPs was proved by Bulatov
\cite{bulatov2003conservative,BulatovConservative2011} 
long before the general CSP Dichotomy Conjecture was confirmed,
and simpler proofs were later given in \cite{BartoConservative,BulatovConservativeRevisited}.
Since the only two-element minimal Taylor algebra having a Maltsev term is (up to term equivalence) the affine algebra of $\mathbb Z_{2}$,
it is natural to expect that the only nontrivial linear equations
we need to solve in the conservative case are equations over $\mathbb Z_{2}$
(compare with \cite{BodirskyMoorhead}).
We show that this is indeed the case.
We only need the singleton version of $\ArcCons+\mathcal Z_{2}$,
where $\mathcal Z_{2}$ is the version of $\AIP$
looking for a solution over $\mathbb Z_{2}$ instead of $\mathbb Z$.

\begin{thm}\label{THMMainConservative}
Suppose $\mathbb A$ is a finite relational structure
containing all unary relations and having a WNU polymorphism.
Then $\Singl(\ArcCons+\mathcal Z_{2})$ solves $\CSP(\mathbb A)$.
\end{thm}

\subsection{Structure of the paper}

In Section~\ref{SECTIONIdeas} we explain how we obtained our results,
starting with the known characterizations of universal algorithms
in terms of symmetric and palette symmetric polymorphisms.
Then we explain the obstacle arising from nilpotent groups
and show how to overcome it by considering weaker symmetries.
We also show how these weaker symmetries can be used to round
solutions of higher levels of $\AIP$.
Finally, we formulate the results on the existence of palette terms
with the required symmetries for the corresponding classes of algebras
and derive our main results from them.

In Section~\ref{SECTIONPreliminaries}
we define all the necessary algebraic notions,
and in Section~\ref{SECTIONNilpotent}
we formulate the properties of nilpotent and supernilpotent algebras
that we use in the paper.

Section~\ref{SECTIONExistenceOfPalette} is the main section of the paper.
Here we introduce an inductive procedure that allows us to construct
palette terms with the required symmetries
from such terms for algebras with smaller domains.
The base case of this induction consists of supernilpotent Maltsev algebras.
Thus, to prove the existence of palette terms with specific symmetries
in a given class of algebras, it suffices to check their existence
for supernilpotent Maltsev algebras in this class.
Applying this procedure to Taylor algebras, Maltsev algebras,
and conservative Taylor algebras, we obtain the required palette terms
that guarantee that the corresponding algorithms solve the problem.

Finally, in the appendix we collect the proofs of several auxiliary results.
This is also the part of the paper in which we made the most extensive use of AI.
Here we give the proofs of all the statements related to the vector minion
corresponding to the $k$-th level of the $\mathcal Z_p$-relaxation.
We expect these ideas to be developed in more detail
in a forthcoming paper by Barto, Kompatscher, and others \cite{futurePaperWIth},
while in this paper we use them only as a tool for rounding.
We also present a counterexample, found with the help of AI,
showing that our approach does not allow us to reduce
the required level of $\AIP$ below $\sqrt{|A|}/4$.

\subsection{Use of AI}

The main ideas of the paper, including the weaker symmetries
arising from nilpotent groups, their palette versions,
the inductive procedure that allows us to reduce the problem
to the supernilpotent case, and the connection between these
symmetries and universal algorithms, were developed entirely without AI.

In the main body of the paper, excluding the appendix, AI was used
only to improve the exposition and polish the arguments, with one exception.
AI helped us strengthen Lemma~\ref{LEMSupernilpotentSymmetric} about symmetric terms in supernilpotent algebras,
which allowed us to replace $\AIP$ by the conjunction of
$\AIP$-$\mathbb Z_p$ relaxations for the corresponding primes $p$.

The results presented in the appendix, with the exception of the
counterexample involving supernilpotent Maltsev algebras,
were originally obtained without AI.
However, AI was used extensively to develop, verify, and simplify
the proofs presented there.
We view the results on vector relaxations and rounding as auxiliary
to the main contribution of this paper and expect these ideas
to be developed in more detail in a forthcoming paper by
Barto, Kompatscher, and others \cite{futurePaperWIth}.
Moreover, many of the technical arguments can be recovered
with the help of AI from known results on scattered subwords,
shuffle products, and free Lie algebras.
For these reasons, we decided to include these proofs in the appendix
without developing the underlying theory further.
The counterexample establishing the lower bound on the symmetry level
was found with the help of AI.

Research in this area is progressing very rapidly, and we have already
heard of several results approaching ours from different directions.
At the same time, with the recent progress in AI, we feel that
the relative importance of working out the technical details of proofs
based on known techniques has decreased.
For these reasons, we decided to make the paper available in its
present form rather than spend more time polishing the exposition.
Nevertheless, we have put considerable effort into making the main
body of the paper readable and the main ideas easy to understand.

\section{Main ideas}\label{SECTIONIdeas}

In this section we explain how we obtained our results.
We start with a formal definition of the algorithms we use, then explain the characterization of the classic algorithms and its generalization to their singleton versions.
Then we explain the obstacle coming from the dihedral group
and how we overcame this difficulty by considering weaker symmetries.
Finally, we formulate identities that are sufficient for our general algorithm to work.

\subsection{Formal definitions of the algorithms}\label{SECTIONAlgorithms}

Suppose we have an instance $\mathcal I$ of $\CSP(\mathbb A)$
with a set of variables $X$, where every variable $x\in X$
has a domain $D_x\subseteq A$.
In the algorithms below we will repeatedly reduce the domains
of the variables and restrict the constraints accordingly.
Thus, for every constraint $C=R(x_1,\dots,x_r)$
by $D_C$ we denote the set of its remaining tuples, i.e.,
$
D_C=R\cap(D_{x_1}\times\dots\times D_{x_r})
$.
If some $D_x$ or $D_C$ becomes empty,
the corresponding algorithm returns ``no''.

\paragraph{The $k$-th level of the affine relaxation.}
Let $\mathbb R$ be a ring with identity.
We define the $k$-th level of the $\AIP$-$\mathbb R$ relaxation, which for $k=1$ is the usual affine relaxation.
For $\mathbb R=\mathbb Z$ we obtain $\AIP^k$,
and for $\mathbb R=\mathbb Z_p$ we obtain $\mathcal Z_p^k$.
As explained above, when defining the levels,
we also view every constraint $C$ as a variable with domain $D_C$.
Thus, below $y$ can be either a variable or a constraint.
To every set $S$ of at most $k$ pairs $(y,b)$,
where $b\in D_y$, we assign a weight $\lambda(S)\in\mathbb R$.

Intuitively, $\lambda(S)$ is the weight of the partial assignment
given by $S$.
We require that $\lambda(\varnothing)=1$ and
$\lambda(S)=0$ whenever $(y,b),(y,b')\in S$ for some $b\neq b'$.
Moreover, for every $S$ of size less than $k$ we require
\begin{align}
\sum_{b\in D_y}\lambda(S\cup\{(y,b)\})
&=\lambda(S),\label{eq:AffineSum}\\
\sum_{\substack{\mathbf t\in D_C\\\mathbf t^j=a}}
\lambda(S\cup\{(C,\mathbf t)\})
&=\lambda(S\cup\{(x_j,a)\}),\label{eq:AffineProjection}
\end{align}
where the first equality is required for every $y$,
and the second one for every constraint $C=R(x_1,\dots,x_r)$,
every $j\in[r]$, and every $a\in D_{x_j}$.

The algorithm accepts the instance if and only if
this system of linear equations has a solution over $\mathbb R$.
For every fixed $k$, the size of the system is polynomial
in the size of the instance.
Thus, both $\AIP^k$ and $\mathcal Z_p^k$ work in polynomial time,
as linear equations can be solved efficiently
over both $\mathbb Z$ and $\mathbb Z_p$.

\paragraph{Combining algorithms.}
Suppose $\mathfrak A$ is an arbitrary algorithm for the CSP.
We write $\ArcCons+\mathfrak A$ if we first establish
arc consistency and then apply $\mathfrak A$ to the reduced instance.

\begin{algorithm}[H]
\caption*{\textbf{Algorithm} $\ArcCons+\mathfrak A$}
\begin{algorithmic}[1]
\Repeat
    \For{every constraint $C=R(x_1,\dots,x_r)$ and every $j\in[r]$}
        \State $D_{x_j}:=\proj_j(D_C)$
    \EndFor
\Until{no domain changes}
\State \Return $\mathfrak A(\mathcal I)$
\end{algorithmic}
\end{algorithm}
By $\bigwedge_{i\in[m]}\mathfrak A_i$ we denote the algorithm
that accepts an instance if and only if all the algorithms
$\mathfrak A_1,\dots,\mathfrak A_m$ accept it.
Notice that $\AIP^{k}$ is at least as strong as
$\bigwedge_{p\in P}\mathcal Z_{p}^{k}$ for any set of primes $P$,
since every integer solution gives a solution modulo $p$.

\paragraph{The singleton strengthening.}
The singleton strengthening $\Singl(\mathfrak A)$
of an algorithm $\mathfrak A$ is defined as follows.
By $\mathcal I_{x=a}$ we denote a copy of the current instance $\mathcal I$
in which we replace $D_x$ by $\{a\}$.

\begin{algorithm}[H]
\caption*{\textbf{Algorithm} $\Singl(\mathfrak A)$}
\begin{algorithmic}[1]
\Repeat
    \For{every $x\in X$}
        \State $D_x:=\{a\in D_x\mid \mathfrak A(\mathcal I_{x=a})=
        \text{``yes''}\}$
    \EndFor
\Until{no domain changes}
\State \Return ``yes''
\end{algorithmic}
\end{algorithm}

In this paper we mainly use the singleton strengthening
of the following algorithms:
$$
\ArcCons+\AIP^k,\qquad
\AIP^k,\qquad
\ArcCons+\bigwedge_{\text{prime }p\le |A|}\mathcal Z_p^k,\qquad
\bigwedge_{\text{prime }p\le |A|}\mathcal Z_p^k.
$$
Notice that we apply the singleton strengthening only to
the original variables, even when we consider higher levels
of the affine relaxation.
In the cohomological $k$-consistency algorithm, however,
we apply the same singleton strengthening to the $k$-th level
of the instance and thus may fix several original variables simultaneously.

\subsection{Characterization of the algorithms}\label{SUBSECTIONIntroCharacterization}

The power of the classic universal algorithms is characterized by the existence of sufficiently symmetric polymorphisms
(see Table~\ref{TableCharacterizationIntro}).
A function $\mathfrak{f}$ of arity $m$ is called
\emph{totally symmetric} if $\mathfrak{f}(x_1,\dots,x_m) \approx \mathfrak{f}(y_1,\dots,y_m)$ whenever $\{x_1,\dots,x_m\} = \{y_1,\dots,y_m\}$,
and \emph{symmetric} if $\mathfrak{f}(x_1,\dots,x_m) \approx \mathfrak{f}(x_{\mathfrak{\sigma}(1)},\dots,x_{\mathfrak{\sigma}(m)})$ for every permutation $\mathfrak{\sigma}$ on $[m]$.
A function $\mathfrak{f}$ of arity $2\ell+1$ is called \emph{alternating} if
it is invariant under permutations of its odd arguments and under permutations of its even arguments, and
$\mathfrak{f}(x_1,\dots,x_{2\ell-1},y,y)\approx \mathfrak{f}(x_1,\dots,x_{2\ell-1},z,z)$;
think of $x_1-x_2+x_3-\dots+x_{2\ell+1}$.
Then $\ArcCons$, $\BLP$, and $\AIP$ solve $\CSP(\mathbb A)$
if and only if $\mathbb A$ has totally symmetric polymorphisms
of all arities, symmetric polymorphisms of all arities,
and alternating polymorphisms of all odd arities, respectively
\cite{FederVardi,DalmauPearson,BLPRef,PCSPBible}.
Combinations of these algorithms are characterized similarly.

For instance, $\BLP+\AIP$ solves $\CSP(\mathbb A)$ if and only if
$\mathbb A$ has $(\ell+1,\ell)$-block symmetric polymorphisms for all $\ell$ \cite{BLPplusAIP},
that is, polymorphisms of arity $2\ell+1$ that are symmetric inside the first $\ell+1$
and inside the last $\ell$ arguments.
In particular, for $\ell=2$ such a polymorphism $\mathfrak f$ satisfies
$$\mathfrak{f}(\underbrace{x_1,x_2,x_3},\underbrace{y_1,y_2}) \approx \mathfrak{f}(\underbrace{x_2,x_3,x_1},\underbrace{y_2,y_1}).$$
Similarly, $\ArcCons+\AIP$ is characterized by weakly alternating polymorphisms \cite{mysingletonpaper},
where we weaken only the last identity in the definition of an alternating function.
More precisely, a function $\mathfrak f$ of arity $2\ell+1$ is called \emph{weakly alternating} if
it is invariant under permutations of its odd arguments and under permutations of its even arguments, and
$\mathfrak{f}(x_1,\dots,x_{2\ell-1},x_i,x_i)\approx \mathfrak{f}(x_1,\dots,x_{2\ell-1},x_j,x_j)$ for all $i,j\in[2\ell-1]$.
That is, the last identity is required only for variables that already appear among $x_1,\dots,x_{2\ell-1}$.

The singleton versions of these algorithms are characterized
by palette polymorphisms \cite{mysingletonpaper}.
The arguments of such a function are divided into blocks,
and some blocks (or groups of consecutive blocks) are marked by an overline;
for instance, $(\overline{k_1},\dots,\overline{k_n})$ means $n$ marked blocks of sizes $k_1,\dots,k_n$,
whereas in $(\overline{k_1,m_1},\dots,\overline{k_n,m_n})$ the marked units are the pairs of consecutive blocks.
A tuple divided into blocks is called a \emph{palette tuple} if
any element that appears in it entirely fills at least one marked block (or group of blocks).
For example, $(1,0,1,1\mid 1,1\mid 0,0,0\mid 1,0,1,1)$ is a $(\overline{4},\overline{2},\overline{3},\overline{4})$-palette tuple, 
while $(1,0,2\mid 2,2,2\mid 1,2,1\mid 1,1,1)$ is not a $(\overline{3},\overline{3},\overline{3},\overline{3})$-palette tuple, since $0$ fills no block.
A function is called
\emph{$(\overline{k_1},\dots,\overline{k_n})$-palette symmetric} if it is symmetric inside every block on palette tuples.
For example, a $(\overline{2},\overline{2},\overline{2})$-palette symmetric function $\mathfrak{f}$ is a $6$-ary function satisfying 
\begin{align*}
\mathfrak{f}(x,y\mid x,x\mid y,y) &= \mathfrak{f}(y,x\mid x,x\mid y,y),\\
\mathfrak{f}(x,x\mid x,y\mid y,y) &= \mathfrak{f}(x,x\mid y,x\mid y,y),\\
\mathfrak{f}(x,x\mid y,y\mid x,y) &= \mathfrak{f}(x,x\mid y,y\mid y,x),
\end{align*}
but not necessarily $\mathfrak{f}(x,y\mid x,y\mid x,x) = \mathfrak{f}(y,x\mid x,y\mid x,x)$.
In the same way, a $(\overline{k_1},\dots,\overline{k_n})$-palette totally symmetric (alternating, weakly alternating, \dots) function
has this property inside every block, but only on palette tuples.
Table~\ref{TableCharacterizationIntro} lists the characterizations we need.
All the characterizations discussed in this subsection also hold for promise CSPs \cite{PCSPBible,mysingletonpaper}.
Recall that for two structures $\mathbb A$ and $\mathbb B$ with $\mathbb A\to\mathbb B$,
the \emph{promise CSP} $\mathrm{PCSP}(\mathbb A,\mathbb B)$ is the problem of distinguishing,
for a given structure $\mathbb X$, between the cases $\mathbb X\to\mathbb A$ and $\mathbb X\not\to\mathbb B$;
here polymorphisms are functions from powers of $A$ to $B$, and $\CSP(\mathbb A) = \mathrm{PCSP}(\mathbb A,\mathbb A)$.
We will not need promise CSPs in this paper.

\begin{table}[!ht]
\caption{Characterization of the algorithms}
{\renewcommand{\arraystretch}{1.3}%
\begin{tabular}{|c|p{12cm}|}
\hline
\cellcolor{blue!25}Algorithms $\mathfrak A$&  $\mathfrak A$ solves $\CSP(\mathbb A)$ if and only if for all $m,\ell,n\in\mathbb N$ the structure $\mathbb A$ has a polymorphism that is an \\ \hline\hline
$\ArcConsistency$&$m$-ary totally symmetric function\\ \hline
$\BLP$&$m$-ary symmetric function\\ \hline
$\AIP$&$(2\ell+1)$-ary alternating function\\ \hline
$\ArcConsistency+\AIP$&$(2\ell+1)$-ary weakly alternating function\\ \hline
$\BLP+\AIP$&$(\ell+1,\ell)$-block symmetric function\\ \hline\hline
$\Singl\ArcConsistency$&$(\underbrace{\overline{m},\dots,\overline{m}}_{n})$-palette totally symmetric function\\ \hline
$\Singl\BLP$&$(\underbrace{\overline{m},\dots,\overline{m}}_{n})$-palette symmetric function\\ \hline
$\Singl(\ArcConsistency+\AIP)$&$(\underbrace{\overline{2\ell+1},\dots,\overline{2\ell+1}}_{n})$-palette weakly alternating function\\ \hline
$\Singl(\BLP+\AIP)$&$(\underbrace{\overline{\ell+1,\ell},\dots,\overline{\ell+1,\ell}}_{2n})$-palette symmetric function\\ \hline
\end{tabular}}
\label{TableCharacterizationIntro}
\end{table}

The case that is most important for us is $\Singl(\BLP+\AIP)$,
the strongest algorithm in Table~\ref{TableCharacterizationIntro}.

\begin{thm}[\cite{mysingletonpaper}]\label{THMIntroSinglBLPAIP}
Suppose $\mathbb A$ is a finite relational structure. Then
\begin{enumerate}
\item[(1)] $\Singl(\BLP+\AIP)$ solves $\CSP(\mathbb A)$ if and only if
$\mathbb A$ has a $(\underbrace{\overline{\ell+1,\ell},\dots,\overline{\ell+1,\ell}}_{2n\text{ blocks}})$-palette symmetric polymorphism
for all $\ell,n\in\mathbb N$;
\item[(2)] if $|A|\le 7$ and $\mathbb A$ has a WNU polymorphism,
then $\mathbb A$ has such polymorphisms, and therefore $\Singl(\BLP+\AIP)$ solves $\CSP(\mathbb A)$.
\end{enumerate}
\end{thm}

The bound $7$ in Theorem~\ref{THMIntroSinglBLPAIP}(2) cannot be improved:
as mentioned in the introduction, the template coming from the dihedral group $\mathbf D_4$ on $8$ elements
has no palette symmetric polymorphisms,
and therefore $\Singl(\BLP+\AIP)$ does not solve it \cite{mysingletonpaper}.
In the next subsection we explain what kind of symmetry $\mathbf D_4$ has instead.

\subsection{Nilpotent groups and weaker symmetries}\label{SUBSECTIONIntroNilpotent}

Consider the dihedral group $\mathbf D_{4}$, the symmetry group of a square.
As noted by Michael Kompatscher, it has no symmetric and not even palette symmetric term operations \cite{mysingletonpaper}.
Nevertheless, its commutators $[x,y] = x^{-1}\circ y^{-1}\circ x\circ y$ commute with 
everything, and $[x,y]^{2}=1$.
Hence, using $x\circ y = y\circ x\circ[x,y]$ twice, we obtain
\begin{align*}
\dots\circ x\circ y\circ \dots\circ x\circ y\circ \dots
&= \dots\circ y\circ x\circ[x,y]\circ \dots\circ y\circ x\circ[x,y]\circ \dots\\
&= \dots\circ y\circ x\circ \dots\circ y\circ x\circ [x,y]^{2}\circ \dots
= \dots\circ y\circ x\circ \dots\circ y\circ x\circ \dots.
\end{align*}
Thus, we cannot permute the arguments of $x_1\circ\dots\circ x_n$ freely,
but we can do this if every swap is performed twice.

To formalize this,
for words $\mathbf u = (\mathbf u^{1},\dots,\mathbf u^{n})$ and $\mathbf s=(\mathbf s^{1},\dots,\mathbf s^{j})$
denote by $\#_{\mathbf s}(\mathbf u)$ the number of occurrences of $\mathbf s$ in $\mathbf u$ as a scattered subword,
i.e., the number of tuples $1\le i_1<i_2<\dots<i_j\le n$ such that $\mathbf u^{i_r} = \mathbf s^{r}$ for every $r\in[j]$.
For example, $xyzxy$ has 3 subwords $xy$ and just one subword $yx$.  
For $N,k\in\mathbb N$, two words $\mathbf u,\mathbf v\in A^{n}$ are called
\emph{$(\mathbb Z_N,k)$-equivalent}, written $\mathbf u\longsim{\mathbb Z_N,k}\mathbf v$,
if
$\#_{\mathbf s}(\mathbf u) \equiv \#_{\mathbf s}(\mathbf v) \pmod N$
for every word $\mathbf s$ of length at most $k$
(see \cite{BinomialWords} for this and related notions of binomial equivalence).
A function $\mathfrak{f}\colon A^{n}\to B$ is called \emph{$(\mathbb Z_N,k)$-symmetric}
if $\mathfrak{f}(\mathbf u) = \mathfrak{f}(\mathbf v)$ whenever $\mathbf u\longsim{\mathbb Z_N,k}\mathbf v$.
For instance, $(\mathbb Z_N,1)$-equivalence only counts the occurrences of every letter modulo $N$,
and $x_1+\dots+x_{n}$ is a $(\mathbb Z_N,1)$-symmetric operation on any abelian group of exponent dividing $N$.
For $k=2$ we also count pairs: for example, every $5$-ary $(\mathbb Z_2,2)$-symmetric function $\mathfrak{t}$ satisfies
$$\mathfrak{t}(x,y,z,x,y) \approx \mathfrak{t}(y,x,z,y,x),$$
and, as the computation above suggests, $x_1\circ\dots\circ x_n$ is a $(\mathbb Z_2,2)$-symmetric term operation of $\mathbf D_4$.
In general, the following theorem of Th\'erien says that
the product $x_1\circ\dots\circ x_n$ is $(\mathbb Z_N,k)$-symmetric
in any $k$-nilpotent group of exponent $N$.

\begin{thm}[\cite{therien1983subword}]\label{THMIntroTherien}
Suppose $\mathbf G = (G,\circ)$ is a finite $k$-nilpotent group and $N$ is the exponent of $\mathbf G$.
Then
$\mathbf a\longsim{\mathbb Z_N,k}\mathbf b$ implies
$\mathbf a^{1}\circ\dots\circ \mathbf a^{n} = \mathbf b^{1}\circ\dots\circ \mathbf b^{n}$
for all $\mathbf a,\mathbf b\in G^{n}$.
\end{thm}

It turns out that this can be generalized
to arbitrary supernilpotent Maltsev algebras,
which are the usual generalization of nilpotent groups in universal algebra.
We have the following (follows from Lemma \ref{LEMSupernilpotentSymmetric}).

\begin{lem}\label{LEMIntroSupernilpotentSymmetric}
Suppose $\mathbf A$ is a finite idempotent supernilpotent
Maltsev algebra.
Then $\mathbf A$ admits
a $(\mathbb Z_N,\lfloor |A|/2\rfloor)$-symmetric term of arity $nN+1$
for any $n\in\mathbb N$, where
$N$ is the product of all primes 
not greater than $|A|$.
\end{lem}

Notice that we cannot 
reduce $\lfloor |A|/2\rfloor$ much as we have the following lower bound.

\begin{lem}[in appendix]\label{LEMIntroLowerBoundSymmetric}
Suppose $h\ge 2$ and $n=4^{h}$.
Then there exists an idempotent supernilpotent Maltsev algebra $\mathbf A$ with $|A|=n$ 
such that for every $N\in\mathbb N$ and every $k<\sqrt{n}/2$ the algebra $\mathbf A$ admits only finitely many $(\mathbb Z_N,k)$-symmetric term operations.
\end{lem}

\subsection{Vector relaxation and higher levels of $\AIP$}\label{SUBSECTIONIntroVectorRelaxation}

Thus, nilpotent groups, which are an obstacle
for combinations of the algorithms without levels,
admit $(\mathbb Z_{N},k)$-symmetric polymorphisms.
It turns out that such polymorphisms
can be used to round solutions
of the $k$-th level of the $\AIP$ relaxation.
This idea originates from a beautiful observation of Libor Barto,
who was the first to systematically study vector minions
over $\mathbb Z$ and $\mathbb Z_p$
similar to the one corresponding to SDP (see \cite{TowardUniversal}).
We would like to emphasize again that the results of this subsection
were obtained in collaboration with Libor Barto and Michael Kompatscher.
A more detailed paper developing these ideas further
will appear soon \cite{futurePaperWIth}.

We will explain how the rounding works using a vector relaxation
that differs from the one introduced in \cite{TowardUniversal}
in that we impose stronger orthogonality and idempotency conditions.
Nevertheless, this relaxation is still equivalent to
$\mathcal Z_p^k$ (see Theorem~\ref{THMIntroVectorRelaxation} below).
For vectors $\mathbf u,\mathbf w\in\mathbb Z_p^{M}$
denote by $\mathbf u^{i}$ the $i$-th coordinate of $\mathbf u$,
by $\mathbf u\odot\mathbf w$ the coordinatewise product of $\mathbf u$ and $\mathbf w$,
that is, $(\mathbf u\odot\mathbf w)^{i} = \mathbf u^{i}\mathbf w^{i}$,
and put
$$\mathfrak w(\mathbf u_1,\dots,\mathbf u_{s}) =
\sum_{i_1<\dots<i_{s}} \mathbf u_1^{i_1}
\mathbf u_2^{i_2}\cdots \mathbf u_s^{i_s}\pmod {p}.$$
Thus, $\mathfrak w(\mathbf u)$ is just
the sum of the coordinates of $\mathbf u$ (modulo $p$),
and $\mathfrak w(\mathbf u,\mathbf w) = \sum_{i<j}\mathbf u^{i}\mathbf w^{j}$.
Note that $\mathfrak w$ is linear in each argument.

Let $\mathcal I$ be an instance of $\CSP(\mathbb A)$ with a set of variables $X$, and let $k\ge 2$.
A \emph{$(\mathbb Z_p,k)$-vector relaxation} of $\mathcal I$  
consists of
vectors $\mathbf v_{x,a}\in \mathbb Z_p^{M}$ (for some $M$) for every variable $x\in X$ and value $a$ from the domain $D_{x}$ of this variable,
and a vector $\mathbf v_{C,\mathbf t}\in \mathbb Z_p^{M}$ for every constraint $C = R(x_1,\dots,x_r)$ of $\mathcal I$ and every tuple $\mathbf t\in R$.
We call all these vectors \emph{the vectors of the relaxation},
and we call $\mathbf v_{x,a}$ and $\mathbf v_{x,b}$ with $a\neq b$,
as well as $\mathbf v_{C,\mathbf t}$ and $\mathbf v_{C,\mathbf t'}$ with $\mathbf t\neq\mathbf t'$,
\emph{neighbors}.
The vectors should satisfy the following conditions:
\begin{itemize}
\item[(s)] $\sum\limits_{a\in D_x}\mathfrak w(\mathbf v_{x,a}) = 1$ for every variable $x\in X$;
\item[(m)] $\mathbf v_{x_j,a} = \sum\limits_{\mathbf t\in R,\ \mathbf t^{j} = a}\mathbf v_{C,\mathbf t}$
for every constraint $C = R(x_1,\dots,x_r)$, every $j\in[r]$, and every $a\in D_{x_j}$;
\item[(o)] $\mathfrak w(\mathbf p_1,\dots,\mathbf p_s) = 0$
whenever each $\mathbf p_j$ is a coordinatewise product of vectors of the relaxation,
the total number of factors in $\mathbf p_1,\dots,\mathbf p_s$ is at most $k$,
and some $\mathbf p_j$ has two neighbors among its factors;
\condexample{For $k=4$, neighbors $\mathbf a,\mathbf b$,
and any vectors $\mathbf c,\mathbf d$ of the relaxation, we have
$$
\mathfrak w(\mathbf a\odot\mathbf b)=
\mathfrak w(\mathbf c,\mathbf a\odot\mathbf b)=
\mathfrak w(\mathbf c,\mathbf a\odot\mathbf b,\mathbf d)=
\mathfrak w(\mathbf a\odot\mathbf b\odot\mathbf c,\mathbf d)=
\mathfrak w(\mathbf a\odot\mathbf b\odot\mathbf c\odot\mathbf d)=
\dots=0;
$$}
\item[(p)] $\mathfrak w(\mathbf p_1,\dots,\mathbf p_i,\dots,\mathbf p_s)
= \mathfrak w(\mathbf p_1,\dots,\mathbf p'_i,\dots,\mathbf p_s)$
whenever each $\mathbf p_j$ is a coordinatewise product of vectors of the relaxation,
the total number of factors in $\mathbf p_1,\dots,\mathbf p_s$ is at most $k$,
some factor occurs at least twice in $\mathbf p_i$, and $\mathbf p'_i$ is obtained from
$\mathbf p_i$ by removing one of these two occurrences.
\condexample{For $k=4$ and any vectors
$\mathbf a,\mathbf b,\mathbf c$ of the relaxation, we have
$$
\mathfrak w(\mathbf b\odot\mathbf b)=\mathfrak w(\mathbf b),\quad
\mathfrak w(\mathbf b\odot\mathbf b,\mathbf c)=
\mathfrak w(\mathbf b,\mathbf c),\quad
\mathfrak w(\mathbf a,\mathbf b\odot\mathbf b,\mathbf c)=
\mathfrak w(\mathbf a,\mathbf b,\mathbf c),\quad\dots
$$}
\end{itemize}

\medskip
\noindent
\begin{minipage}[c]{\dimexpr\textwidth-6cm\relax}
\hspace*{15pt}Let us explain the vector relaxation on a concrete example.
Consider the CSP instance $x\le y$ on the domain $\{0,1\}$.
Its second level vector relaxation assigns a vector to every value of every variable:
$$\mathbf a = \mathbf v_{x,0},\quad \mathbf b = \mathbf v_{x,1},\quad
\mathbf c = \mathbf v_{y,0},\quad \mathbf d = \mathbf v_{y,1},$$
and to every tuple of the constraint:
$$\mathbf p = \mathbf v_{C,(0,0)},\quad \mathbf q = \mathbf v_{C,(0,1)},\quad
\mathbf r = \mathbf v_{C,(1,1)}.$$
\end{minipage}\hfill
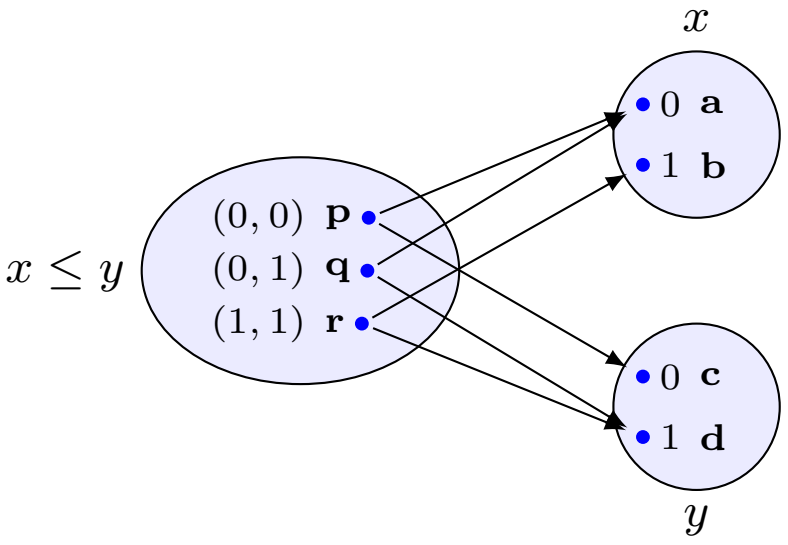
\begin{minipage}[c]{5.6cm}
\centering
\begin{tikzpicture}[
    tuple/.style={inner sep=1pt, font=\scriptsize},
    vec/.style={inner sep=1pt, font=\scriptsize, anchor=west},
    nm/.style={font=\small, inner sep=1pt}]
\draw[fill=blue!8!white] (0,1.40) ellipse (1.05cm and 0.75cm);
\draw[fill=blue!8!white] (2.62,2.30) ellipse (0.55cm and 0.55cm);
\draw[fill=blue!8!white] (2.62,0.50) ellipse (0.55cm and 0.55cm);
\node[nm, anchor=east] at (-1.12,1.40) {$x\le y$};
\node[nm] at (2.62,3.05) {$x$};
\node[nm] at (2.62,-0.25) {$y$};
\foreach \n/\y/\t/\v in {1/1.75/{(0,0)}/p, 2/1.40/{(0,1)}/q, 3/1.05/{(1,1)}/r}{
  \node[tuple, anchor=east] at (0.08,\y) {$\t$};
  \node[vec] (T\n) at (0.12,\y) {$\mathbf \v$};}
\foreach \n/\y/\t/\v in {Xa/2.50/0/a, Xb/2.10/1/b, Yc/0.70/0/c, Yd/0.30/1/d}{
  \node[tuple, anchor=east] (\n) at (2.56,\y) {$\t$};
  \node[vec] at (2.60,\y) {$\mathbf \v$};}
\foreach \s/\t in {T1/Xa,T1/Yc,T2/Xa,T2/Yd,T3/Xb,T3/Yd}
  \draw[-latex, shorten <=0.08cm, shorten >=0.12cm] ([xshift=2pt]\s.east) to ([xshift=-2pt]\t.west);
\foreach \n in {T1,T2,T3} \fill[blue] ([xshift=2pt]\n.east) circle (1.3pt);
\foreach \n in {Xa,Xb,Yc,Yd} \fill[blue] ([xshift=-2pt]\n.west) circle (1.3pt);
\end{tikzpicture}
\end{minipage}
\medskip

\noindent
The conditions of the $(\mathbb Z_p,2)$-vector relaxation for this constraint are the following:
\begin{center}
\begin{tabular}{ll}
\emph{summation (m):} & $\mathbf p+\mathbf q = \mathbf a$,\quad $\mathbf r = \mathbf b$,\quad $\mathbf p = \mathbf c$,\quad $\mathbf q+\mathbf r = \mathbf d$;\\[1mm]
\emph{unit sum (s):} & $\mathfrak w(\mathbf a)+\mathfrak w(\mathbf b) = 1$,\quad $\mathfrak w(\mathbf c)+\mathfrak w(\mathbf d) = 1$;\\[1mm]
\emph{orthogonality (o):} & $\mathfrak w(\mathbf a\odot\mathbf b) = \sum_{i}\mathbf a^{i}\mathbf b^{i} = 0$,\quad
$\mathfrak w(\mathbf c\odot\mathbf d) = 0$,\quad
$\mathfrak w(\mathbf p\odot\mathbf q) = \mathfrak w(\mathbf p\odot\mathbf r) = \mathfrak w(\mathbf q\odot\mathbf r) = 0$;\\[1mm]
\emph{idempotency (p):} & $\mathfrak w(\mathbf p\odot\mathbf p) = \sum_{i}\mathbf p^{i}\mathbf p^{i} = \mathfrak w(\mathbf p)$,\quad
$\mathfrak w(\mathbf a\odot\mathbf a) = \mathfrak w(\mathbf a)$,\quad \dots
\end{tabular}
\end{center}

\begin{thm}[in appendix]\label{THMIntroVectorRelaxation}
Suppose $\mathcal I$ is an instance of $\CSP(\mathbb A)$, $k\in\mathbb N$, 
$p$ is a prime, $k\ge 2$.
Then $\mathcal Z_{p}^{k}$ accepts $\mathcal I$
if and only if $\mathcal I$ has a $(\mathbb Z_p,k)$-vector relaxation.
\end{thm}
One direction is easy to explain.
Consider a connected instance.
Notice that by (m) the sum of the vectors corresponding
to all the values of a variable is the same for every variable.
A vector relaxation gives a solution of $\mathcal Z_p^k$
if we assign to a nonempty partial assignment $y_1\mapsto b_1,\dots,y_s\mapsto b_s$ with $s\le k$ the weight
$$\mathfrak w(\mathbf v_{y_1,b_1}\odot\dots\odot\mathbf v_{y_s,b_s})\in\mathbb Z_p,$$
and similarly use the vectors $\mathbf v_{C,\mathbf t}$ for partial assignments involving constraints.
Then (m) gives the projection equations, (s) says that the weights of the values of every variable sum up to $1$,
(o) gives weight $0$ to inconsistent assignments, and (p) allows us to remove repetitions. 
Finally, summing over all possible values of an additional
variable amounts to summing over all possible values of a variable
already present in the partial assignment, which by (o) and (p)
does not change its weight.
This gives equation~\eqref{eq:AffineSum} in the definition
of $\mathcal Z_p^k$.

For the converse, we first use Theorem~4.4 of \cite{TowardUniversal}
to obtain vectors satisfying (s), (m), and the versions of (o) and (p)
for $\mathfrak w$ with just one argument.
Then Lemma~\ref{LEMAppRepeat} shows how to multiply all the vectors
by the same matrix to achieve (o) and (p) for several arguments
of $\mathfrak w$ while preserving (s) and (m)
and all the values of $\mathfrak w$ with just one argument.

It turns out that a solution of the vector relaxation can be rounded in the following nice way.
This construction comes from the original construction of Libor Barto for the second level \cite{TowardUniversal}.

\begin{lem}[in appendix]\label{LEMIntroRoundingWord}
Suppose $\mathbf v_1,\dots,\mathbf v_s$
are vectors in $\mathbb Z_{p}^{M}$
satisfying conditions (s), (o), and (p) for some $k\ge 2$ (assuming that all of them are neighbors). 
Then there exists a word 
$\alpha$ over $[s]$ of length $n p+1$ for some $n$ 
such that 
$\#_{(i_1,\dots,i_t)}(\alpha)
\equiv \mathfrak w(\mathbf v_{i_1},\dots,\mathbf v_{i_t})
\pmod p$
for all $i_1,\dots,i_t\in[s]$ and $t\le k$.
\end{lem}

Using the Chinese remainder theorem
we can make it stronger.

\begin{cor}[in appendix]\label{CORIntroRoundingWordCRT}
Suppose $\mathbf v_{j,1},\dots,\mathbf v_{j,s}$
are vectors in $\mathbb Z_{p_j}^{M_{j}}$
satisfying conditions (s), (o), and (p) for some $k\ge 2$ (assuming that all of them are neighbors) for $j=1,\dots,r$, 
where $p_1,\dots,p_r$ are distinct primes.
Then there exists a word 
$\alpha$ over $[s]$ of length $n p_1\cdots p_{r}+1$ for some $n$ 
such that 
$\#_{(i_1,\dots,i_t)}(\alpha)
\equiv \mathfrak w(\mathbf v_{j,i_1},\dots,\mathbf v_{j,i_t})
\pmod{p_j}$
for all $j\in[r]$, $i_1,\dots,i_t\in[s]$, and $t\le k$.
\end{cor}

This corollary almost immediately implies the following theorem.

\begin{thm}[in appendix]\label{THMIntroBKZ}
Suppose $\mathbb A$ is a finite structure,
$N=p_1 p_2 \cdots p_{r}$ is a product of distinct primes,  $k\in\mathbb N$, and
$\mathbb A$ has an $(nN+1)$-ary $(\mathbb Z_{N},k)$-symmetric polymorphism for every $n\in\mathbb N$.
Then 
$$\bigwedge\limits_{i\in[r]}\mathcal Z_{p_i}^{k} \text{ solves }\CSP(\mathbb A).$$
\end{thm}

\begin{proof}[Sketch of the proof]
We only explain the idea of the rounding for $p=2$ and $k=2$.
Consider an instance $R(x,\dots)\wedge S(x,\dots)$,
where the variable $x$ has the domain $\{a,b,c\}$,
and let $\mathbf u,\mathbf v,\mathbf w$ be the vectors of the values $a,b,c$ of $x$,
and $\mathbf p_1,\dots,\mathbf p_4$ and $\mathbf q_1,\dots,\mathbf q_4$ the vectors of the tuples of $R$ and $S$
(see Figure \ref{fig:vectorRounding}).
The conditions (m), (s), (o), and (p) of the second level $\mathbb Z_2$-relaxation
for this instance include, for example, $\mathbf p_1+\mathbf p_2 = \mathbf u$, $\mathbf q_2+\mathbf q_3 = \mathbf v$,
$\mathfrak w(\mathbf u)+\mathfrak w(\mathbf v)+\mathfrak w(\mathbf w) = 1$, and $\mathfrak w(\mathbf u\odot\mathbf v) = 0$.

\begin{figure}[!ht]
\centering
\begin{tikzpicture}[
    tuple/.style={inner sep=1pt, font=\scriptsize},
    vec/.style={inner sep=1pt, font=\scriptsize, anchor=west},
    nm/.style={font=\small, inner sep=1pt},
    cell/.style={font=\scriptsize, inner sep=1.2pt},
    lab/.style={font=\scriptsize}]
\draw[fill=blue!8!white] (0,2.55) ellipse (1.05cm and 0.8cm);
\draw[fill=blue!8!white] (0,0.80) ellipse (1.05cm and 0.8cm);
\draw[fill=blue!8!white] (2.62,1.70) ellipse (0.55cm and 0.65cm);
\node[nm, anchor=east] at (-1.12,2.55) {$R$};
\node[nm, anchor=east] at (-1.12,0.80) {$S$};
\node[nm] at (2.62,2.62) {$x$};
\foreach \n/\y/\t in {1/3.06/{(a,a)}, 2/2.72/{(a,b)}, 3/2.38/{(b,c)}, 4/2.04/{(c,a)}}{
  \node[tuple, anchor=east] at (0.08,\y) {$\t$};
  \node[vec] (P\n) at (0.12,\y) {$\mathbf p_{\n}$};}
\foreach \n/\y/\t in {1/1.31/{(a,b)}, 2/0.97/{(b,a)}, 3/0.63/{(b,c)}, 4/0.29/{(c,c)}}{
  \node[tuple, anchor=east] at (0.08,\y) {$\t$};
  \node[vec] (Q\n) at (0.12,\y) {$\mathbf q_{\n}$};}
\foreach \n/\y/\v in {a/2.05/u, b/1.70/v, c/1.35/w}{
  \node[tuple, anchor=east] (X\n) at (2.56,\y) {$\n$};
  \node[vec] at (2.60,\y) {$\mathbf \v$};}
\foreach \s/\t in {P1/Xa, P2/Xa, P3/Xb, P4/Xc, Q1/Xa, Q2/Xb, Q3/Xb, Q4/Xc}
  \draw[-latex, shorten <=0.08cm, shorten >=0.12cm] ([xshift=2pt]\s.east) to ([xshift=-2pt]\t.west);
\foreach \n in {P1,P2,P3,P4,Q1,Q2,Q3,Q4} \fill[blue] ([xshift=2pt]\n.east) circle (1.3pt);
\foreach \n in {Xa,Xb,Xc} \fill[blue] ([xshift=-2pt]\n.west) circle (1.3pt);
\begin{scope}[xshift=5cm, yshift=2.4cm]
\draw[step=0.45, gray!60] (0,-1.35) grid (2.7,0);
\foreach \r/\y/\l/\v in {1/-0.225/a/u, 2/-0.675/b/v, 3/-1.125/c/w}{
  \node[lab] at (-0.25,\y) {$\mathbf \v$};
  \node[lab] at (2.95,\y) {$\l$};}
\foreach \j/\d in {1/1,2/0,3/1,4/0,5/1,6/1} \node[cell] at ({0.45*\j-0.27},-0.225) {$\d$};
\foreach \j/\d in {1/0,2/1,3/0,4/1,5/1,6/1} \node[cell] at ({0.45*\j-0.27},-0.675) {$\d$};
\foreach \j/\d in {1/0,2/0,3/1,4/1,5/0,6/1} \node[cell] at ({0.45*\j-0.27},-1.125) {$\d$};
\foreach \j in {1,...,6} \draw[-latex, blue, thick] ({0.45*\j-0.09},0.12) -- ({0.45*\j-0.09},-1.5);
\end{scope}
\draw[-stealth, line width=10pt, gray!40] (8.2,1.70) -- (9.6,1.70);
\begin{scope}[xshift=10cm, yshift=2.4cm]
\draw[step=0.45, gray!60] (0,-1.35) grid (2.7,0);
\foreach \r/\y/\v in {1/-0.225/u, 2/-0.675/v, 3/-1.125/w}{
  \node[lab] at (-0.25,\y) {$\mathbf \v$};}
\foreach \j/\d in {1/a,2/{},3/a,4/{},5/a,6/a} \node[cell] at ({0.45*\j-0.27},-0.225) {$\d$};
\foreach \j/\d in {1/{},2/b,3/{},4/b,5/b,6/b} \node[cell] at ({0.45*\j-0.27},-0.675) {$\d$};
\foreach \j/\d in {1/{},2/{},3/c,4/c,5/{},6/c} \node[cell] at ({0.45*\j-0.27},-1.125) {$\d$};
\foreach \j in {1,...,6} \draw[-latex, blue, thick] ({0.45*\j-0.09},0.12) -- ({0.45*\j-0.09},-1.5);
\end{scope}
\draw[-latex, dotted, blue, line width=1.2pt] (5,2.75) -- (7.7,2.75);
\draw[-latex, dotted, blue, line width=1.2pt] (10,2.75) -- (12.7,2.75);
\end{tikzpicture}
\caption{Rounding of a vector relaxation}\label{fig:vectorRounding}
\end{figure}
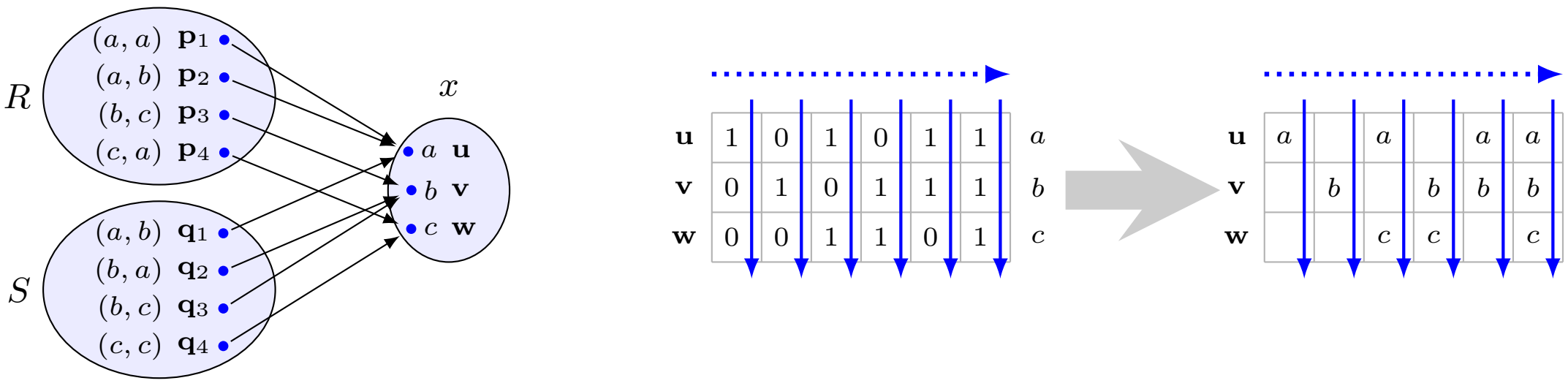

Suppose
$\mathbf u = (1,0,1,0,1,1)$, $\mathbf v = (0,1,0,1,1,1)$, $\mathbf w = (0,0,1,1,0,1)$
(these vectors satisfy unit sum and orthogonality).
Write them as the rows of a matrix, replace every $1$ in the row of $\mathbf u$ (resp. $\mathbf v$, $\mathbf w$) by $a$ (resp. $b$, $c$),
and read the matrix column by column, from top to bottom, skipping zeros 
(see the right part of Figure \ref{fig:vectorRounding}).
We obtain the word $(a,b,a,c,b,c,a,b,a,b,c)$,
whose length is odd by the unit sum condition.
Suppose for simplicity that all the words have this length.
Otherwise, we first make their lengths equal as explained in the appendix.
We round $x$ using a $(\mathbb Z_2,2)$-symmetric polymorphism $\mathfrak{t}$ of this arity.
$$x:= \mathfrak{t}(a,b,a,c,b,c,a,b,a,b,c).$$
The order of the rows was our choice.
If we put $\mathbf v$ above $\mathbf u$, we get
$$\mathfrak{t}(a,b,a,c,b,c,\underline{b,a},\underline{b,a},c),$$
that is, $a$ and $b$ are swapped in every column where both $\mathbf u$ and $\mathbf v$ have $1$.
Every such swap changes $\#_{ab}$ and $\#_{ba}$ by one,
and the number of such columns is $\sum_i\mathbf u^{i}\mathbf v^{i} = \mathfrak w(\mathbf u\odot\mathbf v)\equiv 0\pmod 2$ by orthogonality.
Hence the two words are $(\mathbb Z_2,2)$-equivalent, and $\mathfrak{t}$ returns the same value.

In the same way, we can read the vectors $\mathbf p_1,\dots,\mathbf p_4$ of $R$,
obtaining a word of tuples of $R$;
since $\mathfrak{t}$ is a polymorphism, applying $\mathfrak{t}$ to it coordinatewise gives a tuple of $R$,
and the summation and orthogonality conditions guarantee that its first coordinate is the value of $x$ chosen above.
Thus, all the constraints are satisfied.
\end{proof}

Thus, combining Theorem~\ref{THMIntroBKZ} with
Lemma~\ref{LEMIntroSupernilpotentSymmetric}, we obtain the following corollary.


\begin{cor}\label{CORIntroSupernilpotentAIP}
Suppose $\mathbb A$ is a finite structure having a Maltsev polymorphism $\mathfrak m$
such that the algebra $(A;\mathfrak m)$ is supernilpotent,
$k=\lfloor |A|/2\rfloor$.
Then 
$\bigwedge\limits_{\text{prime }p\le |A|}\mathcal Z_{p}^{k}$ solves $\CSP(\mathbb A)$, and therefore
$\AIP^{k}$ solves $\CSP(\mathbb A)$.
\end{cor}

A function $\mathfrak f$ is called \emph{weakly $(\mathbb Z_N,k)$-symmetric}
if it satisfies all identities
$\mathfrak f(\mathbf u)\approx\mathfrak f(\mathbf v)$,
where $\mathbf u\longsim{\mathbb Z_N,k}\mathbf v$
and $\mathbf u$ and $\mathbf v$ contain exactly the same set of variables.
For example, a weakly $(\mathbb Z_2,1)$-symmetric function $\mathfrak{t}$ satisfies
$\mathfrak{t}(x,x,y,y,y)\approx \mathfrak{t}(x,x,x,x,y)$,
but it does not have to satisfy
$\mathfrak{t}(z,z,y,y,y) \approx \mathfrak{t}(z,z,x,x,y)$,
since the variable $x$ appears only on the right-hand side.
Note that weakly alternating functions from Table~\ref{TableCharacterizationIntro}
are defined in the same spirit, and they characterize $\ArcCons+\AIP$.

\begin{thm}[in appendix]\label{THMIntroWeakZNkRounding}
Suppose $\mathbb A$ is a finite structure,
$N=p_1 p_2 \cdots p_{r}$ is a product of distinct primes,  $k\in\mathbb N$, and
$\mathbb A$ has an $(nN+1)$-ary weakly $(\mathbb Z_{N},k)$-symmetric polymorphism for every $n\in\mathbb N$.
Then 
$$\ArcCons+\bigwedge\limits_{i\in[r]}\mathcal Z_{p_i}^{k} \text{ solves }\CSP(\mathbb A)\quad\quad\text{ and, therefore, }\quad\quad \ArcCons+\AIP^{k} \text{ solves }\CSP(\mathbb A).$$ 
\end{thm}

Let us explain how the rounding changes.
In the rounding for Theorem~\ref{THMIntroBKZ}, the word of $x$ and the projection
of the word of a constraint containing $x$ may contain different letters,
and a weakly $(\mathbb Z_N,k)$-symmetric polymorphism cannot be applied.
Arc consistency fixes this.
We first run arc consistency and then build the vector relaxation on the reduced instance.
When rounding, we append to the word of every variable $x$
every value of its (reduced) domain $D_x$ repeated $L = N\cdot k!$ times,
and to the word of every constraint every remaining tuple repeated $L$ times.
Since every binomial coefficient $\binom{cL}{s}$ with $c\ge 1$ and $1\le s\le k$ is divisible by $N$,
this does not change the numbers of scattered subwords of length at most $k$ modulo $N$,
and the length of the words is still $1$ modulo $N$,
so the rounding works as before.
On the other hand, by arc consistency,
every word obtained for $x$, either from its own vectors or as a projection of the word of a constraint,
now contains exactly the letters from $D_x$.
Therefore, we only need those identities from the definition of
$(\mathbb Z_N,k)$-symmetry in which exactly the same variables
occur on both sides, that is, the identities defining
weak $(\mathbb Z_N,k)$-symmetry.

\subsection{Palette weakly symmetric polymorphisms}\label{SUBSECTIONIntroPWS}

In this section we show how to combine the two ideas.
As in Section~\ref{SUBSECTIONIntroCharacterization},
a function $\mathfrak{f}$ whose arguments are divided into blocks of sizes $k_1,\dots,k_\ell$ is called
\emph{$(\overline{k_1},\dots,\overline{k_\ell})$-palette $(\mathbb Z_N,k)$-symmetric} if
$\mathfrak{f}(\mathbf a_1,\dots,\mathbf a_\ell) = \mathfrak{f}(\mathbf b_1,\dots,\mathbf b_\ell)$
for all palette tuples such that $\mathbf a_i\longsim{\mathbb Z_N,k}\mathbf b_i$ for every $i\in[\ell]$;
and $\mathfrak{f}$ is called 
\emph{$(\overline{k_1},\dots,\overline{k_\ell})$-palette weakly $(\mathbb Z_N,k)$-symmetric} if
$\mathfrak{f}(\mathbf a_1,\dots,\mathbf a_\ell)
= \mathfrak{f}(\mathbf b_1,\dots,\mathbf b_\ell)$
for all palette tuples such that
$\mathbf a_i\longsim{\mathbb Z_N,k}\mathbf b_i$
and $\mathbf a_i$ and $\mathbf b_i$ contain exactly the same elements
for every $i\in[\ell]$.

In the same way as palette symmetric polymorphisms
round the output of $\Singl(\BLP+\AIP)$,
palette $(\mathbb Z_{p},k)$-symmetric and palette weakly $(\mathbb Z_{p},k)$-symmetric polymorphisms
round the output of the singleton versions of $\mathcal Z_p^{k}$ and $\ArcCons+\mathcal Z_p^{k}$.

\begin{thm}[in appendix]\label{THMIntroZNkSymmetricAIP}
Suppose $\mathbb A$ is a finite structure, $N=p_1p_2\cdots p_r$ is a product of distinct primes, and $k\in\mathbb N$.
\begin{enumerate}
\item[(1)] If $\mathbb A$ has an
$(\underbrace{\overline{mN+1},\dots,\overline{mN+1}}_{\ell})$-palette
$(\mathbb Z_N,k)$-symmetric polymorphism for all $m,\ell\in\mathbb N$,
then $\Singl\bigwedge\limits_{i\in[r]}\mathcal Z_{p_i}^{k}$, and therefore $\Singl\AIP^{k}$, solves $\CSP(\mathbb A)$.
\item[(2)] If $\mathbb A$ has an
$(\underbrace{\overline{mN+1},\dots,\overline{mN+1}}_{\ell})$-palette
weakly $(\mathbb Z_N,k)$-symmetric polymorphism for all $m,\ell\in\mathbb N$,
then $\Singl(\ArcCons+\bigwedge\limits_{i\in[r]}\mathcal Z_{p_i}^{k})$, and therefore $\Singl(\ArcCons+\AIP^{k})$, solves $\CSP(\mathbb A)$.
\end{enumerate}
\end{thm}

\begin{proof}[Sketch of the proof]
Suppose the singleton algorithm accepts an instance $\mathcal I$.
Then for every remaining pair $(y,b)$, that is, a variable $y$ and a value $b$ in its reduced domain,
the algorithm $\bigwedge_{i}\mathcal Z_{p_i}^{k}$ (respectively, $\ArcCons+\bigwedge_{i}\mathcal Z_{p_i}^{k}$) accepts the instance
in which $y$ is fixed to $b$.
We round all these solutions simultaneously, using one block of the polymorphism for every pair $(y,b)$:
in the block of $(y,b)$ we put the words obtained from the solution with $y = b$,
as in the sketch of the proof of Theorem~\ref{THMIntroBKZ}.
As before, we can make all the words have the same length $mN+1$
(see Section~\ref{SUBSECTIONAppendixRounding}).
For every variable $x$ we get a palette tuple:
every value $a$ of $x$ that appears in it is a remaining value,
and the block of $(x,a)$ is entirely filled with $a$, since there $x$ is fixed to $a$.
The same holds for the projections of the words of constraints.
Thus, all the identities used in the rounding are applied only to palette tuples,
inside every block we only need $(\mathbb Z_N,k)$-symmetry (or its weak version),
and the arguments from the proofs of Theorems~\ref{THMIntroBKZ} and \ref{THMIntroWeakZNkRounding}
work block by block, exactly as for $\Singl(\BLP+\AIP)$ in \cite{mysingletonpaper}.
\end{proof}

In view of this sufficient condition, it remains to establish the existence of the corresponding term operations.
Such term operations are constructed in Section~\ref{SECTIONExistenceOfPalette}: the three cases of the following theorem are proved in Corollaries~\ref{CORMainTaylorNonidempotent}, \ref{CORMainMaltsev}, and \ref{CORMainConservative}, respectively.


\begin{thm}\label{THMIntroTaylorHasPWS}
Suppose $\mathbf A$ is a finite algebra, $N$ is the product of all primes $p\le |A|$, $k=\lfloor |A|/2\rfloor$, and $m,\ell\in\mathbb N$.
\begin{enumerate}
\item[(1)] If $\mathbf A$ has a WNU term, then
$\mathbf A$ has a
$(\underbrace{\overline{mN+1},\dots,\overline{mN+1}}_{\ell})$-palette weakly
$(\mathbb Z_N,k)$-symmetric term.
\item[(2)] If $\mathbf A$ has a Maltsev term, then
$\mathbf A$ has a
$(\underbrace{\overline{mN+1},\dots,\overline{mN+1}}_{\ell})$-palette
$(\mathbb Z_N,k)$-symmetric term.
\item[(3)] If $\mathbf A$ is conservative and has a WNU term, then
$\mathbf A$ has a
$(\underbrace{\overline{2m+1},\dots,\overline{2m+1}}_{\ell})$-palette weakly
$(\mathbb Z_2,1)$-symmetric term.
\end{enumerate}
\end{thm}

Applying Theorem \ref{THMIntroTaylorHasPWS}
to the algebra of polymorphisms of a relational structure
and using Theorem~\ref{THMIntroZNkSymmetricAIP},  
we obtain our main results for relational structures.

\begin{cor}\label{CORIntroMainResults}
Suppose $\mathbb A$ is a finite relational structure and $k=\lfloor |A|/2\rfloor$.
\begin{enumerate}
\item[(1)] If $\mathbb A$ has a WNU polymorphism,
then $\Singl(\ArcCons+\AIP^{k})$ and $\Singl(\ArcCons+\bigwedge\limits_{\text{prime }p\le |A|}\mathcal Z_{p}^{k})$ solve $\CSP(\mathbb A)$ (Theorem~\ref{THMMainUniversalAlgorithm}).
\item[(2)] If $\mathbb A$ has a Maltsev polymorphism,
then $\Singl(\AIP^{k})$ and $\Singl(\bigwedge\limits_{\text{prime }p\le |A|}\mathcal Z_{p}^{k})$ solve $\CSP(\mathbb A)$ (Theorem~\ref{THMMainMaltsev}).
\item[(3)] If $\mathbb A$ contains all unary relations and has a WNU polymorphism,
then $\Singl(\ArcCons+\mathcal Z_{2})$ solves $\CSP(\mathbb A)$ (Theorem~\ref{THMMainConservative}).
\end{enumerate}
\end{cor}

Our main results also hold for multi-sorted CSPs,
where different coordinates of relations (and hence different variables)
may have different domains,
and then the level depends only on the maximal size of the domains,
not on the size of their union.
Indeed, the rounding works for every sort separately,
and in Section~\ref{SECTIONExistenceOfPalette} we construct the required terms
simultaneously for several algebras $\mathbf A_1,\dots,\mathbf A_s$,
which is exactly what a multi-sorted structure needs.
We did not formulate our results in this generality
because the multi-sorted definitions, though very natural,
would make the statements more cumbersome.
The easiest way to formulate this without introducing new notions
is to bound the projections of the relations:

\begin{cor}\label{CORIntroMainResultsProjections}
Suppose $\mathbb A$ is a finite relational structure such that
$|\proj_{i}(R^{\mathbb A})|\le n$ for every relation $R$ of $\mathbb A$
and every $i\in[\arity(R)]$, and $k=\lfloor n/2\rfloor$.
\begin{enumerate}
\item[(1)] If $\mathbb A$ has a WNU polymorphism,
then $\Singl(\ArcCons+\AIP^{k})$ and $\Singl(\ArcCons+\bigwedge\limits_{\text{prime }p\le n}\mathcal Z_{p}^{k})$ solve $\CSP(\mathbb A)$.
\item[(2)] If $\mathbb A$ has a Maltsev polymorphism,
then $\Singl(\AIP^{k})$ and $\Singl(\bigwedge\limits_{\text{prime }p\le n}\mathcal Z_{p}^{k})$ solve $\CSP(\mathbb A)$.
\end{enumerate}
\end{cor}
\begin{proof}
Consider the algebra of polymorphisms of $\mathbb A$.
Since every projection of a relation of $\mathbb A$
is a subuniverse of this algebra, we can apply
Corollary~\ref{CORMainTaylorNonidempotent} or Corollary \ref{CORMainMaltsev} to all the corresponding
subalgebras simultaneously.
Thus, we obtain a polymorphism having the required
palette symmetry on every such projection.
Since every remaining value of a variable belongs to
the corresponding projection of every constraint containing
this variable, this is sufficient for the rounding
in Theorem \ref{THMIntroZNkSymmetricAIP}.
\end{proof}


Notice that we cannot 
reduce $\lfloor |A|/2\rfloor$ much using our approach as we have the following lower bound
for the palette weakly $(\mathbb Z_N,k)$-symmetric terms.

\begin{lem}[in appendix]\label{LEMIntroLowerBound}
Suppose $h\ge 2$ and $n=4^{h}$.
Then there exist an idempotent supernilpotent Maltsev algebra $\mathbf A$ with $|A|=n$ and $M\in\mathbb N$
such that for all $N\in\mathbb N$, $k<\sqrt{n}/2$, and $m,\ell\ge M$
the algebra $\mathbf A$ has no
$(\underbrace{\overline{mN+1},\dots,\overline{mN+1}}_{\ell})$-palette weakly
$(\mathbb Z_N,k)$-symmetric term operation.
\end{lem}




\section{Preliminaries}\label{SECTIONPreliminaries}


\subsection{Necessary definitions}
\textbf{Algebras.}
We denote algebras by bold letters $\mathbf{A},\mathbf{B}, \mathbf C,\dots$, 
their domains by $A,B,C,\dots$, 
and the basic operations
by $\mathfrak f^{\mathbf A},\mathfrak f^{\mathbf B}, \mathfrak g^{\mathbf C},\dots$.
We use standard universal algebraic notions of term operation, subalgebra,  factor algebra, product of algebras,
see~\cite{bergman2011universal}.
Algebras are called \emph{similar} if they have the same signature.
We write $\mathbf B\le \mathbf A$ if $\mathbf B$ is a subalgebra of $\mathbf A$.
By $\Clo(\mathbf A)$ we denote the set of all term operations in $\mathbf A$, i.e. 
the clone generated by the basic operations of $\mathbf A$.
An algebra is called 
\emph{idempotent} if all of its operations are idempotent.
In this paper we are only interested in finite idempotent Taylor algebras.
An algebra is called \emph{Taylor} if 
it satisfies a nontrivial idempotent identity. 
To distinguish identities and equations, we use $\approx$ instead of 
$=$ for identities. 
Thus, whenever we use the symbol $\approx$, we assume that all variable symbols (usually $x,y,z$) are universally quantified.
For example, an operation $\mathfrak m$ is called \emph{Maltsev} 
if $\mathfrak m(x,x,y) \approx \mathfrak m(y,x,x)\approx y$.
We call an algebra \emph{Maltsev} if it admits a 
Maltsev term.
There are many equivalent definitions of Taylor algebras 
\cite{Taylor1977,siggers2010strong,KozikKrokhinValerioteWillard2015}.
We will need only the following.

\begin{thm}\label{THMMinimalTaylorClassification}
Suppose $\mathbf A$ is a finite idempotent algebra. Then the following conditions are equivalent:
\begin{enumerate}
    \item $\mathbf A$ is a Taylor algebra;
    \item $\mathbf A$ has a WNU term operation of any prime arity $p>|A|$ \cite{MarotiMcKenzie,barto2012absorbing};
    \item $\mathbf A$ has a cyclic term operation of any prime arity $p>|A|$, 
    i.e. an operation $\mathfrak f$ satisfying
    $$\mathfrak f(x_1,x_2,\dots,x_p) \approx \mathfrak f(x_2,x_3,\dots,x_p,x_1) \cite{barto2012absorbing};$$
    \item $\mathbf A$ has an XY-symmetric term operation of any prime arity $p>|A|$, 
    i.e. an operation $\mathfrak f$ such that 
    $\mathfrak f(a_1,\dots,a_p) = \mathfrak f(a_{\sigma(1)},\dots,a_{\sigma(p)})$ 
    for any 
    $a_1,\dots,a_p\in A$ and any permutation $\sigma$ on $[p]$ 
    such that 
    $|\{a_1,\dots,a_p\}|=2$
    \cite{zhuk2024simplified}.
\end{enumerate}
\end{thm}

We will need XY-symmetric terms not only of prime arities, that is why we formulate a stronger result for this case.
\begin{lem}[Theorem 2 in \cite{zhuk2024simplified}]\label{LEMXYSymmetricOddArity}
Suppose $\mathbf A$ is a finite algebra having a WNU term operation of an odd arity $n$.
Then $\mathbf A$ has an XY-symmetric term operation of arity $n$.
\end{lem}

In this paper we assume that every algebra is finite, idempotent, and  Taylor.
By $0_{\mathbf A}$ we denote the equality relation on $A$, which is 
the 0-congruence on $\mathbf A$.
An algebra $(A;F_{A})$ is called \emph{polynomially complete (PC)}
if the clone generated by $F_{A}$ and all constants on $A$ is the clone of all operations on $A$
(see \cite{istinger1979characterization,lausch2000algebra}).

By $\mathcal V_{k}$ we denote the class 
of finite algebras $\mathbf A = (A;\mathfrak w^{\mathbf A})$ 
whose basic operation 
$\mathfrak w^{\mathbf A}$ is a $k$-ary idempotent WNU operation.
So the symbol $\mathfrak w$ always means the basic operation of an algebra from 
$\mathcal V_k$.
Since we only consider finite algebras, $\mathcal V_{k}$ is not a variety.
For a prime $p$ not dividing $k$ by $\mathbf Z_p$
we denote the algebra whose 
domain is $\{0,1,\dots,p-1\}$ and whose 
basic operation
$\mathfrak w^{\mathbf Z_{p}}$ is $a\cdot x_1+\dots+a\cdot x_{k} \pmod p$, 
where $a\cdot k = 1 \pmod p$ and  $k$ is specified by 
the membership in 
 $\mathcal V_{k}$.

For an algebra $\mathbf A\in \mathcal V_{k}$ and 
$\mathfrak h\colon A\to A$ such that $\mathfrak h\circ \mathfrak h = \mathfrak h$
by $\mathfrak h(\mathbf A)$ we denote the \emph{retract algebra}
whose domain is the image of $\mathfrak h$ and whose 
only operation $\mathfrak w$ is defined by
$\mathfrak w^{\mathfrak h(\mathbf A)}(x_1,\dots,x_k):=
\mathfrak h(\mathfrak w^{\mathbf A}(x_1,\dots,x_k))$.
For a function $\mathfrak h$, we denote its image by $\Image(\mathfrak h)$.
It is not hard to verify that 
$\mathfrak h(\mathbf A)\in\mathcal V_{k}$.


\textbf{Notations.}
A relation $R\subseteq A_{1}\times\dots\times A_{s}$ is called \emph{subdirect} if
$\proj_{i}(R) = A_{i}$ for every $i\in [s]$.
We write 
$\mathbf R\le_{sd}\mathbf A_{1}\times\dots\times \mathbf A_{m}$ if 
$R$ is a subdirect relation and $\mathbf R\le\mathbf A_{1}\times\dots\times \mathbf A_{m}$.
For an algebra $\mathbf A$ and $R\subseteq A^{n}$ by 
$\Sg_{\mathbf A}(R)$ we denote the minimal 
subuniverse of $\mathbf A^{n}$ containing $R$, that is 
\emph{the subuniverse of $\mathbf A^{n}$ generated from $R$}.
Notice that if $R = \{\alpha_1,\dots,\alpha_n\}$ then 
$\Sg_{\mathbf A}(R) = \{\mathfrak t^{\mathbf A}(\alpha_1,\dots,\alpha_n)\mid 
\mathfrak t\text{ is a term over }x_1,\dots,x_n\}$.
We say that 
\emph{a tuple $(a_1,\dots,a_n)$ generates an algebra $\mathbf A$} if
$\Sg_{\mathbf A}(\{a_1,\dots,a_n\}) = A$.
For an equivalence relation $\sigma$ on $A$ and $a\in A$ by $a/\sigma$ we denote the equivalence 
class containing $a$.
For an equivalence relation $\sigma$ on $A$ and 
$B\subseteq A$ denote 
$B/\sigma=\{b/\sigma\mid b\in B\}$.

For two binary relations $\delta_{1}\subseteq A_{1}\times A_{2}$ 
and $\delta_{2}\subseteq A_{2}\times A_{3}$ 
by $\delta_{1}\circ\delta_2$ we denote the composition, i.e. the binary 
relation 
$\{(a,b)\mid \exists c\colon (a,c)\in\delta_1\wedge (c,b)\in\delta_2\}$.
 Similarly, for $B\subseteq A_{1}$ and $\delta\subseteq A_{1}\times A_{2}$ put 
 $B\circ\delta = \{c\mid \exists b\in B \colon (b,c)\in\delta\}$.
A binary subdirect relation $\delta\subseteq A\times B$ 
is called \emph{linked} if
the bipartite graph corresponding to $\delta$ is connected.


\textbf{Irreducible congruences.}
A congruence $\sigma$ on $\mathbf A$ is called \emph{irreducible} if 
there are no subalgebras 
$\mathbf S_{1},\mathbf S_{2},\dots,\mathbf S_{k}\le \mathbf A/\sigma \times \mathbf A/\sigma$ 
such that 
$0_{\mathbf A/\sigma} = S_{1}\cap S_{2}\cap \dots\cap S_{k}$ and 
$0_{\mathbf A/\sigma} \neq S_{i}$ for every $i\in[k]$. 
Similarly, we say that 
a congruence 
$\sigma$ is \emph{$\wedge$-irreducible} if it cannot be represented as 
an intersection of other congruences $\sigma_1,\dots,\sigma_n$ on $\mathbf A$.
Thus, the only difference between these two notions is that in one of them we allow any 
binary subalgebras and in another only congruences.
For a $\wedge$-irreducible congruence by $\sigma^{+}$ we denote the minimal congruence above $\sigma$.

\textbf{Bridges.}
Suppose $\sigma_{1}$ and $\sigma_{2}$ are congruences on $\mathbf D_{1}$ and $\mathbf D_{2}$, respectively.
A relation $\delta\le \mathbf D_{1}^{2}\times \mathbf D_{2}^{2}$ is called \emph{a bridge} from $\sigma_{1}$ to $\sigma_{2}$ if the following conditions hold:
\begin{enumerate}
    \item $(a_1,a_2,a_3,a_4)\in \delta\wedge 
    (a_1,b_1)\in \sigma_1\wedge (a_2,b_2)\in \sigma_1
    \wedge 
    (a_3,b_3)\in \sigma_2
    \wedge (a_4,b_4)\in \sigma_2\Longrightarrow (b_1,b_2,b_3,b_4)\in \delta$;
\item $\proj_{1,2}(\delta) \supsetneq \sigma_{1}$,
$\proj_{3,4}(\delta) \supsetneq \sigma_{2}$,
\item $(a_{1},a_2,a_{3},a_{4})\in \delta$ implies
$(a_1,a_2)\in \sigma_{1}\Leftrightarrow (a_3,a_4)\in \sigma_{2}.$
\end{enumerate}

An example of a bridge 
is the 
relation 
$\delta=\{(a_{1},a_{2},a_{3},a_{4})\mid
a_{1},a_{2},a_{3},a_{4}\in  \mathbb Z_{4}:
a_{1}-a_{2} = 2 a_{3} - 2 a_{4}\}$.
We can check that 
$\delta$ is a bridge from 
the equality relation (0-congruence) on $\mathbf Z_{4}$ 
to the $(mod\;2)$-equivalence relation on $\mathbf Z_4$.
The notion of a bridge is strongly related to other notions in Universal Algebra and Tame Congruence Theory
such as similarity and centralizers
(see \cite{willard2025zhuksbridgescentralizerssimilarity} for the detailed comparison).
For a bridge $\delta$ by $\trace(\delta)$ we denote 
the binary relation defined by 
$\trace(\delta)(x,y) = \delta(x,x,y,y)$.

We can compose a bridge $\delta_1$ from 
$\sigma_0$ to $\sigma_1$ and a bridge $\delta_{2}$ from $\sigma_1$ to 
$\sigma_2$ using the following formula:
$$\delta(x_1,x_2,z_{1},z_{2}) = \exists y_{1}\exists y_{2}\; \delta_{1}(x_{1},x_{2},y_{1},y_{2})\wedge \delta_{2}(y_{1},y_{2},z_{1},z_{2}).$$
We can prove (Lemma 28 in \cite{zhuk2024simplified}) that $\delta$ is a bridge from $\sigma_0$ to $\sigma_2$ 
whenever the congruence $\sigma_1$ is irreducible.
Moreover, $\trace(\delta) = \trace(\delta_1)\circ \trace(\delta_2)$.

%

\subsection{Two types of irreducible congruences}

An irreducible congruence $\sigma$ on $\mathbf A$ is called \emph{linear} if
there exists a bridge $\delta$ 
from $\sigma$ to $\sigma$ such that 
$\trace(\delta)\supsetneq \sigma$.
An irreducible congruence that is not linear is called \emph{a PC congruence}.
Note that a different definition is provided in \cite{zhuk2024simplified}; however, as shown in Lemma 7 of \cite{zhuk2024simplified}, it is equivalent to the one presented here.


Notice that a congruence $\sigma$ is 
an irreducible/PC/linear congruence if and only if 
$0_{\mathbf A/\sigma}$ is an irreducible/PC/linear congruence.
An irreducible congruence $\sigma$ on $\mathbf A\in \mathcal V_{k}$ is called \emph{perfect linear} if 
there exists a bridge $\delta$
from $\sigma$ to $\sigma$ such that 
$\trace(\delta) = A^{2}$. 
This definition differs from the original one, but it is equivalent by Lemma 27 of \cite{zhuk2024simplified}. 
An alternative equivalent characterization follows from commutator theory:
$\sigma$ is perfect linear iff 
$\sigma^{+}$ is abelian and 
the centralizer of $\sigma^{+}$ modulo $\sigma$ is the 1-congruence
\cite{willard2025zhuksbridgescentralizerssimilarity}.



Another important fact is that 
a bridge can only connect congruences of the same type.


\begin{lem}[Lemmas 8 and 10 in \cite{zhuk2024simplified}]\label{LEMNoBridgeBetweenDifferentTypes}

Suppose $\sigma_1$ is a linear/PC/perfect linear congruence on $\mathbf A_{1}$, 
$\sigma_2$ is an irreducible congruence on $\mathbf A_{2}$, 
there is a bridge from $\sigma_1$ to $\sigma_2$.
Then $\sigma_2$ is a linear/PC/perfect linear congruence.
Moreover, if $\sigma_1$ is a PC congruence, then 
$\mathbf A_1/\sigma_1\cong \mathbf A_2/\sigma_2$.
\end{lem}

The following claims justify the names chosen for the two types:
\begin{lem}[Theorem~6.4 and Remark~6.5 in \cite{willard2025zhuksbridgescentralizerssimilarity}, Lemma 11 in \cite{zhuk2024simplified}]\label{LEMLInearOnTheTopIsEasy} 
Suppose $\sigma$ is a maximal linear congruence on $\mathbf A\in\mathcal V_{k}$.
Then $\mathbf A/\sigma\cong \mathbf Z_{p}$ for some prime $p$.
\end{lem}

Notice that $0_{\mathbf Z_p}$ is a perfect linear congruence on $\mathbf Z_p$.


\begin{lem}[Lemma 12 in \cite{zhuk2024simplified}]\label{LEMPCOnTheTopIsEasy}
Suppose $\sigma$ is a maximal PC congruence on a BA and center free algebra $\mathbf A\in\mathcal V_k$. 
Then $\mathbf A/\sigma$ is a PC algebra.
\end{lem}




\textbf{$\boxtimes$-product of $\mathbf B$ and $\mathbf Z_{p}$.} 
For $x = (a,b)$
by $x^{(1)}$ and  $x^{(2)}$ we denote 
$a$ and $b$ respectively.
For an algebra $\mathbf B=(B;\mathfrak g^{\mathbf B})$ by 
$\mathbf B\boxtimes \mathbf Z_{p}$ we denote 
the set of algebras $\mathbf A$ such that 
$A = B\times  Z_{p}$, 
$(\mathfrak g^{\mathbf A}(x_1,\dots,x_n))^{(1)} =
\mathfrak g^{\mathbf B}(x_1^{(1)},\dots,x_n^{(1)})$
and 
$(\mathfrak g^{\mathbf A}(x_1,\dots,x_n))^{(2)} = 
\mathfrak f(x_1^{(1)},\dots,x_{n}^{(1)})
+a_1 x_1^{(2)}+\dots+a_n x_{n}^{(2)}$
for some mapping
$\mathfrak f\colon B^{n}\to \mathbb Z_{p}$
and 
$a_{1},\dots,a_n\in \mathbb Z_{p}$.
Notice that 
any $m$-ary term operation of $\mathbf C\in \mathbf B\boxtimes \mathbf Z_{p}$
is also determined by its behavior on the first coordinate, the corresponding coefficients 
$a_1,\dots,a_m$, and a mapping 
$\mathfrak f\colon B^{m}\to \mathbb Z_{p}$.

\begin{lem}[Theorem 52 in \cite{zhuk2024simplified}, Theorem~6.4 in \cite{willard2025zhuksbridgescentralizerssimilarity}]\label{ExistenceOfInjectiveHomomorphismTHM}
Suppose 
$\mathbf A\in \mathcal V_{k}$,
$0_{\mathbf A}$ is a perfect linear congruence.
Then there exist a prime $p$, an algebra $\mathbf C\in (\mathbf A/0_{\mathbf A}^{+}\boxtimes\mathbf Z_{p})\cap \mathcal V_{k}$ and an injective homomorphism $\mathfrak h\colon \mathbf A\to \mathbf C$
such that 
$\mathfrak h(a)^{(1)} = a/0_{\mathbf A}^{+}$ for every $a\in A$.
\end{lem}

Notice that Lemmas \ref{LEMLInearOnTheTopIsEasy} and \ref{ExistenceOfInjectiveHomomorphismTHM}  were proved in
\cite{zhuk2024simplified} for special WNU operations.
However, for an arbitrary idempotent WNU operation of arity $k$
on a simple affine algebra, all its coefficients are equal
to some $a$ with $ka=1$.
Thus, the proofs work in the same way, with
$a(x_1+\dots+x_k)$ instead of $x_1+\dots+x_k$.




\begin{lem}\label{LEMTrivialClassOfPerfectLinearImpliesBA} 
Suppose 
$\mathbf A\in \mathcal V_{k}$,
$0_{\mathbf A}$ is a perfect linear congruence.
Then there exists a prime $p$ such that each equivalence class of $0_{\mathbf A}^{+}$ is either of size 1, or of size $p$,
and 
the union of all the large equivalence classes binary absorbs $\mathbf A$
(see the definition of absorption in Section \ref{SUBSECTIONSTRONGSUBUNIVERSES}).
Moreover, if $\mathbf A$ is a Maltsev algebra, then 
each equivalence class of  $0_{\mathbf A}^{+}$ 
is of size $p$.
\end{lem}


\begin{proof}
By Lemma \ref{ExistenceOfInjectiveHomomorphismTHM}
there exists an algebra $\mathbf C\in (\mathbf A/0_{\mathbf A}^{+}\boxtimes\mathbf Z_{p})\cap \mathcal V_{k}$ 
and an injective homomorphism $\mathfrak h\colon \mathbf A\to \mathbf C$.
Then to every equivalence class of $0_{\mathbf A}^{+}$ 
we assign a subalgebra of $\mathbf Z_{p}$, which implies that 
there are two types of equivalence classes: of size $p$ and of size 1.
We claim that a binary absorbing term can be defined by 
$\mathfrak g(x,y) = \mathfrak w(x,x,\dots,x,y)$. 
Let $D$ be the union of large equivalence classes of $0_{\mathbf A}^{+}$.
We want to 
prove that 
for any 
$(b_1,\dots,b_{k})$
such that $b_i\in D$ for some $i$
we have 
$\mathfrak w(b_1,\dots,b_{\bb{k}})\in D$, i.e. 
that the set $D$ ``strongly'' absorbs.
To simplify notation assume that $i=1$, 
choose $b_1'$ different from $b_1$ from the same equivalence class of 
$0_{\mathbf A}^{+}$ as $b_1$.
Then 
$\mathfrak w^{\mathbf A}(b_1,\dots,b_{k})\neq \mathfrak w^{\mathbf A}(b_1',b_2,\dots,b_k)$
(since $\mathfrak w^{\mathbf C}$ is an idempotent WNU, all the coefficients $a_1,\dots,a_k$ in the definition of $\boxtimes$-product are equal and nonzero, and $\mathfrak h$ is injective), these two elements are $0_{\mathbf A}^{+}$-equivalent,
and therefore $\mathfrak w^{\mathbf A}(b_1,\dots,b_{\bb{k}})\in D$.
Then the binary term
$\mathfrak w(x,\dots,x,y)$ witnesses that 
$D$ is a binary absorbing subuniverse of $\mathbf A$.
Strong absorption also implies that 
$(D\times  A)\cup (A\times  D)$ is preserved by $\mathfrak w$, and therefore it is an invariant relation, 
which cannot happen in the Maltsev case
(if $d\in D$, $b\in A\setminus D$ and $\mathfrak m$ is a Maltsev term, then $\mathfrak m$ applied to the pairs $(b,d),(d,d),(d,b)$ gives $(b,b)$).
Therefore in the Maltsev case $D=A$, and each equivalence class 
of $0_{\mathbf A}^{+}$ is of size $p$.
\end{proof}

\begin{lem}\label{LEMXYSymmetricIsPSForSmall} 
Suppose $\mathbf C\in (\mathbf Z_2\boxtimes\mathbf Z_{2})\cap \mathcal V_{k}$.
Then 
any XY-symmetric term operation is also symmetric term operation.
\end{lem}

\begin{proof}
Let $\mathfrak t$ be an XY-symmetric term operation.
Since $\mathfrak t$ is symmetric on elements $(0,0)$ and $(0,1)$, we derive that 
$a_1=\dots = a_n$ in the definition of $\boxtimes$-product.
Since $\mathfrak t$ is symmetric on elements $(0,0)$ and $(1,0)$, we derive 
that both $\mathfrak g^{(1)}$ and $\mathfrak f$ in this definition are symmetric, which completes the proof.
\end{proof}


\subsection{Strong subuniverses}\label{SUBSECTIONSTRONGSUBUNIVERSES}

\textbf{(Binary) absorbing subuniverse.}
We say $B$ is \emph{an absorbing subuniverse} of an algebra 
$\mathbf A$ if 
there exists $\mathfrak t\in \Clo(\mathbf{A})$ such that
$\mathfrak t(B,B,\dots,B,A,B,\dots,B) \subseteq B$ for any position of $A$. Also in this case we say that 
\emph{$B$ absorbs $\mathbf A$ with a term operation $\mathfrak t$}.
We write $B\absorbseq_{n} \mathbf A$, where $B$ absorbs $\mathbf A$ and the term operation can be chosen $n$-ary.
Since we can always add a dummy variable,
$B\absorbseq_{n} \mathbf A\Rightarrow B\absorbseq_{n+1} \mathbf A$.

We 
say that $B$ binary absorbs $\mathbf A$ if 
$B\absorbseq_2 \mathbf A$, and 
$B$ ternary absorbs $\mathbf A$ if 
$B\absorbseq_3 \mathbf A$.
For brevity, we will sometimes write \emph{BA} instead of 
binary absorbing.

\textbf{Central subuniverse.}
A subuniverse $C$ of $\mathbf A$ is called \emph{central} 
if it is an absorbing subuniverse 
and 
for every $a\in A\setminus C$ 
we have 
$(a,a)\notin \Sg_{\mathbf A}((\{a\}\times C)\cup (C\times \{a\}))$.
Central subuniverses are strongly connected with ternary absorption.

\begin{lem}[\cite{zhuk2021strong}, Corollary 6.11.1]\label{LEMCenterImpliesTernaryAbsorption}
Suppose $B$ is a central subuniverse of $\mathbf A$, 
then $B\absorbseq_{3}\mathbf A$. 
\end{lem}

We say that an algebra $\mathbf A$ is \emph{BA and center free} 
if $\mathbf A$ has no nontrivial binary absorbing subuniverse and no
nontrivial central subuniverse.

\textbf{All types of subuniverses.} 
Suppose $\varnothing\neq \mathbf C\lneq \mathbf B\le \mathbf A$. We write 
\begin{itemize}
\item $C<_{\TBA}^{\mathbf A} \mathbf B$
if $C$ is a BA subuniverse of $\mathbf B$.
\item $C<_{\TC}^{\mathbf A} \mathbf B$
if $C$ is a central subuniverse of $\mathbf B$.
\item $C<_{\TD(\sigma)}^{\mathbf A} \mathbf B$
if there exists an irreducible  congruence $\sigma$ such that 
\begin{enumerate}
    \item $B^2\subseteq \sigma^{+}$;
    \item $C=B\cap E$ for some block $E$ of $\sigma$;
    \item $\mathbf B/\sigma$ is BA and center free.
\end{enumerate}
\item $C<_{\TL(\sigma)}^{\mathbf A} \mathbf B$ if $C<_{\TD(\sigma)}^{\mathbf A} B$  and 
$\sigma$ is linear.
\item $C<_{\TPC(\sigma)}^{\mathbf A} \mathbf B$ if $C<_{\TD(\sigma)}^{\mathbf A} \mathbf B$ and $\sigma$ is a PC congruence.
\item $C<_{\TS}^{\mathbf A} \mathbf B$
if there exists a BA and central (simultaneously) subuniverse $D$ in $\mathbf B$
such that $D\le \mathbf C$.
\end{itemize}

Notice that the above definition of types differs from the 
original one in \cite{zhuk2024simplified}, since  
we write $\sigma^{+}$ instead of $\sigma^{*}$;
that is, we use the minimal congruence above rather than 
the minimal compatible binary  relation above. 
Nevertheless, this does not affect the definition.
Indeed, if $B\lll \mathbf A$ and  $\sigma^{*}\not\supseteq B^2$ 
while $\sigma^{+}\supseteq B^2$, then, by Lemma 91 in \cite{zhuk2024simplified}, 
$\sigma^{*}\cap B^2$ defines a linked binary relation 
on $\mathbf B/\sigma$ and yields either a BA or central subuniverse, which is forbidden
(see Theorem 3.11.1 in \cite{ZebsNotes} or Lemma 70 in \cite{zhuk2024simplified}).

If we do not want to specify the 
congruence 
we write $C<_{T}^{\mathbf A} \mathbf B$
instead of $C<_{T(\sigma)}^{\mathbf A} \mathbf B$. 
If $C<_{T}^{\mathbf A} \mathbf B$ then we say that $C$ is \emph{a subuniverse of $\mathbf B$ of type $T$}.
We write $C\le_{T(\sigma)}^{\mathbf A} \mathbf B$ to mean 
that either $C<_{T(\sigma)}^{\mathbf A} \mathbf B$ or $C=B$.
Often, instead of 
$C<_{\TBA}^{\mathbf A} \mathbf B$,
$C<_{\TC}^{\mathbf A} \mathbf B$,
and $C<_{\TS}^{\mathbf A} \mathbf B$
we write 
$C<_{\TBA} \mathbf B$,
$C<_{\TC} \mathbf B$,
and $C<_{\TS} \mathbf B$, 
respectively, since $\mathbf A$ is irrelevant to the definition.
Also, we write
$C<_{\TBA,\TC} \mathbf B$ to mean that both 
$C<_{\TBA} \mathbf B$ and $C<_{\TC} \mathbf B$ hold.




We write 
$C\lll^{\mathbf A} \mathbf B$ if there exist $B_{0},B_{1},\dots,B_{n}\subseteq B$
and $T_{1},\dots,T_{n}\in\{\TBA,\TC, \TS,\TD\}$ 
such that 
$\mathbf C=\mathbf B_{n}<_{T_{n}}^{\mathbf A} \mathbf B_{n-1}<_{T_{n-1}}^{\mathbf A}\dots <_{T_{2}}^{\mathbf A}\mathbf B_1<_{T_{1}}^{\mathbf A} \mathbf B_{0} = \mathbf B$.
Note that $n$ may be 0 and 
the relation $\lll^{\mathbf A}$ is reflexive.
We do not allow empty subuniverses and 
the condition
$\varnothing\lll \mathbf A$ never holds.
Nevertheless, it is sometimes convenient to allow the empty set.
In this case we place a dot above the symbol and write 
$B\dotr\lll \mathbf A$ to mean that either  
$B\lll \mathbf A$ or $B = \varnothing$.
With the same meaning we use dots in the notations 
$C\dotr<_{T}^{\mathbf A}\mathbf B$ or
$C\dotr\le_{T}^{\mathbf A}\mathbf B$.




\begin{lem}[Lemma 6.4 in \cite{zhuk2021strong}]\label{LEMCenterIntersection} 
Suppose 
$\mathbf C_{1}\le_{\TC}\mathbf A$ 
and 
$\mathbf C_{2}\le_{\TC}\mathbf A$.
Then 
$C_{1}\cap C_{2}\dotr\le_{\TC}\mathbf A$.
\end{lem}

\begin{lem}[Lemma 6.5 in \cite{zhuk2021strong}]\label{LEMCenterIntersectSubalgebra} 
Suppose 
$\mathbf C\le_{\TC}\mathbf A$ 
and 
$\mathbf B\le\mathbf A$.
Then 
$C\cap B\dotr\le_{\TC}\mathbf B$.
\end{lem}

\begin{lem}\label{LEMBAMainProperty}
Suppose 
$B<_{\TBA} \mathbf A$, 
$R\le_{sd} \mathbf A^{n}$. 
Then $R\cap B^{n}\neq\varnothing$.
\end{lem}

\begin{proof}
To get a tuple from $R\cap B^{n}$ we apply a binary absorbing operation to 
all the tuples from $R$. 
\end{proof}

\begin{lem}[Proposition 2.4 in \cite{barto2012absorbing}]\label{LEMAbsOfAbs} 
Suppose $\mathbf C\absorbseq \mathbf B \absorbseq  \mathbf A$. 
Then $\mathbf C\absorbseq  \mathbf A$.
\end{lem}

\begin{lem}\label{LEMCenterOfCenter}  
Suppose $\mathbf C\le_{\TC} \mathbf B \le_{\TC} \mathbf A$. 
Then $\mathbf C\le_{\TC} \mathbf A$.
\end{lem}

\begin{proof}
By Lemma \ref{LEMAbsOfAbs} 
$\mathbf C\absorbseq \mathbf A$.
If $a\in A\setminus B$ then, 
since $B<_{\TC} \mathbf A$, we have
$$
(a,a)
\notin
\Sg_{\mathbf A}(
(\{a\}\times B)\cup (B\times \{a\}))
\supseteq 
\Sg_{\mathbf A}
(
(\{a\}\times C)\cup (C\times \{a\})).
$$
If $a\in B\setminus C$ then, 
since $C<_{\TC} \mathbf B$, we have 
$
(a,a)\notin
\Sg_{\mathbf A}
(
(\{a\}\times C)\cup (C\times \{a\}))$.
\end{proof}

\begin{lem}[Corollary  6.9.2 in \cite{zhuk2021strong}]\label{LEMCenterImplies} 
Suppose $R\le \mathbf A_{1}\times\dots\times \mathbf A_{n}$,
$\proj_{1}(R) = A_{1}$, 
$C_{i}\le_{\TC} \mathbf A_{i}$ for every $i\in[n]$.
Then 
$\proj_{1}(R\cap (C_{1}\times\dots\times C_{n}))\dotr\le_{\TC} \mathbf A_{1}$.
\end{lem}

\begin{lem}[Lemma 13 in \cite{zhuk2024simplified}]\label{LEMUbiquity} 
Suppose $B\lll \mathbf A$ and $|B|>1$.
Then there exists $C<_{T}^{\mathbf A} \mathbf B$, where $T\in \{\TBA, \TC, \TL, \TPC\}$.
\end{lem}

\begin{lem}[Lemma 20(i) in \cite{zhuk2024simplified}]\label{LEMIntersectALL}
Suppose $B\lll \mathbf A$, $D\lll \mathbf A$.
Then $B\cap D\dotr\lll \mathbf A$.
\end{lem}

\begin{lem}[Theorem 21 in \cite{zhuk2024simplified}]\label{LEMMainStableUnaryIntersection}
Suppose 
\begin{enumerate}
    \item $C_{i}<_{T_{i}(\sigma_{i})}^{A} B_{i}\lll A$, where 
    $T_{i}\in\{\TBA, \TC,\TS,\TL,\TPC\}$ for $i=1,2,\dots,n$, $n\ge 2$;
    \item $\bigcap\limits_{i\in[n]} C_{i} = \varnothing$;
    \item $B_{j}\cap\bigcap\limits_{i\in[n]\setminus\{j\}} C_{i} \neq  \varnothing$
    for every $j\in[n]$.
\end{enumerate}
Then one of the following conditions holds:
\begin{enumerate}
    \item[(ba)] $T_1=\dots= T_n=\TBA$;
    \item[(l)] 
        $T_1=\dots= T_n=\TL$ and 
        for every $k,\ell\in [n]$
        there exists a bridge $\delta$ from 
    $\sigma_{k}$ to $\sigma_{\ell}$ 
    such that 
    $\trace(\delta)= \sigma_{k}\circ \sigma_{\ell}$;
    \item[(c)] $n=2$ and $ T_1= T_2=\TC$;
    \item[(pc)] $n=2$, $ T_1= T_2=\TPC$,
    and $\sigma_{1} = \sigma_{2}$.
\end{enumerate}     
\end{lem}

\begin{lem}[Corollary 22 in \cite{zhuk2024simplified}]\label{LEMMainStableIntersection} 
 
Suppose 
\begin{enumerate}
    \item $R\le_{sd} \mathbf A_{1} \times \dots\times 
    \mathbf A_{n}$, $n\ge 2$;
    \item $C_{i}<_{T_{i}(\sigma_{i})}^{\mathbf A_{i}} \mathbf B_{i}\lll \mathbf A_{i}$, where 
    $T_{i}\in\{\TBA, \TC,\TS,\TL,\TPC\}$ for $i=1,2,\dots,n$;
    \item $R\cap (C_{1}\times\dots\times C_{n}) = \varnothing$;
    \item 
    $R\cap (C_{1}\times\dots\times C_{j-1}\times 
    B_{j}\times C_{j+1}\times\dots\times C_{n})  \neq  \varnothing$
    for every $j\in[n]$.
\end{enumerate}
Then one of the following conditions holds:
\begin{enumerate}
    \item[(ba)] $T_1=\dots=T_n=\TBA$;
    \item[(l)] 
        $T_1=\dots= T_n=\TL$ and 
        for every $k,\ell\in [n]$
        there exists a bridge $\delta$ from 
    $\sigma_{k}$ to $\sigma_{\ell}$ such that $\trace(\delta)=
    \sigma_{k}\circ \proj_{k,\ell}(R)\circ \sigma_{\ell}$;
    \item[(c)] $n=2$ and $T_1=T_2=\TC$;
    \item[(pc)] $n=2$, $T_1=T_2=\TPC$, $\mathbf A_{1}/\sigma_{1} \cong \mathbf A_{2}/\sigma_{2}$,
    and the relation $\{(a/\sigma_1,b/\sigma_{2})\mid (a,b)\in R\}$ is bijective. 
\end{enumerate}         
\end{lem}

\begin{remark}\label{remark:multipleSubstitution}
In the paper we will need a more general statement where we have several reductions on every coordinate $i\in [n]$. To avoid 
a cumbersome formulation, we explain it on a concrete example. 
Suppose $R\le_{sd} \mathbf A_{1} \times \mathbf A_{2}$, 
$C_{1},C_{1}'<_{\TC} \mathbf A_{1}$
and 
$C_{2},C_{2}'<_{\TC} \mathbf A_{\bb{2}}$,  
and 
$R\cap ((C_{1}\cap C_{1}')\times (C_{2}\cap C_{2}'))=\varnothing$.
Then one of the following relations is empty:
$C_{1}\cap C_{1}'$, 
$C_{2}\cap C_{2}'$, 
$R\cap (C_1\times C_{2})$,
$R\cap (C_1\times C_{2}')$,
$R\cap (C_1'\times C_{2})$,
$R\cap (C_1'\times C_{2}')$.
To see this consider 
four-ary relation $R'$ defined by 
$\bb{R'}(x,x',y,y') = R(x,y)\wedge x=x' \wedge y = y'$
and
apply Lemma \ref{LEMMainStableIntersection}
with $C_1,C_1',C_2,C_2'$ instead of 
$C_1,C_2,C_3,C_4$.
\end{remark}

\begin{lem}[Corollary 18(r1) in \cite{zhuk2024simplified}]\label{LEMPropagateToRelations}
 
Suppose $R\le_{sd} \mathbf A_{1}\times\dots\times \mathbf A_{n}$,
$B_{i}\lll \mathbf A_{i}$ for every $i\in[n]$. Then 
$\proj_{1}(R\cap (B_1\times\dots\times B_{n}))\dot\lll \mathbf A_{1}$.
\end{lem}

\subsection{Minimal Taylor algebras}\label{SUBSECTIONMinimalTaylor}





An algebra $\mathbf B$ is a \emph{reduct} of $\mathbf A$ if $A=B$ and $\Clo(\mathbf B) \subseteq \Clo(\mathbf A)$.
An algebra $\mathbf A$ is called a \emph{minimal Taylor algebra} if it is Taylor but no proper reduct of $\mathbf A$ is. 


\begin{lem}[Propositions 5.2, 5.4 in \cite{MinimalTaylorUnifying}]\label{LEMMainTaylorLemma}
Every Taylor algebra has a minimal Taylor reduct.
Any subalgebra, finite power, or quotient of a minimal Taylor algebra is again a minimal Taylor algebra.
\end{lem}


\begin{lem}[Theorem 5.10 in \cite{MinimalTaylorUnifying}, Theorem 6.15 in \cite{zhuk2021strong}]\label{LEMTernaryAbsorptionInTM}
Let $\mathbf A$ be a minimal Taylor algebra and $B \subseteq A$. 
Then the following conditions are equivalent.
\begin{enumerate}
    \item[(a)] $B \absorbseq_3 \mathbf A$.
    \item[(b)] $B \le_{\TC} \mathbf A$.
    \item[(c)] 
    The relation $R(x,y) = B(x) \vee B(y)$ is a subuniverse of $\mathbf A^2$.
\end{enumerate}
\end{lem}

For an algebra $\mathbf A$ 
by $\mathcal C(\mathbf A)$ we denote the set of all proper subuniverses 
$B\lneq \mathbf A$ such that 
the relation $R(x,y) = B(x) \vee B(y)$ is a subuniverse of $\mathbf A^2$.
If $\mathbf B$ is a reduct of $\mathbf A$, then 
$\mathcal C(\mathbf B)\supseteq \mathcal C(\mathbf A)$;
this property does not hold for central or ternary absorbing subuniverses, which is exactly why we use $\mathcal C(\mathbf A)$ instead.

\begin{lem}[Theorem 6.5 in \cite{MinimalTaylorUnifying}]\label{LEMMTMaltsevNoAbsorption}
A minimal Taylor algebra $\mathbf A$ has a Maltsev term if and only if 
no subalgebra of $\mathbf A$ has a nontrivial absorbing subuniverse.
\end{lem}








\begin{lem}\label{LemProductOfSmallAlgebrasHasCyclic} 
Suppose $\mathbf A_1,\dots,\mathbf A_s$ are Taylor algebras 
such that $|A_{i}|<p$ for a prime $p$.
Then $\mathbf A_{1}\times\dots\times \mathbf A_{s}$ has a cyclic term operation of 
arity $p$.
\end{lem}

\begin{proof}
The proof is by induction on $s$. For $s=1$ it follows from
Theorem \ref{THMMinimalTaylorClassification}.
Let $\mathfrak w_1$ be a $p$-ary cyclic term in 
$\mathbf A_1,\dots,\mathbf A_{s-1}$,
 $\mathfrak w_2$ be a $p$-ary cyclic term in $\mathbf A_{s}$. 
Then the term 
$$\mathfrak w(x_1,\dots,x_{p})\approx \mathfrak w_{1}(\mathfrak w_2(x_1,\dots,x_{p}),\mathfrak w_2(x_2,\dots,x_{p},x_{1}),\dots,\mathfrak w_2(x_p,x_{1}\dots,x_{p-1}))$$
is a cyclic term for $\mathbf A_{1},\dots,\mathbf A_{s}$.
\end{proof}

\begin{lem}\label{LemFindTMinProduct} 
Suppose $\mathbf A_1,\dots,\mathbf A_s\in\mathcal V_{p}$, $p$ is a prime
such that $p>|A_{i}|$ for every $i\in[s]$.
Then there exists a $p$-ary term 
$\mathfrak c$ such that 
$(A_i;\mathfrak c^{\mathbf A_{i}})$ is a 
minimal Taylor algebra and $\mathfrak c^{\mathbf A_{i}}$ is cyclic for every $i\in[s]$.
\end{lem}

\begin{proof}
Using Lemma \ref{LEMMainTaylorLemma}
choose a minimal Taylor reduct $\mathbf B$ of $\mathbf A_{1}\times \dots\times \mathbf A_{s}$.
Notice that $\mathbf B\cong \mathbf A_{1}'\times\dots\times \mathbf A_{s}'$, 
where each $\mathbf A_{i}'$ is a minimal Taylor reduct of $\mathbf A_{i}$.
By Lemma \ref{LemProductOfSmallAlgebrasHasCyclic}, $\mathbf B$ has a cyclic term of arity $p$.
Then the term defining $\mathfrak c$ from the basic operation $\mathfrak w$ is exactly the term we need.
\end{proof}

An algebra $\mathbf A$ is called a \emph{minimal Maltsev algebra} if it has a Maltsev term operation 
but no proper reduct of $\mathbf A$ has.

\begin{lem}[Theorem 4.2.25 in \cite{ZebsNotes}]\label{LEMMinimalMaltsevIsMT}
Every minimal Maltsev algebra is a minimal Taylor algebra.
\end{lem}

\begin{lem}\label{LEMMaltsevMTReduct}
Suppose $\mathbf A$ is a Maltsev algebra, then there exists 
a minimal Taylor reduct of $\mathbf A$ having a Maltsev term.
\end{lem}
\begin{proof}
Since there are only finitely many ternary operations on $A$, 
we can choose a Maltsev term $\mathfrak m$ of $\mathbf A$ 
such that $\Clo(A;\mathfrak m^{\mathbf A})$ is minimal under inclusion among 
the clones $\Clo(A;\mathfrak m'^{\mathbf A})$, where $\mathfrak m'$ is a Maltsev term of $\mathbf A$.
If a reduct $\mathbf B$ of $(A;\mathfrak m^{\mathbf A})$ has a Maltsev term operation $\mathfrak m'^{\mathbf B}$, 
then $\Clo(A;\mathfrak m'^{\mathbf B})\subseteq \Clo(\mathbf B)\subseteq\Clo(A;\mathfrak m^{\mathbf A})$, 
and by the choice of $\mathfrak m$ we have $\Clo(\mathbf B)=\Clo(A;\mathfrak m^{\mathbf A})$.
Thus, $(A;\mathfrak m^{\mathbf A})$ is a minimal Maltsev algebra, 
and by Lemma \ref{LEMMinimalMaltsevIsMT} it is a minimal Taylor reduct of $\mathbf A$ having a Maltsev term.
\end{proof}




\section{Nilpotent and supernilpotent algebras}\label{SECTIONNilpotent}

In this section we collect all the definitions 
we need to show that 
every supernilpotent algebra admits 
$(\mathbb Z_{N},k)$-symmetric terms.
For groups this is known and here we show how to generalize this for supernilpotent Maltsev algebras. The idea is to go from Maltsev to loop, consider the multiplicative group of the loop, and use the fact that this group is nilpotent.

\subsection{Nilpotency and Supernilpotency}

The notions of nilpotency and supernilpotency come from commutator theory.
The commutator theory for congruence modular varieties was developed
by Freese and McKenzie \cite{freese1987commutator}, building upon earlier
work of Smith \cite{SmithCommutators} and Hagemann and Herrmann 
\cite{hagemannCommutators};
higher commutators, which are needed for supernilpotency, were introduced by Bulatov \cite{higherCommutatorsBulatov}
and further developed by Aichinger and Mudrinski \cite{supernilpotentCharacterization}.
Here we introduce only what is necessary for our purposes 
and refer the reader to \cite{freese1987commutator,supernilpotentCharacterization} for more information.
In particular, we do not introduce commutators, but
define
central extensions and nilpotency directly in terms of term operations.

A surjective homomorphism $\mathfrak h\colon \mathbf A\to\mathbf B$
is called a \emph{central extension} if for every term operation
$\mathfrak t\in\Clo(\mathbf A)$, tuples
$\alpha,\beta\in A^n$ and $\gamma,\delta\in A^m$
such that $\mathfrak h(\alpha)=\mathfrak h(\beta)$, we have
$$
\mathfrak t(\alpha,\gamma)=\mathfrak t(\alpha,\delta)
\quad\Longrightarrow\quad
\mathfrak t(\beta,\gamma)=\mathfrak t(\beta,\delta).
$$

An algebra $\mathbf A$ is called \emph{$0$-nilpotent}
if $|A|=1$.
For $k\ge 1$, an algebra $\mathbf A$ is called
\emph{$k$-nilpotent} if there exists a central extension
$\mathfrak h\colon \mathbf A\to\mathbf B$
such that $\mathbf B$ is $(k-1)$-nilpotent.
An algebra is called \emph{nilpotent} if it is
$k$-nilpotent for some $k\ge 0$.

By Lemma \ref{ExistenceOfInjectiveHomomorphismTHM},
if $\mathbf A\in \mathcal V_{k}$ and $0_{\mathbf A}$ is a perfect linear congruence, then 
the natural homomorphism $\mathbf A\to \mathbf A/0_{\mathbf A}^{+}$ is a central extension. 

For Maltsev algebras, supernilpotency admits an equivalent characterization
in terms of absorbing polynomial operations
\cite{supernilpotentCharacterization}.
A polynomial operation of $\mathbf A$ is an operation obtained
from term operations by fixing some arguments to elements of $A$.
An operation $\mathfrak f\colon A^n\to A$ is called
\emph{absorbing} if there exist $a_1,\dots,a_n,a\in A$
such that
$$
\mathfrak f(x_1,\dots,x_n)=a
\quad\text{whenever }x_i=a_i
\text{ for some }i\in[n].
$$
A Maltsev algebra $\mathbf A$ is called \emph{$k$-supernilpotent}
if every absorbing polynomial operation of arity greater than $k$
is constant.
It is called \emph{supernilpotent} if it is
$k$-supernilpotent for some $k\ge 0$.

We collected some properties of 
nilpotent and supernilpotent Maltsev algebras in the following lemma.

\begin{lem}[\cite{supernilpotentCharacterization,freese1987commutator,kearnes1999congruence}]
\label{lem:nilpotentProperties}
\begin{itemize}
    \item[(1)] every finite $k$-supernilpotent Maltsev algebra is $k$-nilpotent;
    \item[(2)] the classes of $k$-nilpotent and $k$-supernilpotent Maltsev
algebras are closed under taking subalgebras, direct products, and homomorphic images; 
    \item[(3)] a finite group is $k$-supernilpotent if and only if it is $k$-nilpotent;
    \item[(4)] a finite Maltsev algebra in a finite signature is supernilpotent  
    if and only if it is a direct product of nilpotent algebras of prime power sizes;
    \item[(5)]
    a nilpotent Maltsev algebra in a finite signature  of a prime power size 
    is supernilpotent;
    \item[(6)] if $\mathbf A$ is a finite nilpotent Maltsev algebra, and $\mathbf B\le \mathbf A$, then $|B|$ divides $|A|$. 
\end{itemize}
\end{lem}

\begin{lem}\label{lem:coolBridgesImplySupernilpotency}
Suppose $\mathbf A\in\mathcal V_{k}$ is a Maltsev algebra, 
for any $\wedge$-irreducible congruence of $\mathbf A$
there is a bridge to $0_{\mathbf Z_{p}}$. 
Then $\mathbf A$ is supernilpotent and $|A|$ is a power of $p$.
\end{lem}

\begin{proof}
We prove the lemma by induction on $|A|$. If $|A|=1$, there is nothing to prove.
Notice that every subuniverse of $\mathbf A^{2}$ containing $0_{\mathbf A}$ is a congruence, since $\mathbf A$ is a Maltsev algebra. 
In particular, every $\wedge$-irreducible congruence of a quotient of $\mathbf A$ is irreducible.
Also, a bridge from $\sigma$ to $0_{\mathbf Z_p}$ for a congruence $\sigma\supseteq \omega$ 
induces a bridge from $\sigma/\omega$ to $0_{\mathbf Z_p}$; 
hence the quotients of $\mathbf A$ satisfy the conditions of the lemma.

Assume that $0_{\mathbf A}$ is not $\wedge$-irreducible.
Then $0_{\mathbf A}= \omega_1\cap\dots\cap\omega_s$ for $\wedge$-irreducible congruences $\omega_1,\dots,\omega_s\neq 0_{\mathbf A}$
and $\mathbf A \le_{sd} \mathbf A/\omega_1\times\dots\times \mathbf A/\omega_s$. 
By the inductive assumption, each $\mathbf A/\omega_i$ is supernilpotent and $|A/\omega_i|$ is a power of $p$.
By Lemma \ref{lem:nilpotentProperties}(2), $\mathbf A/\omega_1\times\dots\times \mathbf A/\omega_s$ and $\mathbf A$ are supernilpotent, 
and by Lemma \ref{lem:nilpotentProperties}(1,6), $|A|$ divides $|A/\omega_1|\cdots|A/\omega_s|$, which is a power of $p$.

Assume that $0_{\mathbf A}$ is $\wedge$-irreducible and $|A|>1$.
Since $0_{\mathbf Z_{p}}$ is a perfect linear congruence, 
Lemma \ref{LEMNoBridgeBetweenDifferentTypes} implies that $0_{\mathbf A}$ is also perfect linear.  
By Lemmas \ref{ExistenceOfInjectiveHomomorphismTHM} and \ref{LEMTrivialClassOfPerfectLinearImpliesBA}, 
there exist a prime $q$, 
$\mathbf C\in (\mathbf A/0_{\mathbf A}^{+}\boxtimes\mathbf Z_{q})\cap \mathcal V_{k}$, and an injective homomorphism $h\colon \mathbf A\to \mathbf C$ 
with $h(a)^{(1)}=a/0_{\mathbf A}^{+}$, 
and every equivalence class of $0_{\mathbf A}^{+}$ has $q$ elements. 
Hence $|A| = q\cdot|A/0_{\mathbf A}^{+}|=|C|$, $h$ is an isomorphism, 
and the natural homomorphism $\mathbf A\to\mathbf A/0_{\mathbf A}^{+}$ is a central extension.

It remains to show that $q=p$.
Consider a bridge $\delta$ from
$0_{\mathbf A}$ to $0_{\mathbb Z_p}$.
Since $0_{\mathbb Z_p}$ is perfect linear,
composing $\delta$ with a bridge from $0_{\mathbb Z_p}$
to itself whose trace is the full relation,
we can assume that $\operatorname{tr}(\delta)=A\times\mathbb Z_p$.
Choose a tuple $(a,a',b,b')\in\delta$, where
$a\neq a'$ and $(a,a')\in 0_{\mathbf A}^{+}$.
Such a tuple exists since $\operatorname{pr}_{1,2}(\delta)$
is a nonzero congruence.
Let $B$ be the equivalence class of $0_{\mathbf A}^{+}$
containing $a$.
Let us show that the binary relation
$$R(x,y)=B(x)\wedge\delta(a,x,b,y)$$
is bijective.
In fact, the projection onto the first variable is $B$
as it contains both $a$ and $a'$, and the projection
onto the second variable is $\mathbb Z_p$ as it contains
both $b$ and $b'$.
Here we use that $\mathbf B\cong\mathbb Z_q$ and
both algebras have only proper subalgebras of size one.

Notice that $\mathbf B$ and $\mathbb Z_p$ have a common
Maltsev term.
Suppose $(c,d),(c,d')\in R$ and $d\neq d'$.
Then applying the Maltsev term to
$(a,a,d,d),(a,c,b,d),(a,c,b,d')\in\delta$
we obtain $(a,a,d,d')\in\delta$, which is a contradiction.
Similarly, if $(c,d),(c',d)\in R$ and $c\neq c'$,
then $(c,c,b,b),(a,c,b,d),(a,c',b,d)\in\delta$
imply $(c,c',b,b)\in\delta$, which is a contradiction.
Thus, $R$ is bijective, and therefore $p=q$.

By the inductive assumption, 
$\mathbf A/0_{\mathbf A}^{+}$ is supernilpotent and $|A/0_{\mathbf A}^{+}|$ is a power of $p$.
Then $|A| = p\cdot|A/0_{\mathbf A}^{+}|$ is a power of $p$, 
and $\mathbf A$ is nilpotent by Lemma \ref{lem:nilpotentProperties}(1), since $\mathbf A\to\mathbf A/0_{\mathbf A}^{+}$ is a central extension.
Since $\mathbf A$ has one basic operation, 
by Lemma \ref{lem:nilpotentProperties}(5) it is supernilpotent.
\end{proof}

\subsection{Existence of $(\mathbb Z_{N},k)$-symmetric terms}

The \emph{exponent} of a group $\mathbf G$ is the least positive integer
$n$ such that $g^n=1$ for all $g\in G$.
Th\'erien's theorem was already formulated in the introduction
(Theorem~\ref{THMIntroTherien}).
If $\mathbf G$ is a finite $\kappa$-nilpotent group and $N$ is its exponent,
then the product $x_1\circ\dots\circ x_n$ is
$(\mathbb Z_N,\kappa)$-symmetric.
The following theorem was not formulated in the introduction.

\begin{thm}[\cite{EilenbergPgroupCounting}]\label{thm:ThrienCorollary}
Suppose $\mathbf G=(G,\circ)$ is a finite $p$-group.
Then
\[
\mathbf a\longsim{\mathbb Z_p,|G|}\mathbf b
\quad\Rightarrow\quad
\mathbf a^1\circ\dots\circ\mathbf a^n
=\mathbf b^1\circ\dots\circ\mathbf b^n.
\]
\end{thm}

For our purposes, $\mathbf G$ will be a group of permutations of a set
$X$. Let us show that in this case we can replace $|G|$ in
Theorem~\ref{thm:ThrienCorollary} by $\lfloor |X|/p\rfloor$.

\begin{lem}\label{lem:permutationPgroup}
Suppose $\mathbf G=(G,\circ)$ is a nontrivial $p$-group of permutations
of a finite set $X$. Then the product $x_1\circ\dots\circ x_n$ is
$(\mathbb Z_p,\lfloor |X|/p\rfloor)$-symmetric.
\end{lem}

\begin{proof}
It is sufficient to show that the two products agree on every orbit
of $\mathbf G$ on $X$. Let $Y$ be an orbit of size $p^a$, where $a\ge 1$,
and put $r=p^{a-1}$. Clearly, the two products agree on every
one-element orbit.

The group of permutations induced by $\mathbf G$ on $Y$ is a $p$-group,
hence it is contained in a Sylow $p$-subgroup of the symmetric group on
$Y$. By \cite[Propositions~5.1 and~5.12]{GLNS2016}, such a Sylow
$p$-subgroup has a faithful representation by upper unitriangular
matrices of size $(r+1)\times(r+1)$ over $\mathbb F_p$.
Thus, to every $g\in G$ we can assign a matrix
$M_g=I+B_g$ corresponding to the restriction of $g$ to $Y$,
where $B_g$ is strictly upper triangular.

Since the product of any $r+1$ strictly upper triangular matrices
of this size is zero, for every $\mathbf a\in G^n$ we have
\begin{align*}
M_{\mathbf a^1}\dots M_{\mathbf a^n}
&=(I+B_{\mathbf a^1})\dots(I+B_{\mathbf a^n})\\
&=I+\sum_{j=1}^{r}\ \sum_{\mathbf s\in G^j}
\#_{\mathbf s}(\mathbf a)\,
B_{\mathbf s^1}\dots B_{\mathbf s^j}.
\end{align*}
Indeed, every choice of $j$ factors from which we take $B_{\mathbf a^i}$
instead of $I$ corresponds to an occurrence of a scattered subword
of length $j$ in $\mathbf a$.
Since $r=|Y|/p\le \lfloor |X|/p\rfloor$ and the entries of the matrices
belong to $\mathbb F_p$, the right-hand side is the same for any two
$(\mathbb Z_p,\lfloor |X|/p\rfloor)$-equivalent tuples.
Hence the corresponding products agree on $Y$.
\end{proof}

A \emph{loop} is a set $L$ with a binary operation $\circ$ and a neutral
element such that all the translations $\mathfrak l_a$ and $\mathfrak r_a$
defined below are permutations of $L$.
The multiplication group of a loop $\mathbf L=(L,\circ)$, denoted by
$\mathrm{Mlt}(\mathbf L)$, is the permutation group generated by
the permutations $\mathfrak l_a(x):=a\circ x$ and
$\mathfrak r_a(x):=x\circ a$ for all $a\in L$.

\begin{lem}[\cite{semanivsinovaLoops}]\label{lem:loopNilpotency}
Suppose $\mathbf L=(L,\circ)$ is an $\ell$-supernilpotent loop.
Then the group $\mathrm{Mlt}(\mathbf L)$ is $\ell$-nilpotent.
\end{lem}

\begin{lem}\label{lem:loopNilpotencySize}
Suppose $\mathbf L=(L,\circ)$ is a finite supernilpotent loop of size
at most $k$, where $k\ge 2$. Then the group $\mathrm{Mlt}(\mathbf L)$
is $\lfloor k/2\rfloor$-nilpotent and the product in this group is
$(\mathbb Z_N,\lfloor k/2\rfloor)$-symmetric,
where
\[
N=\prod_{\substack{p\le k\\p\text{ prime}}}p.
\]
\end{lem}

\begin{proof}
By Lemma~\ref{lem:loopNilpotency}, $\mathbf G=\mathrm{Mlt}(\mathbf L)$
is nilpotent, hence it is the direct product of its Sylow $p$-subgroups
$\mathbf G_p$. Since $\mathbf G$ is a group of permutations of $L$,
$|G|$ divides $|L|!$. Thus, every prime divisor $p$ of $|G|$ is at
most $k$ and therefore divides $N$.

As in the proof of Lemma~\ref{lem:permutationPgroup}, restricting
$\mathbf G_p$ to its nontrivial orbits gives an embedding of
$\mathbf G_p$ into a direct product of upper unitriangular matrix groups
of size at most $(\lfloor k/2\rfloor+1)\times(\lfloor k/2\rfloor+1)$.
Since the group of upper unitriangular matrices of size $r+1$ has
nilpotency class $r$, every $\mathbf G_p$ and therefore $\mathbf G$
is $\lfloor k/2\rfloor$-nilpotent.

Suppose $\mathbf a$ and $\mathbf b$ are
$(\mathbb Z_N,\lfloor k/2\rfloor)$-equivalent tuples in $G^n$.
Applying the projection onto $\mathbf G_p$ to every letter, we obtain
$(\mathbb Z_p,\lfloor |L|/p\rfloor)$-equivalent tuples, since $p\mid N$
and $\lfloor |L|/p\rfloor\le\lfloor k/2\rfloor$.
Here we use the fact that renaming letters, even if some letters are
identified, preserves equivalence, since the number of occurrences of
a subword in the new word is the sum of the numbers of occurrences
of its preimages in the original word.
By Lemma~\ref{lem:permutationPgroup}, the products of the projected
tuples are equal. Since this holds for every Sylow subgroup, the
products of $\mathbf a$ and $\mathbf b$ are equal.
\end{proof}

\begin{lem}\label{LEMSupernilpotentSymmetric}
Suppose $\mathbf A_1,\dots,\mathbf A_s$ are finite idempotent
supernilpotent algebras of size at most $k$, where $k\ge 2$,
with a common Maltsev term $\mathfrak m$.
Then $\mathbf A_1,\dots,\mathbf A_s$ admit a common
$(\mathbb Z_N,\lfloor k/2\rfloor)$-symmetric term of arity $nN+1$
for any $n\in\mathbb N$, where
$N$ is the product of all primes not greater than $k$.
\end{lem}

\begin{proof}
Fix $k$ and $n$, and denote $m=nN+1$ and $d=\lfloor k/2\rfloor$.
We prove the statement by induction on the maximal size of the algebras
in the list and, for a fixed maximal size, on the number of algebras
of this size. If all the algebras have size one, any projection works.
Without loss of generality assume that $\mathbf A_1$ is an algebra of
maximal size in the list. Let $\sigma$ be a maximal proper congruence
on $\mathbf A_1$.

It is known \cite[Corollary~7.4]{freese1987commutator} that for any
$j\in[s]$ and $a\in A_j$ the operation defined by
\[
x\circ_a^{\mathbf A_j}y:=\mathfrak m^{\mathbf A_j}(x,a,y)
\]
makes $A_j$ a loop with neutral element $a$.
Its translations and their inverses are polynomial operations of
$\mathbf A_j$ (the inverse of a translation is its $(|A_j|!-1)$-th
power). Hence every absorbing polynomial operation of the loop is an
absorbing polynomial operation of $\mathbf A_j$, and the loop is
supernilpotent.

By the inductive assumption there exists a term $\mathfrak t$ of arity
$m$ that is $(\mathbb Z_N,d)$-symmetric for
$\mathbf A_2,\dots,\mathbf A_s$ and for all proper subalgebras of
$\mathbf A_1$. Indeed, these subalgebras are also
supernilpotent by the higher term condition, and the bound $k$
is fixed throughout the induction.

Let us build a term $\mathfrak t'$ that is $(\mathbb Z_N,d)$-symmetric
also for $\mathbf A_1$. We assume that parentheses are associated to
the left, i.e., $x\circ y\circ z=(x\circ y)\circ z$. Put
$$\mathfrak t'(x_1,\dots,x_m):=
\mathfrak t(x_1\circ_{x_1} x_2\circ_{x_1} \dots\circ_{x_1}x_{m},\quad
x_1\circ_{x_2} x_2\circ_{x_2} \dots\circ_{x_2}x_{m},\quad
\dots,\quad
x_1\circ_{x_m} x_2\circ_{x_m} \dots\circ_{x_m}x_{m}).$$

First, let us show that the operation
$x_1\circ_a^{\mathbf A_j}x_2\circ_a^{\mathbf A_j}\dots
\circ_a^{\mathbf A_j}x_m$ is $(\mathbb Z_N,d)$-symmetric for any
$j\in[s]$ and $a\in A_j$. By $\mathfrak b_{a,b}^{\mathbf A_j}$ we
denote the permutation of $A_j$ defined by
$\mathfrak b_{a,b}^{\mathbf A_j}(x)=\mathfrak m^{\mathbf A_j}(x,a,b)$.
Then we have

\begin{align}\label{eq:loopCompositionToGroup}
x_1\circ_{a}^{\mathbf A_{j}} x_2\circ_{a}^{\mathbf A_{j}} \dots\circ_{a}^{\mathbf A_{j}}x_{m} =     
a \circ_{a}^{\mathbf A_{j}} x_1\circ_{a}^{\mathbf A_{j}} x_2\circ_{a}^{\mathbf A_{j}} \dots\circ_{a}^{\mathbf A_{j}}x_{m} =
(\mathfrak b_{a,x_m}^{\mathbf A_{j}}\circ 
\dots \circ 
\mathfrak b_{a,x_2}^{\mathbf A_{j}}\circ 
\mathfrak b_{a,x_1}^{\mathbf A_{j}})(a).
\end{align}
By Lemma~\ref{lem:loopNilpotencySize}, the right-hand side of
\eqref{eq:loopCompositionToGroup} is $(\mathbb Z_N,d)$-symmetric,
since renaming the letters and reversing their order preserve
$(\mathbb Z_N,d)$-equivalence.
A similar use of right translations to evaluate left-associated
products appears in \cite[proof of Theorem~13]{LMT2001}.

Suppose $(a_1,\dots,a_m)$ and $(b_1,\dots,b_m)$ are two tuples
in $\mathbf A_j$ that are $(\mathbb Z_N,d)$-equivalent.
Denote
\[
\mathfrak h(x)=a_1\circ_x^{\mathbf A_j}\dots\circ_x^{\mathbf A_j}a_m,
\]
which, as we just proved, is also equal to
$b_1\circ_x^{\mathbf A_j}\dots\circ_x^{\mathbf A_j}b_m$.

Suppose first that $j=1$. Since $\mathbf A_1/\sigma$ is nilpotent and
simple, it is Abelian, therefore affine \cite{freese1987commutator}.
Consequently,
$\mathfrak m^{\mathbf A_1/\sigma}(x,y,z)=x-y+z$
for some Abelian group $(A_1/\sigma;+,-)$.
Since the corresponding module is finite and simple, its additive
group has prime exponent $p$. Indeed, if $p$ is a prime divisor of
the order of this group, then the elements annihilated by $p$ form
a nonzero submodule, hence the whole module.
Thus $p\le |A_1/\sigma|\le k$, and therefore $p$ divides $N$.
Since $m-1=nN$, for every $x\in A_1$ we have
\begin{align*}
\mathfrak h(x)/\sigma
=a_1/\sigma+\dots+a_m/\sigma-(m-1)(x/\sigma)
=a_1/\sigma+\dots+a_m/\sigma.
\end{align*}
Hence all the values of $\mathfrak h$ belong to the same $\sigma$-class,
which is a proper subalgebra of $\mathbf A_1$ by idempotency.

Finally, for every $j\in[s]$ we have

\begin{align*}
    \mathfrak t'^{\mathbf A_{j}}
(a_1,\dots,a_m)=
\mathfrak t^{\mathbf A_{j}}
(\mathfrak h(a_1),\dots,\mathfrak h(a_m))=
\mathfrak t^{\mathbf A_{j}}
(\mathfrak h(b_1),\dots,\mathfrak h(b_m))=
\mathfrak t'^{\mathbf A_{j}}
(b_1,\dots,b_m),
\end{align*}
where we use that the tuples
$(\mathfrak h(a_1),\dots,\mathfrak h(a_m))$ and
$(\mathfrak h(b_1),\dots,\mathfrak h(b_m))$ are
$(\mathbb Z_N,d)$-equivalent (we just renamed the letters).
For $j=1$ we use that $\mathfrak t$ is $(\mathbb Z_N,d)$-symmetric
on the proper subalgebra corresponding to the $\sigma$-class
$a_1/\sigma+\dots+a_m/\sigma$, and for $j\ne 1$ we use that it is
$(\mathbb Z_N,d)$-symmetric on $\mathbf A_j$.
\end{proof}

\section{The existence of palette symmetric terms}\label{SECTIONExistenceOfPalette}

In this section we prove the existence of different variations of
symmetric functions using the same technique.
To do this, in Section \ref{SUBSECTIONAdmissibleSymmetries} we first define admissible symmetries including the symmetric, the totally symmetric, the $(\mathbb Z_N,\kappa)$-symmetric, 
and the weakly $(\mathbb Z_N,\kappa)$-symmetric cases, so that all of them can be treated at once.
In Section \ref{SUBSECTIONFREEGENERATED} we introduce free generated relations and their symmetric reductions, 
and show how to prove the existence of palette symmetric terms using this idea.

In Section \ref{SUBSECTIONSqueezingOperations} we introduce squeezers, 
terms of arity $n+1$ that 
squeeze the domain after substituting constants into the first $n$ coordinates. 
We can compose squeezers and use them to reduce the domain, 
which allows us to build a required palette term by recursion on the domain. 
The main idea is that the constants necessary for squeezers are taken from the constant blocks of palette tuples. 

In Section \ref{SUBSECTIONGoodSetsOfTerms} we build good sets of terms, from which squeezers are chosen, 
for the linear, the central, and the PC cases. 
In Sections \ref{SUBSECTIONCentralandPCSqueezers} and \ref{SUBSECTIONLinearSqueezers} 
we show that these sets really squeeze the domain unless the algebras have a very special form; 
in the linear case such algebras are supernilpotent and have a common Maltsev term (Theorem \ref{thm:mainNoLinearSqueezers}).

In Section \ref{SUBSECTIONHereditaryClasses}
we describe classes of algebras that are closed under 
retracts, quotients, and minimal Taylor reducts. 
Our main induction runs over finite sets of algebras from such a class.
In Section \ref{SUBSECTIONThreeWays} 
we show three concrete ways to reduce the domain, corresponding to the different types of squeezers.
Finally, in Section \ref{SUBSECTIONMainProof} we prove 
two main theorems that give palette symmetric terms for 
classes of Taylor algebras  
and for classes of Maltsev algebras, respectively,  
provided that such terms exist for supernilpotent minimal Taylor algebras. 
Then the results for Taylor algebras, for Maltsev algebras, for conservative algebras, 
and even the old result about palette symmetric terms on domains of size at most 7 \cite{mysingletonpaper} 
are just corollaries.

\subsection{Admissible symmetries}\label{SUBSECTIONAdmissibleSymmetries}

By $A^{*}$ we denote the set of all finite words over a set $A$,
and by $\mathbf a\mathbf c$ the concatenation of words $\mathbf a$ and $\mathbf c$.
Every mapping $\mathfrak h\colon A\to B^{\ell}$
extends to $\mathfrak h\colon A^{*}\to B^{*}$ by
$\mathfrak h(\mathbf a) = \mathfrak h(a^{1})\mathfrak h(a^{2})\dots\mathfrak h(a^{m})$
for $\mathbf a\in A^{m}$.
An \emph{admissible symmetry} $\mathfrak S$ assigns to every
set $A$ a length-preserving equivalence relation
$\overset{\mathfrak S}{\sim}$ on $A^{*}$ satisfying
the following conditions:
\begin{enumerate}
\item[(c)]
$\mathbf a\overset{\mathfrak S}{\sim}\mathbf b$ and
$\mathbf c\overset{\mathfrak S}{\sim}\mathbf d$ imply
$\mathbf a\mathbf c\overset{\mathfrak S}{\sim}
\mathbf b\mathbf d$;
\item[(s)]
$\mathbf a\overset{\mathfrak S}{\sim}\mathbf b$ implies
$\mathfrak h(\mathbf a)\overset{\mathfrak S}{\sim}
\mathfrak h(\mathbf b)$
for every set $B$, every positive integer $\ell$,
and every mapping $\mathfrak h\colon A\to B^{\ell}$.
\end{enumerate}
In other words, an admissible symmetry is a family of
length-preserving congruences of free monoids that is
preserved by uniform morphisms.

Words $\mathbf a$ and $\mathbf b$ with $\mathbf a\overset{\mathfrak S}{\sim}\mathbf b$ are called \emph{$\mathfrak S$-equivalent}.

\begin{lem}\label{LEMExamplesOfAdmissible}
The following families of equivalences on $A^{*}$ are admissible symmetries, where $\mathbf a,\mathbf b\in A^{m}$:
\begin{enumerate}
    \item \emph{symmetric}: $\mathbf a\overset{\mathfrak S}{\sim}\mathbf b$ if $\mathbf b$ is a permutation of $\mathbf a$;
    \item \emph{totally symmetric}: $\mathbf a\overset{\mathfrak S}{\sim}\mathbf b$ if $\mathbf a$ and $\mathbf b$ contain the same set of elements;
    \item \emph{$(\mathbb Z_N,\kappa)$-symmetric}: $\mathbf a\overset{\mathfrak S}{\sim}\mathbf b$ if $\mathbf a\longsim{\mathbb Z_{N},\kappa}\mathbf b$;
    \item \emph{weakly $(\mathbb Z_N,\kappa)$-symmetric}: $\mathbf a\overset{\mathfrak S}{\sim}\mathbf b$ if $\mathbf a\longsim{\mathbb Z_{N},\kappa}\mathbf b$ and 
    $\mathbf a$ and $\mathbf b$ contain the same set of elements.
\end{enumerate}
\end{lem}

\begin{proof}
All four relations are equivalence relations relating only words of the same length, 
so we need to check properties (c) and (s).
For $(\mathbb Z_N,\kappa)$-equivalence both properties follow directly
by counting scattered subwords \cite{BinomialWords}.
For the first relation, it is enough to notice that permutations of $\mathbf a$ and $\mathbf c$
give a permutation of $\mathbf a\mathbf c$, 
and a permutation of $\mathbf a$ 
induces a permutation of the blocks $\mathfrak h(a^{1}),\dots,\mathfrak h(a^{m})$ of $\mathfrak h(\mathbf a)$.
For the second and the fourth relations, it remains to notice that the set of elements of $\mathbf a\mathbf c$ is the union of the sets of elements of $\mathbf a$ and $\mathbf c$, 
and the set of elements of $\mathfrak h(\mathbf a)$ is the union of the sets of elements of 
$\mathfrak h(a)$ over all elements $a$ of $\mathbf a$.
\end{proof}

Then for an admissible symmetry $\mathfrak S$ we may say that a function is 
$\mathfrak S$-symmetric, or palette $\mathfrak S$-symmetric, meaning the corresponding adjective.
Thus, a function $\mathfrak f\colon A^{n}\to B$ is $\mathfrak S$-symmetric if 
$\mathfrak f(\mathbf a)=\mathfrak f(\mathbf b)$ whenever $\mathbf a\overset{\mathfrak S}{\sim}\mathbf b$,
and palette $\mathfrak S$-symmetric if this holds inside every block on palette tuples.

An admissible symmetry $\mathfrak S$ is called \emph{content-preserving} if 
any two $\mathfrak S$-equivalent words contain the same set of elements. 
For example, the first, the second, and the fourth symmetries in Lemma \ref{LEMExamplesOfAdmissible} are content-preserving, 
while the $(\mathbb Z_N,\kappa)$-symmetry is not (e.g., $aaaaa\longsim{\mathbb Z_2,2}abbbb$).

\begin{lem}\label{lem:preservingBinomialEquivalence}
Suppose that $\mathbf a_j,\mathbf b_j\in A^*$, 
$\mathfrak S$ is an admissible symmetry,
$\mathbf a_j\overset{\mathfrak S}{\sim}\mathbf b_j$ for every $j\in[s]$, $\mathfrak f\colon A^s\to B$.
Then 
$$\bigl(\mathfrak f(a_1^{i_1},\ldots,a_s^{i_s})\bigr)_{
        (i_1,\ldots,i_s)\in
        [|\mathbf a_1|]\times\cdots\times[|\mathbf a_s|]}   
        \overset{\mathfrak S}{\sim}\bigl(\mathfrak f(b_1^{i_1},\ldots,b_s^{i_s})\bigr)_{
        (i_1,\ldots,i_s)\in
        [|\mathbf b_1|]\times\cdots\times[|\mathbf b_s|]}
        $$
where the indices are ordered lexicographically.
\end{lem}
\begin{proof}
We proceed by induction on $s$, for $s=1$ it follows from 
the fact that the equivalence is preserved under 
substitutions (substitute $\mathfrak f(a)$ for every letter $a$).

Denote $\mathfrak f_{\otimes}(\mathbf c_1,\dots,\mathbf c_s):=
\bigl(\mathfrak f(c_1^{i_1},\ldots,c_s^{i_s})\bigr)_{
        (i_1,\ldots,i_s)\in
        [|\mathbf c_1|]\times\cdots\times[|\mathbf c_s|]}$.
For each $a\in A$, define $\mathfrak f_a:A^{s-1}\to B$ by
$\mathfrak f_a(x_2,\ldots,x_s)=\mathfrak f(a,x_2,\ldots,x_s)$.
        By the induction hypothesis, for every $a\in A$,
$$\mathfrak f_{a,\otimes}(\mathbf a_2,\ldots,\mathbf a_s)
    \overset{\mathfrak S}{\sim}
  \mathfrak f_{a,\otimes}(\mathbf b_2,\ldots,\mathbf b_s).
$$
Since $\mathfrak S$-equivalence
is preserved under concatenation, it follows that

$$\mathfrak f_\otimes(\mathbf a_1,\ldots,\mathbf a_s) =
    \prod_{i=1}^{|\mathbf a_1|}
    \mathfrak f_{a_1^i,\otimes}(\mathbf a_2,\ldots,\mathbf a_s)
   \overset{\mathfrak S}{\sim}
    \prod_{i=1}^{|\mathbf a_1|}
    \mathfrak f_{a_1^i,\otimes}(\mathbf b_2,\ldots,\mathbf b_s),
$$
where the products denote concatenation.

Now define a substitution $\mathfrak h:A\to B^*$ by
$\mathfrak h(a)=
    \mathfrak f_{a,\otimes}(\mathbf b_2,\ldots,\mathbf b_s)$.
Note that all the words $\mathfrak h(a)$ have the same length $|\mathbf b_2|\cdots|\mathbf b_s|$.
Since $\mathbf a_1\overset{\mathfrak S}{\sim}\mathbf b_1$,
preservation under substitutions yields
$$\mathfrak f_\otimes(\mathbf a_1,\ldots,\mathbf a_s) \overset{\mathfrak S}{\sim} \prod_{i=1}^{|\mathbf a_1|}
    \mathfrak f_{a_1^i,\otimes}(\mathbf b_2,\ldots,\mathbf b_s)=\mathfrak h(\mathbf a_1)
    \overset{\mathfrak S}{\sim}
    \mathfrak h(\mathbf b_1)
    =\mathfrak f_\otimes(\mathbf b_1,\ldots,\mathbf b_s).
$$
\end{proof}

\subsection{Free generated relations and symmetric reductions}\label{SUBSECTIONFREEGENERATED}

\textbf{The free generated relations.} 
For algebras 
$\mathbf A_1,\dots,\mathbf A_{s}\in\mathcal V_{k}$
by 
$R^{n}_{\mathbf A_1,\dots,\mathbf A_{s}}$
we denote the following relation.
Coordinates of the relation 
are indexed by 
$(\mathbf A_{i},\alpha)$, where $\alpha\in A_{i}^{n}$ is 
a tuple generating $\mathbf A_{i}$.
We denote the set of all indices by $I^{n}_{\mathbf A_1,\dots,\mathbf A_{s}}$.
For $i\in[n]$
by $\gamma_{i}$ we denote the tuple whose elements are indexed by 
$I^{n}_{\mathbf A_1,\dots,\mathbf A_{s}}$ and 
whose $(\mathbf A_{i},\alpha)$-th element is equal to 
$\alpha(i)$ for every $(\mathbf A_{i},\alpha)\in I$.
Then $R^{n}_{\mathbf A_1,\dots,\mathbf A_{s}}$
is the subalgebra generated by 
$\gamma_1,\dots,\gamma_n$, 
and the tuples $\gamma_1,\dots,\gamma_n$ 
are called \emph{the generators} of $R^{n}_{\mathbf A_1,\dots,\mathbf A_{s}}$.
By $\mathcal R^{n}_{\mathbf A_1,\dots,\mathbf A_{s}}$ we denote the set of 
all relations $R$ whose coordinates are indexed by $I^{n}_{\mathbf A_1,\dots,\mathbf A_{s}}$, and 
the projection of $R$ onto the $(\mathbf A_{i},\alpha)$-th coordinate is 
$A_{i}$ for every $(\mathbf A_{i},\alpha)\in I^{n}_{\mathbf A_1,\dots,\mathbf A_{s}}$.

Similarly, for $k_1,\dots,k_{n}\in\mathbb N$ and algebras 
$\mathbf A_1,\dots,\mathbf A_{s}\in\mathcal V_{k}$
by 
$R^{\overline{k_1},\dots,\overline{k_n}}_{\mathbf A_1,\dots,\mathbf A_{s}}$
we denote the following relation.
Coordinates of the relation 
are indexed by 
$(\mathbf A_{i},\alpha)$, where $\alpha\in A_{i}^{k_1+\dots+k_n}$ is 
a $(\overline{k_1},\dots,\overline{k_n})$-palette tuple generating $\mathbf A_{i}$.
The set of all indices we denote by $I^{\overline{k_1},\dots,\overline{k_n}}_{\mathbf A_1,\dots,\mathbf A_{s}}$. 
For $i\in[k_1+\dots+k_n]$
by $\gamma_{i}$ we denote the tuple whose elements are indexed by 
$I^{\overline{k_1},\dots,\overline{k_n}}_{\mathbf A_1,\dots,\mathbf A_{s}}$ and 
whose $(\mathbf A_j;\alpha)$-th element is equal to 
$\alpha(i)$ for every $(\mathbf A_j;\alpha)\in I^{\overline{k_1},\dots,\overline{k_n}}_{\mathbf A_1,\dots,\mathbf A_{s}} $.
Then $R^{\overline{k_1},\dots,\overline{k_n}}_{\mathbf A_1,\dots,\mathbf A_{s}}$
is the subuniverse generated by 
$\gamma_1,\dots,\gamma_{k_1+\dots+k_n}$, 
and the tuples $\gamma_1,\dots,\gamma_{k_1+\dots+k_n}$ 
are called \emph{the generators} of $R^{\overline{k_1},\dots,\overline{k_n}}_{\mathbf A_1,\dots,\mathbf A_{s}}$.
By $\mathcal R^{\overline{k_1},\dots,\overline{k_n}}_{\mathbf A_1,\dots,\mathbf A_{s}}$ we denote the set of 
all relations $R$ 
whose coordinates are indexed by $I^{\overline{k_1},\dots,\overline{k_n}}_{\mathbf A_1,\dots,\mathbf A_{s}}$, and 
the projection of $R$ onto the $(\mathbf A_{i},\alpha)$-th coordinate is 
$A_{i}$ for every $(\mathbf A_{i},\alpha)\in I^{\overline{k_1},\dots,\overline{k_n}}_{\mathbf A_1,\dots,\mathbf A_{s}}$.
Note that we will use the same notations for $(\overline{k_1},\dots,\overline{k_n},\ell)$-palette tuples. 
For example, 
the coordinates of the free generated relation 
$R^{\overline{k_1},\dots,\overline{k_n},\ell}_{\mathbf A_1,\dots,\mathbf A_{s}}$
are indexed by 
$(\overline{k_1},\dots,\overline{k_n},\ell)$-palette tuples generating $\mathbf A_{i}$.

\textbf{Palette patterns.}
The block structure of a palette tuple, that is, 
the sizes of the blocks together with the marked blocks (or groups of blocks), 
such as $(\overline{k_1},\dots,\overline{k_n})$, $(\overline{k_1},\dots,\overline{k_n},\ell)$, or 
$(\overline{k_1,m_1},\dots,\overline{k_n,m_n})$, 
is called \emph{a palette pattern}.
For a palette pattern $\varrho$ a palette tuple with this block structure is called 
\emph{a $\varrho$-palette tuple}, 
and 
$R^{\varrho}_{\mathbf A_1,\dots,\mathbf A_{s}}$, 
$I^{\varrho}_{\mathbf A_1,\dots,\mathbf A_{s}}$, 
and 
$\mathcal R^{\varrho}_{\mathbf A_1,\dots,\mathbf A_{s}}$ 
denote the corresponding free generated relation, set of indices, and set of relations.

\textbf{Reductions}. 
To avoid repetitions, 
we define reductions for 
relations from $\mathcal R^{\varrho}_{\mathbf A_1,\dots,\mathbf A_{s}}$, where $\varrho$ is a palette pattern, 
assuming 
that 
the same definitions can be applied to 
$\mathcal R^{n}_{\mathbf A_1,\dots,\mathbf A_{s}}$.
In our proof we reduce a relation $R\in\mathcal R^{\varrho}_{\mathbf A_1,\dots,\mathbf A_{s}}$
by reducing its coordinates.
\emph{A reduction} $D^{(\top)}$ for $R\in\mathcal R^{\varrho}_{\mathbf A_1,\dots,\mathbf A_{s}}$ 
is a mapping that assigns a subuniverse 
$D_{(\mathbf A_{i},\alpha)}^{(\top)}\le \mathbf A_{i}$ to every $(\mathbf A_{i},\alpha)\in I^{\varrho}_{\mathbf A_1,\dots,\mathbf A_{s}}$.
We write 
$D^{(\bot)}\lll D^{(\top)}$ and $D^{(\bot)}\le_{T} D^{(\top)}$ 
whenever
$D_{i}^{(\bot)}\lll D_{i}^{(\top)}$ for every $i\in I^{\varrho}_{\mathbf A_1,\dots,\mathbf A_{s}}$ and 
$D_{i}^{(\bot)}\le_{T} D_{i}^{(\top)}$ for every $i\in I^{\varrho}_{\mathbf A_1,\dots,\mathbf A_{s}}$, respectively.
Notice that any reduction $D^{(\top)}$ can be viewed as a relation 
whose coordinates are also indexed by $I^{\varrho}_{\mathbf A_1,\dots,\mathbf A_{s}}$.
Then for any $R\in \mathcal R^{\varrho}_{\mathbf A_1,\dots,\mathbf A_{s}}$  
and a reduction $D^{(\bot)}$ 
by $R^{(\bot)}$ we denote 
$R\cap D^{(\bot)}$.
A reduction $D^{(\bot)}$ is called \emph{1-consistent} for $R\in \mathcal R^{\varrho}_{\mathbf A_1,\dots,\mathbf A_{s}}$
if 
$\proj_{i}(R^{(\bot)}) = D_{i}^{(\bot)}$ for every $i\in I^{\varrho}_{\mathbf A_1,\dots,\mathbf A_{s}}$.

\textbf{$\mathfrak S$-symmetric reductions.}
Let $\varrho$ be a palette pattern with $n$ blocks and 
$\mathfrak S$ be an admissible symmetry.
Two indices 
$(\mathbf A_{d},(\mathbf a_1,\dots,\mathbf a_n)),(\mathbf A_{d'},(\mathbf b_1,\dots,\mathbf b_n))\in I^{\varrho}_{\mathbf A_1,\dots,\mathbf A_{s}}$, 
where $\mathbf a_t$ and $\mathbf b_t$ are the $t$-th blocks, 
are called \emph{$\mathfrak S$-equivalent} if 
$d = d'$ and 
$\mathbf a_t\overset{\mathfrak S}{\sim}\mathbf b_t$ for every $t\in[n]$. 
As for words, we write $i\overset{\mathfrak S}{\sim}j$ if the indices $i$ and $j$ are $\mathfrak S$-equivalent.
A reduction $D^{(\top)}$ for $R\in\mathcal R^{\varrho}_{\mathbf A_1,\dots,\mathbf A_{s}}$ 
is called \emph{$\mathfrak S$-symmetric} if 
$D^{(\top)}_{i} = D^{(\top)}_{j}$ whenever $i\overset{\mathfrak S}{\sim}j$.
As before, 
for the admissible symmetries from Lemma \ref{LEMExamplesOfAdmissible}
we use the corresponding adjective, e.g. a totally symmetric reduction.

\begin{remark}\label{REMConstantBlocksSameElements}
Suppose $\mathfrak S$ is an admissible symmetry such that
for every $t\in[n]$ the constant tuples
$(\underbrace{a,a,\dots,a}_{k_t})$ and $(\underbrace{b,b,\dots,b}_{k_t})$ are $\mathfrak S$-equivalent only if $a= b$.
Then any two $\mathfrak S$-equivalent $(\overline{k_1},\dots,\overline{k_n})$-palette tuples
consist of the same elements; in particular, they generate the same subalgebra.
Indeed, let $(\mathbf a_1,\dots,\mathbf a_n)$ and $(\mathbf b_1,\dots,\mathbf b_n)$ be such tuples
with $\mathbf a_t\overset{\mathfrak S}{\sim}\mathbf b_t$ for every $t\in[n]$,
and let $a$ be an element of $(\mathbf a_1,\dots,\mathbf a_n)$.
Since the tuple is palette, $\mathbf a_t=(a,\dots,a)$ for some $t$.
If $a$ does not appear in $\mathbf b_t$,
then for the mapping $\mathfrak h$ sending $a$ to $a$ and all other elements to a new element $b$
property (s) gives
$(a,\dots,a) = \mathfrak h(\mathbf a_t)\overset{\mathfrak S}{\sim}\mathfrak h(\mathbf b_t)=(b,\dots,b)$, which contradicts our assumption.
Hence, every element of the first tuple appears in the second one, and vice versa.
\end{remark}

We say that 
a term $\mathfrak t$ is  
\emph{local $(\overline{k_1},\dots,\overline{k_n})$-palette symmetric} in $\mathbf A$
if we require symmetry only 
on $(\overline{k_1},\dots,\overline{k_n})$-palette tuples generating 
$\mathbf A$.

A reduction $D^{(\top)}$ for $R\in\mathcal R^{\varrho}_{\mathbf A_1,\dots,\mathbf A_{s}}$ is called \emph{central} if $D^{(\top)}_{(\mathbf A_{d},\alpha)}\le_{\TC}\mathbf A_{d}$ for every $(\mathbf A_{d},\alpha)\in I^{\varrho}_{\mathbf A_1,\dots,\mathbf A_{s}}$.

\begin{lem}\label{lem:NoTotallySymmetricGivesPath}
Suppose $\mathbf A_{1},\dots, \mathbf A_{s}\in\mathcal V_{k}$, 
$\varrho$ is a palette pattern, 
$\mathfrak S$ is an admissible symmetry,
$D^{(\top)}$ is a central $\mathfrak S$-symmetric reduction of 
$R= R^{\varrho}_{\mathbf A_1,\dots,\mathbf A_{s}}$
such that there is no 
central
$\mathfrak S$-symmetric reduction $D^{(\bot)}\subseteq D^{(\top)}$ (including $D^{(\top)}$ itself)
that is 1-consistent for $R$.
Then 
there exists 
$(i_1,j_1),\dots,(i_m,j_m)$, where
$i_{\ell}, j_{\ell} \in I^{\varrho}_{\mathbf A_1,\dots,\mathbf A_{s}}$
for all $\ell\in[m]$, such that 
\begin{enumerate}
    \item $i_{\ell+1}\overset{\mathfrak S}{\sim} j_{\ell}$ for every
    $\ell\in[m-1]$.
    \item  
    $D^{(\top)}_{i_1}\circ \proj_{i_1,j_{1}}(R)\circ \dots\circ \proj_{i_m,j_{m}}(R)\circ 
    D^{(\top)}_{j_m}=\varnothing$.
\end{enumerate}
\end{lem}

\begin{proof}
We prove by induction on the size of the reduction, i.e. 
assume that for all smaller (smaller sets) central reductions this is already known. 
We consider three cases in the following order, assuming in each case that none of the conditions corresponding to the preceding cases holds:

Case 1. $R\cap D^{(\top)}=\varnothing$. 
By Lemma \ref{LEMMainStableIntersection}, 
there are $i,j\in I^{\varrho}_{\mathbf A_1,\dots,\mathbf A_{s}}$ such that 
$D_{i}^{(\top)}\circ \proj_{i,j}(R)\circ D_{j}^{(\top)}=\varnothing$, which is exactly what we need.

Case 2. 
$\bigcap\limits_{j\overset{\mathfrak S}{\sim} i}\proj_{j}(R\cap D^{(\top)})=\varnothing$
for some $i\in I^{\varrho}_{\mathbf A_1,\dots,\mathbf A_{s}}$.
By Lemma \ref{LEMCenterImplies}, 
$\proj_{j}(R\cap D^{(\top)})\le_{\TC} \mathbf A_{d}$ for any $j=(\mathbf A_{d},\alpha)$, 
then by Lemma \ref{LEMMainStableUnaryIntersection}
there are $j, j'\overset{\mathfrak S}{\sim} i$ such that 
$\proj_{j}(R\cap D^{(\top)})\cap \proj_{j'}(R\cap D^{(\top)})=\varnothing$.
Let us double the relation $R$ to get a relation of arity 
$2\cdot|I^{\varrho}_{\mathbf A_1,\dots,\mathbf A_{s}}|$ in the following way. 
We require that both parts are from $R$, 
and require the $j$-th coordinate in the first copy is equal to the $j'$-th coordinate in the second. 
Notice that the obtained relation is subdirect and we can apply 
Lemma \ref{LEMMainStableIntersection} to it. 
This implies that we can find $i'$ and $i''$ such that 
$D^{(\top)}_{i'}\circ \proj_{i',j}(R)\circ \proj_{j',i''}(R)\circ 
D^{(\top)}_{i''}=\varnothing$, which is a sequence we wanted to obtain.

Case 3. Otherwise.
Put $D^{(\bot)}_{i}:=\bigcap\limits_{j\overset{\mathfrak S}{\sim} i}\proj_{j}(R\cap D^{(\top)})$.
Since $D^{(\top)}$ is not 1-consistent, 
$D^{(\bot)}$ is smaller than 
$D^{(\top)}$.
By Lemmas \ref{LEMCenterImplies} and \ref{LEMCenterIntersection}, $D^{(\bot)}$ is central.
By the inductive assumption for $D^{(\bot)}$ 
there is a sequence such that 
$D^{(\bot)}_{i_1}\circ \proj_{i_1,j_{1}}(R)\circ \dots\circ \proj_{i_m,j_{m}}(R)\circ 
    D^{(\bot)}_{j_m}=\varnothing$.
    Denote the binary relation 
$\proj_{i_1,j_{1}}(R)\circ \dots\circ \proj_{i_m,j_{m}}(R)$
by $L$. 
The condition above means that 
if we restrict 
both left and right sides of $L$ 
to $D^{(\bot)}_{i_1}$ and $D^{(\bot)}_{j_m}$
respectively, 
we get an empty set. 
By Remark \ref{remark:multipleSubstitution}
there exist
$i_1'\overset{\mathfrak S}{\sim} i_1$ and 
$j_m'\overset{\mathfrak S}{\sim} j_m$
such that 
$$\proj_{i_1'}(R\cap D^{(\top)})\circ L \circ \proj_{j_m'}(R\cap D^{(\top)})=\varnothing.$$
Similarly to what we did in the previous case, 
we double the relation $R$, and connect the $i_1'$-th coordinate 
in the first with the $j_m'$-th coordinate in the second by the subdirect relation $L$. 
The obtained relation is subdirect, hence
Lemma \ref{LEMMainStableIntersection} implies that 
for some $i'$ and $j'$ 
we have a desired sequence
$$D^{(\top)}_{i'}\circ \proj_{i',i_1'}(R)\circ 
\proj_{i_1,j_{1}}(R)\circ \dots\circ \proj_{i_m,j_{m}}(R)\circ 
\proj_{j_m',j'}(R)
\circ 
    D^{(\top)}_{j'}=\varnothing.$$%
\end{proof}

\begin{cor}\label{cor:RestrictionOfTotallySymmetric}
Suppose $\mathbf A_{1},\dots, \mathbf A_{s}\in\mathcal V_{k}$, 
$\varrho$ is a palette pattern,
$D^{(\top)}$ is a central 1-consistent totally symmetric reduction of 
$R^{\varrho}_{\mathbf A_1,\dots,\mathbf A_{s}}$,
$B<_{\TC} D_i^{(\top)}$ 
for some $i\in I^{\varrho}_{\mathbf A_1,\dots,\mathbf A_{s}}$.
Then 
there exists a smaller 
central 1-consistent totally symmetric reduction of $R^{\varrho}_{\mathbf A_1,\dots,\mathbf A_{s}}$.
\end{cor}

\begin{proof}
Let $\mathfrak S$ be the total symmetry (Lemma \ref{LEMExamplesOfAdmissible}).
Let us define a reduction $D^{(\bot)}$ for
$R^{\varrho}_{\mathbf A_1,\dots,\mathbf A_s}$
by
$D^{(\bot)}_{j} = B$
for any $j\overset{\mathfrak S}{\sim} i$,
and by $D^{(\bot)}_{j} = D^{(\top)}_{j}$ otherwise.
By Lemma \ref{LEMCenterOfCenter}, $D^{(\bot)}$ is central.
By Lemma \ref{lem:NoTotallySymmetricGivesPath}
applied to $D^{(\bot)}$
we either get a smaller 1-consistent totally symmetric reduction, or 
get a path 
    \begin{equation}\label{eq:emptypath}
        D^{(\bot)}_{i_1}\circ \proj_{i_1,j_{1}}(R^{\varrho}_{\mathbf A_1,\dots,\mathbf A_{s}})\circ \dots\circ \proj_{i_m,j_{m}}(R^{\varrho}_{\mathbf A_1,\dots,\mathbf A_{s}})\circ 
    D^{(\bot)}_{j_m}=\varnothing.
    \end{equation}
If $i_1\overset{\mathfrak S}{\not\sim} i$ then 
$D^{(\bot)}_{i_1}=D^{(\top)}_{i_1}$.
Since $D^{(\top)}$ is totally symmetric and 1-consistent, 
going from left to right in (\ref{eq:emptypath})
we never get 
a set smaller than the corresponding set in $D^{(\top)}$.
Therefore, even if $j_m\overset{\mathfrak S}{\sim} i$
and $D^{(\bot)}_{j_m}=B$, (\ref{eq:emptypath}) cannot hold.
Similarly, we get a contradiction if $j_m\overset{\mathfrak S}{\not\sim} i$.
Thus, it remains to consider the case when 
both $i_1\overset{\mathfrak S}{\sim} i$ and $j_m\overset{\mathfrak S}{\sim} i$
and $D^{(\bot)}_{i_1} = D^{(\bot)}_{j_m}=B$.
Let $i = (\mathbf A_\ell, \alpha)$, 
where $\alpha$ is $\varrho$-palette tuple. Choose any element $b\in B$, 
and a term $\mathfrak t$ such that 
$\mathfrak t^{\mathbf A_\ell}(b_1,\dots,b_u) = b$ and 
$b_1,\dots,b_u$ appear in $\alpha$. 
For every $e\in[u]$ let 
$p_e$ be the position of 
the constant block $b_e$ in $\alpha$. 
For 
every $(\mathbf A_d,\beta)\in I^{\varrho}_{\mathbf A_1,\dots,\mathbf A_{s}}$ 
let 
$S_e$ be the set of elements that appear in the 
$p_e$-th block of $\beta$, 
and denote 
$D^{(\triangle)}_{(\mathbf A_d,\beta)}:=
\Sg_{\mathbf A_{d}}\left(\{\mathfrak t^{\mathbf A_{d}}(a_1,\dots,a_u)\mid a_1\in S_1, \dots,a_u\in S_u\}\right)$.
We claim that $D^{(\triangle)}$ is a totally symmetric 
1-consistent reduction for $R^{\varrho}_{\mathbf A_1,\dots,\mathbf A_s}$.
It is totally symmetric just by the definition. 
To show 1-consistency notice that 
a term $\mathfrak t$ applied to 
a tuple from the $p_1$-th block, a tuple from the $p_2$-th block, and so on to a tuple from the $p_u$-th block, 
give a tuple from
$R^{\varrho}_{\mathbf A_1,\dots,\mathbf A_s}\cap D^{(\triangle)}$. 
The tuples witnessing consistency can be generated that way. 

Since $D^{(\triangle)}$ is totally symmetric 
1-consistent reduction, if we start from $b$ in the left-hand side of (\ref{eq:emptypath}) and go to the right, we always get a subset that is larger than the corresponding coordinate of 
$D^{(\triangle)}$. Hence, we cannot get an empty set in the end.    
\end{proof}

\begin{lem}\label{LEMPCHasLocalSSymmetric}
Suppose $\mathbf A_{1},\dots,\mathbf A_{s}$ are BA and center free PC algebras,
$k_1,\dots,k_n\in\mathbb N$, 
$\mathfrak S$ is an admissible symmetry such that 
for every $i\in[n]$ the constant tuples 
$(\underbrace{a,a,\dots,a}_{k_i})$ and $(\underbrace{b,b,\dots,b}_{k_i})$ are $\mathfrak S$-equivalent only if $a= b$.
Then there exists a 
local $(\overline{k_1},\dots,\overline{k_n})$-palette $\mathfrak S$-symmetric term 
for $\mathbf A_{1},\dots,\mathbf A_{s}$.
\end{lem}

\begin{proof}
For every $(\overline{k_1},\dots,\overline{k_n})$-palette tuple $\mathbf a = (\mathbf a_1,\dots,\mathbf a_n)$ 
define $\phi(\mathbf a)$
as follows:
choose the first block $\mathbf a_j$ that is $\mathfrak S$-equivalent to a constant block
$(c,\dots,c)$.
By our assumptions, for a given block there is at most one such $c$. Then we set $\phi(\mathbf a)=c$.

Define a reduction $D^{(\bot)}$ for
$R^{\overline{k_1},\dots,\overline{k_n}}_{\mathbf A_1,\dots,\mathbf A_s}$
by
$D^{(\bot)}_{(\mathbf A_{i},\alpha)} = \{\phi(\alpha)\}$.
As our algebras are BA and center free PC algebras,
$D^{(\bot)}_{(\mathbf A_{i},\alpha)}<_{\TPC} \mathbf A_{i}$ whenever $|A_{i}|>1$.
If $R^{\overline{k_1},\dots,\overline{k_n}}_{\mathbf A_1,\dots,\mathbf A_s}\cap D^{(\bot)}=\varnothing$, then
by Lemma \ref{LEMMainStableIntersection}, applied to a minimal set of coordinates whose restriction is empty,
there are two indices such that restricting just these
two coordinates already gives an empty set.
Notice that the binary relation on PC algebras must be a bijection
(case (pc) of Lemma \ref{LEMMainStableIntersection}, where $\sigma_1$ and $\sigma_2$ are the equality relations).
Let $\mathfrak h$ be this bijection. 
Since the binary projections of all the generators belong to the relation,
the second tuple is obtained from the first one by applying
$\mathfrak h$ coordinatewise.
Since both $\mathfrak h$ and $\mathfrak h^{-1}$ preserve
$\mathfrak S$-equivalence, we choose the same block in both
tuples, and the two values we choose are mapped to one another
by $\mathfrak h$, a contradiction.
\end{proof}
\begin{lem}\label{LEMPSInsideCenters}
Suppose 
$\mathbf A_1,\dots,\mathbf A_s\in\mathcal V_{k}$,
then for every $n,k_1,\dots,k_n,\ell\in\mathbb N$ there exist terms $\mathfrak t_1,\dots,\mathfrak t_M$ of arity $k_1+\dots+k_n+\ell$
such that for any $i\in[s]$ and any $(\overline{k_1},\dots,\overline{k_n},\ell)$-palette tuple
$(\mathbf a_1,\dots,\mathbf a_n,\mathbf b)$ generating
$\mathbf A_{i}$: 
\begin{enumerate}
\item the set
$B=\{\mathfrak t_{j}^{\mathbf A_{i}}(\mathbf a_1,\dots,\mathbf a_n,\mathbf b)\mid j\in[M]\}$
is a minimal central subuniverse of $\mathbf A_{i}$, and
$B=\{\mathfrak t_{j}^{\mathbf A_{i}}(\mathbf a_1',\dots,\mathbf a_n',\mathbf b')\mid j\in[M]\}$
for any tuple
$(\mathbf a_1',\dots,\mathbf a_n',\mathbf b')$ such that
$\mathbf a_t'$ and $\mathbf a_t$ contain the same set of elements for every $t\in[n]$, and
$\mathbf b'$ and $\mathbf b$ contain the same set of elements;
\item if $C<_{\TC} \mathbf A_{i}$ and
$\mathbf b\in C^{\ell}$ then
$B\subseteq C$.
\end{enumerate}
\end{lem}

\begin{proof}
Let us consider the free-generated relation
$R^{\overline{k_1},\dots,\overline{k_n},\ell}_{\mathbf A_1,\dots,\mathbf A_s}$.
For every $i\in [s]$ and every 
 tuple
$(\mathbf a_1,\dots,\mathbf a_n,\mathbf b)$
put $D^{(\top)}_{(\mathbf A_{i},(\mathbf a_1,\dots,\mathbf a_n,\mathbf b))} = B$,
where $B$ is the minimal central subuniverse of $\mathbf A_{i}$ containing all the elements of $\mathbf b$.
It exists because the intersection of two central subuniverses is central
(Lemma \ref{LEMCenterIntersection}).
The reduction $D^{(\top)}$ is totally symmetric because the last block $\mathbf b$ always contains the same set of elements.
Since $R^{\overline{k_1},\dots,\overline{k_n},\ell}_{\mathbf A_1,\dots,\mathbf A_s}\cap D^{(\top)}$ contains the last $\ell$ generators of 
$R^{\overline{k_1},\dots,\overline{k_n},\ell}_{\mathbf A_1,\dots,\mathbf A_s}$, 
it is not empty.
By Lemma \ref{LEMCenterImplies},
$\proj_{(\mathbf A_{i},\alpha)}(R^{\overline{k_1},\dots,\overline{k_n},\ell}_{\mathbf A_1,\dots,\mathbf A_{s}}\cap 
D^{(\top)})\le_{\TC}\mathbf A_{i}$
for every $(\mathbf A_{i},\alpha)\in I^{\overline{k_1},\dots,\overline{k_n},\ell}_{\mathbf A_1,\dots,\mathbf A_{s}}$.
Then, by the minimality of the central subuniverses 
the reduction $D^{(\top)}$ is 1-consistent.


Let us consider 
an inclusion minimal 1-consistent totally symmetric reduction 
$D^{(\bot)}\le _{\TC} D^{(\top)}$.
If
$D^{(\bot)}_{(\mathbf A_i, \alpha)}$ is a minimal central subuniverse for every $(\mathbf A_i, \alpha)\in I^{\overline{k_1},\dots,\overline{k_n},\ell}_{\mathbf A_1,\dots,\mathbf A_s}$,
then we are done:
let $\gamma_1,\dots,\gamma_M$ be all the tuples of
$R^{\overline{k_1},\dots,\overline{k_n},\ell}_{\mathbf A_1,\dots,\mathbf A_s}\cap D^{(\bot)}$, and
let $\mathfrak t_j$ be a term giving $\gamma_j$ on the generators of
$R^{\overline{k_1},\dots,\overline{k_n},\ell}_{\mathbf A_1,\dots,\mathbf A_s}$.
Since $D^{(\bot)}$ is 1-consistent,
$\{\mathfrak t_{j}^{\mathbf A_{i}}(\alpha)\mid j\in[M]\} = D^{(\bot)}_{(\mathbf A_i, \alpha)}$
for every index $(\mathbf A_i, \alpha)$.
Since $D^{(\bot)}$ is totally symmetric, this set does not change if we replace each block of $\alpha$ by
a tuple with the same set of elements, which gives condition 1.
Condition 2 follows from $D^{(\bot)}\subseteq D^{(\top)}$ and the definition of $D^{(\top)}$.
Otherwise, 
fix $(\mathbf A_i, \alpha)\in I^{\overline{k_1},\dots,\overline{k_n},\ell}_{\mathbf A_1,\dots,\mathbf A_s}$, choose 
$B<_{\TC} D^{(\bot)}_{(\mathbf A_i, \alpha)}$,
and apply Corollary \ref{cor:RestrictionOfTotallySymmetric}
to obtain a smaller totally symmetric 1-consistent reduction, which contradicts our assumptions.
\end{proof}

\subsection{Squeezing operations}\label{SUBSECTIONSqueezingOperations}

For two terms $\mathfrak t_1$ and $\mathfrak t_2$ over the variables
$x_1,\dots,x_{n+1}$ 
we denote the term 
$\mathfrak t_1(x_1,\dots,x_n, \mathfrak t_2(x_1,\dots,x_n,x_{n+1}))$
by $\mathfrak t_1\circ \mathfrak t_2$.
Similarly, 
by $\mathfrak t^{m}$ we denote 
$\underbrace{\mathfrak t\circ \mathfrak t\circ\dots\circ \mathfrak t}_{m}$.
We say that a set $\mathcal F$ of terms over the variables 
$x_1,\dots,x_{n+1}$ is \emph{closed under right composition} 
if 
$\mathfrak f_1\circ \mathfrak f_2\in \mathcal F$ for all 
$\mathfrak f_1,\mathfrak f_2\in \mathcal F$.



Let $\mathcal F$ be a set of terms 
over the variables 
$x_1,\dots,x_{n+1}$.
By $\squeezer(\mathcal F,\mathbf A_{1},\dots,\mathbf A_{s})$ we denote 
the set of all terms $\mathfrak f\in \mathcal F$ 
such that 
\begin{enumerate}
\item 
for any term $\mathfrak t\in \mathcal F$, $j\in[s]$, and $a_{1},\dots,a_n\in A_{j}$
    $$|\{\mathfrak f^{\mathbf A_j}(a_1,\dots,a_n,b)\mid b\in A_{j}\}|
    \le |\{\mathfrak t^{\mathbf A_j}(a_1,\dots,a_n,b)\mid b\in A_{j}\}|;$$ 
\item for all $j\in[s]$ we have $\mathfrak f^{\mathbf A_j}\circ \mathfrak f^{\mathbf A_j} = \mathfrak f^{\mathbf A_j}$.
\end{enumerate}

Thus, $\squeezer(\mathcal F,\mathbf A_1,\dots,\mathbf A_{s})$
consists of terms from $\mathcal F$ such that the corresponding images are the smallest ones among all such terms.

We say that a family of terms $\mathcal F$
is \emph{good for algebras $\mathbf A_1,\dots,\mathbf A_{s}\in\mathcal V_{k}$}
if 
for any $\mathfrak f\in \mathcal F$, any $i\in [s]$, any tuples 
$(a_1,\dots,a_n)$ and 
$(b_1,\dots,b_m)$ with $m\le n$ generating $\mathbf A_{i}$,
there exists 
$\mathfrak t\in \mathcal F$
such that 
$\mathfrak t(b_1,\dots,b_{m},y_1,\dots,y_{n-m},x)\approx 
\mathfrak f(a_1,\dots,a_{n},x)$.





We will need the following technical lemma. 

\begin{lem}\label{LEMfgh}
Suppose $\mathfrak f,\mathfrak g$ are unary mappings on a finite set $A$
such that $\mathfrak f\circ \mathfrak f=\mathfrak f$ and
$|\Image(\mathfrak f)|=
|\Image(\mathfrak f\circ \mathfrak g\circ \mathfrak f)|.$
Then
$(\mathfrak f\circ \mathfrak g\circ \mathfrak f)^{|A|!}=\mathfrak f.$
\end{lem}



\begin{proof}
Put $B=\Image(\mathfrak f)$.
Since $\mathfrak f\circ \mathfrak f=\mathfrak f$, the restriction of $f$ to $B$
is the identity.
By our assumption, $\mathfrak f\circ \mathfrak g$ restricted to $B$
is a permutation of $B$.
Therefore,
$(\mathfrak f\circ \mathfrak g\circ \mathfrak f)^{|A|!}
=(\mathfrak f\circ \mathfrak g)^{|A|!}\circ \mathfrak f=\mathfrak f.$
\end{proof}

\begin{lem}\label{LEMSquizProperties}
Suppose 
$\mathbf A_{1},\dots,\mathbf A_s\in\mathcal V_{k}$,
$\mathcal F$ is a nonempty set of terms over the variables $x_1,\dots,x_{n+1}$
closed under right composition.
Then \begin{enumerate}
    \item[(1)] $\squeezer(\mathcal F,\mathbf A_{1},\dots,\mathbf A_{s'})\supseteq 
    \squeezer(\mathcal F,\mathbf A_{1},\dots,\mathbf A_s)$ if $s'\le s$;
    \item[(2)] $\squeezer(\mathcal F,\mathbf A_{1},\dots,\mathbf A_s)=
    \squeezer(\mathcal F,\mathbf A_1,\dots,\mathbf A_s,\mathbf A_i/\sigma,\mathbf B )$
    for any congruence $\sigma$  on $\mathbf A_i$
    and subalgebra $\mathbf B\le \mathbf A_i$;
    \item[(3)] 
    $(\mathfrak t_{1}\circ \mathfrak t_2\circ \mathfrak t_3)^{N!}\in \squeezer(\mathcal F,\mathbf A_{1},\dots,\mathbf A_s)$ 
    for any $\mathfrak t_1, \mathfrak t_3\in\mathcal F$
    and $\mathfrak t_2\in \squeezer(\mathcal F,\mathbf A_{1},\dots,\mathbf A_s)$,
     where $N = \max\{|A_{1}|,\dots,|A_s|\}$;
    \item[(4)] $\squeezer(\mathcal F,\mathbf A_{1},\dots,\mathbf A_s)\neq\varnothing$.
\end{enumerate}
\end{lem}

\begin{proof}
Property (1) follows immediately from the definition.
To prove property (2), notice that for every
$\mathfrak f\in\squeezer(F,\mathbf A_1,\dots,\mathbf A_s)$
and $\mathfrak t\in F$ we have
$(\mathfrak f\circ\mathfrak t\circ\mathfrak f)^{|A_i|!}
\approx\mathfrak f$ in $\mathbf A_i$
by Lemma \ref{LEMfgh}.
Since this identity also holds in every subalgebra and quotient
of $\mathbf A_i$, the required inequality between the sizes
of the images follows.

To prove property (3) notice that 
$(\mathfrak t_{1}\circ \mathfrak t_2\circ \mathfrak t_3)$ is from $\mathcal F$
and 
satisfies property 1 of squeezers. 
Property 2 is guaranteed by the $N!$-th power.

Let us prove that 
$\squeezer(\mathcal F,\mathbf A_{1},\dots,\mathbf A_s)$ is not empty
(property (4)).
Since we can compose terms, 
we can derive a term $\mathfrak t$ 
such that 
the set 
    $\{\mathfrak t^{\mathbf A_j}(a_1,\dots,a_n,b)\mid b\in A_{j}\}$
    is of minimal size for 
    all $j\in[s]$ and $a_1,\dots,a_n\in A_j$. 
It remains to obtain property 2 of squeezers by taking the 
$N!$-th power of the term, where $N = \max\{|A_{1}|,\dots,|A_s|\}$.
\end{proof}

\begin{lem}\label{LEMSqueezForGenerating}
Suppose 
$\mathbf A\in\mathcal V_{k}$,
$\mathcal F$ is a set of terms over the variables 
$x_1,\dots,x_{n+1}$ closed under right composition,
$\mathcal F$ is good for $\mathbf A$,
$\Sg_{\mathbf A}(\{a_1,\dots,a_n\}) 
= \Sg_{\mathbf A}(\{b_1,\dots,b_n\}) = A$.
Then for all $\mathfrak f\in \squeezer(\mathcal F,\mathbf A)$
and $\mathfrak t\in \mathcal F$ 
we have 
$|\{\mathfrak f(a_1,\dots,a_n,c)\mid c\in A\}|\le 
|\{\mathfrak t(b_1,\dots,b_n,c)\mid c\in A\}|$.
\end{lem}

\begin{proof}
Since $\mathcal F$ is good for $\mathbf A$, 
there exists $\mathfrak t'\in\mathcal F$ such that 
$\mathfrak t'(a_1,\dots,a_n,x)\approx \mathfrak t(b_1,\dots,b_n,x)$.
Then the required condition follows from 
the definition of a squeezer.
\end{proof}


\begin{lem}\label{LEMGoodSqueezer}
Suppose 
$\mathbf A_{1},\dots,\mathbf A_s\in\mathcal V_{k}$,
$\mathcal F$ is a set of terms over the variables 
$x_1,\dots,x_{n+1}$ closed under right composition,
$\mathcal F$ is good for $\mathbf A_{1}$, 
$m\le n$,  
$\mathfrak g\in \squeezer(\mathcal F,\mathbf A_{1},\dots,\mathbf A_s)$,
$\Sg_{\mathbf A_{1}}(\{a_1,\dots,a_n\}) 
= \Sg_{\mathbf A_{1}}(\{b_1,\dots,b_m\}) = A_{1}$.
Then there exists a term 
$\mathfrak f\in \squeezer(\mathcal F,\mathbf A_{1},\dots,\mathbf A_s)$
such that 
$$\mathfrak f^{\mathbf A_{1}}(b_1,\dots,b_m,y_1,\dots,y_{n-m},x) \approx 
\mathfrak g^{\mathbf A_{1}}(a_1,\dots,a_n,x).$$
\end{lem}

\begin{proof}
Since $\mathcal F$ is good for $\mathbf A_{1}$, 
there exists 
$\mathfrak g'\in \mathcal F$ such that 
$\mathfrak g'(b_1,\dots,b_{m},y_1,\dots,y_{n-m},x) \approx \mathfrak g(a_1,\dots,a_n,x)$.
Choose any term $\mathfrak f'\in\squeezer(\mathcal F, \mathbf A_{1},\dots,\mathbf A_s).$ Put
$\mathfrak f = (\mathfrak g'\circ \mathfrak f'\circ \mathfrak g')^{S!}$, where 
$S$ is the maximal size of an algebra in $\mathbf A_1,\dots,\mathbf A_s$.
By Lemma \ref{LEMSquizProperties}(3), 
$\mathfrak f\in \squeezer(\mathcal F, \mathbf A_{1},\dots,\mathbf A_s)$.
Choose some
$c_1,\dots,c_{n-m}\in A_{1}$.
Denote 
\begin{align*}
\mathfrak g_{0}'(x)&:= \mathfrak g'^{\mathbf A_{1}}(b_1,\dots,b_m,c_1,\dots,c_{n-m},x) = 
\mathfrak g^{\mathbf A_{1}}(a_1,\dots,a_n,x), \\
\mathfrak f_{0}'(x)&:= \mathfrak f'^{\mathbf A_{1}}(b_1,\dots,b_m,c_1,\dots,c_{n-m},x).
\end{align*} 
By Lemma \ref{LEMSqueezForGenerating}, we have 
$|\Image(\mathfrak g_{0}')| = |\Image(\mathfrak f_{0}')|=|\Image(\mathfrak g_{0}'\circ \mathfrak f_{0}'\circ \mathfrak g_{0}')|$.
By property 2 of squeezers, we obtain
$(\mathfrak g_{0}'\circ \mathfrak g_{0}'\circ \mathfrak g_{0}')^{S!} = \mathfrak g_{0}'$.
Then Lemma \ref{LEMfgh} implies 
$(\mathfrak g_{0}'\circ \mathfrak f_{0}'\circ \mathfrak g_{0}')^{S!} = (\mathfrak g_{0}'\circ \mathfrak g_{0}'\circ \mathfrak g_{0}')^{S!}= \mathfrak g_{0}'$, which is exactly the equality we need. 
\end{proof}

\begin{lem}\label{LEMMagicListOfTerms}
Suppose 
$\mathbf A_{1},\dots,\mathbf A_s\in\mathcal V_{k}$,
$\mathcal F$ is a nonempty set of terms over the variables 
$x_1,\dots,x_{n+1}$ closed under right composition and permutation of variables 
$x_1,\dots,x_n$,
$\mathcal F$ is good for $\mathbf A_{1},\dots,\mathbf A_{s}$. 
Then there exists a nonempty finite set $\mathcal F_{0}\subseteq \squeezer(\mathcal F,\mathbf A_{1},\dots,\mathbf A_{s})$
such that 
for every $j\in [s]$, 
every
$(\overline{k_1},\dots,\overline{k_n})$-palette tuple 
$(\mathbf a_1,\dots,\mathbf a_n)\in A_{j}^{k_1+\dots+k_n}$
generating $\mathbf A_{j}$, 
and every mapping $\mathfrak h:A_{j}\to A_{j}$
the following conditions are equivalent:
\begin{enumerate}
\item[(1)] $\exists \mathfrak f\in \mathcal F_0 \;\exists i_{1}\in[k_1]\dots\exists i_n\in[k_n]\colon \mathfrak f^{\mathbf A_{j}}(\mathbf a_{1}^{i_1},\dots,\mathbf a_{n}^{i_n},x)\approx \mathfrak h(x)$;
\item[(2)] $\exists \mathfrak f\in \mathcal F_0\; 
\forall i_{1}\in[k_1]\dots\forall i_n\in[k_n]\colon  \mathfrak f^{\mathbf A_{j}}(\mathbf a_{1}^{i_1},\dots,\mathbf a_{n}^{i_n},x)\approx \mathfrak h(x)$.
\end{enumerate}

\end{lem}

\begin{proof}
Let us choose one representative for 
every tuple of term operations induced
by squeezers on $\mathbf A_1,\dots,\mathbf A_s$, 
and denote the set of obtained squeezers by $\mathcal F_{0}$.
Let us show that $\mathcal F_{0}$ satisfies the required 
conditions.
Assume that condition (1) is satisfied, that is, for some $\mathfrak f\in \mathcal F_0$ and $i_1,\dots,i_n$ we have 
$\mathfrak f^{\mathbf A_{j}}(\mathbf a_{1}^{i_1},\dots,\mathbf a_{n}^{i_n},x)\approx \mathfrak h(x)$.

Since $(\mathbf a_1,\dots,\mathbf a_n)$ is a
$(\overline{k_1},\dots,\overline{k_n})$-palette tuple
generating $\mathbf A_j$, there exist constant blocks
$\mathbf a_{j_1},\dots,\mathbf a_{j_m}$
whose elements $b_1,\dots,b_m$ generate $\mathbf A_j$.
By Lemma \ref{LEMGoodSqueezer},
there exists $\mathfrak g\in
\squeezer(\mathcal F,\mathbf A_1,\dots,\mathbf A_s)$
such that for all $c_1,\dots,c_{n-m}\in A_j$
$$
\mathfrak g^{\mathbf A_j}(b_1,\dots,b_m,c_1,\dots,c_{n-m},x)
\approx
\mathfrak f^{\mathbf A_j}(\mathbf a_1^{i_1},\dots,\mathbf a_n^{i_n},x).
$$
Since $\mathcal F$ is closed under permutations of the first
$n$ variables, applying to $\mathfrak g$ a permutation
that sends each $\ell$ to $j_\ell$ gives a squeezer
whose representative in $\mathcal F_0$ witnesses condition (2).
\end{proof}

We introduce an order on finite sets of finite algebras 
by comparing lexicographically the sizes of algebras. 
Formally, 
we say that 
$\{\mathbf A_1,\dots,\mathbf A_s\}< \{\mathbf B_1,\dots,\mathbf B_m\}$ if 
there exists $n_0$
such that 
\begin{enumerate}
    \item for every $n>n_0$ 
    both $\{\mathbf B_1,\dots,\mathbf B_m\}$
    and $\{\mathbf A_1,\dots,\mathbf A_s\}$
    have the same number of algebras of size $n$;
\item     the set $\{\mathbf B_1,\dots,\mathbf B_m\}$
    has more algebras of size $n_0$ than
    $\{\mathbf A_1,\dots,\mathbf A_s\}$.
\end{enumerate}

\subsection{The existence of good sets of terms}\label{SUBSECTIONGoodSetsOfTerms}

In this section we show how to build good sets of terms that will help us to squeeze the domains later. The idea is to choose terms that preserve a congruence or unary relations in the last coordinate. For the linear and central case it is enough to consider all such terms 
to get a good family satisfying all the necessary properties. 
However, for the PC case we have to use a more involved definition, and this is precisely the reason why we introduce good sets of terms.

\begin{lem}\label{LEMPreservingSetsIsGood}
Suppose $\mathbf A_1,\dots,\mathbf A_{s}\in\mathcal V_{k}$, 
$\mathcal B_{i}$ is a set of subsets of $\mathbf A_{i}$ for every $i$, 
$\mathcal T$ is the set of all terms $\mathfrak t$ 
over the variables $x_1,\dots,x_{n+1}$ such that 
$\mathfrak t^{\mathbf A_{i}}(a_1,\dots,a_{n+1}) \in B$
for any $i\in[s]$, $B\in\mathcal B_{i}$, $a_1,\dots,a_n\in A_{i}$, $a_{n+1}\in B$.
Then 
\begin{itemize}
    \item[(n)] $\mathcal T$ is not empty;
    \item[(c)] $\mathcal T$ is closed under right composition and permutation of the first $n$ variables;
    \item[(g)] $\mathcal T$ is good for $\mathbf A_1,\dots,\mathbf A_{s}$;
    \item[(s)] for every $i\in[s]$ one of the following conditions holds: \begin{enumerate}
        \item there exists 
    $\mathfrak t\in\mathcal T$ and a tuple 
    $(a_1,\dots,a_n)$ generating $\mathbf A_{i}$ such that 
    $|\{\mathfrak t^{\mathbf A_{i}}(a_1,\dots,a_n,b)\mid b\in A_{i}\}|<|A_{i}|$;
    \item there is no tuple $(a_1,\dots,a_n)$ generating $\mathbf A_{i}$;
    \item 
    $\{\mathfrak t^{\mathbf A_{i}}(a_1,\dots,a_n,b)\mid b\in A_{i}\}=A_{i}$ for every $\mathfrak t\in \mathcal T$ and $a_1,\dots,a_n\in A_{i}$.
    \end{enumerate}    
\end{itemize}
\end{lem}
\begin{proof}
$\mathcal T$ is nonempty because the projection onto the variable $x_{n+1}$ belongs to $\mathcal T$.
Property (c) follows immediately from the definition. 
To prove property (g) for $i\in[s]$, tuples 
$(a_1,\dots,a_n)$ and $(b_1,\dots,b_m)$ generating $\mathbf A_{i}$, 
and $\mathfrak f\in \mathcal T$, 
we can define a required term as follows. 
For every $j\in[n]$
choose a term $\mathfrak t_{j}$ such that 
$\mathfrak t_{j}^{\mathbf A_{i}}(b_1,\dots,b_{m}) = a_{j}$.
Then the term $\mathfrak f(\mathfrak t_1(x_1,\dots,x_{m}),\dots,\mathfrak t_{n}(x_1,\dots,x_{m}), x_{n+1})$
with dummy variables $x_{m+1},\dots,x_{n}$ belongs to $\mathcal T$ and satisfies the required condition.

Let us prove property (s).
If conditions 2 or 3 are satisfied then we are done. 
Otherwise, consider a tuple 
$(b_1,\dots,b_n)$ generating $\mathbf A_{i}$, a 
tuple 
$(a_1,\dots,a_n)$, and a term $\mathfrak t\in\mathcal T$ such that 
$\{\mathfrak t^{\mathbf A_{i}}(a_1,\dots,a_n,b)\mid b\in A_{i}\}\neq A_{i}$.
Again, for every $j\in[n]$
choose a term $\mathfrak t_{j}$ such that 
$\mathfrak t_{j}^{\mathbf A_{i}}(b_1,\dots,b_{n}) = a_{j}$.
Then the term $\mathfrak t'(x_1,\dots,x_{n+1}) \approx 
\mathfrak t(\mathfrak t_1(x_1,\dots,x_{n}),\dots,\mathfrak t_n(x_1,\dots,x_{n}),x_{n+1})$ 
and the tuple $(b_1,\dots,b_n)$ witness condition 1.
\end{proof}


\begin{cor}\label{CORLinearTerms}
Suppose $\mathbf A_1,\dots,\mathbf A_{s}\in\mathcal V_{k}$, 
$\sigma$ is a maximal linear congruence on $\mathbf A_{1}$,
$\mathcal T$ is the set of all terms $\mathfrak t$ 
over the variables $x_1,\dots,x_{n+1}$ such that 
$\mathfrak t^{\mathbf A_{1}/\sigma}(x_1,\dots,x_{n+1}) \approx x_{n+1}$. 
Then $\mathcal T$ satisfies
properties (n),(c),(g), and (s) from Lemma \ref{LEMPreservingSetsIsGood}.
\end{cor}
\begin{proof}
 It is sufficient to set $\mathcal B_{1}$ to be the set of all  equivalence classes of $\sigma$, $\mathcal B_{i} = \varnothing$ for 
 $i\ge 2$,
 and apply Lemma \ref{LEMPreservingSetsIsGood}.
\end{proof}


\begin{cor}\label{CORCentralTerms}
Suppose $\mathbf A_1,\dots,\mathbf A_{s}\in\mathcal V_{k}$, 
$\mathcal T$ is the set of all 
terms $\mathfrak t$ over the variables 
$x_1,\dots,x_{n+1}$ such that 
$\mathfrak t^{\mathbf A_{i}}(a_1,\dots,a_{n+1})\in B$ 
for any $i\in[s]$, $B<_{\TC}\mathbf A_{i}$, $a_1,\dots,a_{n}\in A_{i}$, 
$a_{n+1}\in B$.
Then $\mathcal T$ satisfies
properties (n),(c),(g), and (s) from Lemma \ref{LEMPreservingSetsIsGood}.
\end{cor}

\begin{proof}
 It is sufficient to set $\mathcal B_{i}$ to be the set of all proper central subuniverses of $\mathbf A_{i}$ for every $i\in[s]$ and apply Lemma \ref{LEMPreservingSetsIsGood}.
\end{proof}

\begin{lem}\label{LEMPCTerms}
Suppose $\mathbf A_1,\dots,\mathbf A_{s}\in\mathcal V_{k}$, 
$\mathcal T$ is the set of all 
terms $\mathfrak t$ over the variables 
$x_1,\dots,x_{n+1}$ such that 
\begin{itemize}
    \item $\{\mathfrak t^{\mathbf A_{i}}(a_1,\dots,a_n,b)\}\lll \mathbf A_{i}$ for every $i\in[s]$, every tuple $(a_1,\dots,a_n)$ generating $\mathbf A_{i}$, and every $b\in A_{i}$;
    \item for every $i\in[s]$, every maximal PC congruence $\sigma$ on $\mathbf A_{i}$ such that $\mathbf A_{i}/\sigma$ is BA and center free, 
    and every tuple $(a_1,\dots,a_n)$ generating $\mathbf A_{i}$ 
    we have $\mathfrak t^{\mathbf A_{i}/\sigma}(a_1/\sigma,\dots,a_n/\sigma,x)\approx x$.
\end{itemize}
Then 
\begin{itemize}
    \item[(n)] $\mathcal T$ is not empty;
    \item[(c)] $\mathcal T$ is closed under right composition and permutation of the first $n$ variables;
    \item[(g)] $\mathcal T$ is good for $\mathbf A_1,\dots,\mathbf A_{s}$;
    \item[(s)] for every $i\in[s]$ one of the following conditions holds: \begin{enumerate}
        \item there exists 
    $\mathfrak t\in\mathcal T$ and a tuple 
    $(a_1,\dots,a_n)$ generating $\mathbf A_{i}$ such that 
    $|\{\mathfrak t^{\mathbf A_{i}}(a_1,\dots,a_n,b)\mid b\in A_{i}\}|<|A_{i}|$;
    \item there is no tuple $(a_1,\dots,a_n)$ generating $\mathbf A_{i}$;
    \item $\mathbf A_{i}\cong \mathbf B_1\times\dots\times \mathbf B_{\ell}$ 
    for some PC algebras $\mathbf B_1,\dots,\mathbf B_{\ell}$.
    \end{enumerate}    
\end{itemize}
\end{lem}
\begin{proof}

(n). Consider the free generated relation $R^{n+1}_{\mathbf A_1,\dots,\mathbf A_{s}}$.
Let $\sigma_{i}$ be the intersection of all the maximal PC
congruences $\sigma$ on $\mathbf A_{i}$ such that $\mathbf A_{i}/\sigma$ is BA and center free ($\sigma_{i}=1_{\mathbf A_{i}}$ if there are no such congruences) for each $i\in[s]$.
Let $D^{(\top)}$ be the reduction defined 
by $D^{(\top)}_{(\mathbf A_{i},(a_1,\dots,a_{n+1}))} = a_{n+1}/\sigma_{i}$,
where
$a_{n+1}/\sigma_{i}$ is the equivalence class of $\sigma_{i}$ containing $a_{n+1}$.
By Lemma \ref{LEMIntersectALL}, 
$D^{(\top)}_{(\mathbf A_{i},(a_1,\dots,a_{n+1}))}\lll \mathbf A_{i}$.
Note that 
$R^{n+1}_{\mathbf A_1,\dots,\mathbf A_{s}}\cap D^{(\top)}$ is not empty because the intersection contains the $(n+1)$-th generator.
Using Lemmas \ref{LEMUbiquity} and \ref{LEMPropagateToRelations}, we can find a reduction 
$D^{(\bot)}\lll D^{(\top)}$ 
such that 
$|R^{n+1}_{\mathbf A_1,\dots,\mathbf A_{s}}\cap D^{(\bot)}|=1$.
The term defining the only tuple in this intersection belongs to $\mathcal T$ and witnesses that it is not empty.

(c). Since the first $n$ arguments of $\mathfrak f(x_1,\dots,x_n,\mathfrak g(x_1,\dots,x_{n+1}))$ are the same as in $\mathfrak f$ and $\mathfrak g$, both conditions of $\mathcal T$ are preserved by right composition; they are also preserved by permutations of $x_1,\dots,x_n$.

(g). Let $\mathfrak f\in\mathcal T$, $i\in[s]$, 
$(a_1,\dots,a_n)$ and $(b_1,\dots,b_{m})$ generate $\mathbf A_{i}$. 
Choose terms $\mathfrak t_1,\dots,\mathfrak t_n$ such that 
$\mathfrak t_j^{\mathbf A_{i}}(b_1,\dots,b_{m}) = a_{j}$ for every $j\in [n]$.
Let $\mathfrak t'(x_1,\dots,x_{n+1}) \approx 
\mathfrak f(\mathfrak t_1(x_1,\dots,x_{m}),\dots,\mathfrak t_n(x_1,\dots,x_{m}),x_{n+1})$, 
where variables $x_{m+1},\dots,x_{n}$ are dummy.
To define the required term consider the free generated relation $R^{n+1}_{\mathbf A_1,\dots,\mathbf A_{s}}$.
Let $D^{(\top)}$ be the reduction defined 
by $D^{(\top)}_{(\mathbf A_{j},(c_1,\dots,c_{n+1}))} = c_{n+1}/\sigma_{j}$
for any $j\in[s]$ and $c_1,\dots,c_{n+1}\in A_{j}$.
Since the $(n+1)$-th generator of $R^{n+1}_{\mathbf A_1,\dots,\mathbf A_{s}}$ is in $D^{(\top)}$,
$R^{n+1}_{\mathbf A_1,\dots,\mathbf A_{s}}\cap D^{(\top)}\neq \varnothing$.
Let $D^{(\triangle)}$
be the reduction defined 
by $D^{(\triangle)}_{(\mathbf A_{i},(b_1,\dots,b_{n+1}))}
= \{\mathfrak f(a_1,\dots,a_n,b_{n+1})\}$ for any $b_{m+1},\dots,b_{n+1}\in A_i$.
Since $(a_1,\dots,a_n)$ generates $\mathbf A_{i}$ and $\mathfrak f\in\mathcal T$, 
$D^{(\triangle)}_{(\mathbf A_{i},(b_1,\dots,b_{n+1}))}\lll \mathbf A_{i}$. 
Since $\mathfrak t'$ applied to $R^{n+1}_{\mathbf A_1,\dots,\mathbf A_{s}}$
gives a tuple from $D^{(\triangle)}$, 
the intersection $R^{n+1}_{\mathbf A_1,\dots,\mathbf A_{s}}\cap D^{(\triangle)}$ is not empty. 

Assume that 
$R^{n+1}_{\mathbf A_1,\dots,\mathbf A_{s}}\cap D^{(\top)}\cap D^{(\triangle)}=\varnothing$.
Since both $R^{n+1}_{\mathbf A_1,\dots,\mathbf A_{s}}\cap D^{(\top)}$
and $R^{n+1}_{\mathbf A_1,\dots,\mathbf A_{s}}\cap D^{(\triangle)}$ are nonempty,
by Lemma \ref{LEMMainStableIntersection} (applied to a minimal set of restrictions),
we get a contradiction between a PC restriction coming from $D^{(\top)}$
and a PC restriction coming from $D^{(\triangle)}$.
Let the latter restriction be on the coordinate
$(\mathbf A_i,(b_1,\dots,b_{n+1}))$
and correspond to a PC congruence $\delta$ on $\mathbf A_i$.
Since the corresponding quotients are isomorphic,
$\delta$ is a maximal PC congruence and $\mathbf A_i/\delta$ is BA and center free.
Since $\mathfrak f\in \mathcal T$ and $(a_1,\dots,a_n)$ generates $\mathbf A_i$,
we have
$\mathfrak f^{\mathbf A_i}(a_1,\dots,a_n,b_{n+1})
\equiv b_{n+1}\pmod{\delta}.$
Hence, the $(n+1)$-th generator witnesses that the two restrictions
are compatible modulo the corresponding PC congruences.
Since the binary relation on the corresponding quotients is bijective,
any tuple from $R^{n+1}_{\mathbf A_1,\dots,\mathbf A_{s}}\cap D^{(\triangle)}$
satisfies the PC restriction coming from $D^{(\top)}$,
which is a contradiction.
Thus, $R^{n+1}_{\mathbf A_1,\dots,\mathbf A_{s}}\cap D^{(\top)}\cap D^{(\triangle)}\neq\varnothing$.
It remains to use Lemmas \ref{LEMUbiquity} and \ref{LEMPropagateToRelations}
to find a reduction 
$D^{(\bot)}\lll D^{(\top)}\cap D^{(\triangle)}$ 
such that 
$|R^{n+1}_{\mathbf A_1,\dots,\mathbf A_{s}}\cap D^{(\bot)}|=1$.
The term defining the only tuple in this intersection satisfies the required conditions.


(s). If conditions 2 or 3 are satisfied then we are done. 
Otherwise, choose a tuple $(a_1,\dots,a_n)$ generating $\mathbf A_{i}$ and consider the free generated relation 
$R^{n+1}_{\mathbf A_1,\dots,\mathbf A_{s}}$. 
As before, we define a reduction $D^{(\top)}$ 
by $D^{(\top)}_{(\mathbf A_{j},(c_1,\dots,c_{n+1}))} = c_{n+1}/\sigma_{j}$
for any $j\in[s]$ and $c_1,\dots,c_{n+1}\in A_{j}$.
Since $\mathbf A_{i}$ is not a product of PC algebras, 
$\sigma_{i}\neq 0_{\mathbf A_{i}}$.
Indeed, if $\sigma_{i}=0_{\mathbf A_{i}}$, then by Lemma \ref{LEMMainStableUnaryIntersection} any choice of equivalence classes of distinct maximal PC congruences with BA and center free quotients has nonempty intersection, hence $\mathbf A_{i}$ is isomorphic to the direct product of the corresponding quotients, which are PC algebras.
Choose an equivalence class $C$ of $\sigma_{i}$
containing more than one element. 
Using Lemma \ref{LEMUbiquity} choose an element $e$ such 
that $\{e\}\lll^{\mathbf A_{i}} C$.
Let us define a reduction $D^{(\triangle)}$ 
by $D^{(\triangle)}_{(\mathbf A_{i},(a_1,\dots,a_{n},d))}=\{e\}$
for any $d\in C$.
Notice that 
$R^{n+1}_{\mathbf A_1,\dots,\mathbf A_{s}}\cap D^{(\triangle)}$ is not empty 
because 
the elements $a_1,\dots,a_n$ generate the whole $\mathbf A_{i}$ including the element $e$.
Let us show that $R^{n+1}_{\mathbf A_1,\dots,\mathbf A_{s}}\cap D^{(\top)}\cap D^{(\triangle)}$ is also not empty.
This follows from Lemma \ref{LEMMainStableIntersection}
and the fact that there is no maximal PC congruence with a BA and center free quotient that cuts the class $C$.
Again, it remains to use Lemmas \ref{LEMUbiquity} and \ref{LEMPropagateToRelations} to find a reduction 
$D^{(\bot)}\lll D^{(\top)}\cap D^{(\triangle)}$ 
such that 
$|R^{n+1}_{\mathbf A_1,\dots,\mathbf A_{s}}\cap D^{(\bot)}|=1$.
The term defining the only tuple in this intersection satisfies the required conditions.
\end{proof}

\subsection{Central and PC squeezers}\label{SUBSECTIONCentralandPCSqueezers}

First, we will show that the families of terms we defined earlier actually squeeze the domains 
unless the algebras satisfy very strong property. 
Second, we prove a technical claim that allows us to combine freely a term operation on one PC 
algebra and a strongly stable term on another algebra.

\begin{lem}\label{LEMCenterImpliesSqueezing}
Suppose $\mathbf A_1,\dots,\mathbf A_s\in\mathcal V_{k}$,
$j\in[s]$, 
$\{c\}$ is not a central subuniverse of $\mathbf A_j$
for some $c\in A_{j}$,
$(c_1,\dots,c_n)$ is a tuple generating $\mathbf A_{j}$.
Then there exists 
a term $\mathfrak t$ such that 
\begin{enumerate}
    \item $\mathfrak t^{\mathbf A_i}(a_1,\dots,a_{n},a_{n+1})\in C$
for all $i\in[s]$, $C<_{\TC}\mathbf A_{i}$, $a_1,\dots,a_n\in A_{i}$, and $a_{n+1}\in C$;
    \item $\{\mathfrak t^{\mathbf A_j}(c_1,\dots,c_{n},b)\mid b\in A_{j}\}\neq A_{j}$.
\end{enumerate}
\end{lem}

\begin{proof}
First, let us add all subalgebras $\mathbf A_{s+1},\dots, \mathbf A_{s'}$ of the algebras 
$\mathbf A_1,\dots,\mathbf A_s$ to the list.
By Lemma \ref{LEMCenterIntersectSubalgebra},
$C\le_{\TC} \mathbf A$ and $B\le \mathbf A$ imply
$C\cap B \dotr\le_{\TC} \mathbf B$.
Then, having all subalgebras in the list, 
it is sufficient to prove condition 1 only 
for tuples $(a_1,\dots,a_n,a_{n+1})$ generating $\mathbf A_{i}$ for 
each $i\in[s']$.

Let us consider 
the free generated relation 
$R^{n+1}_{\mathbf A_1,\dots,\mathbf A_{s'}}$.
Let $\gamma_1,\dots,\gamma_{n+1}$ be the generators of this relation. 
For every 
$(\mathbf A_{i},\alpha)\in I_{\mathbf A_1,\dots,\mathbf A_{s'}}^{n+1}$ 
by 
$D^{(\top)}_{(\mathbf A_{i},(a_1,\dots,a_{n+1}))}$
we denote the minimal central subuniverse of $\mathbf A_{i}$ containing $a_{n+1}$, which can be equal to  $A_{i}$.
It exists because the intersection of two central subuniverses is central
(Lemma \ref{LEMCenterIntersection}).
Let 
$C$ be the minimal central subuniverse of $\mathbf A_{j}$ 
containing $c$.
By Lemma \ref{LEMCenterImplies},
$\proj_{(\mathbf A_{j},(c_1,\dots,c_n,c))}(R^{n+1}_{\mathbf A_1,\dots,\mathbf A_{s'}}\cap 
D^{(\top)})\dotr\le_{\TC}\mathbf A_{j}$.
Since $R^{n+1}_{\mathbf A_1,\dots,\mathbf A_{s'}}\cap 
D^{(\top)}$
contains the tuple $\gamma_{n+1}$, 
it is not empty.
Then, by the minimality of the central subuniverses 
we have
$\proj_{(\mathbf A_{j},(c_1,\dots,c_n,c))}(R^{n+1}_{\mathbf A_1,\dots,\mathbf A_{s'}}\cap 
D^{(\top)})=C$.
By Lemma \ref{LEMUbiquity} we have one of the two cases:

Case 1. There exists $B<_{\TC}^{\mathbf A_{j}} C$.
Choose a tuple  
$\gamma\in R^{n+1}_{\mathbf A_1,\dots,\mathbf A_{s'}}\cap 
D^{(\top)}$ such that 
$\gamma(\mathbf A_{j},(c_1,\dots,c_n,c))\in B$
and the corresponding term $\mathfrak t$ generating this tuple
from $\gamma_1,\dots,\gamma_{n+1}$.
Since $\gamma\in D^{(\top)}$, the term $\mathfrak t$ satisfies the required condition 1.
It remains to show that 
$\mathfrak h(x)\approx \mathfrak t^{\mathbf A_{j}}(c_1,\dots,c_n,x)$ is not a bijection. 
By Lemma \ref{LEMCenterOfCenter}, $B<_{\TC} \mathbf A_{j}$, 
then condition 1 implies that 
$\mathfrak h(B)\subseteq B$.
Since 
$\mathfrak h(c)\in B$ and $c\notin B$, 
the operation $\mathfrak h$ cannot be bijective.

Case 2. 
There exists $B<_{T}^{\mathbf A_{j}} C$ for some 
$T\in\{\TBA,\TPC,\TL\}$. 
Let $D^{(\bot)}$ be defined by 
$D^{(\bot)}_{(\mathbf A_{j},(c_1,\dots,c_n,d))} = B$
for every $d\in C$ 
and $D^{(\bot)}_{(\mathbf A_i,\alpha)}=
A_{i}$
 for all other coordinates 
$(\mathbf A_i,\alpha)\in I^{n+1}_{\mathbf A_1,\dots,\mathbf A_{s'}}$.
Since the tuple 
$(c_1,\dots,c_{n})$ generates $\mathbf A_{j}$, 
$R^{n+1}_{\mathbf A_1,\dots,\mathbf A_{s'}}\cap D^{(\bot)}\neq\varnothing$.
Combining this with 
$R^{n+1}_{\mathbf A_1,\dots,\mathbf A_{s'}}\cap D^{(\top)}\neq\varnothing$
and Lemma \ref{LEMMainStableIntersection},
we derive that 
$R^{n+1}_{\mathbf A_1,\dots,\mathbf A_{s'}}\cap D^{(\top)}\cap D^{(\bot)}\neq\varnothing$.
Then any term generating a tuple 
from this nonempty intersection
satisfies the required conditions 1 and 2.
\end{proof}

A term $\mathfrak t$ is called \emph{strongly stable} for an algebra $\mathbf A$ 
if 
$\{\mathfrak t^{\mathbf A}(a_1,\dots,a_n)\}\lll \mathbf A$ for any tuple $(a_1,\dots,a_n)$
generating $\mathbf A$.

\begin{lem}\label{LEMChooseCombineStronglyStable}
Suppose 
$\mathbf B, \mathbf A_{1},\dots,\mathbf A_s\in\mathcal V_{k}$, 
$\mathbf B$ is a BA and center free PC algebra, and 
\begin{enumerate}
    \item[(1)] $\mathbf B$ is not isomorphic to $\mathbf A_{i}/\sigma$ 
    for any $i\in[s]$ and any congruence $\sigma$;
    \item[(2)] $\mathfrak t_{1}$ is an $n$-ary term that is strongly stable in $\mathbf A_{i}$ for every $i\in[s]$;
    \item[(3)] $\mathfrak t_{2}$ is an $m$-ary term.
\end{enumerate}
Then there exists an $(m+n)$-ary term $\mathfrak t$ 
such that 
\begin{itemize}
\item[(a)] $\mathfrak t^{\mathbf A_{i}}(b_1,\dots,b_{m},a_1,\dots,a_n) = \mathfrak t_1^{\mathbf A_{i}}(a_1,\dots,a_{n})$
for every $i\in [s]$ and any tuples $(b_1,\dots,b_m)$ and $(a_1,\dots,a_n)$ generating $\mathbf A_{i}$,
    \item[(b)] $\mathfrak t^{\mathbf B}(b_1,\dots,b_{m},a_1,\dots,a_n) = \mathfrak t_2^{\mathbf B}(b_1,\dots,b_{m})$
for any tuples $(b_1,\dots,b_m)$ and $(a_1,\dots,a_n)$ generating $\mathbf B$.
\end{itemize}
\end{lem}
\begin{proof}
Let 
$R^{m+n}_{\mathbf B,\mathbf A_1,\dots,\mathbf A_{s}}$
be the free generated relation. 
Let us define a reduction 
$D^{(\top)}$ by 
$D^{(\top)}_{(\mathbf B,(b_1,\dots,b_m,a_1,\dots,a_n))} = \{\mathfrak t_{2}^{\mathbf B}(b_1,\dots,b_m)\}$ 
when $(a_1,\dots,a_n)$ and $(b_1,\dots,b_m)$ generate $\mathbf B$, 
and $D^{(\top)}_{(\mathbf C,\alpha)} = C$ otherwise.
Since $\mathbf B$ is a BA and center free PC algebra, 
$D_{(\mathbf B,(b_1,\dots,b_m,a_1,\dots,a_n))}^{(\top)}<_{\TPC} \mathbf B$.
Similarly, 
define a reduction 
$D^{(\bot)}$ by 
$D^{(\bot)}_{(\mathbf A_{i},(b_1,\dots,b_m,a_1,\dots,a_n))} = \{\mathfrak t_{1}^{\mathbf A_{i}}(a_1,\dots,a_n)\}$
when $(a_1,\dots,a_n)$ and $(b_1,\dots,b_m)$ generate $\mathbf A_{i}$, 
and $D^{(\bot)}_{(\mathbf C,\alpha)} = C$ otherwise.
The terms $\mathfrak t_1$ and $\mathfrak t_2$ witness that 
$R^{m+n}_{\mathbf B,\mathbf A_1,\dots,\mathbf A_{s}}\cap D^{(\top)}$ and 
$R^{m+n}_{\mathbf B,\mathbf A_1,\dots,\mathbf A_{s}}\cap D^{(\bot)}$
are not empty. 
If 
$R^{m+n}_{\mathbf B,\mathbf A_1,\dots,\mathbf A_{s}}\cap D^{(\top)}\cap D^{(\bot)}=\varnothing$
then Lemma \ref{LEMMainStableIntersection} implies that 
there exists a congruence $\sigma$ on some $\mathbf A_{i}$ 
such that $\mathbf A_{i}/\sigma\cong \mathbf B$, which contradicts condition (1).
Thus, $R^{m+n}_{\mathbf B,\mathbf A_1,\dots,\mathbf A_{s}}\cap D^{(\top)}\cap D^{(\bot)}\neq\varnothing$. 
It remains to choose any tuple from this nonempty intersection, then a term $\mathfrak t$
generating this tuple satisfies the required conditions.
\end{proof}

\begin{lem}\label{LEMGoodPropertyForStable}
Suppose  
$\mathfrak t_1$ is an $n$-ary strongly stable term in algebras $\mathbf A_{1},\dots,\mathbf A_s\in\mathcal V_{k}$,
then 
for any $i\in [s]$, $m\le n$, and tuples $(b_1,\dots,b_m)$ and $(a_1,\dots,a_n)$ generating $\mathbf A_i$
there exists a term $\mathfrak t_2$ such that 
\begin{itemize}
    \item[(s)] $\mathfrak t_2$ is strongly stable in $\mathbf A_{1},\dots,\mathbf A_s$,
    \item[(g)] 
    $\mathfrak t_2^{\mathbf A_{i}}(b_1,\dots,b_m,c_1,\dots,c_{n-m}) = \mathfrak t_{1}^{\mathbf A_{i}}(a_1,\dots,a_n)$
    for any $c_1,\dots,c_{n-m}\in A_{i}$.
\end{itemize}
\end{lem}
\begin{proof}
Since $a_1,\dots,a_n\in\Sg_{\mathbf A_{i}}(\{b_1,\dots,b_m\})$, 
there are $m$-ary terms $\mathfrak g_1,\dots,\mathfrak g_n$ such that 
$\mathfrak g_{j}^{\mathbf A_{i}}(b_1,\dots,b_{m})=a_{j}$ for every $j\in[n]$.
Define 
$\mathfrak t_{3}(x_1,\dots,x_m) = \mathfrak t_1(\mathfrak g_1(x_1,\dots,x_m),\dots,\mathfrak g_{n}(x_1,\dots,x_m))$.
Consider the free generated relation
$R^{n}_{\mathbf A_1,\dots,\mathbf A_{s}}$.
Let us define a reduction 
$D^{(\top)}$ by 
$D^{(\top)}_{(\mathbf A_{i},(b_1,\dots,b_m,c_1,\dots,c_{n-m}))} = \{\mathfrak t_{3}^{\mathbf A_{i}}(b_1,\dots,b_m)\}$ 
for all $c_1,\dots,c_{n-m}\in A_{i}$, 
and $D^{(\top)}_{(\mathbf C,\alpha)} = C$ otherwise.
Notice that 
$\{\mathfrak t_{3}^{\mathbf A_{i}}(b_1,\dots,b_m)\}=
\{\mathfrak t_{1}^{\mathbf A_{i}}(a_1,\dots,a_n)\}\lll \mathbf A_{i}$.
The term $\mathfrak t_3$ witnesses that 
$R^{n}_{\mathbf A_1,\dots,\mathbf A_{s}}\cap D^{(\top)}\neq \varnothing$.
Using Lemmas \ref{LEMUbiquity} and \ref{LEMPropagateToRelations}, 
we can find a reduction 
$D^{(\bot)}\lll D^{(\top)}$ such that 
$|R^{n}_{\mathbf A_1,\dots,\mathbf A_{s}}\cap D^{(\bot)}|=1$.
It remains to choose a term $\mathfrak t_2$ generating 
the only tuple in $R^{n}_{\mathbf A_1,\dots,\mathbf A_{s}}\cap D^{(\bot)}$.
\end{proof}

\subsection{Linear squeezers}\label{SUBSECTIONLinearSqueezers}

\begin{lem}\label{LEMLinearGivesSquizing}
Suppose $p$ is a prime, $\mathbf A\in\mathcal V_{k}$, 
$0_{\mathbf A}$ is $\wedge$-irreducible, there is no bridge 
from $0_{\mathbf A}$ to $0_{\mathbf Z_{p}}$,
$(a_1,\dots,a_n)$ is a tuple generating $\mathbf A$.
Then there exists 
a term $\mathfrak t$ such that 
\begin{enumerate}
    \item $\mathfrak t^{\mathbf Z_{p}}(x_1,\dots,x_{n+1})\approx x_{n+1}$;
    \item $\{\mathfrak t^{\mathbf A}(a_1,\dots,a_{n},b)\mid b\in A\}\neq A$.
\end{enumerate}
\end{lem}

\begin{proof}
Let us consider 
the free generated relation 
$R^{n+1}_{\mathbf Z_{p},\mathbf A}$.
Let $\gamma_1,\dots,\gamma_{n+1}$ be the generators for this relation. 
Choose two different elements $c$ and $c'$
such that
$(c,c')\in 0_{\mathbf A}^{+}$.
Let us define a reduction $D^{(\top)}$ as follows. 
For  
$(\mathbf Z_{p},\alpha)\in I^{n+1}_{\mathbf Z_{p},\mathbf A}$ 
let
$D^{(\top)}_{(\mathbf Z_{p},\alpha)} = \{\alpha(n+1)\}$, 
and $D^{(\top)}_{(\mathbf A,\alpha)}=A$ for $(\mathbf A,\alpha)\in I^{n+1}_{\mathbf Z_{p},\mathbf A}$.
We define a reduction $D^{(\bot)}$ by  
$D_{(\mathbf A,\alpha)}^{(\bot)} = 
\proj_{(\mathbf A,\alpha)}(R^{n+1}_{\mathbf Z_{p},\mathbf A}\cap 
D^{(\top)})$
for $(\mathbf A,\alpha)\in I^{n+1}_{\mathbf Z_{p},\mathbf A}$,
and $D_{(\mathbf Z_{p},\alpha)}^{(\bot)} = D_{(\mathbf Z_{p},\alpha)}^{(\top)}$ for 
$(\mathbf Z_{p},\alpha)\in I^{n+1}_{\mathbf Z_{p},\mathbf A}$.
By Lemma \ref{LEMPropagateToRelations},  
$D^{(\bot)}\lll D^{(\top)}$, and 
$R^{n+1}_{\mathbf Z_{p},\mathbf A}\cap D^{(\bot)}$ is not empty as it contains 
$\gamma_{n+1}$.

By Lemma \ref{LEMUbiquity} choose $\{b\}\lll^{A} D^{(\bot)}_{(\mathbf A,(a_1,\dots,a_n,c))}$.
If there exists a tuple 
in $R^{n+1}_{\mathbf Z_{p},\mathbf A}\cap 
D^{(\top)}$ such that 
its coordinates 
$(\mathbf A,(a_1,\dots,a_n,c))$
and $(\mathbf A,(a_1,\dots,a_n,c'))$
are equal to $b$, 
then the term corresponding to this tuple is a required term.
Otherwise, 
choose a minimal $C$ 
such that 
$\{b\}\lll^{\mathbf A} C\lll^{\mathbf A}A$
and $R^{n+1}_{\mathbf Z_{p},\mathbf A}\cap 
D^{(\top)}$ contains a tuple $\gamma$ 
whose $(\mathbf A,(a_1,\dots,a_n,c))$-th coordinate equals $b$ 
and $(\mathbf A,(a_1,\dots,a_n,c'))$-th coordinate 
belongs to $C$.
Choose $B$ such that 
$\{b\}\lll^{A} B<_{T(\delta)}^{\mathbf A} C$.
Since 
$b\in\Sg_{\mathbf A}(\{a_1,\dots,a_{n}\})$, 
$R^{n+1}_{\mathbf Z_{p},\mathbf A}$ contains a tuple whose 
coordinates $(\mathbf A,(a_1,\dots,a_n,c))$
and $(\mathbf A,(a_1,\dots,a_n,c'))$ are equal to $b$.
Then by Lemma \ref{LEMMainStableIntersection},
$T = \TL$  and there is a bridge from 
$\delta$ to $0_{\mathbf Z_{p}}$.
Since $(c,c')\in 0_{\mathbf A}^{+}$, we have 
$$(\gamma(\mathbf A,(a_1,\dots,a_n,c)),\gamma(\mathbf A,(a_1,\dots,a_n,c')))\in 0_{\mathbf A}^{+}\setminus \delta.$$
Hence, $\delta\not\supseteq 0_{\mathbf A}^{+}$ and 
by the $\wedge$-irreducibility of 
$0_{\mathbf A}$ we get 
$\delta = 0_{\mathbf A}$.
The existence of a bridge 
between $0_{\mathbf A}$
and $0_{\mathbf Z_{p}}$ contradicts our assumptions and  completes the proof.

\end{proof}

\begin{cor}\label{CORLinearGivesSquizing}
Suppose $\mathbf A_1,\mathbf A_2\in\mathcal V_{k}$, 
$\sigma$ is a maximal congruence on $\mathbf A_{1}$ of linear type,
$\omega$ is a $\wedge$-irreducible congruence on $\mathbf A_2$, there is no bridge 
from $\omega$ to $\sigma$, 
$(a_1,\dots,a_n)$ is a tuple generating $\mathbf A_2$.
Then there exists 
a term $\mathfrak t$ such that 
\begin{enumerate}
    \item $\mathfrak t^{\mathbf A_1/\sigma}(x_1,\dots,x_{n+1})\approx x_{n+1}$;
    \item $\{\mathfrak t^{\mathbf A_2}(a_1,\dots,a_{n},b)\mid b\in A_{2}\}\neq A_{2}$.
\end{enumerate}
\end{cor}

\begin{proof}
By Lemma \ref{LEMLInearOnTheTopIsEasy},
$\mathbf A_{1}/\sigma\cong \mathbf Z_{p}$ for some prime $p$.
It remains to 
apply Lemma \ref{LEMLinearGivesSquizing}
to the algebras $\mathbf A_1/\sigma$ and $\mathbf A_{2}/\omega$.
\end{proof}



\begin{lem}\label{LEMNoMaltsevImpliesSqueezing}
Suppose $\mathbf A_1,\dots,\mathbf A_s\in\mathcal V_{q}$,
$\sigma$ is a maximal congruence on $\mathbf A_1$ of linear type, 
there does not exist a term $\mathfrak m$ such that 
$\mathfrak m^{\mathbf A_{i}}$ is a Maltsev operation for every $i\in[s]$. 
Then there exists 
a term $\mathfrak t$ such that 
\begin{enumerate}
    \item $\mathfrak t^{\mathbf A_{1}/\sigma}(x,y)\approx y$;
    \item $\{\mathfrak t^{\mathbf A_j}(a,b)\mid b\in A_{j}\}\neq A_{j}$ for some $j\in[s]$ and  
    $a\in A_{j}$.
\end{enumerate}
\end{lem}
\begin{proof}
By Lemma \ref{LEMLInearOnTheTopIsEasy},
$\mathbf A_{1}/\sigma\cong \mathbf Z_{p}$ for some prime $p$.
Let us consider a term $\mathfrak g_1$ 
such that 
$\mathfrak g_1^{\mathbf A_1/\sigma}(x_1,\dots,x_{p+1})\approx x_1+\dots+x_{p+1}$.
For every 
$i\in\mathbb N$
we define 
$\mathfrak g_{i+1}$ as a composition of $\mathfrak g_1$ with $p+1$ copies of $\mathfrak g_{i}$ with different variables. So, $\mathfrak g_{i}$ is of arity $(p+1)^{i}$ for every $i$.
Let $N = \max\limits_{i\in[s]}(|A_{i}|)$.
Then $\mathfrak g_{N!}^{\mathbf A_i}(x,\dots, x,\mathfrak g_{N!}^{\mathbf A_i}(x,\dots, x,y)) = \mathfrak g_{N!}^{\mathbf A_i}(x,\dots, x,y)$
for every $i$ and 
$\mathfrak g_{N!}^{\mathbf A_1/\sigma}(x,x,\dots,x,y) = 
\mathfrak g_{N!}^{\mathbf A_1/\sigma}(y,x,\dots,x,x) = y$.
Put 
$\mathfrak t_1(x,y) = \mathfrak g_{N!}(x,\dots,x,y)$,
$\mathfrak t_2(x,y) = \mathfrak g_{N!}(y,x,\dots,x)$,
and 
$\mathfrak m(x,y,z) = \mathfrak g_{N!}(x,y,\dots,y,z)$. 
Then $\mathfrak m^{\mathbf A_{i}}$ is a Maltsev operation
for every $i\in[s]$, or one of the $\mathfrak t_1$ or $\mathfrak t_2$ satisfies the required conditions 1 and 2.
\end{proof}

\begin{thm}\label{thm:mainNoLinearSqueezers}
Suppose $n\ge 2$, $\mathbf A_1,\dots,\mathbf A_s\in\mathcal V_{q}$,
every algebra $A_{i}$ is generated by at most $n$ elements,
$\sigma$ is a maximal congruence on $\mathbf A_1$ of linear type, 
for any term $\mathfrak t$ over the variables $x_1,\dots,x_{n+1}$ 
$$\left(\mathfrak t^{\mathbf A_{1}/\sigma}(x_1,\dots,x_{n+1}) \approx x_{n+1}\right)\Rightarrow 
\left(\forall j\in[s] \forall a_1,\dots,a_n\in A_j\colon \{\mathfrak t^{\mathbf A_{j}}(a_1,\dots,a_n,b)\mid b\in A_{j}\}=A_{j}\right).
$$
Then 
\begin{itemize}
    \item[(1)] there exists  a term $\mathfrak m$ such that 
$\mathfrak m^{\mathbf A_{j}}$ is a Maltsev operation  
and $\mathfrak l(x,y):= \mathfrak m^{\mathbf A_{j}}(x,a,y)$ is a loop operation for every $j\in[s]$ and $a\in A_{j}$;
\item[(2)] algebras $\mathbf A_1,\dots,\mathbf A_s$ are supernilpotent;
\item[(3)] any $\wedge$-irreducible congruence 
    of $\mathbf A_{i}$ is perfect linear for any $i\in[s]$;
    \item[(4)] for any $i,j\in[s]$ and any $\wedge$-irreducible congruences 
    on $\mathbf A_{i}$ and $\mathbf A_{j}$, respectively,
    there exists a bridge between them.
\end{itemize}
\end{thm}

\begin{proof}
By Lemma \ref{LEMLInearOnTheTopIsEasy},
$\mathbf A_{1}/\sigma\cong \mathbf Z_{p}$ for some prime $p$.

(1) If there is no term $\mathfrak m$ such that $\mathfrak m^{\mathbf A_{j}}$ is a Maltsev operation for every $j\in[s]$, 
then Lemma \ref{LEMNoMaltsevImpliesSqueezing} gives a binary term contradicting the assumption of the theorem.
Let $\mathfrak m$ be such a term.
Since every term operation of $\mathbf Z_{p}$ is affine, 
$\mathfrak m^{\mathbf A_{1}/\sigma}(x,y,z) = x-y+z$.
Put 
$\mathfrak t_{1}(x_1,x_2,x_3) = \mathfrak m(x_2,x_1,\mathfrak m(x_1,x_2,x_3))$ and 
$\mathfrak t_{2}(x_1,x_2,x_3) = \mathfrak m(\mathfrak m(x_3,x_2,x_1),x_1,x_2)$.
Then 
$\mathfrak t_{1}^{\mathbf A_{1}/\sigma}(x_1,x_2,x_3)\approx\mathfrak t_{2}^{\mathbf A_{1}/\sigma}(x_1,x_2,x_3)\approx x_3$.
By the assumption, 
for every $j\in[s]$ and $c,d\in A_{j}$ the mappings 
$b\mapsto \mathfrak t_{1}^{\mathbf A_{j}}(c,d,b)$ and 
$b\mapsto \mathfrak t_{2}^{\mathbf A_{j}}(c,d,b)$ are surjective, and therefore bijective.
Hence, the mappings 
$b\mapsto \mathfrak m^{\mathbf A_{j}}(c,d,b)$ and 
$b\mapsto \mathfrak m^{\mathbf A_{j}}(b,d,c)$ are injective, and therefore bijective.
Thus, for every $a\in A_{j}$ all the translations of 
$\mathfrak l(x,y)= \mathfrak m^{\mathbf A_{j}}(x,a,y)$ are permutations, 
and $a$ is its neutral element, i.e. $\mathfrak l$ is a loop operation.

(3) Let $\omega$ be a $\wedge$-irreducible congruence on $\mathbf A_{j}$.
If there is no bridge from $\omega$ to $\sigma$, 
then Corollary \ref{CORLinearGivesSquizing} applied to $\mathbf A_{1}$, $\mathbf A_{j}$, and 
a tuple generating $\mathbf A_{j}$
gives a term contradicting the assumption of the theorem.
Hence, there is a bridge from $\omega$ to $\sigma$.
Since $\mathbf A_{1}/\sigma\cong \mathbf Z_{p}$, $\sigma$ is perfect linear.
By Lemma \ref{LEMNoBridgeBetweenDifferentTypes}, 
$\omega$ is also perfect linear.

(4) For $\wedge$-irreducible congruences $\omega_{i}$ on $\mathbf A_{i}$ and $\omega_{j}$ on $\mathbf A_{j}$
we compose a bridge from $\omega_{i}$ to $\sigma$ and a bridge from $\sigma$ to $\omega_{j}$, 
which exist by the proof of (3). Since $\sigma$ is irreducible, the composition is a bridge from $\omega_i$ to $\omega_j$.

(2) By (1) and the proof of (3), each $\mathbf A_{j}$ is a Maltsev algebra and 
for every $\wedge$-irreducible congruence of $\mathbf A_{j}$ there is a bridge to $0_{\mathbf A_{1}/\sigma}$, 
where $\mathbf A_{1}/\sigma\cong\mathbf Z_{p}$.
By Lemma \ref{lem:coolBridgesImplySupernilpotency}, $\mathbf A_{j}$ is supernilpotent.
\end{proof}

\subsection{Closed classes of algebras}\label{SUBSECTIONHereditaryClasses}

Recall that for $\mathbf A\in\mathcal V_{k}$ and $\mathfrak h\colon A\to A$ with $\mathfrak h\circ\mathfrak h=\mathfrak h$
by $\mathfrak h(\mathbf A)$ we denote the retract algebra.
Notice that every subalgebra $\mathbf B$ of $\mathbf A$ is a retract algebra of $\mathbf A$.
We say that a class $\mathcal K\subseteq \mathcal V_{k}$ is
\begin{itemize}
\item \emph{closed under retracts} if $\mathfrak h(\mathbf A)\in\mathcal K$ for every $\mathbf A\in\mathcal K$ and every $\mathfrak h\colon A\to A$ with $\mathfrak h\circ\mathfrak h=\mathfrak h$
(in particular, $\mathcal K$ is closed under taking subalgebras);
\item \emph{closed under quotients} if $\mathbf A/\sigma\in\mathcal K$ for every $\mathbf A\in\mathcal K$ and every congruence $\sigma$ on $\mathbf A$;
\item \emph{closed under minimal Taylor reducts} if for all $\mathbf A_{1},\dots,\mathbf A_{s}\in\mathcal K$ there exists 
a $k$-ary term $\mathfrak c$ such that $(A_{i};\mathfrak c^{\mathbf A_{i}})\in\mathcal K$ and it is a minimal Taylor algebra for every $i\in[s]$.
\end{itemize}

\begin{lem}\label{LEMVpIsHereditary}
Suppose $p$ is a prime and $r<p$. 
Then the class of all algebras $\mathbf A\in\mathcal V_{p}$ with $|A|\le r$ is closed under retracts, quotients, and minimal Taylor reducts.
\end{lem}

\begin{proof}
Denote this class by $\mathcal K$ and let $\mathbf A=(A;w)\in\mathcal K$.
If $\mathfrak h\colon A\to A$ and $\mathfrak h\circ\mathfrak h=\mathfrak h$, then 
the operation $\mathfrak h\circ w$ restricted to $\mathfrak h(A)$ is idempotent, 
since $\mathfrak h(w(a,\dots,a))=\mathfrak h(a)=a$ for every $a\in\mathfrak h(A)$, 
and it satisfies the WNU identities, since $w$ satisfies them.
Hence $\mathfrak h(\mathbf A)\in\mathcal V_{p}$ and $|\mathfrak h(A)|\le r$, that is, $\mathfrak h(\mathbf A)\in\mathcal K$.
Identities are preserved under quotients, therefore $\mathcal K$ is closed under quotients.
Let $\mathbf A_{1},\dots,\mathbf A_{s}\in\mathcal K$.
Since $p>|A_{i}|$ for every $i$, 
by Lemma \ref{LemFindTMinProduct} there exists a $p$-ary term $\mathfrak c$ such that 
$(A_{i};\mathfrak c^{\mathbf A_{i}})$ is a minimal Taylor algebra and $\mathfrak c^{\mathbf A_{i}}$ is cyclic for every $i\in[s]$.
A cyclic idempotent operation is an idempotent WNU, 
therefore $(A_{i};\mathfrak c^{\mathbf A_{i}})\in\mathcal K$ for every $i\in[s]$.
\end{proof}

An operation $w$ is called a \emph{generalized minority} if 
$$w(x,y,\dots,y) \approx  w(y,x,y,\dots,y) \approx \dots \approx w(y,y,\dots,y,x) \approx x.$$
Notice that a generalized minority is an idempotent WNU, 
and if its arity is at least 3, then $w(x,z,y,y,\dots,y)$ is a Maltsev operation.

\begin{lem}\label{LEMGeneralizedMinority} 
Suppose $\mathbf A_1,\dots,\mathbf A_s$ are finite algebras of the same signature with a common Maltsev term, 
$N=\max_{i}|A_{i}|$, $M = N^{N^{2}}$, 
and $n = cM!+1$ for some $c\ge 2$.
Then there exists an $n$-ary term $\mathfrak w$ such that 
$\mathfrak w^{\mathbf A_{i}}$ is a generalized minority for every $i\in[s]$.
\end{lem}

\begin{proof}
Let $\mathfrak m$ be a common Maltsev term. 
All the identities below hold in every $\mathbf A_{i}$.
Define terms $\mathfrak t_{r}$ of arity $r+1$ recursively by
$\mathfrak t_0(x_0) = x_0$ and 
$$\mathfrak t_{r+1}(x_0,x_1,\dots,x_{r+1})\approx\mathfrak m(\mathfrak t_{r}(x_0,x_1,\dots,x_r),x_0,x_{r+1}).$$
By induction on $r$ we derive  
\begin{align}
\mathfrak t_{r}(\underbrace{x,\dots,x}_{\ell},y,x,\dots,x)&\approx y \quad\text{ for every } \ell\in[r].\label{EQTrOneDifferent}
\end{align}
Notice that we do not know what happens if $x_0$ is the only different variable.
Put $\mathfrak f_{r}(x,y) = \mathfrak t_{r}(y,x,\dots,x)$.
Then $\mathfrak f_{r+1}(x,y) \approx \mathfrak m(\mathfrak f_{r}(x,y),y,x)$, 
hence the operation $\mathfrak f_{r+1}^{\mathbf A_{i}}$ is uniquely determined by $\mathfrak f_{r}^{\mathbf A_{i}}$.
Since there are at most $M$ binary operations on $A_{i}$, 
the sequence $\mathfrak f_{0}^{\mathbf A_{i}},\mathfrak f_{1}^{\mathbf A_{i}},\dots$ 
becomes periodic starting from some $r<M$ with a period at most $M$.
Since the period divides $M!$, we obtain $\mathfrak f_{M}\approx \mathfrak f_{M+M!}$ in every $\mathbf A_{i}$.
Put $L = M!$ and 
$$\mathfrak s(x_0,x_1,\dots,x_{M+L}) = 
\mathfrak m(\mathfrak t_{M+L}(x_0,x_1,\dots,x_{M+L}),\mathfrak t_{M}(x_0,x_1,\dots,x_M),x_0).$$
Let us evaluate $\mathfrak s$ when exactly one variable is $y$ and all the others are $x$.
If this variable is $x_0$, we get $\mathfrak m(\mathfrak f_{M+L}(x,y),\mathfrak f_{M}(x,y),y)\approx y$.
If this variable is $x_{\ell}$ for $\ell\in[M]$, then by (\ref{EQTrOneDifferent}) we get $\mathfrak m(y,y,x)\approx x$.
If this variable is $x_{\ell}$ for $\ell\in\{M+1,\dots,M+L\}$, then by idempotency and (\ref{EQTrOneDifferent})
we get $\mathfrak m(y,x,x)\approx y$.
Thus, $\mathfrak s$ returns $y$ if the different variable is one of $x_0,x_{M+1},\dots,x_{M+L}$, 
and returns $x$ otherwise.

We say that an $n$-ary term $\mathfrak u$ \emph{realizes} a set $S\subseteq [n]$ if 
for every $\ell\in[n]$
$$\mathfrak u(\underbrace{x,\dots,x,y}_{\ell},x,\dots,x) \approx 
\begin{cases} y, & \text{if } \ell\in S,\\ x, & \text{if } \ell\notin S.\end{cases}$$
Thus, we need to find a term realizing $[n]$.
Every subset $T\subseteq [n]$ of size $L+1$ is realized by a term obtained from $\mathfrak s$ 
by renaming of the variables and adding dummy variables:
we send the variables $x_0,x_{M+1},\dots,x_{M+L}$ to the variables $x_{\ell}$, $\ell\in T$, 
and the variables $x_1,\dots,x_M$ to pairwise different variables $x_{\ell}$, $\ell\notin T$;
this is possible because $n\ge 2L+1\ge M+L+1$.
Suppose $\mathfrak u$ realizes $S$, $\mathfrak v$ realizes $T$, and $S\cap T = \{q\}$. 
Then 
$\mathfrak m(\mathfrak u(x_1,\dots,x_n),x_{q},\mathfrak v(x_1,\dots,x_n))$
realizes $S\cup T$, which follows from 
$\mathfrak m(y,x,x) \approx \mathfrak m(x,x,y) \approx\mathfrak m(y,y,y) \approx y$.
Starting with the projection onto the first variable, which realizes $\{1\}$, 
we apply this $c$ times, each time with a set $T$ consisting of $1$ and $L$ elements not covered before.
Since $n = cL+1$, we get a term realizing $[n]$, which is the required term $\mathfrak w$.
\end{proof}

\begin{lem}\label{LEMClassOfMinorities}
Suppose $r\in\mathbb N$, $M = r^{r^{2}}$, $n = cM!+1$ for some $c\ge 2$, and 
$\mathcal K$ is the class of all algebras $(A;w)$ with $|A|\le r$ such that $w$ is an $n$-ary generalized minority.
Then $\mathcal K\subseteq \mathcal V_{n}$ is a class of Maltsev algebras that is closed under retracts, quotients, and minimal Taylor reducts.
\end{lem}

\begin{proof}
Since a generalized minority is an idempotent WNU, $\mathcal K\subseteq \mathcal V_{n}$, 
and $\mathfrak m(x,y,z):=w(x,z,y,\dots,y)$ is a common Maltsev term of all the algebras in $\mathcal K$.
Let $(A;w)\in\mathcal K$.
If $\mathfrak h\colon A\to A$ and $\mathfrak h\circ\mathfrak h=\mathfrak h$, then 
for all $a,b\in \mathfrak h(A)$ we have $\mathfrak h(w(a,b,\dots,b)) = \mathfrak h(a) = a$, and similarly for the other positions; 
hence $\mathfrak h\circ w$ is a generalized minority on $\mathfrak h(A)$ and $\mathfrak h((A;w))\in\mathcal K$.
Identities are preserved under quotients, therefore $\mathcal K$ is closed under quotients.

Let $\mathbf A_{1},\dots,\mathbf A_{s}\in\mathcal K$.
Since $\mathfrak m$ is a common Maltsev term, 
$\mathbf A:=\mathbf A_{1}\times\dots\times\mathbf A_{s}$ is a Maltsev algebra.
By Lemma \ref{LEMMaltsevMTReduct} there exists a minimal Taylor reduct $\mathbf B$ of $\mathbf A$ having a Maltsev term.
Every operation of $\mathbf B$ is of the form $\mathfrak t^{\mathbf A}$ for a term $\mathfrak t$, 
and we define $\mathbf B_{i}$ as the algebra on $A_{i}$ with the operations $\mathfrak t^{\mathbf A_{i}}$, 
where $\mathfrak t^{\mathbf A}$ runs over all operations of $\mathbf B$.
Then $\mathbf B_{i}$ is a quotient of $\mathbf B$; 
hence, by Lemma \ref{LEMMainTaylorLemma}, it is a minimal Taylor algebra, 
and $\mathbf B_{1},\dots,\mathbf B_{s}$ have a common Maltsev term.
Since $|A_{i}|\le r$ and $N^{N^{2}}!$ divides $M!$ for every $N\le r$, 
Lemma \ref{LEMGeneralizedMinority} applied to $\mathbf B_{1},\dots,\mathbf B_{s}$ 
gives an $n$-ary term of $\mathbf B_{1},\dots,\mathbf B_{s}$, which we consider as a term $\mathfrak c$ of $\mathbf A_{1},\dots,\mathbf A_{s}$, 
such that $\mathfrak c^{\mathbf A_{i}}$ is a generalized minority for every $i$.
Then $(A_{i};\mathfrak c^{\mathbf A_{i}})$ is a Taylor reduct of the minimal Taylor algebra $\mathbf B_{i}$, 
hence it is term equivalent to $\mathbf B_{i}$ and it is a minimal Taylor algebra.
Thus, $(A_{i};\mathfrak c^{\mathbf A_{i}})\in\mathcal K$ is a minimal Taylor algebra for every $i\in[s]$.
\end{proof}

\subsection{Three ways to reduce the domain}\label{SUBSECTIONThreeWays}

In this section we show how squeezers can be used to reduce domains
and define a palette $\mathfrak S$-symmetric term using 
palette $\mathfrak S$-symmetric terms on smaller domains.
First, we will show how to do this for a very special PC case even without squeezers. 
 Then, using squeezers we do this for the linear 
 case and remaining PC cases. Finally, we present the construction for the central case, which is the most complicated one.

 We will cover 3 types of palette functions we require to solve all tractable CSPs, all Maltsev CSPs, and all conservative CSPs. 

 That is why we use $\mathfrak S$-symmetric terms,
 where $\mathfrak S$ is an admissible symmetry
 (see Section \ref{SUBSECTIONAdmissibleSymmetries}).
In the proofs below, instead of permutations inside blocks we
replace blocks by $\mathfrak S$-equivalent ones, and the following observation replaces
the argument that permutations of the blocks only imply permutations in the corresponding blocks of size $k^{n}$.

\begin{remark}\label{REMSEquivalentBlocks}
Suppose $\mathfrak g$ is an operation on $A$ of arity $kn+n$,
$\mathbf a_1,\dots,\mathbf a_n,\mathbf a_1',\dots,\mathbf a_n'\in A^{k}$,
$\mathbf a_{j}\overset{\mathfrak S}{\sim}\mathbf a_{j}'$ for every $j\in[n]$,
and
$\mathfrak g(\mathbf a_1,\dots,\mathbf a_n,a_1^{j_1},\dots,a_n^{j_n})=\mathfrak g(\mathbf a_1',\dots,\mathbf a_n',a_1^{j_1},\dots,a_n^{j_n})$
for all $j_1,\dots,j_n\in[k]$.
Applying Lemma \ref{lem:preservingBinomialEquivalence} to
$\mathfrak F(y_1,\dots,y_n):=\mathfrak g(\mathbf a_1',\dots,\mathbf a_n',y_1,\dots,y_n)$
we obtain
$$(\mathfrak g(\mathbf a_1,\dots,\mathbf a_n,a_1^{j_1},\dots,a_n^{j_n}))_{j_1,\dots,j_n\in[k]} =
\mathfrak F_{\otimes}(\mathbf a_1,\dots,\mathbf a_n)\overset{\mathfrak S}{\sim}
\mathfrak F_{\otimes}(\mathbf a_1',\dots,\mathbf a_n')=
(\mathfrak g(\mathbf a_1',\dots,\mathbf a_n',a_1'^{j_1},\dots,a_n'^{j_n}))_{j_1,\dots,j_n\in[k]},$$
where the tuples are ordered lexicographically.
The same holds if $\mathfrak g$ has additional arguments that are fixed.
Thus, if the value of $\mathfrak g$ does not change when we replace the first $n$ blocks by $\mathfrak S$-equivalent ones,
then the block of size $k^{n}$ built from $\mathfrak g$ is replaced by an $\mathfrak S$-equivalent block.
\end{remark}

\begin{thm}\label{THMReductionForPCCongruence}
Suppose
$\mathfrak S$ is an admissible symmetry such that  
$(\underbrace{a,a,\dots,a}_{k})$ and $(\underbrace{b,b,\dots,b}_{k})$ are $\mathfrak S$-equivalent only if $a= b$,
$\mathcal K\subseteq\mathcal V_{k'}$ is a class closed under retracts,
$\mathbf A_{1},\dots,\mathbf A_s\in\mathcal K$,
$|\mathbf A_{1}|\ge |\mathbf A_{j}|$ for all $j\in [s]$,
$\mathbf A_{1}$ is a BA and center free PC algebra, and 
\begin{itemize}
    \item[(i)] for every 
    $\{\mathbf B_{1},\dots,\mathbf B_u\}<\{\mathbf A_{1},\dots,\mathbf A_{s}\}$ with $\mathbf B_{1},\dots,\mathbf B_u\in\mathcal K$
    and every $m,n\in\mathbb N$ there exists  a
    $(\underbrace{\overline{k^{n}},\dots,\overline{k^{n}}}_{m})$-palette 
    $\mathfrak S$-symmetric
    term 
    for 
    $\mathbf B_{1},\dots,\mathbf B_{u}$.
\end{itemize}
Then $\mathbf A_{1},\dots,\mathbf A_s$
admit a 
    $(\underbrace{\overline{k},\dots,\overline{k}}_{n})$-palette 
    $\mathfrak S$-symmetric term 
    for every $n\in \mathbb N$.
\end{thm}
\begin{proof}
First, assume that 
$\mathbf A_{i}$ is not isomorphic to $\mathbf A_{1}$ for any $i\ge 2$ as 
otherwise we could exclude $\mathbf A_{i}$ from the list and use 
assumption (i).
Let
$\mathbf A_{s+1},\dots,\mathbf A_{s'}$ be the set of all proper subalgebras
of $\mathbf A_{1},\dots,\mathbf A_{s}$; they belong to $\mathcal K$ since $\mathcal K$ is closed under retracts.

Let $\mathfrak f_1,\dots,\mathfrak f_m$ be a set of $n$-ary terms that are strongly stable in
$\mathbf A_2,\dots,\mathbf A_{s'}$
such that 
for any other strongly stable term $\mathfrak f$ there exists 
$j\in[m]$ such that $\mathfrak f_{j}^{\mathbf A_{i}} = \mathfrak f^{\mathbf A_{i}}$ for all $i\in[s']$. Thus, these terms should cover all possible (strongly stable) term operations on each $\mathbf A_{i}$.

Recall that 
local palette symmetric terms in $\mathbf A$
 differ from ordinary palette symmetric terms in that the symmetry is required only on tuples that generate 
$\mathbf A$.
By Lemma \ref{LEMPCHasLocalSSymmetric},
there exists
a local $(\underbrace{\overline{k},\dots,\overline{k}}_{n})$-palette $\mathfrak S$-symmetric  term $\mathfrak t_1$
for $\mathbf A_1$.
Using Lemma \ref{LEMChooseCombineStronglyStable}
we build terms $\mathfrak g_1,\dots,\mathfrak g_m$ of arity 
$k\cdot n+n$ such that for every 
$j\in [m]$ 
\begin{itemize}
\item[(a)] $\mathfrak g_{j}^{\mathbf A_{i}}(b_1,\dots,b_{k\cdot n},a_1,\dots,a_n) = \mathfrak f_{j}^{\mathbf A_{i}}(a_1,\dots,a_{n})$
for every $i\ge 2$ and any tuples $(b_1,\dots,b_{k\cdot n})$ and $(a_1,\dots,a_n)$ generating $\mathbf A_{i}$,
    \item[(b)] $\mathfrak g_{j}^{\mathbf A_1}(b_1,\dots,b_{k\cdot n},a_1,\dots,a_n) = \mathfrak t_1^{\mathbf A_1}(b_1,\dots,b_{k\cdot n})$
for any tuples $(b_1,\dots,b_{k\cdot n})$ and $(a_1,\dots,a_n)$ generating $\mathbf A_{1}$.
\end{itemize}

By condition (i), 
we can find 
a $(\underbrace{\overline{k^{n}},\dots,\overline{k^{n}}}_{m})$-palette $\mathfrak S$-symmetric  term $\mathfrak t_2$
for $\mathbf A_{2},\dots,\mathbf A_{s'}$.
Then the required $(\underbrace{\overline{k},\dots,\overline{k}}_{n})$-palette $\mathfrak S$-symmetric  term can be defined by 
\begin{align*}
\mathfrak t(\mathbf x_1, \dots,\mathbf x_n):=
\mathfrak t_2((\mathfrak g_{1}(\mathbf x_1, 
\dots,\mathbf x_n,\mathbf x_1^{j_1},\dots,\mathbf x_n^{j_n}))_{j_1,\dots,j_n\in[k]},\dots,&\\
\dots, (\mathfrak g_{m}(\mathbf x_1, \dots,\mathbf x_n,\mathbf x_1^{j_1},\dots,&\mathbf x_n^{j_n}))_{j_1,\dots,j_n\in[k]}).
\end{align*}
Here, the first $k^{n}$ arguments of $\mathfrak t_2$ are filled with 
$\mathfrak g_{1}$, where 
$\mathbf x_1^{j_1},\dots,\mathbf x_n^{j_n}$ are substituted into the last $n$ coordinates for $j_1,\dots,j_n\in[k]$. 
The next $k^{n}$ arguments are filled with $\mathfrak g_{2}$ and so on.
Let us show that $\mathfrak t$ is in fact a $(\overline{k},\dots,\overline{k})$-palette $\mathfrak S$-symmetric  term for $\mathbf A_1,\dots,\mathbf A_s$.
Since we added all the subalgebras to the list, it is sufficient to prove that  
$\mathfrak t$ is local $(\overline{k},\dots,\overline{k})$-palette $\mathfrak S$-symmetric  term for 
each $i\in[s']$.
Let 
$(\mathbf a_1,\dots,\mathbf a_n)$ be a $(\overline{k},\dots,\overline{k})$-palette tuple generating $A_{i}$.
Notice that 
$(\mathbf a_1^{j_1},\dots,\mathbf a_n^{j_n})$ also generates $\mathbf A_{i}$
for all $j_1,\dots,j_n\in[k]$.
First, we consider the case when $i=1$.
By condition (b), 
$\mathfrak g_{i}^{\mathbf A_{1}}(\mathbf a_1,\dots,\mathbf a_n,\mathbf a_1^{j_1},\dots,\mathbf a_{n}^{j_{n}}) = \mathfrak t_{1}^{\mathbf A_{1}}(\mathbf a_1,\dots,\mathbf a_n)$. 
Hence, the result does not depend on $j_1,\dots,j_n$ and we substitute only one value in $\mathfrak t_2$. 
Since $\mathfrak t_1$ is local $(\overline k,\dots,\overline k)$-palette $\mathfrak S$-symmetric in $\mathbf A_1$
and $\mathfrak t_{2}$ is idempotent,
replacing $\mathbf a_1,\dots,\mathbf a_n$ by $\mathfrak S$-equivalent blocks (with the same elements by Remark \ref{REMConstantBlocksSameElements}) does not change this one value.
Thus, we proved the required condition for such tuples.

Consider the case when $i\ge 2$.
Property (a) implies that 
each $\mathfrak g_{j}^{\mathbf A_{i}}$ on such tuples only depends on the last
$n$ coordinates, hence, by Remark \ref{REMSEquivalentBlocks},
replacing the blocks of $(\mathbf a_1,\dots,\mathbf a_n)$ by $\mathfrak S$-equivalent ones
only implies replacing
the corresponding blocks of size $k^{n}$ of $\mathfrak t_2$ by $\mathfrak S$-equivalent ones.
Since $\mathfrak t_2$ is $(\overline{k^{n}},\dots,\overline{k^{n}})$-palette $\mathfrak S$-symmetric in $\mathbf A_{i}$, 
it remains to prove that the tuple we substitute in $\mathfrak t_2^{\mathbf A_{i}}$ is 
$(\overline{k^{n}},\dots,\overline{k^{n}})$-palette.

If a value $c\in A_{i}$ appears in the tuple we substitute in 
$\mathfrak t_{2}^{\mathbf A_{i}}$, then there should be 
$j\in[m]$ and 
a tuple $(c_1,\dots,c_n)$ generating $\mathbf A_{i}$ 
such that 
$\mathfrak f_{j}^{\mathbf A_{i}}(c_1,\dots,c_n) = c$.
Since the tuple $(\mathbf a_1,\dots,\mathbf a_n)$
is palette, 
there exist constant blocks $\mathbf a_{\ell_1},\dots,\mathbf a_{\ell_v}$ 
containing all the elements $c_1,\dots,c_n$. 
By Lemma \ref{LEMGoodPropertyForStable} 
there exists $j'\in [m]$
such that 
$\mathfrak f_{j'}^{\mathbf A_{i}}(\mathbf a_{1}^{j_1},\dots,\mathbf a_{n}^{j_{n}})= \mathfrak f_{j}^{\mathbf A_{i}}(c_1,\dots,c_{n})$ for all $j_1,\dots,j_{n}\in[k]$. 
Hence, the $j'$-th block of the tuple we substitute in $\mathfrak t_2$ consists of 
the element $c$.
Thus,  the tuple we substitute in $\mathfrak t_2^{\mathbf A_{i}}$ is palette.
\end{proof}




\begin{thm}\label{THMNotMinimalExampleCongruence}
Suppose
$\mathfrak S$ is an admissible symmetry such that  
$(\underbrace{a,a,\dots,a}_{k})$ and $(\underbrace{b,b,\dots,b}_{k})$ are $\mathfrak S$-equivalent only if $a= b$,
$\mathcal K\subseteq\mathcal V_{p}$ is a class closed under retracts and quotients,
$\mathbf A_{1},\dots,\mathbf A_s\in\mathcal K$,
$\sigma$ is a congruence on $\mathbf A_{1}$ such that $\sigma\neq 1_{\mathbf A_{1}}$, 
$\mathcal F$ is a set of terms over the variables 
$x_1,\dots,x_{n+1}$ closed under right composition and permutation of the variables $x_1,\dots,x_n$,
$\mathcal F$ is good for algebras $\mathbf A_1,\dots,\mathbf A_{s}$
and their subalgebras,
$\varnothing \neq J\subseteq [s]$,
$I\subseteq [s]$, 
\begin{enumerate}
\item [(p)] $\mathfrak f^{\mathbf A_{1}/\sigma}(a_1/\sigma,\dots,a_n/\sigma,x)\approx x$ for any $\mathfrak f\in \mathcal F$ 
and any tuple $(a_1,\dots, a_n)$ generating $\mathbf A_{1}$;
    \item[(s)] for every $j\in J$ there exist $\mathfrak t\in \mathcal F$ and a tuple $(a_1,\dots,a_n)$ generating $\mathbf A_{j}$ such that $|\{\mathfrak t^{\mathbf A_{j}}(a_1,\dots,a_n,b)\mid b\in A_{j}\}|<|A_{j}|$;
    \item[(k)] $\{\mathfrak t^{\mathbf A_{i}}(a_1,\dots,a_n,b)\mid b\in A_{i}\}=A_{i}$ for every $i\in I$, $\mathfrak t\in \mathcal F$, and $a_1,\dots,a_n\in A_{i}$;    
    \item[($\ell$)] 
    $|A_{i}|\le\max\limits_{j\in J} |A_{j}|$ for any $i\notin J\cup I$; 
    \item[(i)] for every 
    $\{\mathbf B_{1},\dots,\mathbf B_u\}<\{\mathbf A_{1},\dots,\mathbf A_{s}\}$ with $\mathbf B_{1},\dots,\mathbf B_u\in\mathcal K$
    and every $m,\ell\in\mathbb N$ there exists  a
    $(\underbrace{\overline{k^{\ell}},\dots,\overline{k^{\ell}}}_{m})$-palette $\mathfrak S$-symmetric  term 
    for 
    $\mathbf B_{1},\dots,\mathbf B_{u}$.
\end{enumerate}
Then $\mathbf A_{1},\dots,\mathbf A_s$
admit a 
    $(\underbrace{\overline{k},\dots,\overline{k}}_{n})$-palette $\mathfrak S$-symmetric  term.
\end{thm}
Before proving the theorem, let us comment on
some of the above conditions. 
Condition (s) describes the nonempty set $J$ of algebras we can squeeze with a tuple generating the whole algebra, 
condition (k) describes the set $I$ of algebras that we cannot squeeze at all. 
Thus, $I\cap J=\varnothing$ but it is possible that $I\cup J\neq [s]$.
Condition ($\ell$) says that any algebra outside of $I$ and $J$ is not larger than one of the algebras in $J$.

\begin{proof}
Let 
$\mathbf A_{s+1},\dots,\mathbf A_{s'}$ be the set of all subalgebras 
of $\mathbf A_{1},\dots,\mathbf A_{s}$; they belong to $\mathcal K$ since $\mathcal K$ is closed under retracts.
Using Lemma \ref{LEMMagicListOfTerms}
we choose a finite set 
$\{\mathfrak f_1,\dots,\mathfrak f_{m}\}\subseteq\squeezer(\mathcal F,\mathbf A_{1},\dots,\mathbf A_{s'})$.
Let $\mathcal U$ be the set of all algebras $\mathbf B\in \mathcal K$
such that $|B|<\max_{j\in J}|A_j|$.
Here and below, when considering all algebras
of bounded size in $\mathcal K$, we take one representative
of every isomorphism class.
Let $\mathcal U'=\mathcal U\cup \{\mathbf A_{i}\mid i\in [s]\setminus J\}$ if $1\in I$ or $\sigma=0_{\mathbf A_{1}}$, 
and $\mathcal U'=\mathcal U\cup \{\mathbf A_{i}\mid i\in [s]\setminus J\}\cup\{\mathbf A_{1}/\sigma\}$ otherwise; 
$\mathbf A_{1}/\sigma\in\mathcal K$ since $\mathcal K$ is closed under quotients.
In the second case $1\notin I$, hence $|A_{1}|\le\max_{j\in J}|A_{j}|$ (by condition ($\ell$) or since $1\in J$), 
and $|A_{1}/\sigma|<|A_{1}|$.
Then $\mathcal U'<\{\mathbf A_1,\dots,\mathbf A_{s}\}$, and, by condition (i), 
$\mathcal U'$
admits a
    $(\underbrace{\overline{k},\dots,\overline{k}}_{n})$-palette $\mathfrak S$-symmetric  term $\mathfrak t_0$.
Notice that if $1\notin I$, then $\mathfrak t_0$ is $(\overline{k},\dots,\overline{k})$-palette $\mathfrak S$-symmetric in $\mathbf A_{1}/\sigma$:
either $\mathbf A_{1}/\sigma\in\mathcal U'$, 
or $\sigma = 0_{\mathbf A_{1}}$, and then condition (p) implies $1\notin J$, hence $\mathbf A_{1}\in\mathcal U'$.
Let $\mathcal U_{0}$ be the set of all proper subalgebras of $\mathbf A_{1}$; they belong to $\mathcal K$ since $\mathcal K$ is closed under retracts.
Since 
 $\mathcal U_{0}\cup \{\mathbf A_2,\dots,\mathbf A_{s}\}<\{\mathbf A_1,\dots,\mathbf A_s\}$,  by assumption (i) 
there exists  a 
$(\underbrace{\overline{k^{n}},\dots,\overline{k^{n}}}_{m})$-palette $\mathfrak S$-symmetric  term $\mathfrak t_1$ for 
 $\mathcal U_{0}$ and $\mathbf A_2,\dots,\mathbf A_s$. 
Then 
a 
    $(\underbrace{\overline{k},\dots,\overline{k}}_{n})$-palette $\mathfrak S$-symmetric  term $\mathfrak t$ 
    for 
    $\mathbf A_{1},\dots,\mathbf A_s$ can be obtained as follows.
    
First, for every $i\in[m]$ let the term  
$\mathfrak g_{i}(\mathbf x_1,\dots,\mathbf x_n,y_1,\dots,y_n)$
be obtained from 
$\mathfrak t_0(\mathbf x_1,\dots,\mathbf x_n)$ by replacing 
each $w(z_1,\dots,z_p)$ by 
$$\mathfrak f_{i}(y_1,\dots,y_n,w(\mathfrak f_{i}(y_1,\dots,y_n,z_1),\dots,\mathfrak f_{i}(y_1,\dots,y_n,z_p))).$$
Thus, 
we add $\mathfrak f_{i}(y_1,\dots,y_n,z)$ to every variable $z$ to reduce the corresponding domain.
Then put 
\begin{align*}
\mathfrak t(\mathbf x_1, \dots,\mathbf x_n):=
\mathfrak t_1((\mathfrak g_{1}(\mathbf x_1, 
\dots,\mathbf x_n,\mathbf x_1^{j_1},\dots,\mathbf x_n^{j_n}))_{j_1,\dots,j_n\in[k]},\dots,&\\
\dots, (\mathfrak g_{m}(\mathbf x_1, \dots,\mathbf x_n,\mathbf x_1^{j_1},\dots,&\mathbf x_n^{j_n}))_{j_1,\dots,j_n\in[k]}).
\end{align*}
Here, the first $k^{n}$ arguments of $\mathfrak t_1$ are filled with 
$\mathfrak g_{1}$ where we replace the variables
$y_1,\dots,y_n$ by 
$\mathbf x_1^{j_1},\dots,\mathbf x_n^{j_n}$ for $j_1,\dots,j_n\in[k]$.
The next $k^{n}$ arguments are filled with $\mathfrak g_{2}$ and so on.
Let us show that $\mathfrak t$ is in fact a $(\overline{k},\dots,\overline{k})$-palette $\mathfrak S$-symmetric  term for 
$\mathbf A_1,\dots,\mathbf A_s$.

First, let us prove this for $\mathbf A_{i}$, where $i\in I$.
Let 
$(\mathbf a_1,\dots,\mathbf a_n)$ be a $(\overline{k},\dots,\overline{k})$-palette tuple from $A_{i}^{nk}$.
Condition $(k)$ together with property 2 of squeezers imply that 
$\mathfrak f_{\ell}(a_1,\dots,a_n,x)\approx x$ for any $\ell\in[m]$ and $a_1,\dots,a_n\in A_{i}$.
Hence
$\mathfrak g_{\ell}^{\mathbf A_i}(\mathbf a_1, \dots,\mathbf a_n,\mathbf a_1^{j_1},\dots,\mathbf a_n^{j_n}) =\mathfrak t_{0}^{\mathbf A_{i}}(\mathbf a_1, \dots,\mathbf a_n)$
for all $\ell\in[m]$ and $j_1,\dots,j_{n}\in[k]$.
Since 
$\mathfrak t_0$ is $(\overline{k},\dots,\overline{k})$-palette $\mathfrak S$-symmetric in $\mathbf A_{i}$,
replacing $\mathbf a_1,\dots,\mathbf a_n$ by $\mathfrak S$-equivalent blocks does not change the result.
Then the idempotency of $\mathfrak t_1^{\mathbf A_{i}}$ implies that $\mathfrak t$ is 
$(\overline{k},\dots,\overline{k})$-palette $\mathfrak S$-symmetric in $\mathbf A_{i}$.

Second, let us prove that $\mathbf A_{i}$ is $(\overline{k},\dots,\overline{k})$-palette $\mathfrak S$-symmetric for $i\in [s]\setminus I$.
Again, let 
$(\mathbf a_1,\dots,\mathbf a_n)$ be a $(\overline{k},\dots,\overline{k})$-palette tuple from $A_{i}^{nk}$.
Let us fix $j_1,\dots,j_n\in[k]$ and define 
$\mathfrak h(x) \approx \mathfrak f_{\ell}(\mathbf a_1^{j_1},\dots,\mathbf a_n^{j_n},x)$.
Let
$\mathbf B= \Sg_{\mathbf A_{i}}(\{\mathbf a_1^{j_1},\dots,\mathbf a_n^{j_n}\})$ and
$\mathbf B'=\mathfrak h(\mathbf B)$.
Let us show that
$\mathbf B'\in \mathcal U\cup \{\mathbf A_{j}\mid j\in [s]\setminus J\}$.
Notice that $\mathbf B\in\mathcal K$ and $\mathbf B'\in\mathcal K$,
since $\mathbf B'$ is the retract algebra of $\mathbf B$ given by the restriction of $\mathfrak h$ to $B$
and $\mathcal K$ is closed under retracts.
In fact, if $i\in J$ and 
$(\mathbf a_1^{j_1},\dots,\mathbf a_n^{j_n})$ generates $\mathbf A_{i}$ 
then 
it follows from 
condition (s) and Lemma \ref{LEMSqueezForGenerating}
that $\mathbf B'\lneq \mathbf B=\mathbf A_{i}$ and $\mathbf B'\in \mathcal U$.
If $i\in J$ and $(\mathbf a_1^{j_1},\dots,\mathbf a_n^{j_n})$ does not generate $\mathbf A_{i}$, then $\mathbf B,\mathbf B'\in\mathcal U$. 
If $i\notin I\cup J$,
then either $\mathfrak h(x)\approx x$ and $\mathbf B'=\mathbf B= \mathbf A_{i}$, 
or by condition ($\ell$) $|B'|< |A_{i}|\le \max\limits_{j\in J} |A_{j}|$
and $\mathbf B'\in\mathcal U$.
Thus, the term $\mathfrak t_0$ is $(\overline{k},\dots,\overline{k})$-palette $\mathfrak S$-symmetric in $\mathbf B'$.
Recall that the choice of $j_1,\dots,j_n\in[k]$ 
determines the function $\mathfrak h$, and the function $\mathfrak h$ determines the algebra $\mathbf B'$.
By the assumption on constant words and Remark \ref{REMConstantBlocksSameElements}, 
every palette tuple whose blocks are $\mathfrak S$-equivalent to $\mathbf a_1,\dots,\mathbf a_n$ consists of the same elements as $(\mathbf a_1,\dots,\mathbf a_n)$;
hence it lies in $B$, and $\mathfrak h$ maps it into $B'$.
Since $\mathfrak t_{0}$ is
$(\overline{k},\dots,\overline{k})$-palette $\mathfrak S$-symmetric in each $\mathbf B'$,
the value $\mathfrak g_{\ell}^{\mathbf A_i}(\mathbf a_1,\dots,\mathbf a_n,\mathbf a_1^{j_1},\dots,\mathbf a_n^{j_n})$ does not change if we replace
the first $n$ blocks $\mathbf a_1,\dots,\mathbf a_n$ by $\mathfrak S$-equivalent ones.
By Remark \ref{REMSEquivalentBlocks},
this only implies replacing
the corresponding blocks of size $k^{n}$ of $\mathfrak t_1$ by $\mathfrak S$-equivalent ones.

Let us show that the tuple 
we substitute in $\mathfrak t_1^{\mathbf A_{i}}$ is 
$(\overline{k^{n}},\dots,\overline{k^{n}})$-palette. 
This follows from the fact that any value $c$ that ever appears in this tuple 
comes from some $\mathfrak g_{e}^{\mathbf A_{i}}(\mathbf a_1, 
\dots,\mathbf a_n,\mathbf a_1^{j_1},\dots,\mathbf a_n^{j_n})=c$.
Since conditions (1) and (2) in Lemma \ref{LEMMagicListOfTerms} are equivalent, 
there exists $d\in[m]$ such that 
$\mathfrak g_{d}^{\mathbf A_{i}}(\mathbf a_1, 
\dots,\mathbf a_n,\mathbf a_1^{i_1},\dots,\mathbf a_n^{i_n})=
c$
for all $i_1,\dots,i_n\in[k]$.
This implies that 
the $d$-th block of the tuple we substitute into $\mathfrak t_1^{\mathbf A_{i}}$
contains only value $c$, which means that it is palette.

Thus, we showed that the tuple we substitute in 
$\mathfrak t_1^{\mathbf A_{i}}$ is 
$(\overline{k^{n}},\dots,\overline{k^{n}})$-palette 
and replacing
$\mathbf a_1,\dots,\mathbf a_n$ by $\mathfrak S$-equivalent blocks only implies replacing
the corresponding blocks of size $k^{n}$ by $\mathfrak S$-equivalent ones.
Since
$\mathfrak t_1$ is $(\overline{k^{n}},\dots,\overline{k^{n}})$-palette $\mathfrak S$-symmetric in $\mathbf A_{i}$ for $i\ge 2$, 
the term $\mathfrak t$ is
$(\overline{k},\dots,\overline{k})$-palette $\mathfrak S$-symmetric in $\mathbf A_i$ for $i\ge 2$.



Assume that $i=1$, $1\notin I$, and 
$(\mathbf a_1, 
\dots,\mathbf a_n)$ generates $\mathbf A_{1}$.
Let $(\mathbf a_1',\dots,\mathbf a_n')$ be a palette tuple such that $\mathbf a_{j}'\overset{\mathfrak S}{\sim}\mathbf a_{j}$ for every $j\in[n]$.
By the assumption on constant words and Remark \ref{REMConstantBlocksSameElements}, 
it consists of the same elements as $(\mathbf a_1,\dots,\mathbf a_n)$; in particular, it also generates $\mathbf A_{1}$.
By condition (p) and since $\sigma$ is preserved by $w^{\mathbf A_{1}}$,
the value $\mathfrak g_{e}^{\mathbf A_{1}}(\mathbf a_1,\dots,\mathbf a_n,\mathbf a_1^{i_1},\dots,\mathbf a_n^{i_n})$
is equivalent to $\mathfrak t_0^{\mathbf A_{1}}(\mathbf a_1,\dots,\mathbf a_n)$ modulo $\sigma$, 
and the value $\mathfrak g_{e}^{\mathbf A_{1}}(\mathbf a_1',\dots,\mathbf a_n',\mathbf a_1'^{i_1},\dots,\mathbf a_n'^{i_n})$
is equivalent to $\mathfrak t_0^{\mathbf A_{1}}(\mathbf a_1',\dots,\mathbf a_n')$ modulo $\sigma$
for all $e\in[m]$ and $i_1,\dots,i_{n}\in[k]$.
The tuples $(\mathbf a_1/\sigma,\dots,\mathbf a_n/\sigma)$ and $(\mathbf a_1'/\sigma,\dots,\mathbf a_n'/\sigma)$ are palette, 
and $\mathbf a_{j}/\sigma\overset{\mathfrak S}{\sim}\mathbf a_{j}'/\sigma$ for every $j$ by property (s) of admissible symmetries.
Since $\mathfrak t_0$ is $(\overline{k},\dots,\overline{k})$-palette $\mathfrak S$-symmetric in $\mathbf A_{1}/\sigma$, 
the values  $\mathfrak t_0^{\mathbf A_{1}}(\mathbf a_1,\dots,\mathbf a_n)$ and $\mathfrak t_0^{\mathbf A_{1}}(\mathbf a_1',\dots,\mathbf a_n')$ are equivalent modulo $\sigma$.
Therefore, for both tuples we substitute into $\mathfrak t_{1}^{\mathbf A_1}$
only values from one equivalence class $C$ of $\sigma$, which is a proper subuniverse of $\mathbf A_{1}$ since $\mathbf A_{1}$ is idempotent and $\sigma\neq 1_{\mathbf A_{1}}$.
We showed above that both tuples we substitute into $\mathfrak t_{1}^{\mathbf A_1}$ are palette and their corresponding blocks are $\mathfrak S$-equivalent.
Since $\mathfrak t_1$ is $(\overline{k^{n}},\dots,\overline{k^{n}})$-palette $\mathfrak S$-symmetric
for all proper subalgebras of $\mathbf A_1$, 
we get $\mathfrak t^{\mathbf A_{1}}(\mathbf a_1,\dots,\mathbf a_n)=\mathfrak t^{\mathbf A_{1}}(\mathbf a_1',\dots,\mathbf a_n')$.

Finally, if $i=1$ and 
$(\mathbf a_1, 
\dots,\mathbf a_n)$ does not generate $\mathbf A_{1}$, 
then it follows from the fact that $\mathfrak t_1$ is $(\overline{k^{n}},\dots,\overline{k^{n}})$-palette $\mathfrak S$-symmetric
in the subalgebra generated by 
$(\mathbf a_1, 
\dots,\mathbf a_n)$.
\end{proof}


Recall that 
by $\mathcal C(\mathbf A)$ we denote the set of all proper subuniverses $B\le \mathbf A$ 
such that $(B\times A)\cup (A\times B)$ is a subuniverse of 
$\mathbf A^{2}$ (see Section \ref{SUBSECTIONMinimalTaylor}).

\begin{lem}\label{LEMCenterGoesInside}
Suppose $\mathbf A\in \mathcal V_{p}$, $\mathfrak h\colon A\to A$, $\mathfrak h\circ \mathfrak h = \mathfrak h$, 
$B\in\mathcal C(\mathbf A)$,
$\mathfrak h(B)\subseteq B$. 
Then $\mathfrak h(B)\in \mathcal C(\mathfrak h(\mathbf A))\cup \{\mathfrak h(A)\}$.
\end{lem}

\begin{proof}

It is sufficient to check that 
$w^{\mathfrak h(\mathbf A)}(x_1,\dots,x_p):= 
\mathfrak h(w^{\mathbf A}(x_1,\dots,x_p))$ preserves the relation 
$(\mathfrak h(B)\times \mathfrak h(A))\cup 
(\mathfrak h(A)\times \mathfrak h(B))$, which is straightforward.
\end{proof}



Let $\mathfrak S$ be an admissible symmetry.
A function is called \emph{$(\overline{k_1},\dots,\overline{k_n},\ell)$-palette tailed $\mathfrak S$-symmetric} 
if it is palette $\mathfrak S$-symmetric in the marked blocks and totally symmetric in the last block; 
that is, on $(\overline{k_1},\dots,\overline{k_n},\ell)$-palette tuples its value does not change if we replace 
each of the first $n$ blocks by an $\mathfrak S$-equivalent one 
and the last block by a tuple of the same length with the same set of elements.
We say that a $(\overline{k_1},\dots,\overline{k_n},\ell)$-palette tailed $\mathfrak S$-symmetric  term operation $\mathfrak f$ in $\mathbf A$
\emph{satisfies property (c)} if 
for any $B\in \centers(\mathbf A)$ and 
any $(\overline{k_1},\dots,\overline{k_n},\ell)$-palette tuple 
$(\mathbf a_1,\dots,\mathbf a_n,\mathbf b)$ such that 
$\mathbf b\in B^{\ell}$ 
we have $\mathfrak f(\mathbf a_1,\dots,\mathbf a_n,\mathbf b)\in B$.

For an algebra $\mathbf A$, a tuple $(a_1,\dots,a_{n})\in A^{n}$ is called \emph{self-contained} if
$\{a_1,\dots,a_n\}$ is a subuniverse of $\mathbf A$.
We say that
a function 
is \emph{self-contained
$(\underbrace{\overline{k^{n}},\dots,\overline{k^{n}}}_{m},\ell)$-palette tailed $\mathfrak S$-symmetric satisfying property (c)}, 
if we require both palette symmetry and property (c) only on 
self-contained tuples.

\begin{lem}\label{LEMWeaKPSImpliesPS}
Suppose $\mathfrak S$ is an admissible symmetry, $k,n,\ell \in \mathbb N$, algebras 
$\mathbf A_1,\dots,\mathbf A_s$ admit
a self-contained 
$(\underbrace{\overline{k^{n}},\dots,\overline{k^{n}}}_{m},\ell)$-palette tailed $\mathfrak S$-symmetric term satisfying property (c) for all $m \in \mathbb N$.
Then $\mathbf A_1,\dots,\mathbf A_s$ admit
$(\underbrace{\overline{k},\dots,\overline{k}}_{n},\ell)$-palette tailed $\mathfrak S$-symmetric  term satisfying property (c).
\end{lem}

\begin{proof}
Choose terms $\mathfrak t_1,\dots,\mathfrak t_{m}$ of arity $n$ so that
for any $i\in [s]$ and any $n$-ary term operation $\mathfrak g$ in $\mathbf A_{i}$ there exists $j\in [m]$ 
such that $\mathfrak t_{j}^{\mathbf A_{i}}=\mathfrak g$.
Let $\mathfrak f$ be  
a self-contained 
$(\underbrace{\overline{k^{n}},\dots,\overline{k^{n}}}_{m},\ell)$-palette tailed $\mathfrak S$-symmetric
term satisfying property (c) 
for $\mathbf A_1,\dots,\mathbf A_s$.
Then a $(\underbrace{\overline{k},\dots,\overline{k}}_{n},\ell)$-palette tailed $\mathfrak S$-symmetric  term
$\mathfrak t$ can be defined by 
\begin{align*}
\mathfrak t(\mathbf x_1, \dots,\mathbf x_n,\mathbf x_{n+1}):=
\mathfrak f((\mathfrak t_{1}(\mathbf x_1^{j_1},\dots,\mathbf x_n^{j_n}))_{j_1,\dots,j_n\in[k]},\dots,
(\mathfrak t_{m}(\mathbf x_1^{j_1},\dots,\mathbf x_n^{j_n}))_{j_1,\dots,j_n\in[k]},\mathbf x_{n+1}).
\end{align*}
By Lemma \ref{lem:preservingBinomialEquivalence}
replacement of  
$\mathbf x_1,\dots,\mathbf x_{n}$ 
by $\mathfrak S$-equivalent words 
implies replacement of 
the corresponding words of length $k^n$ by equivalent ones.
Thus, we only need to check that the tuple we substitute in $\mathfrak f$ is 
$(\underbrace{\overline{k^{n}},\dots,\overline{k^{n}}}_{m},\ell)$-palette
and self-contained.
Fix $i\in [s]$
and a $(\underbrace{\overline{k},\dots,\overline{k}}_{n},\ell)$-palette tuple 
$(\mathbf a_1,\dots,\mathbf a_{n+1})\in A_{i}^{kn+\ell}$.
Let $b$ be an element of the subalgebra generated by elements of this tuple 
in $\mathbf A_{i}$.
Let $\mathbf a_{j_1},\dots,\mathbf a_{j_r}$ be all the constant blocks.
Let $\mathfrak g$ be an $n$-ary term operation in $\mathbf A_{i}$ such that 
only variables on positions $j_1,\dots,j_{r}$ are not dummy,
and $\mathfrak g(\mathbf a_1^{1},\dots,\mathbf a_{n}^{1}) = b$.
By our assumptions, $\mathfrak g = \mathfrak t_{j}^{\mathbf A_{i}}$ for some $j\in[m]$.
Then, the $j$-th block of the tuple we substitute consists only of 
element $b$, which means that the corresponding tuple is palette and self-contained.
\end{proof}


\begin{remark}\label{REMRemoveEllBlock}
For any content-preserving admissible symmetry $\mathfrak S$ and any
$(\overline{k_1},\dots,\overline{k_n},k_i)$-palette tailed $\mathfrak S$-symmetric function $\mathfrak f$  
we can derive 
a $(\overline{k_1},\dots,\overline{k_n})$-palette $\mathfrak S$-symmetric function $\mathfrak g$  
by 
$$\mathfrak g(\mathbf x_1,\dots,\mathbf x_n):=
\mathfrak f(\mathbf x_1,\dots,\mathbf x_n,\mathbf x_{i}).$$
\end{remark}

\begin{thm}\label{THMNotMinimalExampleTernaryAbs}

Suppose
$\mathfrak S$ is a content-preserving admissible symmetry,
$\mathcal K\subseteq\mathcal V_{p}$ is a class closed under retracts,
$\mathbf A_{1},\dots,\mathbf A_s\in\mathcal K$ are minimal Taylor,
$\mathcal F$ is a set of terms over the variables 
$x_1,\dots,x_{n+1}$ closed under right composition and permutation of the variables $x_1,\dots,x_n$,
$\mathcal F$ is good for algebras $\mathbf A_1,\dots,\mathbf A_{s}$
and their subalgebras,  $\varnothing\neq I\subseteq [s]$, 
\begin{enumerate}
\item [(p)] $\mathfrak f^{\mathbf A_{i}}(a_1,\dots,a_n,b)\in B$ for any $\mathfrak f\in \mathcal F$,
$i\in[s]$, $B\in\mathcal C(\mathbf A_{i})$, $a_1,\dots,a_n\in A_{i}$, and $b\in B$; 
\item[(s)] for every $i\in I$ there exist $\mathfrak t\in \mathcal F$ and a tuple $(a_1,\dots,a_n)$ generating  $\mathbf A_{i}$ such that $|\{\mathfrak t^{\mathbf A_{i}}(a_1,\dots,a_n,b)\mid b\in A_{i}\}|<|A_{i}|$;
    \item[(k)] $\{\mathfrak t^{\mathbf A_{i}}(a_1,\dots,a_n,b)\mid b\in A_{i}\}=A_{i}$ for every $i\in [s]\setminus I$, $\mathfrak t\in \mathcal F$, and $a_1,\dots,a_n\in A_{i}$;    
\item[(n)] $\mathcal C(\mathbf A_{i})$ is not empty for some $i\in[s]$;
    \item[(i)] for every 
    $\{\mathbf B_{1},\dots,\mathbf B_u\}<\{\mathbf A_{1},\dots,\mathbf A_{s}\}$ with $\mathbf B_{1},\dots,\mathbf B_u\in\mathcal K$
    and every $m,\ell,n_0\in\mathbb N$ there exists a 
 $(\underbrace{\overline{k^{n_0}},\dots,\overline{k^{n_0}}}_{m},\ell)$-palette tailed $\mathfrak S$-symmetric  term $\mathfrak t$
    for 
    $\mathbf B_{1},\dots,\mathbf B_{u}$ satisfying property (c).     
\end{enumerate}
Then for every $\ell\in\mathbb N$ the algebras $\mathbf A_{1},\dots,\mathbf A_s$
admit a self-contained
$(\underbrace{\overline{k},\dots,\overline{k}}_{n},\ell)$-palette tailed $\mathfrak S$-symmetric  term 
satisfying property (c).
\end{thm}
\begin{proof}
Let 
$\mathbf A_{s+1},\dots,\mathbf A_{s'}$ be the set of all subalgebras 
of $\mathbf A_{1},\dots,\mathbf A_{s}$; they belong to $\mathcal K$ since $\mathcal K$ is closed under retracts.
Using Lemma \ref{LEMMagicListOfTerms}
we choose a finite set 
$\{\mathfrak f_1,\dots,\mathfrak f_{m}\}\subseteq\squeezer(\mathcal F,\mathbf A_{1},\dots,\mathbf A_{s'})$.
Let us fix $\ell\in\mathbb N$.
By Lemma \ref{LEMPSInsideCenters}
there exist $(\underbrace{\overline{k},\dots,\overline{k}}_{n},\ell)$-block terms $\mathfrak t_{2,1},\dots,\mathfrak t_{2,M}$
for $\mathbf A_1,\dots,\mathbf A_{s'}$
satisfying properties 1 and 2 in Lemma \ref{LEMPSInsideCenters}.
Let $\mathcal U$ be the set of all 
algebras $\mathbf B\in$ $\mathcal K$ such that  
$B\subsetneq A_{i}$ for some $i\in I$.
Then $\mathcal U\cup \{\mathbf A_{i}\mid i\in [s]\setminus I\}<\{\mathbf A_1,\dots,\mathbf A_{s}\}$, and, by condition (i), 
$\mathcal U\cup \{\mathbf A_{i}\mid i\in [s]\setminus I\}$
admits a 
   $(\underbrace{\overline{k},\dots,\overline{k}}_{n},M)$-palette tailed $\mathfrak S$-symmetric  term $\mathfrak t_0$
satisfying property (c).
Let $J$ be the set of all $j\in [s]$ such that 
$\mathcal C(\mathbf A_{j})$ is not empty.
By condition (n), $J\neq \varnothing$.
Let $\mathcal U_0$ be the set of all 
algebras $\mathbf B\in$ $\mathcal K$ such that  
$B\subsetneq A_{i}$ for some $i\in J$.
Then $\mathcal U_0\cup \{\mathbf A_{i}\mid i\in [s]\setminus J\}<\{\mathbf A_1,\dots,\mathbf A_{s}\}$ and, by condition (i) and Remark \ref{REMRemoveEllBlock},
$\mathcal U_0\cup \{\mathbf A_{i}\mid i\in [s]\setminus J\}$
admits a 
$(\underbrace{\overline{k^{n}},\dots,\overline{k^{n}}}_{m})$-palette $\mathfrak S$-symmetric  term $\mathfrak t_1$.
Note that the only reason for requiring the algebras $\mathbf A_1,\dots,\mathbf A_{s}$ to be minimal Taylor is to ensure that every subalgebra $\mathbf B\in\mathcal C(\mathbf A_{i})$ is 
central, and conversely that every proper central subalgebra of $\mathbf A_{i}$ belongs to $\mathcal C(\mathbf A_{i})$ (by Lemma \ref{LEMTernaryAbsorptionInTM}). 
Thus, properties 1 and 2 in Lemma \ref{LEMPSInsideCenters} can be reformulated for 
subalgebras from $\mathcal C(\mathbf A_{i})$.
Then 
a self-contained
    $(\underbrace{\overline{k},\dots,\overline{k}}_{n},\ell)$-palette tailed $\mathfrak S$-symmetric  term $\mathfrak t$ 
    for 
    $\mathbf A_{1},\dots,\mathbf A_s$ satisfying property (c) can be obtained as follows.

First, for every $i\in[m]$ let the term  
$\mathfrak g_{i}(\mathbf x_1,\dots,\mathbf x_n,\mathbf u, y_1,\dots,y_n)$
be obtained from 
$\mathfrak t_{0}(\mathbf x_1,\dots,\mathbf x_n,\mathbf u)$ by replacing 
each $w(z_1,\dots,z_p)$ by 
$$\mathfrak f_{i}(y_1,\dots,y_n,w(\mathfrak f_{i}(y_1,\dots,y_n,z_1),\dots,\mathfrak f_{i}(y_1,\dots,y_n,z_p))).$$
Thus, 
we add $\mathfrak f_{i}(y_1,\dots,y_n,z)$ to every variable $z$ to reduce the corresponding domain $\mathbf A_{j}$ for $j\in I$.
Then put 
\begin{align*}
\mathfrak t_3(\mathbf x_1, \dots,\mathbf x_n,\mathbf u):=
\mathfrak t_1((\mathfrak g_{1}(\mathbf x_1, 
\dots,\mathbf x_n,\mathbf u,\mathbf x_1^{j_1},\dots,\mathbf x_n^{j_n}))_{j_1,\dots,j_n\in[k]},\dots,&\\
\dots, (\mathfrak g_{m}(\mathbf x_1, \dots,\mathbf x_n,\mathbf u,\mathbf x_1^{j_1},\dots,&\mathbf x_n^{j_n}))_{j_1,\dots,j_n\in[k]}).
\end{align*}
Here, the first $k^{n}$ arguments of $\mathfrak t_1$ are filled with 
$\mathfrak g_{1}$ where we replace the variables
$y_1,\dots,y_n$ by 
$\mathbf x_1^{j_1},\dots,\mathbf x_n^{j_n}$ for $j_1,\dots,j_n\in[k]$.
The next $k^{n}$ arguments are filled with $\mathfrak g_{2}$ and so on.

Finally, to define $\mathfrak t$ we replace $\mathbf u$ in $\mathfrak t_{3}$ by
the terms $\mathfrak t_{2,1},\dots,\mathfrak t_{2,M}$:
$$\mathfrak t(\mathbf x_1,\dots,\mathbf x_{n+1}) :=
\mathfrak t_{3}(\mathbf x_1,\dots,\mathbf x_{n},
\mathfrak t_{2,1}(\mathbf x_{1},\dots,\mathbf x_{n+1}),\dots,\mathfrak t_{2,M}(\mathbf x_{1},\dots,\mathbf x_{n+1})).$$
By property 1 of Lemma \ref{LEMPSInsideCenters},
if $(\mathbf a_1,\dots,\mathbf a_{n+1})$ is a palette tuple and
$(\mathbf a_1',\dots,\mathbf a_{n+1}')$ is obtained from it by replacing
the first $n$ blocks by $\mathfrak S$-equivalent ones
and the last block by a tuple with the same set of elements,
then the tuples $\mathbf u$ and $\mathbf u'$ substituted instead of $\mathbf u$
contain the same set of elements (we apply property 1 to the subalgebra generated by the tuple).
Since the last block of $\mathfrak t_0$ is totally symmetric,
this is all we need about $\mathbf u$ below.
Let us show that $\mathfrak t$ is in fact a self-contained $(\overline{k},\dots,\overline{k},\ell)$-palette tailed $\mathfrak S$-symmetric  term for 
$\mathbf A_1,\dots,\mathbf A_s$ satisfying property (c).

First, let us show property (c).
Suppose $(\mathbf a_1,\dots,\mathbf a_n,\mathbf a_{n+1})$
is a self-contained $(\overline{k},\dots,\overline{k},\ell)$-palette tuple on $\mathbf A_i$
such that
$\mathbf a_{n+1}\in B^{\ell}$ and $B\in\mathcal C(\mathbf A_i)$.
By property 2 of Lemma \ref{LEMPSInsideCenters} (applied to the subalgebra generated by the tuple),
we have
$\mathfrak t_{2,i'}(\mathbf a_1,\dots,\mathbf a_{n+1})\in B$ for every $i'\in[M]$.
Fix $q\in[m]$ and $j_1,\dots,j_n\in[k]$ and put
$\mathfrak h(x):=\mathfrak f_q^{\mathbf A_i}(a_1^{j_1},\dots,a_n^{j_n},x)$.
By property (p) and Lemma \ref{LEMCenterGoesInside},
$\mathfrak h(B)\in\mathcal C(\mathfrak h(\mathbf A_i))\cup\{\mathfrak h(A_i)\}$.
Let us show that we can apply $\mathfrak t_0$ to the corresponding retract algebra.
If $i\notin I$, then by condition (k) and property 2 of squeezers,
$\mathfrak h(\mathbf A_i)=\mathbf A_i$.
If $i\in I$ and the tuple generates $\mathbf A_i$,
then $(a_1^{j_1},\dots,a_n^{j_n})$ also generates $\mathbf A_i$,
and by Lemma \ref{LEMSqueezForGenerating} and condition (s),
$|\mathfrak h(A_i)|<|A_i|$.
Otherwise, we just consider the proper subalgebra generated by the tuple
and its intersection with $B$ instead of $\mathbf A_i$ and $B$, respectively.
In this case the corresponding retract algebra is already smaller than $\mathbf A_i$.
Thus, since $\mathcal K$ is closed under retracts,
in all cases the corresponding retract algebra belongs to
$\mathcal U\cup\{\mathbf A_j\mid j\in[s]\setminus I\}$.
Since the original tuple is self-contained,
the tuple we substitute in $\mathfrak t_0$ is palette,
which is exactly the reason why we only prove the existence of a self-contained(!) palette term.
Since $\mathfrak t_0$ satisfies property (c)
on $\mathcal U\cup\{\mathbf A_j\mid j\in[s]\setminus I\}$,
each $\mathfrak g_q^{\mathbf A_i}$ returns an element
of $\mathfrak h(B)\subseteq B$.
Since $B$ is a subalgebra of $\mathbf A_i$,
$\mathfrak t_1^{\mathbf A_i}$ also returns an element of $B$.
Hence $\mathfrak t^{\mathbf A_i}(\mathbf a_1,\dots,\mathbf a_n,\mathbf a_{n+1})\in B$.

Let us show that $\mathfrak t$ is 
$(\overline{k},\dots,\overline{k},\ell)$-palette tailed $\mathfrak S$-symmetric  term for 
each $\mathbf A_{i}$. 
We start with the case when $i\in [s]\setminus I$.
In this case $\mathfrak t_{0}$ is $(\underbrace{\overline{k},\dots,\overline{k}}_{n},M)$-palette tailed $\mathfrak S$-symmetric in $\mathbf A_{i}$.
By property (k) and property 2 of squeezers,  $\mathfrak f_{q}(c_1,\dots,c_n,x)\approx x$ for any $q\in[m]$ and $c_1,\dots,c_n\in A_{i}$, 
hence
the value $\mathfrak g_{q}^{\mathbf A_i}(\mathbf a_1, \dots,\mathbf a_n,\mathbf u,y_1,\dots,y_n)$ only 
depends on $\mathbf a_1, \dots,\mathbf a_n,\mathbf u$, where $\mathbf u$ depends only on
 $\mathbf a_1,\dots,\mathbf a_{n+1}$, and the set of elements of $\mathbf u$ does not change under the replacements we consider.  
Since $\mathfrak t_{0}$ is $(\underbrace{\overline{k},\dots,\overline{k}}_{n},M)$-palette tailed $\mathfrak S$-symmetric in $\mathbf A_{i}$, 
performing the replacements described above 
does not change this value.
Thus, all the values we substitute in $\mathfrak t_1^{\mathbf A_{i}}$ are the same, 
and the idempotency of $\mathfrak t_1^{\mathbf A_{i}}$ implies that $\mathfrak t$ is self-contained
$(\overline{k},\dots,\overline{k},\ell)$-palette tailed $\mathfrak S$-symmetric in $\mathbf A_{i}$.

Let us prove that $\mathfrak t$ is  $(\overline{k},\dots,\overline{k},\ell)$-palette tailed $\mathfrak S$-symmetric in $\mathbf A_{i}$ for $i\in I$.
Since the tuple $(\mathbf a_1,\dots,\mathbf a_n,\mathbf a_{n+1})$ is $(\overline{k},\dots,\overline{k},\ell)$-palette,  
$(\mathbf a_1^{j_1},\dots,\mathbf a_n^{j_n})$ generates the same subalgebra of $\mathbf A_{i}$ as $(\mathbf a_1,\dots,\mathbf a_n,\mathbf a_{n+1})$
for any $j_1,\dots,j_n\in[k]$.
Let us fix $q\in[m]$ and $j_1,\dots,j_n\in[k]$ and define 
$\mathfrak h(x) \approx \mathfrak f_{q}(\mathbf a_1^{j_1},\dots,\mathbf a_n^{j_n},x)$.
Let 
$\mathbf B=
\Sg_{\mathfrak h(\mathbf A_{i})}(\{\mathfrak h(\mathbf a_1^{j_1}),\dots,\mathfrak h(\mathbf a_n^{j_n})\})$. 
If the tuple generates $\mathbf A_i$, then property (s)
and Lemma~\ref{LEMSqueezForGenerating} imply that
$B\subsetneq A_i$. Otherwise, this follows immediately
by considering the proper subalgebra generated by the tuple.
Since $\mathbf B$ is a subalgebra of the retract algebra $\mathfrak h(\mathbf A_{i})$ and $\mathcal K$ is closed under retracts, $\mathbf B\in\mathcal K$.
Since $\mathbf B\in \mathcal U\cup \{\mathbf A_{i}\mid i\in [s]\setminus I\}$,
the term $\mathfrak t_0$ is a 
$(\overline{k},\dots,\overline{k},M)$-palette tailed $\mathfrak S$-symmetric  term on $\mathbf B$
satisfying property (c).
Thus, the choice of $q\in[m]$ and $j_1,\dots,j_n\in[k]$ 
determines the function $\mathfrak h$ and the function $\mathfrak h$ determines the algebra $\mathbf B$.
Since $\mathfrak t_0$ is a
$(\overline{k},\dots,\overline{k},M)$-palette tailed $\mathfrak S$-symmetric on each $\mathbf B$,
the value of each $\mathfrak g_{q}^{\mathbf A_{i}}$ does not change if we 
perform the replacement described above with the last $n$ arguments fixed.
By Remark \ref{REMSEquivalentBlocks} (with $\mathbf u$ and $\mathbf u'$ as additional arguments; the values coincide since $\mathbf u$ and $\mathbf u'$ contain the same elements and the last block of $\mathfrak t_0$ is totally symmetric),
this only implies replacing
the corresponding blocks of size $k^{n}$ of $\mathfrak t_1$ by $\mathfrak S$-equivalent ones.

Let us show that the tuple 
we substitute in $\mathfrak t_1^{\mathbf A_{i}}$ is 
$(\overline{k^{n}},\dots,\overline{k^{n}})$-palette. 
Any value $c$ that ever appears in this tuple 
comes from some $\mathfrak g_{q}^{\mathbf A_{i}}(\mathbf a_1, 
\dots,\mathbf a_{n},\mathbf u,\mathbf a_1^{j_1},\dots,\mathbf a_n^{j_n})=c$.
Since conditions (1) and (2) in Lemma \ref{LEMMagicListOfTerms} are equivalent, 
there exists $d\in[m]$ such that 
$\mathfrak g_{d}^{\mathbf A_{i}}(\mathbf a_1, 
\dots,\mathbf a_{n},\mathbf u,\mathbf a_1^{i_1},\dots,\mathbf a_n^{i_n})=
c$
for all $i_1,\dots,i_n\in[k]$.
This implies that 
the $d$-th block of the tuple we substitute into $\mathfrak t_1^{\mathbf A_{i}}$
contains only value $c$, which means that it is palette.

Thus, the tuple we substitute in 
$\mathfrak t_1^{\mathbf A_{i}}$ is 
$(\overline{k^{n}},\dots,\overline{k^{n}})$-palette 
and 
performing the replacements described above
only implies replacing
the corresponding blocks of size $k^{n}$ by $\mathfrak S$-equivalent ones.

If $i\notin J$, then 
$\mathfrak t_1$ is $(\overline{k^{n}},\dots,\overline{k^{n}})$-palette $\mathfrak S$-symmetric in $\mathbf A_{i}$.
Therefore, $\mathfrak t$ is self-contained
$(\overline{k},\dots,\overline{k},\ell)$-palette tailed $\mathfrak S$-symmetric in $\mathbf A_i$.

Assume that $i\in J$
and 
the tuple 
$(\mathbf a_{1},\dots,\mathbf a_{n+1})$ does not generate $\mathbf A_{i}$.
Since $\mathfrak t_1$ is $(\overline{k^{n}},\dots,\overline{k^{n}})$-palette $\mathfrak S$-symmetric in any proper subalgebra of $\mathbf A_{i}$, 
the term $\mathfrak t$ is self-contained
$(\overline{k},\dots,\overline{k},\ell)$-palette tailed $\mathfrak S$-symmetric in $\mathbf A_i$.
Finally, assume that $i\in J$
and the tuple 
$(\mathbf a_{1},\dots,\mathbf a_{n+1})$ generates $\mathbf A_{i}$.
By property 1 of Lemma \ref{LEMPSInsideCenters},
all the elements of $\mathbf u$ form a minimal central subuniverse $B$ of $\mathbf A_{i}$,
and $B\in\mathcal C(\mathbf A_{i})$ since $i\in J$.
The same $B$ is obtained for the tuple $(\mathbf a_{1}',\dots,\mathbf a_{n+1}')$.
Since each $\mathfrak f_{q}$ right-preserves $\mathcal C(\mathbf A_{i})$ in $\mathbf A_{i}$ 
and $\mathfrak t_{0}$ satisfies property (c), 
all the elements we substitute into $\mathfrak t_{1}$ are from $B$.
Since $\mathfrak t_1$ is $(\overline{k^{n}},\dots,\overline{k^{n}})$-palette $\mathfrak S$-symmetric on 
$\mathbf B$, $\mathfrak t$ is self-contained $(\overline{k},\dots,\overline{k},\ell)$-palette tailed $\mathfrak S$-symmetric in $\mathbf A_i$.
\end{proof}

\subsection{Main result}\label{SUBSECTIONMainProof}

Here we combine the results of the previous section and show 
how to build palette $\mathfrak S$-symmetric terms 
for different classes of algebras.

\begin{thm}\label{THMMainContentPreserving}
Suppose
$\mathfrak S$ is a content-preserving admissible symmetry, $k,n\in \mathbb N$, $p$ is a prime,
$\mathcal K\subseteq\mathcal V_{p}$ is a class closed under retracts, quotients, and minimal Taylor reducts, $p>|A|$ for every $\mathbf A\in\mathcal K$,
for all $m,n_0\in\mathbb N$ and all supernilpotent minimal Taylor algebras $\mathbf A_1,\dots,\mathbf A_r\in\mathcal K$ having a common Maltsev term
there exists a term $\mathfrak t_1$ such that
$\mathfrak t_1^{\mathbf A_{i}}$ is
$(\underbrace{\overline{k^{n_0}},\dots,\overline{k^{n_0}}}_{m})$-palette
$\mathfrak S$-symmetric
for every $i\in[r]$.
Then there exists a term $\mathfrak t$ such that
$\mathfrak t^{\mathbf A}$ is
$(\underbrace{\overline{k},\dots,\overline{k}}_{n})$-palette
$\mathfrak S$-symmetric
for every $\mathbf A\in\mathcal K$.
\end{thm}

\begin{proof}
For a finite set $\mathcal X\subseteq\mathcal K$ consider the following statement.
\begin{enumerate}
\item[$\mathbf P(\mathcal X)$:] for all $m,n_0,\ell\in\mathbb N$ the algebras of $\mathcal X$ admit a
$(\underbrace{\overline{k^{n_0}},\dots,\overline{k^{n_0}}}_{m},\ell)$-palette tailed $\mathfrak S$-symmetric term satisfying property (c).
\end{enumerate}

First, let us show that the theorem follows from $\mathbf P(\mathcal X)$.
Since all the algebras in $\mathcal K$ are of size smaller than $p$, we can choose $\mathbf A_1,\dots,\mathbf A_s\in\mathcal K$ such that
every algebra of $\mathcal K$ is isomorphic to some $\mathbf A_{i}$.
By $\mathbf P(\{\mathbf A_1,\dots,\mathbf A_s\})$ for $n_0=1$, $m=n$, and $\ell=k$,
the algebras $\mathbf A_1,\dots,\mathbf A_s$ admit a
$(\underbrace{\overline{k},\dots,\overline{k}}_{n},k)$-palette tailed $\mathfrak S$-symmetric term $\mathfrak f$.
Since $\mathfrak S$ is content-preserving, by Remark \ref{REMRemoveEllBlock} the term
$\mathfrak t(\mathbf x_1,\dots,\mathbf x_n):=\mathfrak f(\mathbf x_1,\dots,\mathbf x_n,\mathbf x_1)$
is $(\underbrace{\overline{k},\dots,\overline{k}}_{n})$-palette $\mathfrak S$-symmetric in $\mathbf A_1,\dots,\mathbf A_s$.
Hence $\mathfrak t^{\mathbf A}$ is
$(\underbrace{\overline{k},\dots,\overline{k}}_{n})$-palette $\mathfrak S$-symmetric for every $\mathbf A\in\mathcal K$.

We prove $\mathbf P(\mathcal X)$ by induction on $\mathcal X$, i.e. we assume that
$\mathbf P(\mathcal Y)$ holds for every finite $\mathcal Y\subseteq\mathcal K$ with $\mathcal Y<\mathcal X$.
By Lemma \ref{LEMWeaKPSImpliesPS} it is sufficient to 
prove a weaker version of $\mathbf P(\mathcal X)$
with a self-contained $(\underbrace{\overline{k^{n_0}},\dots,\overline{k^{n_0}}}_{m},\ell)$-palette tailed $\mathfrak S$-symmetric term satisfying property (c).

Let $\mathcal X=\{\mathbf A_1,\dots,\mathbf A_s\}$.
Together with Remark \ref{REMRemoveEllBlock}
the inductive assumption implies that
every such $\mathcal Y$ admits
$(\underbrace{\overline{k^{n_0}},\dots,\overline{k^{n_0}}}_{m})$-palette
$\mathfrak S$-symmetric terms for all $m,n_0\in\mathbb N$.
Thus, condition (i) of Theorems \ref{THMReductionForPCCongruence}, \ref{THMNotMinimalExampleCongruence}, and \ref{THMNotMinimalExampleTernaryAbs}
holds for $\mathbf A_1,\dots,\mathbf A_s$.
Since $(k^{a})^{n_0}=k^{an_0}$, condition (i) also holds if we replace $k$ by $k^{a}$ for any $a\in\mathbb N$.

Let us fix $m,n_0,\ell\in\mathbb N$ and put $K:=k^{n_0}$.
We need to find a
$(\underbrace{\overline{K},\dots,\overline{K}}_{m},\ell)$-palette tailed $\mathfrak S$-symmetric term
for $\mathbf A_1,\dots,\mathbf A_s$ satisfying property (c).

Since $\mathcal K$ is closed under minimal Taylor reducts, there exists a $p$-ary term $\mathfrak c$
such that $\mathbf A_{i}':=(A_{i}; \mathfrak c^{\mathbf A_{i}})\in\mathcal K$ is a minimal Taylor algebra for every $i\in[s]$.
Since $\mathbf A_{i}'$ has the same domain as $\mathbf A_{i}$,
the inductive assumption holds for $\{\mathbf A_{1}',\dots,\mathbf A_{s}'\}$ as well.
Since $\mathbf A_{i}'$ contains fewer term operations, property (c) only becomes stronger
for $\mathbf A_{1}',\dots,\mathbf A_{s}'$.
Thus, a required term for $\mathbf A_1',\dots,\mathbf A_s'$
is also a required term for $\mathbf A_1,\dots,\mathbf A_s$.
To avoid using prime notation, we henceforth assume that the algebras $\mathbf A_1,\dots,\mathbf A_s$ are minimal Taylor.

Assume that for some $j\in[s]$ there is no
$(\underbrace{\overline{K},\dots,\overline{K}}_{m},\ell)$-palette tuple generating $\mathbf A_{j}$.
Then we replace $\mathbf A_{j}$ by all of its proper subalgebras, which belong to $\mathcal K$ since $\mathcal K$ is closed under retracts,
and find a required term $\mathfrak f$ for the new smaller set of algebras using the inductive assumption.
Every $(\underbrace{\overline{K},\dots,\overline{K}}_{m},\ell)$-palette tuple
$(\mathbf a_1,\dots,\mathbf a_m,\mathbf b)$ of $\mathbf A_{j}$
lies in a proper subalgebra $\mathbf S$ of $\mathbf A_{j}$,
and so does every tuple obtained from it by replacing the blocks by $\mathfrak S$-equivalent ones.
Hence $\mathfrak f^{\mathbf A_{j}}$ is palette tailed $\mathfrak S$-symmetric.
If $C\in\mathcal C(\mathbf A_{j})$ and $\mathbf b\in C^{\ell}$, then $C\cap S<_{\TC}\mathbf S$ by Lemma \ref{LEMCenterIntersectSubalgebra},
and property (c) in $\mathbf S$ gives
$\mathfrak f^{\mathbf A_{j}}(\mathbf a_1,\dots,\mathbf a_m,\mathbf b)\in C\cap S\subseteq C$.
Thus, $\mathfrak f$ is a required term for $\mathbf A_1,\dots,\mathbf A_s$, and
we assume that such a generating tuple exists for every $\mathbf A_{j}$.
Consider three cases.

Case 1. $\{c\}<_{\TC} \mathbf A_{j}$ for every $j\in[s]$ and $c\in A_{j}$.
By Lemma \ref{LEMCenterIntersectSubalgebra},
$\{c\}<_{\TC} \mathbf S$ for any subalgebra $\mathbf S$ of $\mathbf A_{j}$
and $c\in S$.
Apply Lemma \ref{LEMPSInsideCenters} to
$\mathbf A_{1},\dots,\mathbf A_{s}$ and all their subalgebras with $k_1=\dots=k_m=K$ and $\ell$ and 
take any of the terms it gives. 
Denote it by $\mathfrak g$.
Since every minimal central subuniverse of any subalgebra of $\mathbf A_{j}$ has exactly one element, the property 1 of Lemma \ref{LEMPSInsideCenters} 
implies that 
$\mathfrak g^{\mathbf A_{j}}$ is 
$(\underbrace{\overline{K},\dots,\overline{K}}_{m},\ell)$-palette totally symmetric, 
and therefore 
$\mathfrak g^{\mathbf A_{j}}$ is 
$(\underbrace{\overline{K},\dots,\overline{K}}_{m},\ell)$-palette tailed 
$\mathfrak S$-symmetric.
Similarly, Lemma \ref{LEMCenterIntersectSubalgebra},
and property 2 of Lemma \ref{LEMPSInsideCenters} imply that $\mathfrak g$ satisfies property (c), which completes this case.

Case 2. $\mathcal C(\mathbf A_{i})$ is not empty for some $i\in [s]$
but
$\{c\}\not<_{\TC} \mathbf A_{j}$ for some $j\in[s]$ and $c\in A_{j}$.
Consider a family of terms $\mathcal F$ over the variables $x_1,\dots,x_{m+1}$ defined in Corollary \ref{CORCentralTerms} for $\mathbf A_{1},\dots,\mathbf A_{s}$.
By Lemma \ref{LEMCenterImpliesSqueezing}
there exists $\mathfrak t\in \mathcal F$
such that
$\{\mathfrak t^{\mathbf A_j}(c_1,\dots,c_{m},b)\mid b\in A_{j}\}\neq A_{j}$
for a tuple  $(c_1,\dots,c_{m})$ generating $\mathbf A_{j}$.
Then
the algebras $\mathbf A_1, \dots,\mathbf A_{s}$
together with the family of terms $\mathcal F$
satisfy all the conditions of Theorem \ref{THMNotMinimalExampleTernaryAbs}
with $k$ replaced by $K$ and $n$ replaced by $m$.
Then
there exists a self-contained  $(\underbrace{\overline{K},\dots,\overline{K}}_{m},\ell)$-palette tailed $\mathfrak S$-symmetric  term in $\mathbf A_1, \dots,\mathbf A_{s}$ satisfying
property (c), which completes this case.

Case 3. $\mathcal C(\mathbf A_{i})$ is empty for all $i\in [s]$.
Then property (c) is void, and it is sufficient to
find a
$(\underbrace{\overline{K},\dots,\overline{K}}_{m})$-palette $\mathfrak S$-symmetric  term in $\mathbf A_1, \dots,\mathbf A_{s}$
and add $\ell$ dummy variables to it (a term that does not depend on the last block is totally symmetric in it).
If $0_{\mathbf A_{i}}$ is not $\wedge$-irreducible for some $i\in[s]$,
then we replace
$\mathbf A_{i}$ by
$\mathbf A_{i}/\omega_1,\dots, \mathbf A_{i}/\omega_r$,
where $\omega_1\cap\dots\cap \omega_r = 0_{\mathbf A_{i}}$ and $\omega_1,\dots,\omega_r\neq 0_{\mathbf A_{i}}$.
These algebras belong to $\mathcal K$ since $\mathcal K$ is closed under quotients, and the new set of algebras is smaller.
By the inductive assumption, the new set admits a
$(\underbrace{\overline{K},\dots,\overline{K}}_{m})$-palette $\mathfrak S$-symmetric term $\mathfrak f$.
If two tuples give the same value of $\mathfrak f$ in every $\mathbf A_{i}/\omega_{d}$,
then the values of $\mathfrak f^{\mathbf A_{i}}$ are equal modulo $\omega_1\cap\dots\cap \omega_r = 0_{\mathbf A_{i}}$.
Hence $\mathfrak f$ is also a required term for $\mathbf A_1,\dots,\mathbf A_s$.
Thus, we assume that $0_{\mathbf A_{i}}$ is $\wedge$-irreducible for every $i\in[s]$.
Since $\mathcal C(\mathbf A_{j})$ is empty and $\mathbf A_{j}$ is a minimal Taylor algebra, it has no central or binary absorbing subuniverses (by Lemmas \ref{LEMCenterImpliesTernaryAbsorption} and \ref{LEMTernaryAbsorptionInTM}, since $B\absorbseq_{2}\mathbf A_{j}$ implies $B\absorbseq_{3}\mathbf A_{j}$).
By Lemma \ref{LEMUbiquity} we have one of the two subcases:

Subcase 3A. There exists a maximal linear congruence
$\sigma$ on some $\mathbf A_{i}$.
By Lemma \ref{LEMLInearOnTheTopIsEasy}
$\mathbf A_{i}/\sigma \cong \mathbf Z_{q}$ for some prime $q$.
Consider a family of terms $\mathcal F$ defined in Corollary \ref{CORLinearTerms} for the chosen $\sigma$
and apply Theorem \ref{THMNotMinimalExampleCongruence}; its assumption on constant words holds because $\mathfrak S$ is content-preserving. 
Notice that 
in definitions of the theorem, 
we have $I\cup J=[s]$,  
and the only assumption that we still need to check is that $J\neq \varnothing$. 
If $J\neq\varnothing$, then
Theorem \ref{THMNotMinimalExampleCongruence} 
gives the required term, since condition ($\ell$) is void.
If $J=\varnothing$ then Theorem \ref{thm:mainNoLinearSqueezers}
implies that 
$\mathbf A_{1},\dots,\mathbf A_{s}$ are supernilpotent minimal Taylor algebras having a common Maltsev term,
our assumptions give a term $\mathfrak t_1$ such that
$\mathfrak t_1^{\mathbf A_{j}}$ is
$(\underbrace{\overline{K},\dots,\overline{K}}_{m})$-palette
$\mathfrak S$-symmetric for every $j\in[s]$, which completes this subcase.

Subcase 3B. Every maximal congruence on each
$\mathbf A_{i}$ is a PC congruence.
Consider the family of terms $\mathcal T$ defined in Lemma \ref{LEMPCTerms}
for $\mathbf A_1,\dots,\mathbf A_s$ and all their subalgebras.
For every $i\in[s]$ either there exist
    $\mathfrak t\in\mathcal T$ and a tuple
    $(a_1,\dots,a_m)$ generating $\mathbf A_{i}$ such that
    $|\{\mathfrak t^{\mathbf A_{i}}(a_1,\dots,a_m,b)\mid b\in A_{i}\}|<|A_{i}|$,
    or $\mathbf A_{i}$ is a PC algebra.
Let $\mathbf A_{v}$ be a maximal algebra in the set $\{\mathbf A_{1},\dots,\mathbf A_{s}\}$.
If $\mathbf A_{v}$ is a PC algebra, then we apply Theorem \ref{THMReductionForPCCongruence}
(with $\mathbf A_{v}$ as the first algebra, $k$ replaced by $K$, and $n$ replaced by $m$).
Otherwise, choose some maximal congruence $\sigma$ on $\mathbf A_{v}$
and apply Theorem \ref{THMNotMinimalExampleCongruence} to
the family $\mathcal T$ and the congruence $\sigma$
(with the same replacements), because
$v\in J$ and condition ($\ell$) is satisfied.
This completes the proof.
\end{proof}

\begin{cor}\label{CORMainTaylor}
Suppose $\mathbf A_1,\dots,\mathbf A_s$
are finite Taylor algebras of the same signature, 
$k = \max_{i}|A_{i}|$, and $N$ is the product of all primes $p\le k$.
Then 
$\mathbf A_1,\dots,\mathbf A_s$ admit a
$(\underbrace{\overline{n N+1},\dots,\overline{n N+1}}_{m})$-palette 
weakly 
$(\mathbb Z_N,\lfloor k/2\rfloor)$-symmetric
term for all $m,n\in\mathbb N$.
\end{cor}

\begin{proof}
Choose a prime $p>k$.
By Lemma \ref{LemProductOfSmallAlgebrasHasCyclic}, $\mathbf A_1\times\dots\times\mathbf A_s$ has a $p$-ary cyclic term $\mathfrak c$.
Since the algebras are idempotent, $\mathfrak c^{\mathbf A_{i}}$ is an idempotent WNU operation,
and $\mathbf A_{i}':=(A_{i};\mathfrak c^{\mathbf A_{i}})\in\mathcal V_{p}$ for every $i\in[s]$.
Every term operation of $\mathbf A_{i}'$ is a term operation of $\mathbf A_{i}$, so it is sufficient to find the required term for
$\mathbf A_1',\dots,\mathbf A_s'$.

Let $\mathfrak S$ be the weakly $(\mathbb Z_N,\lfloor k/2\rfloor)$-symmetry, which is content-preserving,
and let $\mathcal K$ be the class of all algebras $\mathbf A\in\mathcal V_{p}$ with $|A|\le k$.
By Lemma \ref{LEMVpIsHereditary}, $\mathcal K$ is closed under retracts, quotients, and minimal Taylor reducts.
To apply Theorem \ref{THMMainContentPreserving}
with $nN+1$ instead of $k$ and $m$ instead of $n$
we only need to check the last assumption
for supernilpotent minimal Taylor algebras. 
It follows from Lemma \ref{LEMSupernilpotentSymmetric}
(a $(\mathbb Z_N,\lfloor k/2\rfloor)$-symmetric term is weakly $(\mathbb Z_N,\lfloor k/2\rfloor)$-symmetric, and $(nN+1)^{n_0}\equiv 1\pmod N$)
and the fact that we can always add dummy variables to obtain sufficient number of blocks.%
\end{proof}

We can generalize the above corollary to the non-idempotent case
using the standard construction with cores.
\begin{cor}\label{CORMainTaylorNonidempotent}
Suppose $\mathbf A_1,\dots,\mathbf A_s$
are finite algebras of the same signature
having WNU terms, 
$k = \max_{i}|A_{i}|$, and $N$ is the product of all primes $p\le k$.
Then 
$\mathbf A_1,\dots,\mathbf A_s$ admit a
$(\underbrace{\overline{n N+1},\dots,\overline{n N+1}}_{m})$-palette 
weakly 
$(\mathbb Z_N,\lfloor k/2\rfloor)$-symmetric
term for all $m,n\in\mathbb N$.
\end{cor}
\begin{proof}
Choose a unary term $\mathfrak\rho$ whose image is of minimal
size in every $\mathbf A_i$ and such that
$\mathfrak\rho\circ\mathfrak\rho\approx\mathfrak\rho$.
Such a term can be obtained by composing unary terms of minimal
image for each algebra and taking the $k!$-th power.
Put $B_i=\mathfrak\rho^{\mathbf A_i}(A_i)$.

For every $i\in[s]$ choose a WNU term $\mathfrak w_i$
of $\mathbf A_i$ and put
$\mathfrak g_i:=\mathfrak\rho\circ\mathfrak w_i$ and
$\mathfrak h_i(x):=\mathfrak g_i(x,\dots,x)$.
Since $\mathfrak h_i(B_j)\subseteq B_j$,
the minimality of the image of $\mathfrak\rho$ implies that
$\mathfrak h_i$ is a permutation on every $B_j$.
Hence, the term
$\mathfrak f_i:=\mathfrak h_i^{k!-1}\circ\mathfrak g_i$
is idempotent on every $B_j$ and is a WNU operation on $B_i$.

Thus, the algebras
$\mathbf B_j=(B_j;\mathfrak f_1^{\mathbf A_j}|_{B_j},\dots,
\mathfrak f_s^{\mathbf A_j}|_{B_j})$ are Taylor.
Applying Corollary \ref{CORMainTaylor} to
$\mathbf B_1,\dots,\mathbf B_s$ and composing the obtained palette term
with $\mathfrak\rho$ in every coordinate, we get the required term.
Here we use that $\max_i|B_i|\le k$, and therefore the corresponding
product of primes divides $N$.
\end{proof}

\begin{cor}\label{CORMainConservative}
Suppose $\mathbf A_1,\dots,\mathbf A_s$ are finite conservative Taylor algebras in the same signature. 
Then 
$\mathbf A_1,\dots,\mathbf A_s$ admit a
$(\underbrace{\overline{2n+1},\dots,\overline{2n+1}}_{m})$-palette 
weakly 
$(\mathbb Z_2,1)$-symmetric
term for all $m,n\in\mathbb N$.
\end{cor}

\begin{proof}
Put $k=\max_i |A_i|$, choose a prime $p>k$ and a $p$-ary cyclic term $\mathfrak c$ of $\mathbf A_1\times\dots\times\mathbf A_s$, and put
$\mathbf A_{i}':=(A_{i};\mathfrak c^{\mathbf A_{i}})\in\mathcal V_{p}$.
The algebras $\mathbf A_{i}'$ are conservative.
Let $\mathfrak S$ be the weakly $(\mathbb Z_2,1)$-symmetry
and $\mathcal K$ be the class of all conservative algebras $\mathbf A\in\mathcal V_{p}$ with $|A|\le k$.
The class $\mathcal K$ is closed under minimal Taylor reducts by Lemma \ref{LemFindTMinProduct}, since a reduct of a conservative algebra is conservative.
It is closed under retracts: if $U\subseteq\mathfrak h(A)$, then $U$ is a subuniverse of $\mathbf A$ and $\mathfrak h$ is identical on $U$,
hence $U$ is a subuniverse of $\mathfrak h(\mathbf A)$.
It is closed under quotients, since
$w^{\mathbf A/\sigma}(a_1/\sigma,\dots,a_p/\sigma)=w^{\mathbf A}(a_1,\dots,a_p)/\sigma\in\{a_1/\sigma,\dots,a_p/\sigma\}$.
To apply Theorem \ref{THMMainContentPreserving}
and complete the proof
we just need to check the assumption about supernilpotent algebras. 
Let $\mathbf B_1,\dots,\mathbf B_r\in\mathcal K$ be supernilpotent minimal Taylor algebras having a common Maltsev term.
Each $\mathbf B_{i}$ is nilpotent by Lemma \ref{lem:nilpotentProperties}(1), and every subset of $B_{i}$ is a subuniverse.
By Lemma \ref{lem:nilpotentProperties}(6), $|B_{i}|-1$ divides $|B_{i}|$, hence $|B_{i}|\le 2$.
Thus, all the nontrivial algebras are of size 2 
and isomorphic to $(\mathbb Z_{2},x_1+\dots+x_{p})$.
Hence, they admit 
a $(\mathbb Z_2,1)$-symmetric term of any odd arity.
Adding dummy variables to it we can get a $(\underbrace{\overline{(2n+1)^{n_0}},\dots,\overline{(2n+1)^{n_0}}}_{m'})$-palette weakly $(\mathbb Z_2,1)$-symmetric term
for all $n$ and $m'$.
Theorem \ref{THMMainContentPreserving} completes the proof.
\end{proof}

\begin{cor}\label{CORMainSmallDomain}\cite{mysingletonpaper}
Suppose $\mathbf A_1,\dots,\mathbf A_s$ are  Taylor algebras in the same signature of size at most 7.
Then 
$\mathbf A_1,\dots,\mathbf A_s$ admit  
a $(\underbrace{p^{m},\dots,p^{m}}_{n})$-palette symmetric term
for every prime $p>8$ and $m,n\in\mathbb N$.
\end{cor}
\begin{proof}
Fix a prime $p>8$ and $m,n\in\mathbb N$.
By Lemma \ref{LemProductOfSmallAlgebrasHasCyclic}, $\mathbf A_1\times\dots\times\mathbf A_s$ has a $p$-ary cyclic term $\mathfrak c$.
Since the algebras are idempotent, $\mathfrak c^{\mathbf A_{i}}$ is an idempotent WNU operation,
and $\mathbf A_{i}':=(A_{i};\mathfrak c^{\mathbf A_{i}})\in\mathcal V_{p}$ for every $i\in[s]$.
Every term operation of $\mathbf A_{i}'$ is a term operation of $\mathbf A_{i}$, so it is sufficient to find the required term for
$\mathbf A_1',\dots,\mathbf A_s'$.
Let $\mathfrak S$ be the symmetric symmetry, which is content-preserving, 
and let $\mathcal K$ be the class of all algebras $\mathbf A\in\mathcal V_{p}$ with $|A|\le 7$.
By Lemma \ref{LEMVpIsHereditary}, $\mathcal K$ is closed under retracts, quotients, and minimal Taylor reducts.
We apply Theorem \ref{THMMainContentPreserving} with $p^{m}$ instead of $k$, 
and it remains to check its last assumption.

Let $L= p^{\ell}$ and 
$\mathbf B_1,\dots,\mathbf B_r\in\mathcal K$ be supernilpotent minimal Taylor algebras with a common Maltsev term.
It is sufficient to find an $L$-ary symmetric term $\mathfrak u$
because adding dummy variables to it gives a 
palette symmetric term for any number of blocks of length $L$.

If $0_{\mathbf B_{i}}$ is not $\wedge$-irreducible for some $i$, 
then we replace $\mathbf B_{i}$ by $\mathbf B_{i}/\omega_1,\dots,\mathbf B_{i}/\omega_{t}$, 
where $\omega_1\cap\dots\cap\omega_t=0_{\mathbf B_{i}}$ and $\omega_1,\dots,\omega_t\neq 0_{\mathbf B_{i}}$.
These algebras are in $\mathcal K$, they are supernilpotent (Lemma \ref{lem:nilpotentProperties}(2)) minimal Taylor algebras (Lemma \ref{LEMMainTaylorLemma}), 
and a term that is symmetric in all of them is symmetric in $\mathbf B_{i}$.
Repeating this, we assume that $0_{\mathbf B_{i}}$ is $\wedge$-irreducible for every $i$; also we may assume $|B_i|>1$.
Then $\mathbf B_{i}$ is directly indecomposable, and by Lemma \ref{lem:nilpotentProperties}(4) $|B_{i}|\in\{2,3,4,5,7\}$.

Let us show that each $\mathbf B_{i}$ is isomorphic to $\mathbf Z_{q}$ for a prime $q$ or 
to an algebra from $(\mathbf Z_{2}\boxtimes\mathbf Z_{2})\cap\mathcal V_{p}$.

Since $\mathbf B_{i}$ is nilpotent, there is a central extension $\mathfrak h\colon\mathbf B_{i}\to\mathbf B'$ with a nonzero kernel. 
The kernel contains $0_{\mathbf B_{i}}^{+}$, therefore 
$0_{\mathbf B_{i}}^{+}$ is abelian and its centralizer is $1_{\mathbf B_{i}}$, 
which means that $0_{\mathbf B_{i}}$ is a perfect linear congruence.
By Lemmas \ref{ExistenceOfInjectiveHomomorphismTHM} and \ref{LEMTrivialClassOfPerfectLinearImpliesBA}, 
there exist a prime $q$, an algebra $\mathbf C\in (\mathbf B_{i}/0_{\mathbf B_{i}}^{+}\boxtimes\mathbf Z_{q})\cap\mathcal V_{p}$, 
and an injective homomorphism $\mathbf B_{i}\to\mathbf C$, 
and every equivalence class of $0_{\mathbf B_{i}}^{+}$ has $q$ elements. 
Hence $|B_{i}| = q\cdot|B_{i}/0_{\mathbf B_{i}}^{+}| = |C|$ and $\mathbf B_{i}\cong\mathbf C$.
If $|B_{i}/0_{\mathbf B_{i}}^{+}|=1$, then $\mathbf C\cong\mathbf Z_{q}$.
Otherwise, $|B_{i}|=4$, $q=2$, and $\mathbf B_{i}/0_{\mathbf B_{i}}^{+}$ is a two-element minimal Taylor algebra (Lemma \ref{LEMMainTaylorLemma}) with a Maltsev term.
Its Maltsev term operation is $x+y+z$, hence all its term operations are affine and $w$ is $x_1+\dots+x_p$, 
i.e. $\mathbf B_{i}/0_{\mathbf B_{i}}^{+}\cong\mathbf Z_{2}$.  
Thus $\mathbf C\in (\mathbf Z_{2}\boxtimes\mathbf Z_{2})\cap\mathcal V_{p}$.

Composing the $p$-ary WNU term with itself we 
can derive a WNU of any arity $L = p^\ell$.
By Lemma \ref{LEMXYSymmetricOddArity} applied to $\mathbf B_1\times\dots\times\mathbf B_r$, 
there exists an $L$-ary term $\mathfrak u$ such that 
$\mathfrak u^{\mathbf B_1\times\dots\times\mathbf B_r}$ is XY-symmetric, 
and therefore $\mathfrak u^{\mathbf B_{i}}$ is XY-symmetric for every $i$.
If $\mathbf B_{i}\cong\mathbf Z_{q}$, then $\mathfrak u^{\mathbf B_{i}} = a_1x_1+\dots+a_Lx_L$, 
and XY-symmetry on $\{0,1\}$ implies $a_1=\dots=a_L$, hence $\mathfrak u^{\mathbf B_{i}}$ is symmetric.
If $\mathbf B_{i}\in(\mathbf Z_{2}\boxtimes\mathbf Z_{2})\cap\mathcal V_{p}$, then 
$\mathfrak u^{\mathbf B_{i}}$ is symmetric by Lemma \ref{LEMXYSymmetricIsPSForSmall}.
\end{proof}

\begin{thm}\label{THMMainMaltsevRecursion}
Suppose
$\mathfrak S$ is an  admissible symmetry, $k,n\in \mathbb N$,
for every $n_0\in\mathbb N$ the tuples $(\underbrace{a,\dots,a}_{k^{n_0}})$ and $(\underbrace{b,\dots,b}_{k^{n_0}})$ are $\mathfrak S$-equivalent only if $a=b$,
$k'\in\mathbb N$,
$\mathcal K\subseteq\mathcal V_{k'}$ is a class of Maltsev algebras closed under retracts, quotients, and minimal Taylor reducts, $\max\{|A| \mid A\in \mathcal K\}<\infty$, and
for all $m,n_0\in\mathbb N$ there exists a term $\mathfrak t_1$ 
such that 
$\mathfrak t_1^{\mathbf A}$ is
$(\underbrace{\overline{k^{n_0}},\dots,\overline{k^{n_0}}}_{m})$-palette
$\mathfrak S$-symmetric
for every supernilpotent minimal Taylor algebra $\mathbf A\in\mathcal K$.
Then there exists a term $\mathfrak t$ such that
$\mathfrak t^{\mathbf A}$ is
$(\underbrace{\overline{k},\dots,\overline{k}}_{n})$-palette
$\mathfrak S$-symmetric
for every $\mathbf A\in\mathcal K$.
\end{thm}

\begin{proof}
For a finite set $\mathcal X\subseteq\mathcal K$ consider the following statement.
\begin{enumerate}
\item[$\mathbf P(\mathcal X)$:] for all $m,n_0\in\mathbb N$ the algebras of $\mathcal X$ admit a
$(\underbrace{\overline{k^{n_0}},\dots,\overline{k^{n_0}}}_{m})$-palette $\mathfrak S$-symmetric term.
\end{enumerate}

First, let us show that the theorem follows from $\mathbf P(\mathcal X)$.
Since all the algebras in $\mathcal K$ are of bounded size, we can choose $\mathbf A_1,\dots,\mathbf A_s\in\mathcal K$ such that
every algebra of $\mathcal K$ is isomorphic to some $\mathbf A_{i}$.
By $\mathbf P(\{\mathbf A_1,\dots,\mathbf A_s\})$ 
the algebras $\mathbf A_1,\dots,\mathbf A_s$ admit a
$(\underbrace{\overline{k},\dots,\overline{k}}_{n})$-palette $\mathfrak S$-symmetric term $\mathfrak f$, which is what we need.

We prove $\mathbf P(\mathcal X)$ by induction on $\mathcal X$, i.e. we assume that
$\mathbf P(\mathcal Y)$ holds for every finite $\mathcal Y\subseteq\mathcal K$ with $\mathcal Y<\mathcal X$.
Let $\mathcal X=\{\mathbf A_1,\dots,\mathbf A_s\}$.
Then condition (i) of Theorems \ref{THMReductionForPCCongruence} and \ref{THMNotMinimalExampleCongruence}
holds for $\mathbf A_1,\dots,\mathbf A_s$, also if we replace $k$ by $k^{a}$ for any $a\in\mathbb N$.

Let us fix $m,n_0\in\mathbb N$ and put $K:=k^{n_0}$.
We need to find a
$(\underbrace{\overline{K},\dots,\overline{K}}_{m})$-palette $\mathfrak S$-symmetric term
for $\mathbf A_1,\dots,\mathbf A_s$.
By our assumption on constant words and Remark \ref{REMConstantBlocksSameElements}, two $\mathfrak S$-equivalent
$(\overline{K},\dots,\overline{K})$-palette tuples consist of the same elements.

Since $\mathcal K$ is closed under minimal Taylor reducts, there exists a $k'$-ary term $\mathfrak c$ such that 
$\mathbf A_{i}':=(A_{i};\mathfrak c^{\mathbf A_{i}})\in\mathcal K$ is a minimal Taylor algebra for every $i\in[s]$.
Since $\mathcal K$ is a class of Maltsev algebras, every $\mathbf A_{i}'$ has a Maltsev term.
If $\mathfrak f$ is a required term for $\mathbf A_{1}',\dots,\mathbf A_{s}'$, then 
the term obtained from $\mathfrak f$ by replacing every $w$ by $\mathfrak c$ is a required term for $\mathbf A_{1},\dots,\mathbf A_{s}$.
Since $\{\mathbf A_{1}',\dots,\mathbf A_{s}'\}$ consists of algebras of the same sizes, 
the inductive assumption holds for every $\mathcal Y<\{\mathbf A_{1}',\dots,\mathbf A_{s}'\}$.
Thus, replacing $\mathbf A_{i}$ by $\mathbf A_{i}'$, we assume that 
every $\mathbf A_{i}$ is a minimal Taylor algebra.

Assume that for some $j\in[s]$ there is no
$(\underbrace{\overline{K},\dots,\overline{K}}_{m})$-palette tuple generating $\mathbf A_{j}$.
Then we replace $\mathbf A_{j}$ by all of its proper subalgebras, which belong to $\mathcal K$ since $\mathcal K$ is closed under retracts,
and find a required term $\mathfrak f$ for the new smaller set of algebras using the inductive assumption.
Every palette tuple of $\mathbf A_{j}$, together with all $\mathfrak S$-equivalent palette tuples, lies in a proper subalgebra of $\mathbf A_{j}$.
Hence $\mathfrak f$ is a required term for $\mathbf A_1,\dots,\mathbf A_s$, and
we assume that such a generating tuple exists for every $\mathbf A_{j}$.

If $0_{\mathbf A_{i}}$ is not $\wedge$-irreducible for some $i\in[s]$,
then we replace
$\mathbf A_{i}$ by
$\mathbf A_{i}/\omega_1,\dots, \mathbf A_{i}/\omega_r$,
where $\omega_1\cap\dots\cap \omega_r = 0_{\mathbf A_{i}}$ and $\omega_1,\dots,\omega_r\neq 0_{\mathbf A_{i}}$.
These algebras belong to $\mathcal K$ since $\mathcal K$ is closed under quotients, and the new set of algebras is smaller.
A required term for the new set of algebras is also a required term for $\mathbf A_1,\dots,\mathbf A_s$.
Thus, we assume that $0_{\mathbf A_{i}}$ is $\wedge$-irreducible for every $i\in[s]$.

By Lemma \ref{LEMMTMaltsevNoAbsorption}, a minimal Taylor algebra having a Maltsev term 
has no nontrivial absorbing subuniverses.
Since binary absorbing and central subuniverses are absorbing, 
every $\mathbf A_{j}$ is BA and center free.
Since every maximal congruence is $\wedge$-irreducible, it is either linear or PC, and we have one of the two cases.

Case 1. There exists a maximal linear congruence
$\sigma$ on some $\mathbf A_{i}$.
By Lemma \ref{LEMLInearOnTheTopIsEasy}
$\mathbf A_{i}/\sigma \cong \mathbf Z_{q}$ for some prime $q$.
Consider a family of terms $\mathcal F$ defined in Corollary \ref{CORLinearTerms} for the chosen $\sigma$
and apply Theorem \ref{THMNotMinimalExampleCongruence}. 
The only missing assumption is 
$J\neq\varnothing$.
If $J=\varnothing$, 
Theorem \ref{thm:mainNoLinearSqueezers} implies
that all the algebras are supernilpotent and the condition of this theorem gives a required term.

Case 2. 
Every maximal congruence on each
$\mathbf A_{i}$ is a PC congruence.
Consider the family of terms $\mathcal T$ defined in Lemma \ref{LEMPCTerms}
for $\mathbf A_1,\dots,\mathbf A_s$ and all their subalgebras.
For every $i\in[s]$ either there exist
    $\mathfrak t\in\mathcal T$ and a tuple
    $(a_1,\dots,a_m)$ generating $\mathbf A_{i}$ such that
    $|\{\mathfrak t^{\mathbf A_{i}}(a_1,\dots,a_m,b)\mid b\in A_{i}\}|<|A_{i}|$,
    or $\mathbf A_{i}$ is a PC algebra.
Let $\mathbf A_{v}$ be a maximal algebra in the set $\{\mathbf A_{1},\dots,\mathbf A_{s}\}$.
If $\mathbf A_{v}$ is a PC algebra, then we apply Theorem \ref{THMReductionForPCCongruence}
(with $\mathbf A_{v}$ as the first algebra, $k$ replaced by $K$, and $n$ replaced by $m$).
Otherwise, choose some maximal congruence $\sigma$ on $\mathbf A_{v}$
and apply Theorem \ref{THMNotMinimalExampleCongruence} to
the family $\mathcal T$ and the congruence $\sigma$
(with the same replacements), because
$v\in J$ and condition ($\ell$) is satisfied.
This completes the proof.
\end{proof}

\begin{cor}\label{CORMainMaltsev}
Suppose $\mathbf A_1,\dots,\mathbf A_s$ are finite algebras in the same signature with a common Maltsev term, 
$k = \max_{i}|A_{i}|$, and $N$ is the product of all primes $p\le k$.
Then 
$\mathbf A_1,\dots,\mathbf A_s$ admit a
$(\underbrace{\overline{n N+1},\dots,\overline{n N+1}}_{m})$-palette  
$(\mathbb Z_N,\lfloor k/2\rfloor)$-symmetric
term for all $m,n\in\mathbb N$.
\end{cor}

\begin{proof}
If $k=1$, then any term works, so we assume that $k\ge 2$.
Put $M:=k^{k^{2}}$ and $n_1:=2M!+1$.
By Lemma \ref{LEMGeneralizedMinority} there exists an $n_1$-ary term $\mathfrak w$ such that 
$\mathfrak w^{\mathbf A_{i}}$ is a generalized minority for every $i\in[s]$.
Put $\mathbf A_{i}':=(A_{i};\mathfrak w^{\mathbf A_{i}})$.
Every term operation of $\mathbf A_{i}'$ is a term operation of $\mathbf A_{i}$, so it is sufficient to find the required term for
$\mathbf A_1',\dots,\mathbf A_s'$.
Let $\mathcal K$ be the class of all algebras $(A;w)$ with $|A|\le k$ such that $w$ is an $n_1$-ary generalized minority.
By Lemma \ref{LEMClassOfMinorities}, $\mathcal K\subseteq\mathcal V_{n_1}$ is a class of Maltsev algebras closed under retracts, quotients, and minimal Taylor reducts, 
and $\mathbf A_{1}',\dots,\mathbf A_{s}'\in\mathcal K$.
Moreover, $w(x,z,y,\dots,y)$ is a common Maltsev term of all the algebras in $\mathcal K$.
We apply Theorem \ref{THMMainMaltsevRecursion} to the $(\mathbb Z_N,\lfloor k/2\rfloor)$-symmetry with $nN+1$ instead of $k$ and $m$ instead of $n$.
Its assumption on constant words holds, since $(nN+1)^{n_0}\equiv 1\pmod N$ and $N\ge 2$.
It remains to prove that  
a required term exists for 
supernilpotent algebras in $\mathcal K$, which follows from Lemma \ref{LEMSupernilpotentSymmetric}
and the fact that we can always add dummy variables to obtain sufficient number of blocks.%
\end{proof}

\bibliographystyle{plain}
\bibliography{refs}
\appendix
\section{Appendix}\label{SECTIONAppendix}

\subsection{Vector relaxations}\label{SECTIONVectorRelaxations}

Throughout this subsection we write $\mathbf a\mathbf b$ for the
coordinatewise product $\mathbf a\odot\mathbf b$ of two vectors.

\subsubsection{From $\mathcal Z_p^k$ to vectors}\label{SUBSECTIONLevelToVectors}

As we mentioned in Section~\ref{SUBSECTIONIntroVectorRelaxation},
in the vector relaxation from \cite{TowardUniversal} the conditions
of orthogonality and idempotency are required only for $\mathfrak w$
with one argument. We denote these versions of (o) and (p)
by $(o')$ and $(p')$, respectively. That is, for every
$0\le t\le k-2$ and all vectors $\mathbf z_1,\dots,\mathbf z_t$
of the relaxation we require
\begin{align*}
 \mathfrak w(\mathbf u\mathbf v\mathbf z_1\cdots\mathbf z_t)
 &=0
 &&\text{for all neighbors $\mathbf u,\mathbf v$}, \tag{$o'$}\\
 \mathfrak w(\mathbf u\mathbf u\mathbf z_1\cdots\mathbf z_t)
 &=\mathfrak w(\mathbf u\mathbf z_1\cdots\mathbf z_t)
 &&\text{for every vector $\mathbf u$ of the relaxation}. \tag{$p'$}
\end{align*}

\begin{thm}[{\cite[Theorem~4.4]{TowardUniversal}}]\label{THMAppWeakVectors}
Suppose $\mathcal I$ is an instance of $\CSP(\mathbb A)$, $p$ is a prime
and $k\ge 2$. Then $\mathcal Z_p^k$ accepts $\mathcal I$ if and only if
we can choose vectors satisfying (s), (m), $(o')$, and $(p')$.
\end{thm}

In \cite[Definition~4.1]{TowardUniversal} the vectors corresponding
to all the values of a variable sum to the all-ones vector.
Thus, by multilinearity, we can complete any product to $k$ factors
by multiplying it by this sum as many times as needed.
Here we only require (s), so we impose $(o')$ and $(p')$ for
products of at most $k$ factors. Together with (m), these conditions
suffice for the implication from vectors to weights, as explained after Theorem~\ref{THMIntroVectorRelaxation}.

\begin{lem}\label{LEMAppRepeat}
Let $\mathcal V$ be a family of vectors in $\mathbb Z_p^M$ with
some pairs declared to be neighbors. Suppose $\mathcal V$ satisfies
$(o')$ and $(p')$ for some $k\ge 2$.
Then there exists a matrix $A$ with $M$ columns, every row of which
is a standard unit vector, such that
\begin{enumerate}
\item[(1)] For every $t\ge 1$ and $\mathbf u_1,\dots,\mathbf u_t\in\mathbb Z_p^M$
we have
$
 \mathfrak w((A\mathbf u_1)\cdots(A\mathbf u_t))
 =\mathfrak w(\mathbf u_1\cdots\mathbf u_t)$.
\item[(2)] After multiplying all the vectors of $\mathcal V$ by $A$,
conditions (o) and (p) hold.
\end{enumerate}
\end{lem}

\begin{thm}[Theorem~\ref{THMIntroVectorRelaxation}]\label{THMAppVectors}
Let $p$ be a prime and $k\ge 2$. Then $\mathcal Z_p^k$ accepts an instance $\mathcal I$
if and only if $\mathcal I$ has a $(\mathbb Z_p,k)$-vector relaxation. 
\end{thm}

\begin{proof}
Suppose $\mathcal I$ has a $(\mathbb Z_p,k)$-vector relaxation.
Since (o) and (p) imply $(o')$ and $(p')$, respectively,
$\mathcal Z_p^k$ accepts $\mathcal I$ by Theorem~\ref{THMAppWeakVectors}.

Conversely, suppose $\mathcal Z_p^k$ accepts $\mathcal I$.
By Theorem~\ref{THMAppWeakVectors} we can choose vectors satisfying
(s), (m), $(o')$, and $(p')$. Multiply all these vectors by the
matrix $A$ from Lemma~\ref{LEMAppRepeat}. Condition (s) is preserved
by (1) with $t=1$, and (m) is preserved by linearity.
By (2) the new vectors also satisfy (o) and (p), hence they give
a $(\mathbb Z_p,k)$-vector relaxation of $\mathcal I$.
\end{proof}

\subsubsection{From vectors to words}\label{SUBSECTIONVectorsToWords}

\begin{lem}[Lemma~\ref{LEMIntroRoundingWord}]\label{LEMAppWord}
Suppose $\mathbf v_1,\dots,\mathbf v_s\in\mathbb Z_p^M$ satisfy
(s), (o), and (p) for $k\ge 2$, where $\mathbf v_a$ and $\mathbf v_b$
are neighbors for $a\ne b$. Then there exists a word $\alpha$ over $[s]$
of length $np+1$ for some $n$ such that
\[
 \#_{a_1\dots a_t}(\alpha)\equiv
 \mathfrak w(\mathbf v_{a_1},\dots,\mathbf v_{a_t})\pmod p
\]
for all $1\le t\le k$ and $a_1,\dots,a_t\in[s]$.
\end{lem}

\begin{proof}
Write $\mathbf v_1,\dots,\mathbf v_s$ as the rows of a matrix with
entries in $\{0,\dots,p-1\}$. Replace every entry $r$ in row $a$
by $r$ copies of $a$ and read the matrix column by column, from top
to bottom, skipping zeros, as in Figure~1. Denote the resulting word
by $\alpha$.

Let us first count the occurrences of $abc$ for $a<b<c$ and $k\ge 3$.
Depending on which of the letters $a,b,c$ we take from the same column,
we get
\begin{align*}
\#_{abc}(\alpha)\equiv{}&
\mathfrak w(\mathbf v_a,\mathbf v_b,\mathbf v_c)
+\mathfrak w(\mathbf v_a\mathbf v_b,\mathbf v_c)\\
&+\mathfrak w(\mathbf v_a,\mathbf v_b\mathbf v_c)
+\mathfrak w(\mathbf v_a\mathbf v_b\mathbf v_c)
\pmod p.
\end{align*}
By (o), the last three summands are zero, which is exactly what we need.

Similarly, let us count the occurrences of $aab$ for $a<b$.
If we take both copies of $a$ from column $i$ and $b$ from column
$j>i$, we have $\binom{\mathbf v_a^i}{2}$ ways to choose the two
copies of $a$ and $\mathbf v_b^j$ ways to choose $b$.
Summing over all $i<j$, we get
\[
 \sum_{i<j}\binom{\mathbf v_a^i}{2}\mathbf v_b^j
 \equiv\mathfrak w\Bigl(\binom{\mathbf v_a}{2},\mathbf v_b\Bigr)
 =\frac12\bigl(\mathfrak w(\mathbf v_a\mathbf v_a,\mathbf v_b)
 -\mathfrak w(\mathbf v_a,\mathbf v_b)\bigr)=0\pmod p
\]
for $p>2$ by (p), where we take binomial coefficients coordinatewise.
For $p=2$ we simply have $\binom{\mathbf v_a}{2}=\mathbf 0$.
Thus, by (o) and (p),
\begin{align*}
 \#_{aab}(\alpha)\equiv{}&
 \mathfrak w(\mathbf v_a,\mathbf v_a,\mathbf v_b)
 +\mathfrak w\Bigl(\binom{\mathbf v_a}{2},\mathbf v_b\Bigr)\\
 &+\mathfrak w(\mathbf v_a,\mathbf v_a\mathbf v_b)
 +\mathfrak w\Bigl(\binom{\mathbf v_a}{2}\mathbf v_b\Bigr)
 =\mathfrak w(\mathbf v_a,\mathbf v_a,\mathbf v_b)\pmod p.
\end{align*}

Let us now count the occurrences of $a_1\dots a_t$ for $1\le t\le k$.
As in the examples, we divide $a_1\dots a_t$ into consecutive blocks
according to which letters we take from the same column.
Since we read each column from top to bottom, the letters in
each block must be in nondecreasing order. Otherwise, this division
gives zero.

For each of the remaining divisions we get one summand with
one argument of $\mathfrak w$ for each block. Indeed, if a letter $a$
occurs $r$ times in a block, we can choose these $r$ copies of $a$
in column $j$ in $\binom{\mathbf v_a^j}{r}$ ways. We multiply these
numbers for all distinct letters of the block and sum over all
strictly increasing choices of columns for the blocks.
Thus, in the argument of $\mathfrak w$ corresponding to this block
we get a factor $\binom{\mathbf v_a}{r}$ for each such letter $a$.

Let us show that if $r\ge2$, the whole summand is zero.
For $r\ge p$ this is clear, since each entry of the matrix is less
than $p$. For $2\le r<p$ write
\[
 \binom xr=\frac{x(x-1)\cdots(x-r+1)}{r!}
 =c_1x+c_2x^2+\dots+c_rx^r
 \quad\text{over }\mathbb Z_p.
\]
Thus, the factor $\binom{\mathbf v_a}{r}$ is equal to
\[
 c_1\mathbf v_a+c_2\mathbf v_a\mathbf v_a+\dots+
 c_r\underbrace{\mathbf v_a\cdots\mathbf v_a}_{r}.
\]
Expand all such factors by multilinearity of $\mathfrak w$.
Since $r$ occurrences of a letter give at most $r$ factors,
the total number of factors in each term is at most $t\le k$.
By (p), we can replace all copies of $\mathbf v_a$ in the same
argument by just one copy without changing the value of $\mathfrak w$.
Thus, for any fixed choice of terms from the other factors,
the $r$ terms above give the same value of $\mathfrak w$ with
coefficients whose sum is
\[
 c_1+c_2+\dots+c_r=\binom 1r=0.
\]

If a block contains two different letters and no repetitions,
the corresponding argument contains two neighbors, so we get zero
by (o). Thus, we are left with the division into blocks of length one,
which gives exactly $\mathfrak w(\mathbf v_{a_1},\dots,\mathbf v_{a_t})$.

Finally, by (s) we have $|\alpha|\equiv\sum_a\mathfrak w(\mathbf v_a)
=1\pmod p$.
\end{proof}

\subsubsection{Several primes}\label{SUBSECTIONSeveralPrimes}

\begin{cor}[Corollary~\ref{CORIntroRoundingWordCRT}]\label{CORAppWord}
Let $p_1,\dots,p_r$ be distinct primes and $N=p_1\cdots p_r$.
Suppose that for each $j\in[r]$ the vectors
$\mathbf v_{j,1},\dots,\mathbf v_{j,s}\in\mathbb Z_{p_j}^{M_j}$
satisfy the assumptions of Lemma~\ref{LEMAppWord} for the same $k$.
Then there exists a word $\alpha$ over $[s]$ of length $nN+1$
for some $n$ such that
\[
 \#_{a_1\dots a_t}(\alpha)\equiv
 \mathfrak w(\mathbf v_{j,a_1},\dots,\mathbf v_{j,a_t})\pmod{p_j}
\]
for all $j\in[r]$, $1\le t\le k$ and $a_1,\dots,a_t\in[s]$.
\end{cor}

\begin{proof}
For every $j\in[r]$ let $\alpha_j$ be the word given by
Lemma~\ref{LEMAppWord} and let $q_j$ be the smallest power of $p_j$
greater than $k$.
Notice that we can delete $q_j$ consecutive copies of any word
without changing the numbers of occurrences of subwords of length
at most $k$ modulo $p_j$. Indeed, if an occurrence uses letters
from exactly $t$ of these copies, then each of the $\binom{q_j}t$
choices of the copies gives the same number of such occurrences.
For $1\le t\le k$ this binomial coefficient is divisible by $p_j$,
since $(1+z)^{q_j}=1+z^{q_j}$ over $\mathbb Z_{p_j}$.

By the Chinese remainder theorem we can choose positive integers
$b_1,\dots,b_r$ such that
\[
 b_i\equiv 1\pmod{q_i},\qquad
 b_i\equiv 0\pmod{q_j}\quad\text{for }j\ne i.
\]
Put $\alpha=\alpha_1^{b_1}\dots\alpha_r^{b_r}$.
When counting modulo $p_j$, we can delete all copies of every
$\alpha_i$ with $i\ne j$ and all but one copy of $\alpha_j$.
Thus $\alpha$ has the required subword counts and
$|\alpha|\equiv|\alpha_j|\equiv1\pmod{p_j}$ for every $j$.
\end{proof}

\subsubsection{Rounding the solution}\label{SUBSECTIONAppendixRounding}

Let $N=p_1\cdots p_r$ be a product of distinct primes, let $k\ge1$,
and suppose $\mathcal Z_{p_j}^k$ accepts $\mathcal I$ for every $j$.
For every variable $x$ and every constraint $C=R(x_1,\dots,x_b)$
we will construct words $\alpha_x$ over $D_x$ and $\alpha_C$ over
$D_C$ of the same length $nN+1$ such that
\[
 \alpha_{x_i}\longsim{\mathbb Z_N,k}\alpha_{C,i}\qquad(i\in[b]),
\]
where $\alpha_{C,i}$ is the $i$-th projection of $\alpha_C$.

Suppose first that $k\ge2$. For each $p_j$ take a vector relaxation
given by Theorem~\ref{THMAppVectors}. Apply Corollary~\ref{CORAppWord}
to the vectors of each variable and each constraint separately.
Notice that for a constraint, (s) follows by summing (m) over all
values of one of its variables and using (s) for this variable.

Fix $p_j$ and omit $j$ in the notation for the vectors.
To count the occurrences of $\mathbf a=(a_1,\dots,a_t)$, $t\le k$,
in $\alpha_{C,i}$, we sum the numbers of occurrences in $\alpha_C$
of all words of tuples whose $i$-th projection is $\mathbf a$.
Thus, by multilinearity of $\mathfrak w$ and (m), we get
\begin{align*}
 \#_{\mathbf a}(\alpha_{C,i})
 &=\sum_{\substack{\mathbf t_1,\dots,\mathbf t_t\in D_C\\
                   \mathbf t_1^i=a_1,\dots,\mathbf t_t^i=a_t}}
      \#_{(\mathbf t_1,\dots,\mathbf t_t)}(\alpha_C)\\
 &\equiv\mathfrak w\Bigl(
 \sum_{\mathbf t^i=a_1}\mathbf v_{C,\mathbf t},\dots,
 \sum_{\mathbf t^i=a_t}\mathbf v_{C,\mathbf t}\Bigr)\\
 &=\mathfrak w(\mathbf v_{x_i,a_1},\dots,\mathbf v_{x_i,a_t})
 \equiv\#_{\mathbf a}(\alpha_{x_i})\pmod{p_j}.
\end{align*}
For $k=1$ we simply use the Chinese remainder theorem to choose
the multiplicity of each letter so that it agrees with its weight
modulo every $p_j$.
Then \eqref{eq:AffineSum} and \eqref{eq:AffineProjection} give the
same conclusions. In both cases all lengths are $1$ modulo $N$.

\emph{Making the lengths equal.}
For each $j$ let $q_j$ be the smallest power of $p_j$ greater
than $k$ and put $Q=q_1\cdots q_r$. We can append $Q$ copies of any letter
without changing the counts modulo $N$. If arc consistency has been
established, append $Q$ copies of each remaining value and tuple
to the corresponding word. Then $\alpha_{x_i}$ and $\alpha_{C,i}$
contain exactly the same letters.

Let us show that $|\alpha_{x_i}|\equiv|\alpha_C|\pmod Q$.
If the lengths are different, denote the larger one by $u$
and the smaller one by $v$.
Summing the subword counts of $\alpha_{x_i}$ and $\alpha_{C,i}$
over all words of length $t\le k$, we get
$\binom ut\equiv\binom vt\pmod{p_j}$ for every $j$.
Thus, over $\mathbb Z_{p_j}$,
\[
 (1+z)^u\equiv(1+z)^v\pmod{z^{k+1}},
 \qquad (1+z)^{u-v}\equiv1\pmod{z^{k+1}}.
\]
Write $u-v=p_j^e c$, where $p_j\nmid c$.
Since $(1+z)^{u-v}=(1+z^{p_j^e})^c$, the first nonconstant term
is $cz^{p_j^e}$. Hence $p_j^e>k$, so $q_j$ divides $u-v$ for every $j$.

Thus, within each connected component we can make all the lengths
equal and greater than $1$ by appending groups of $Q$ equal letters.
If we have several components or several instances with resulting
lengths $d_1,\dots,d_u$, put $D=d_1\cdots d_u$ and repeat each word
of length $d_i$ exactly $D/d_i$ times. Then $D\equiv1\pmod N$.
This preserves the required equivalences since we repeat both words
in each comparison equally often. Indeed, to count the occurrences
of a subword in a concatenation, we sum over all ways of splitting
the subword between the two parts.

\begin{proof}[Proof of Theorem~\ref{THMIntroBKZ}]
Take a $(\mathbb Z_N,k)$-symmetric polymorphism $\mathfrak f$ of the
common arity and assign $\mathfrak f(\alpha_x)$ to $x$.
By symmetry and since $\mathfrak f$ is a polymorphism, for every $C$ we get
\begin{equation}\label{eq:AppRound}
 \bigl(\mathfrak f(\alpha_{x_1}),\dots,\mathfrak f(\alpha_{x_b})\bigr)
 =\bigl(\mathfrak f(\alpha_{C,1}),\dots,\mathfrak f(\alpha_{C,b})\bigr)
 \in R.
\end{equation}
Conversely, every solution gives $0/1$ weights for all the relaxations.
\end{proof}

\begin{proof}[Proof of Theorem~\ref{THMIntroWeakZNkRounding}]
First establish arc consistency. Since $\alpha_{x_i}$ and $\alpha_{C,i}$
now contain exactly the same letters, weak $(\mathbb Z_N,k)$-symmetry
suffices for \eqref{eq:AppRound}. Arc consistency preserves every solution,
and an integer solution of $\AIP^k$ gives a solution modulo every $p_j$.
\end{proof}

\subsubsection{Rounding the singleton versions}\label{SUBSECTIONSingletonRounding}

\begin{proof}[Proof of Theorem~\ref{THMIntroZNkSymmetricAIP}]
Suppose the singleton algorithm in (1) or (2) accepts.
Let $D_x$ be the remaining domain
of each original variable $x\in X$ and put
$P=\{(x,a)\mid x\in X,\ a\in D_x\}$.
For every $\rho=(y,b)\in P$ consider the singleton test in which
we fix $y$ to $b$. In case (2) we also establish arc consistency
in this copy of the instance. Since $b$ was not removed,
$\mathcal Z_{p_j}^k$ accepts the resulting instance for every $j$.
This also holds if we use $\AIP^k$, since we can reduce an integer
solution modulo each $p_j$.

Construct the words $\alpha_x^\rho,\alpha_C^\rho$ as in
Section~\ref{SUBSECTIONAppendixRounding}, with the same length $mN+1$
for all copies. In case (2) include all remaining values and tuples of
each copy. In a fixed order of $P$ put
\[
 \alpha_x=(\alpha_x^\rho)_{\rho\in P},\qquad
 \alpha_C=(\alpha_C^\rho)_{\rho\in P}.
\]
For $C=R(x_1,\dots,x_b)$ both $\alpha_{x_i}$ and the $i$-th projection
$\alpha_{C,i}$ of $\alpha_C$ are palette tuples. Indeed, all their
letters belong to $D_{x_i}$ and for each $a\in D_{x_i}$ the block
indexed by $(x_i,a)$ is filled with $a$ in both tuples.
Indeed, in this copy we fixed $x_i$ to $a$, so every remaining
tuple of $C$ has $a$ in its $i$-th coordinate.

Corresponding blocks are $(\mathbb Z_N,k)$-equivalent and in case (2)
contain the same letters. Hence the palette polymorphism $\mathfrak f$
with $|P|$ blocks of length $mN+1$ gives \eqref{eq:AppRound}.
Conversely, fixing a variable to its value in a solution preserves
this solution, so no such value is ever removed.
\end{proof}

\subsubsection{The cohomological algorithm}\label{SUBSECTIONCohomological}

We use the description of the $k$-th level from
\cite[Definition~3.1]{TowardUniversal}. Its variables are $k$-tuples
$\mathbf y=(y_1,\dots,y_k)$ of variables of the label cover instance,
with repetitions allowed and domains $D_{y_1}\times\dots\times D_{y_k}$.
The constraints $\mathbf u=\pi(\mathbf v)$ are obtained by applying
a label cover projection or the identity independently in each
coordinate, or by selecting $k$ coordinates in any order with repetitions.
Writing $\lambda_{\mathbf y}(\mathbf b)$ for the weight of the
value $\mathbf b$ of $\mathbf y$, we require
\begin{align}
 \sum_{\mathbf b}\lambda_{\mathbf y}(\mathbf b)&=1,\label{eq:AppSum}\\
 \sum_{\pi(\mathbf b)=\mathbf d}\lambda_{\mathbf v}(\mathbf b)
 &=\lambda_{\mathbf u}(\mathbf d).\label{eq:AppMap}
\end{align}

Given the weights from Section~\ref{SECTIONAlgorithms}, put
\[
 \lambda_{\mathbf y}(\mathbf b)=
 \lambda(\{(y_1,b_1),\dots,(y_k,b_k)\}).
\]
Summing out unused coordinates by \eqref{eq:AffineSum} and applying
\eqref{eq:AffineProjection} one coordinate at a time gives the above
equations. Conversely, repeat any pair of a nonempty partial assignment
to obtain $k$ pairs. By \eqref{eq:AppMap} the weight is independent
of the order and repetitions, and inconsistent tuples have weight zero
by the map copying one occurrence of a variable to all its occurrences.
Dropping a coordinate and repeating another gives \eqref{eq:AffineSum},
and projecting in one coordinate gives \eqref{eq:AffineProjection}.
For the empty assignment use \eqref{eq:AppSum}.

\begin{proof}[Proof of Lemma~1.2]
Suppose $\Singl\AIP$ accepts the $(k+1)$-th level.
Denote the remaining domains by $E_{\mathbf y}$.
For every constraint $\mathbf u=\pi(\mathbf v)$ we have
\begin{equation}\label{eq:AppDomains}
 E_{\mathbf u}=\pi(E_{\mathbf v}).
\end{equation}
Indeed, fixing either variable to an unsupported value makes the
constraint empty, so $\AIP$ rejects.

Write $y^s$ for $s$ copies of $y$. By \eqref{eq:AppDomains}, repeating
one coordinate $k+1$ times gives
$E_{y^{k+1}}=\{b^{k+1}\mid b\in D_y\}$ for some nonempty $D_y$.
Fix an original variable $x$ and $a\in D_x$. For every variable or
constraint $y$ of the original instance put
\[
 D_y^{x,a}=\{b\mid(a,b^k)\in E_{(x,y^k)}\}.
\]
The map keeping the first coordinate and repeating the second one
$k$ times maps $E_{(x,y^k)}$ onto itself. Thus the last $k$ entries
of every tuple in this set are equal. Repeating the first or the second
coordinate $k+1$ times gives $\varnothing\ne D_y^{x,a}\subseteq D_y$, and
$D_x^{x,a}=\{a\}$.

For $C=R(x_1,\dots,x_r)$ apply \eqref{eq:AppDomains} to the map
from $(x,C^k)$ to $(x,x_j^k)$ projecting each copy of $C$ onto
its $j$-th coordinate. We get
\[
 D_{x_j}^{x,a}=\{\mathbf t^j\mid\mathbf t\in D_C^{x,a}\}.
\]
If $x_i=x_j$, applying the $i$-th and $j$-th projections to different
copies of $C$ in $C^{k+1}$ gives $\mathbf t^i=\mathbf t^j$ as well.
Thus arc consistency preserves these sets after fixing $x$ to $a$.

Take an integer solution $\lambda$ of the successful singleton test
fixing $x^{k+1}$ to $a^{k+1}$ and extend it by zeros to removed values.
For every $k$-tuple $\mathbf y$ put
\[
 \mu_{\mathbf y}(\mathbf b)=\lambda_{(x,\mathbf y)}(a,\mathbf b).
\]
For $c\ne a$ the tuple $(c,\mathbf b)$ has no support in the
constraint given by $(c,\mathbf b)\mapsto c^{k+1}$. Its marginal
equation therefore gives $\lambda_{(x,\mathbf y)}(c,\mathbf b)=0$.
Hence the weights of $\mu_{\mathbf y}$ sum to $1$.

If $\mu_{\mathbf y}(\mathbf b)\ne0$, then
$(a,\mathbf b)\in E_{(x,\mathbf y)}$. Keeping the first coordinate
and repeating coordinate $i+1$ gives $(a,b_i^k)\in E_{(x,y_i^k)}$
by \eqref{eq:AppDomains}, so $b_i\in D_{y_i}^{x,a}$.
For every map $\pi$ at level $k$, equation~\eqref{eq:AppMap} for
$(c,\mathbf b)\mapsto(c,\pi(\mathbf b))$ at level $k+1$, evaluated
at $(a,\mathbf d)$, gives exactly \eqref{eq:AppMap} for $\mu$.

Thus, as long as the current domains of the original variables
contain the corresponding sets $D_y$,
the test for $x=a$ succeeds. Arc consistency preserves the sets
$D_y^{x,a}$ and we can extend $\mu$ by zeros to larger domains.
Hence $\Singl(\ArcCons+\AIP^k)$ never removes any value from
any $D_x$ and accepts.
\end{proof}

\subsection{Repeating coordinates}\label{SUBSECTIONRepeatingCoordinates}

We prove Lemma~\ref{LEMAppRepeat}.

\subsubsection{Writing the matrix as a word}

For each row of $A$ write the position of its unique $1$.
Reading these positions from top to bottom we obtain a word.
For instance, the mapping
$(u^1,u^2,u^3)\mapsto(u^2,u^1,u^2,u^3,u^2)$
is given by $21232$.
For a word $\alpha$ over $[M]$ put
\[
 A_\alpha\mathbf u=(\mathbf u^{\alpha^1},\dots,
                         \mathbf u^{\alpha^{|\alpha|}})^{\mathsf T},
 \qquad
 \mathfrak w_\alpha(\mathbf u_1,\dots,\mathbf u_d)
 =\mathfrak w(A_\alpha\mathbf u_1,\dots,A_\alpha\mathbf u_d).
\]
For the standard unit vectors we have
\[
 \mathfrak w_\alpha(\mathbf e_{i_1},\dots,\mathbf e_{i_d})
 =\#_{(i_1,\dots,i_d)}(\alpha)\pmod p.
\]
Indeed, a summand is $1$ precisely when the chosen positions form
an occurrence of $(i_1,\dots,i_d)$ in $\alpha$.
Since $\mathfrak w_\alpha$ is multilinear, its values on $d$ arguments
are determined by the numbers of scattered subwords of length $d$.
We want to change these numbers without changing the numbers for shorter words.

For example, if we keep the numbers of $a$'s and $b$'s, where $a\ne b$,
then adding $c$ to $\#_{ab}$ means adding $-c$ to $\#_{ba}$, since
$\#_a\#_b=\#_{ab}+\#_{ba}$.
Let us describe the corresponding condition for arbitrary $d$.

\subsubsection{Changing the counts of subwords of a given length}

A \emph{shuffle} of two words is obtained by merging them so that
the order of the letters of each word is preserved. We count each
way of merging separately. For instance, the shuffles of $ab$ and $a$
are $aab$, $aab$, and $aba$.
We say that a family of numbers $c_{\mathbf u}$ indexed by the words
of length $d$ satisfies the \emph{shuffle equalities} if for every two
nonempty words of total length $d$ the sum of $c_{\mathbf u}$ over
all their shuffles $\mathbf u$ is zero. For example, we require
$2c_{aab}+c_{aba}=0$.

For a word $\alpha$ over $[s]$ put
\[
 M(\alpha)=(1+X_{\alpha^1})\cdots(1+X_{\alpha^{|\alpha|}}),
\]
where $X_1,\dots,X_s$ are noncommuting variables.
We write $X_{\mathbf u}=X_{u^1}\cdots X_{u^d}$ for
$\mathbf u=(u^1,\dots,u^d)$. Choosing the factors from which we take
a variable gives
\[
 M(\alpha)=1+\sum_{d=1}^{|\alpha|}\sum_{|\mathbf u|=d}
                  \#_{\mathbf u}(\alpha)X_{\mathbf u},
 \qquad M(\alpha\beta)=M(\alpha)M(\beta).
\]
Whenever we count subwords of length at most $k$, we omit monomials
of degree greater than $k$ after each multiplication.

We will use the following fact about Lie polynomials
(see \cite{ReutenauerFreeLieAlgebras}). We include a proof since
we need both the version modulo $p$ and the version over the integers.

\begin{lem}\label{LEMAppShuffle}
Suppose $P=\sum_{|\mathbf u|=d}c_{\mathbf u}X_{\mathbf u}$, where $d\ge 1$
and the coefficients satisfy the shuffle equalities.
\begin{enumerate}
\item[(1)] Over $\mathbb Z$, $P$ is an integer linear combination
of expressions obtained from the variables by taking commutators
$[U,V]=UV-VU$.
\item[(2)] Over $\mathbb Z_p$, $P$ is a linear combination of expressions
obtained from the variables by taking commutators and $p$-th powers.
\end{enumerate}
In both cases all the expressions can be chosen to have degree $d$.
\end{lem}

\begin{proof}
Let us take two copies of the alphabet, allowing letters from
different copies to commute. We write $U\otimes V$ for the product of
$U$ in the first copy and $V$ in the second one. In particular, $1$
stands for the empty word. Denote by $\Delta P$ the polynomial obtained
from $P$ by replacing each $X_i$ by $X_i\otimes1+1\otimes X_i$.
The coefficient of $U\otimes V$ is the sum of the coefficients of
all shuffles of $U$ and $V$. Thus, the shuffle equalities mean that
\begin{equation}\label{eq:AppPrimitive}
 \Delta P=P\otimes1+1\otimes P.
\end{equation}
Notice that if $U$ and $V$ satisfy \eqref{eq:AppPrimitive}, then so
does $[U,V]$, since the terms involving both copies cancel.

We proceed by induction on $d$ and, for a fixed $d$, on the number
of variables. For $d=1$ the claim is obvious.
Choose one variable $X$. For every other variable $Y$ put
$Y_0=Y$, $Y_{i+1}=[X,Y_i]$. In particular, every $Y_i$ satisfies
\eqref{eq:AppPrimitive}.
Let us show that the products
\begin{equation}\label{eq:AppProducts}
 (Y^{(1)})_{i_1}\cdots(Y^{(t)})_{i_t}X^j,
 \qquad t,j,i_1,\dots,i_t\ge 0,
\end{equation}
form a basis. Here the $Y^{(\ell)}$ are variables other than $X$
and need not be distinct. Order the variables so that $X$ is the
largest one. The lexicographically largest monomial of
\eqref{eq:AppProducts} is
$X^{i_1}Y^{(1)}\cdots X^{i_t}Y^{(t)}X^j$, with coefficient $1$.
Every monomial occurs exactly once as such a largest monomial, since
we just count the $X$'s before each of the other letters and at the end.
Thus, in each degree the change of basis is triangular with ones
on the diagonal, also over $\mathbb Z$.

Write $P=\sum_{j=0}^d P_jX^j$ in this basis, where the $P_j$ are
polynomials in the $Y_i$'s. For $0<j<d$ collect the terms of $\Delta P$
having precisely $X^j$ in the second copy. By \eqref{eq:AppPrimitive}
their coefficient in the first copy is
\[
 \sum_{b=j}^d\binom bj P_bX^{b-j}=0.
\]
Indeed, every $Y_i$ has to go into the first copy since it contains
a letter different from $X$. Of the remaining $b$ letters $X$ we choose
$j$ for the second copy. In the basis \eqref{eq:AppProducts} only $P_j$
has no final factor $X$. Hence $P_j=0$.

If the coefficient $P_d$ of $X^d$ is nonzero, then all the intermediate
binomial coefficients $\binom dj$ vanish in the coefficient ring.
Over $\mathbb Z$ this is impossible. Over $\mathbb Z_p$ write
$d=p^a b$ with $p\nmid b$. Since $(1+z)^d=(1+z^{p^a})^b$ has a nonzero
coefficient at $z^{p^a}$, we have $b=1$. Thus $X^d$ is obtained by
taking $p$-th powers.

It remains to consider $P_0$. By \eqref{eq:AppProducts}, distinct
products of the $Y_i$'s are linearly independent. Thus we can regard
the $Y_i$'s as new variables. Since each of them satisfies
\eqref{eq:AppPrimitive}, the same equality holds for $P_0$ written in
the new variables. Group the monomials by their degree in these variables.
Each part separately satisfies \eqref{eq:AppPrimitive}, since $\Delta$
preserves the total degree in the two copies.
For parts of degree less than $d$ we use induction on the degree.
In degree $d$ only $Y_0$'s occur, so we use induction on the number of
variables. Substitute back the expressions for the $Y_i$'s and keep
the terms of original degree $d$.
\end{proof}

\begin{lem}\label{LEMAppCorrection}
Suppose $1\le d\le k$ and the numbers $c_{\mathbf u}\in\mathbb Z_p$,
$|\mathbf u|=d$, satisfy the shuffle equalities.
Then there exists a word $\beta$ over the same alphabet such that
\[
 \#_{\mathbf u}(\beta)\equiv
 \begin{cases}
  0 &\text{if }1\le|\mathbf u|<d,\\
  c_{\mathbf u}&\text{if }|\mathbf u|=d
 \end{cases}
 \pmod p.
\]
\end{lem}

\begin{proof}
Let us construct $\beta$ such that $M(\beta)$ agrees with
$1+\sum_{|\mathbf u|=d}c_{\mathbf u}X_{\mathbf u}$ through degree $d$.
We work modulo $p$. For a power $q$ of $p$ greater than $k$ and
$M(\alpha)=1+H$ we have, through degree $k$,
\begin{equation}\label{eq:AppPower}
 M(\alpha^q)=(1+H)^q=1+H^q=1.
\end{equation}
Here $\alpha^q$ means $q$ consecutive copies of $\alpha$.
Thus $M(\alpha^{q-1})=M(\alpha)^{-1}$.

By Lemma~\ref{LEMAppShuffle}(2) it suffices to explain how to realize
a variable, a commutator, and a $p$-th power.
A one-letter word $i$ gives $1+X_i$.
Suppose $M(\alpha)$ agrees with $1+U$ through degree $a$ and
$M(\gamma)$ agrees with $1+V$ through degree $b$, where $U,V$ are
homogeneous of degrees $a,b$, respectively.
Then $\alpha\gamma\alpha^{q-1}\gamma^{q-1}$ gives $1+[U,V]$
through degree $a+b$. Indeed, putting $G=M(\alpha)$ and $H=M(\gamma)$,
we get
\[
 GHG^{-1}H^{-1}-1=(GH-HG)G^{-1}H^{-1},
\]
and the first possible nonzero part of $GH-HG$ is $UV-VU$ in degree
$a+b$. Similarly, $\alpha^p$ gives $1+U^p$ through degree $pa$.
Finally, concatenating words with zero coefficients in degrees
$1,\dots,d-1$ adds their coefficients in degree $d$. Thus, we can
realize a linear combination by taking the required number of copies
of each word.
\end{proof}

\subsubsection{Choosing the matrix}

\begin{proof}[Proof of Lemma~\ref{LEMAppRepeat}]
Let $V$ be the linear span of $\mathcal V$.
To treat (o) and (p) in the same way, move the right-hand side
of (p) to the left and let $W$ be the linear span of the vectors
\[
 \mathbf u\odot\mathbf v\quad\text{for neighbors }\mathbf u,\mathbf v,
 \qquad
 \mathbf u\odot\mathbf u-\mathbf u\quad\text{for }\mathbf u\in\mathcal V.
\]
Each of these expressions accounts for two of the $k$ factors.
Thus, putting $\ell=k-1$, by our assumption and linearity we have
\begin{equation}\label{eq:AppLinear}
 \mathfrak w(\mathbf z\odot\mathbf v_1\odot\dots\odot\mathbf v_t)=0
 \quad\text{for }\mathbf z\in W,\quad
 \mathbf v_1,\dots,\mathbf v_t\in V,\quad 0\le t<\ell.
\end{equation}
We want the equality to hold after we distribute these $t+1$ vectors
among several arguments in any order and apply $A$ to each argument.
For example, for $t=2$ we want, among other equalities,
\[
 \mathfrak w(A\mathbf v_1,A(\mathbf z\odot\mathbf v_2))
 =\mathfrak w(A\mathbf v_2,A\mathbf z,A\mathbf v_1)=0.
\]

For $1\le i\le\ell$ let $V_i$ be the linear span of the products
of at least one and at most $i$ vectors from $V$, and let $W_i$
be the linear span of the products of one vector from $W$ and
at most $i-1$ vectors from $V$. Thus $V_1=V$ and $W_1=W$.
Put $V_0=W_0=\{0\}$. Notice that
\[
 V_i\odot V_j\subseteq V_{i+j},\qquad
 W_i\odot V_j\subseteq W_{i+j}\qquad(i+j\le\ell).
\]
We will construct a word $\alpha$ over $[M]$ such that
\begin{equation}\label{eq:AppZero}
 \mathfrak w_\alpha(\mathbf u_1,\dots,\mathbf u_d)=0
\end{equation}
whenever for some $t\in[d]$ and positive integers $i_1,\dots,i_d$ we have
\begin{equation}\label{eq:AppAdmissible}
 \mathbf u_t\in W_{i_t},\qquad
 \mathbf u_j\in V_{i_j}\quad(j\ne t),\qquad i_1+\dots+i_d\le\ell.
\end{equation}
Indeed, the argument containing $\mathbf z$ belongs to $W_{i_t}$,
and $i_1,\dots,i_d$ bound the numbers of vectors in the respective
products, counting $\mathbf z$ once.
Start with $\alpha=12\cdots M$. For $d=1$ we already have
\eqref{eq:AppZero} by \eqref{eq:AppLinear}.
Assume that we have obtained all the equalities for fewer than
$d$ arguments, where $2\le d\le\ell$. We will append a word to $\alpha$
to obtain them for $d$ arguments as well.

\emph{Which values do we want to change?}
Let us choose a basis of $\mathbb Z_p^M$ such that each $V_i$ and
each $W_i$ is spanned by a subset of this basis.
For completeness, put $V_{\ell+1}=W_{\ell+1}=\mathbb Z_p^M$.
For every $i,j\in[\ell+1]$ choose a basis of a complement of
\[
 (V_{i-1}\cap W_j)+(V_i\cap W_{j-1})
 \quad\text{in }V_i\cap W_j.
\]
The union of the chosen bases for indices at most $i,j$, respectively,
is a basis of $V_i\cap W_j$. Indeed, by induction on $i+j$ the two
summands have bases whose common part is a basis of their intersection
$V_{i-1}\cap W_{j-1}$. We only need to add the basis of the complement.
Taking $i=j=\ell+1$ gives the required basis.

On $d$-tuples of these basis vectors put
\[
 \mathfrak f(\mathbf u_1,\dots,\mathbf u_d)=
 \begin{cases}
 -\mathfrak w_\alpha(\mathbf u_1,\dots,\mathbf u_d)
                  &\text{if \eqref{eq:AppAdmissible} holds},\\
 0                &\text{otherwise},
 \end{cases}
\]
and extend $\mathfrak f$ by multilinearity.
By our choice of the basis, if arbitrary vectors satisfy
\eqref{eq:AppAdmissible}, then expanding them in the basis gives
only tuples satisfying the same condition. Hence the first equality
still holds for them.

\emph{Why do the corrections satisfy the shuffle equalities?}
Take two nonempty lists of basis vectors of total length $d$.
Either all their shuffles satisfy \eqref{eq:AppAdmissible} or none
of them does, since the order of the vectors does not matter in
\eqref{eq:AppAdmissible}. In the latter case all the corrections are zero.
In the former case mark the occurrence of $\mathbf u_t\in W_{i_t}$.
The list containing this occurrence has fewer than $d$ arguments,
so the value of $\mathfrak w_\alpha$ on this list is zero by induction.

Now multiply the values of $\mathfrak w_\alpha$ on the two lists.
For instance,
\begin{align*}
 \mathfrak w_\alpha(\mathbf u,\mathbf v)\mathfrak w_\alpha(\mathbf z)
 &=\mathfrak w_\alpha(\mathbf u,\mathbf v,\mathbf z)
   +\mathfrak w_\alpha(\mathbf u,\mathbf z,\mathbf v)
   +\mathfrak w_\alpha(\mathbf z,\mathbf u,\mathbf v)\\
 &\quad+\mathfrak w_\alpha(\mathbf u\odot\mathbf z,\mathbf v)
   +\mathfrak w_\alpha(\mathbf u,\mathbf v\odot\mathbf z).
\end{align*}
Indeed, in the product we choose two increasing sequences of positions.
If they are disjoint we obtain a shuffle. If they share a position,
the two corresponding vectors are multiplied coordinatewise.
Every summand obtained in the second way has fewer than $d$ arguments
and still satisfies \eqref{eq:AppAdmissible}. When two arguments are
multiplied we add their indices $i_j$, and if one of them was marked,
we mark the product. By induction all these summands vanish.
The product on the left is zero as well. Thus the sum of
$\mathfrak w_\alpha$, and hence of $\mathfrak f$, over all the shuffles
is zero. By multilinearity this holds for arbitrary vectors.

\emph{How do we change the coordinates?}
Return to the standard unit vectors $\mathbf e_1,\dots,\mathbf e_M$.
Apply Lemma~\ref{LEMAppCorrection} with
\[
 c_{(j_1,\dots,j_d)}=\mathfrak f(\mathbf e_{j_1},\dots,\mathbf e_{j_d}).
\]
For the resulting word $\beta$, the function $\mathfrak w_\beta$
on $d$ arguments agrees with $\mathfrak f$ on all tuples of unit
vectors, hence everywhere. Similarly, $\mathfrak w_\beta$ is zero
on $1,\dots,d-1$ arguments.
An increasing sequence of positions in $\alpha\beta$ first uses some
positions in $\alpha$ and then some positions in $\beta$.
If it uses between $1$ and $d-1$ positions in $\beta$, the corresponding
sum is zero. Thus on $d$ arguments
\[
 \mathfrak w_{\alpha\beta}=\mathfrak w_\alpha+\mathfrak f,
\]
and on fewer arguments the values do not change.
This proves \eqref{eq:AppZero} for $d$ arguments and completes the
induction.

Take $A=A_\alpha$ for the final word. Since each row of $A$ selects
one coordinate and the value of $\mathfrak w$ on one argument never
changed, for every $t\ge 1$ we have
\[
 \mathfrak w(A\mathbf u_1\odot\dots\odot A\mathbf u_t)
 =\mathfrak w\bigl(A(\mathbf u_1\odot\dots\odot\mathbf u_t)\bigr)
 =\mathfrak w(\mathbf u_1\odot\dots\odot\mathbf u_t).
\]
This proves (1). Taking $\mathbf z=\mathbf u\odot\mathbf v$ in
the marked argument gives (o), and taking
$\mathbf z=\mathbf u\odot\mathbf u-\mathbf u$ gives (p).
Thus (2) holds as well.
\end{proof}

\subsection{Lower bound on the level}\label{SUBSECTIONLowerBoundSL}

Let us explain the idea of the example. We want to have an automorphism
$\sigma$ interchanging two elements $x,y$ and fixing an element $o$.
Suppose $\mathbf c$ is a word in $x,y,o$ such that
$\#_{\mathbf s}(\mathbf c)=\#_{\mathbf s}(\sigma(\mathbf c))$
for every word $\mathbf s$ of length at most $k$. Then for every
$(\mathbb Z_N,k)$-symmetric term operation $\mathfrak t$ of the
corresponding arity we have
\[
 \mathfrak t(\mathbf c)=\mathfrak t(\sigma(\mathbf c))
                     =\sigma(\mathfrak t(\mathbf c)).
\]
Thus the result has to be a fixed point of $\sigma$.
We will construct the algebra so that this gives a linear equation
on the coefficients of $\mathfrak t$. By placing the letters $x,y$
in different positions we will get a contradiction.

\subsubsection{The algebra}

\begin{definition}
Let $h\ge 2$ and $L=2^h$. The domain of $\mathbf B_h$ is
$\mathbb Z_L\times\mathbb Z_2^h$. We write its elements as $(u,\mathbf a)$
with $\mathbf a=(\mathbf a^0,\dots,\mathbf a^{h-1})$.
For $u\in\mathbb Z_L$ let $\nu(u)$ be the maximal $j\le h$ such that
$2^j$ divides $u$ (so $\nu(0)=h$). For $u\ne 0$ let $\mathbf g(u)$ be
the vector with $1$ in position $\nu(u)$ and $0$ elsewhere, and put
$\mathbf g(0)=\mathbf 0$.

The first component of our Maltsev operation will be $u_1-u_2+u_3$.
In the second component we add the three vectors and make a correction
so that adding $\mathbf g(u)$ to the second component of $(u,\mathbf a)$ gives an
automorphism. More precisely, for $x_i=(u_i,\mathbf a_i)$, $i=1,2,3$, put
\begin{align*}
 u&=u_1-u_2+u_3,\qquad e=\min(\nu(u_1),\nu(u_2),\nu(u_3)),\\
 \boldsymbol\delta&=\mathbf g(u)+\mathbf g(u_1)+\mathbf g(u_2)+\mathbf g(u_3),\\
 \mathfrak m(x_1,x_2,x_3)&=
 (u,\mathbf a_1+\mathbf a_2+\mathbf a_3+\eta\boldsymbol\delta),
\end{align*}
where $\eta=\mathbf a_i^e$ for the minimal $i$ with $\nu(u_i)=e$
if $e<h$, and $\eta=0$ if $e=h$.
Let $\mathbf B_h=(\mathbb Z_L\times\mathbb Z_2^h,\mathfrak m)$,
$\pi(u,\mathbf a)=u$, and $\sigma(u,\mathbf a)=(u,\mathbf a+\mathbf g(u))$.
\end{definition}

\begin{lem}\label{LEMExampleProperties}
The algebra $\mathbf B_h$ has the following properties.
\begin{itemize}
\item[(1)] $\mathfrak m$ is a Maltsev operation.
\item[(2)] $\sigma$ is an automorphism of $\mathbf B_h$ whose fixed
points are exactly the elements $(0,\mathbf a)$.
\item[(3)] For every $r$-ary term operation $\mathfrak t$ of $\mathbf B_h$
there are $\lambda_1,\dots,\lambda_r\in\mathbb Z_L$ with
$\lambda_1+\dots+\lambda_r=1$ such that
\[
 \pi(\mathfrak t(x_1,\dots,x_r))=\lambda_1\pi(x_1)+\dots+\lambda_r\pi(x_r).
\]
\item[(4)] $\mathbf B_h$ is $(h+1)$-nilpotent and supernilpotent.
\end{itemize}
\end{lem}

\begin{proof}
(1) If $x_1=x_2$ or $x_2=x_3$, then $\boldsymbol\delta=\mathbf 0$.
Hence $\mathfrak m(x,x,y)=\mathfrak m(y,x,x)=y$.

(2) Clearly, $\sigma^2$ is the identity and the fixed points of $\sigma$
are the elements $(0,\mathbf a)$. Applying $\sigma$ to $x_1,x_2,x_3$
does not change $u_1,u_2,u_3,e$, or $\boldsymbol\delta$. If $e<h$,
it changes $\eta$ to $\eta+1$, hence the second component of the result
changes by
\[
 \mathbf g(u_1)+\mathbf g(u_2)+\mathbf g(u_3)+\boldsymbol\delta=\mathbf g(u),
\]
as required. If $e=h$, all $u_i$ are zero and nothing changes.

(3) The mapping $\pi$ is a homomorphism onto $(\mathbb Z_L,x-y+z)$.
Every projection has the required form, and taking the first linear
combination minus the second one plus the third one again gives
coefficients with sum $1$.

(4) First, $\boldsymbol\delta^j=0$ whenever $0\le j<h$ and $j\le e$.
Indeed, for $j<e$ all four numbers $u_1,u_2,u_3,u$ are divisible by
$2^{j+1}$. For $j=e<h$ we use that on multiples of $2^e$ the function
$u\mapsto\mathbf g(u)^e$ is the homomorphism $u\mapsto u/2^e\bmod 2$.
Hence the $j$-th coordinate of the second component of $\mathfrak m$
is $\mathbf a_1^j+\mathbf a_2^j+\mathbf a_3^j$ plus a function of
$u_1,u_2,u_3$ and the coordinates $\mathbf a_i^0,\dots,\mathbf a_i^{j-1}$,
$i=1,2,3$. Indeed, $\eta=\mathbf a_i^e$ is used in this coordinate
only if $e<j$.

For $0\le i\le h$ let $\theta_i$ be the equivalence relation of having
the same $u$ and the same coordinates $\mathbf a^0,\dots,\mathbf a^{i-1}$.
By the above, every $\theta_i$ is a congruence. By induction on a term
$\mathfrak t$, for $i<h$ the $i$-th coordinate of its second component
has the form
\[
 \varepsilon_1\mathbf a_1^i+\dots+\varepsilon_r\mathbf a_r^i+
 \mathfrak f(x_1/\theta_i,\dots,x_r/\theta_i)
\]
for some $\varepsilon_1,\dots,\varepsilon_r\in\mathbb Z_2$.
Therefore, if $\alpha$ and $\beta$ agree modulo $\theta_i$, then
$\mathfrak t(\alpha,\gamma)$ and $\mathfrak t(\beta,\gamma)$ agree
modulo $\theta_i$ and the difference of their $i$-th coordinates
does not depend on $\gamma$. Thus, replacing $\alpha$ by $\beta$
preserves every equality
$\mathfrak t(\alpha,\gamma)=\mathfrak t(\alpha,\delta)$ modulo
$\theta_{i+1}$. This means that the natural homomorphism
\[
 \mathbf B_h/\theta_{i+1}\longrightarrow\mathbf B_h/\theta_i
\]
is a central extension. Since $\theta_h$ is equality and
$\mathbf B_h/\theta_0\cong(\mathbb Z_L,x-y+z)$ is Abelian,
$\mathbf B_h$ is $(h+1)$-nilpotent. It is supernilpotent by
Lemma~\ref{lem:nilpotentProperties}(5), since $|B_h|=4^h$ and
the algebra has just one basic operation.
\end{proof}

\subsubsection{A word interchanging two letters}

We write $\mathbf u\longsim{\mathbb Z,k}\mathbf v$ if
$\#_{\mathbf s}(\mathbf u)=\#_{\mathbf s}(\mathbf v)$ for every word
$\mathbf s$ of length at most $k$. This implies
$\mathbf u\longsim{\mathbb Z_N,k}\mathbf v$ for every $N$.
The relation is preserved under concatenation and under replacing
letters by words \cite{BinomialWords}. Indeed, the first claim follows
from $M(\mathbf u\mathbf v)=M(\mathbf u)M(\mathbf v)$. To replace a
letter $a$ by a word $\mathbf u_a$ we substitute $M(\mathbf u_a)-1$
for $X_a$. Since this polynomial has zero constant term, monomials of
degree greater than $k$ cannot contribute to degrees at most $k$.

For a word $\mathbf w$ in letters $x,y$ denote by $\overline{\mathbf w}$
the word obtained by interchanging $x$ and $y$.
For instance, $xyyx$ and $yxxy$ have the same numbers of scattered
subwords of lengths $1$ and $2$. Starting with $x$ and $y$ and
repeatedly replacing a pair $\mathbf a,\mathbf b$ by
$\mathbf a\mathbf b,\mathbf b\mathbf a$ gives such examples for
arbitrary $k$. However, after $k$ steps the length is $2^k$.
For our application it is important that the length is not divisible
by a large power of $2$.

\begin{lem}\label{LEMExactSwapWord}
For all positive integers $k,L$ there exists a nonempty word $\mathbf w$
in letters $x,y$ such that
\[
 \mathbf w\longsim{\mathbb Z,k}\overline{\mathbf w},\qquad
 |\mathbf w|\equiv 2\cdot\mathrm{lcm}(1,\dots,k)\pmod L.
\]
\end{lem}

\begin{proof}
We use $M$ with $X_x=X$, $X_y=Y$, working over the rationals and
omitting all terms of degree greater than $k$. We also allow inverse
letters and put $M(x^{-1})=(1+X)^{-1}$ and $M(y^{-1})=(1+Y)^{-1}$.
The idea is to construct a polynomial invariant under interchanging
$X$ and $Y$, realize it by a word with inverse letters, and then
remove the inverse letters. For a polynomial $T$ without constant term
we use the truncated series
\[
 \exp T=\sum_{i=0}^k\frac{T^i}{i!},\qquad
 \log(1+T)=\sum_{i=1}^k(-1)^{i-1}\frac{T^i}{i}.
\]
Put
\[
 q=\mathrm{lcm}(1,\dots,k),\qquad
 W=\exp\bigl(q\log(1+X)+q\log(1+Y)\bigr).
\]
Notice that $W$ does not change if we swap $X$ and $Y$, and the
coefficients of $X$ and $Y$ in $W$ are both $q$.

\emph{Why do we take this particular $q$?} It guarantees that all coefficients of $W$ are integers.
Up to a sign, every summand in a nonconstant coefficient has the form
\[
 \frac{q^j}{j!\,d_1\cdots d_j},
 \qquad d_1,\dots,d_j\ge 1,\qquad d_1+\dots+d_j\le k.
\]
For a prime $p\le k$ choose $a$ such that $p^a\le k<p^{a+1}$.
At most $p-1$ of the $d_i$ are divisible by $p^a$, hence at least
$j-p+1$ of the integers $q/d_i$ are divisible by $p$. If $j\ge p$,
the exponent of $p$ in $j!$ is at most $(j-1)/(p-1)\le j-p+1$
by Legendre's formula. For $j<p$ it is zero. This proves the claim,
since primes greater than $k$ do not occur in the denominator.

\emph{Let us show that $W=M(\mathbf g)$ for a word $\mathbf g$ with
inverse letters.}
Suppose $M(\mathbf g)$ and $W$ agree in degrees less than $d$
(for $d=1$ take the empty word). Write
\[
 M(\mathbf g)^{-1}W=1+P+\text{terms of degree greater than }d,
\]
where $P$ is homogeneous of degree $d$ with integer coefficients.
Here we used that the inverse of $1+X$ has integer coefficients,
and similarly for $1+Y$.

In the notation of Lemma~\ref{LEMAppShuffle}, take two copies of $X,Y$
and now make the substitution
\[
 1+X\mapsto(1+X)\otimes(1+X),\qquad
 1+Y\mapsto(1+Y)\otimes(1+Y).
\]
We omit terms of \emph{total} degree greater than $k$ in the two copies.
This substitution sends $M(\mathbf g)$ to
$M(\mathbf g)\otimes M(\mathbf g)$. It also sends $W$ to $W\otimes W$.
Indeed, the logarithm of $(1+X)\otimes(1+X)$ is the sum of the two
copies of $\log(1+X)$, since the two factors commute. The same holds
for $Y$, and after taking the exponential the two copies separate again.
Consequently, comparing degree $d$ for $M(\mathbf g)^{-1}W$ gives
$\Delta P=P\otimes 1+1\otimes P$, since using $X\otimes X$ or
$Y\otimes Y$ in $P$ increases the total degree.

By Lemma~\ref{LEMAppShuffle}(1), $P$ is an integer linear combination
of iterated commutators. As in the proof of Lemma~\ref{LEMAppCorrection},
we can realize each commutator by a word with inverse letters, this time
using the actual inverses. A negative coefficient is realized by taking
the inverse of the corresponding word, since the first nonconstant
term then changes sign. Appending these words to $\mathbf g$ makes
$M(\mathbf g)$ agree with $W$ also in degree $d$. This finishes the
induction.

\emph{Removing inverse letters.}
For two words $\mathbf a,\mathbf b$ without inverse letters put
\[
 \mathbf a_0=\mathbf a,\quad \mathbf b_0=\mathbf b,\qquad
 \mathbf a_{i+1}=\mathbf a_i\mathbf b_i,\quad
 \mathbf b_{i+1}=\mathbf b_i\mathbf a_i.
\]
Then $M(\mathbf a_i)$ and $M(\mathbf b_i)$ agree through degree $i$.
Indeed, they agree in degree zero, and if $M(\mathbf a_i)=1+A$ and
$M(\mathbf b_i)=1+B$, then
\[
 M(\mathbf a_{i+1})-M(\mathbf b_{i+1})=(A-B)B-B(A-B).
\]
Thus $M(\mathbf a_k)=M(\mathbf b_k)$. Since $\mathbf a_k$ starts with
$\mathbf a$ and $\mathbf b_k$ starts with $\mathbf b$, we can write $\mathbf a_k=\mathbf a\mathbf c$ and
$\mathbf b_k=\mathbf b\mathbf d$. Thus
\[
 M(\mathbf a)^{-1}M(\mathbf b)=M(\mathbf c)M(\mathbf d)^{-1}.
\]
It follows that products of two expressions of the form
$M(\mathbf a)M(\mathbf b)^{-1}$ again have this form, by applying the
last equality to the two middle factors. Hence
$W=M(\mathbf a)M(\mathbf b)^{-1}$ for some such words.
Comparing the coefficients of $X$ and $Y$ gives
$|\mathbf a|-|\mathbf b|=2q$.

Apply the same construction starting with $\mathbf b$ and
$\overline{\mathbf b}$. At every step the two words are obtained
from one another by swapping $x$ and $y$. Take the first word after
$k$ steps and repeat it $L$ times. We obtain a word
$\mathbf C=\mathbf b\mathbf D$ such that
$M(\mathbf C)=M(\overline{\mathbf C})$ and $L$ divides $|\mathbf C|$.
Put $\mathbf w=\mathbf a\mathbf D$. Then $M(\mathbf w)=W M(\mathbf C)$
does not change if we swap $X$ and $Y$, and
$|\mathbf w|=2q+|\mathbf C|\equiv 2q\pmod L$.
\end{proof}

\subsubsection{Applying the automorphism}

Put $x=(1,\mathbf 0)$, $y=\sigma(x)$, and $o=(0,\mathbf 0)$.
We will use the argument below twice, first for the whole tuple and
then for each block of a palette tuple.

\begin{lem}\label{LEMAppNoOdd}
Suppose $h\ge 2$ and $1\le k<2^{h-1}$. There exists $R$ such that
the following holds. Let $r\ge R$ and let $\mathfrak f$ be an $r$-ary operation
on $B_h$ commuting with $\sigma$ such that
\[
 \pi(\mathfrak f(z_1,\dots,z_r))=\sum_{i=1}^r\lambda_i\pi(z_i)
 \qquad(\lambda_i\in\mathbb Z_L).
\]
Suppose $\mathfrak f(\mathbf c)=\mathfrak f(\sigma(\mathbf c))$ whenever
$\mathbf c\in\{x,y,o\}^r$ and
$\mathbf c\longsim{\mathbb Z,k}\sigma(\mathbf c)$.
Then all $\lambda_i$ are even.
\end{lem}

\begin{proof}
Take $\mathbf w$ from Lemma~\ref{LEMExactSwapWord} for $k$ and $L=2^h$,
and put $b=|\mathbf w|$ and $R=b^2+b$.
The largest power of $2$ dividing $2\cdot\mathrm{lcm}(1,\dots,k)$ is
$2^{1+\lfloor\log_2 k\rfloor}$. Since $1+\lfloor\log_2 k\rfloor<h$,
$b$ is not divisible by $L$.

For every tuple $\mathbf c$ as in the assumption we have
$\mathfrak f(\mathbf c)=\sigma(\mathfrak f(\mathbf c))$, hence $\pi(\mathfrak f(\mathbf c))=0$
by Lemma~\ref{LEMExampleProperties}(2). Thus, the sum of $\lambda_i$
over all positions of $x$ and $y$ in $\mathbf c$ is zero.

First, put the letters of $\mathbf w$ in consecutive positions,
that is, take $\mathbf c=o^{j-1}\mathbf w o^{r-j-b+1}$. Since $\sigma$
swaps $x$ and $y$ and fixes $o$, we obtain
$\lambda_j+\dots+\lambda_{j+b-1}=0$ for every $j\le r-b+1$.
Subtracting consecutive equalities gives $\lambda_{j+b}=\lambda_j$
for every $j\le r-b$.

Second, put the letters at distance $b$ from each other.
Replace $x$ by $xo^{b-1}$ and $y$ by $yo^{b-1}$ in $\mathbf w$,
obtaining a word $\mathbf w'$. This substitution commutes with $\sigma$,
so $\mathbf w'\longsim{\mathbb Z,k}\sigma(\mathbf w')$.
For $i\in[b]$ take $\mathbf c=o^{i-1}\mathbf w'o^{r-i+1-b^2}$.
The letters $x$ and $y$ are at the positions $i,i+b,\dots,i+(b-1)b$.
Thus,
\[
 0=\lambda_i+\lambda_{i+b}+\dots+\lambda_{i+(b-1)b}
   =b\lambda_i\quad\text{in }\mathbb Z_L.
\]
Since $L$ does not divide $b$, $\lambda_i$ is even. By periodicity
all coefficients are even.
\end{proof}

\begin{thm}\label{THMLowerBoundExample}
Suppose $h\ge 2$ and $1\le k<2^{h-1}$. Then there exists $R$ such that
for every $N$ the algebra $\mathbf B_h$ has no $(\mathbb Z_N,k)$-symmetric
term operations of arity at least $R$.
\end{thm}

\begin{proof}
Take $R$ from Lemma~\ref{LEMAppNoOdd}. Every term commutes with the
automorphism $\sigma$, and exact equality of the counts implies equality
modulo $N$. Thus, by Lemma~\ref{LEMAppNoOdd} all the coefficients from
Lemma~\ref{LEMExampleProperties}(3) are even, which contradicts
$\lambda_1+\dots+\lambda_r=1$.
\end{proof}

\subsubsection{Supernilpotency and groups of arguments}

We will use the term condition for $d$-supernilpotency twice.
Suppose $\mathbf A$ is $d$-supernilpotent. Divide the arguments
of a polynomial operation $\mathfrak t$ of $\mathbf A$ into $d+1$ groups and choose two
tuples of values for each group. Suppose changing the last group
does not change the result for all but possibly one of the $2^d$
choices for the first $d$ groups. Then the same holds for the
remaining choice.

For Maltsev algebras this follows directly from the definition
of supernilpotency via absorbing polynomials. Indeed, denote the two choices in group $i$ by $\alpha_i,\beta_i$,
where the remaining choice is $(\beta_1,\dots,\beta_d)$. Put
$c=\mathfrak t(\beta_1,\dots,\beta_d,\alpha_{d+1})$.
Starting with $\mathfrak f=\mathfrak t$, for $i=d+1,d,\dots,1$
replace $\mathfrak f$ by
\[
 \mathfrak m\bigl(\mathfrak f(\mathbf z),
                  \mathfrak f(\mathbf z\vert_{i=\alpha_i}),c\bigr),
\]
where $\mathbf z\vert_{i=\alpha_i}$ means that we replace group $i$
by $\alpha_i$. After the first step the result on the chosen tuples
is $c$ except possibly at $(\beta_1,\dots,\beta_{d+1})$, where the
value is unchanged. Every further step preserves these values.
Moreover, after step $i$ the result is $c$ whenever group $i$ is
$\alpha_i$, whatever the other arguments are. This property is
preserved at all subsequent steps.

If the final polynomial is nonconstant, choose a smallest set of
individual arguments such that fixing all the others to their entries
in $(\alpha_1,\dots,\alpha_{d+1})$ leaves it nonconstant.
This set meets every group. By minimality, fixing any one of the
remaining arguments to its corresponding entry gives the constant $c$.
Thus we have a nonconstant absorbing polynomial of arity at least
$d+1$, a contradiction.

\begin{cor}\label{CORExampleClasses}
For $h\ge 2$ the algebra $\mathbf B_h$ is $(h+1)$-nilpotent but
not $k$-supernilpotent for any $k<2^{h-1}$.
\end{cor}

\begin{proof}
The first claim is Lemma~\ref{LEMExampleProperties}(4).
Put $b=2^{h-1}$. Let us find $b$ arguments with two choices each
for which the preceding observation fails.
Let $z$ be the left-associated product of $z_1,\dots,z_{b-1}$ under
$u\circ v=\mathfrak m(u,o,v)$, and consider the polynomial
\[
 \mathfrak F(z_1,\dots,z_{b-1},w)=\mathfrak m(w,o,z).
\]
Choose each $z_i$ from $\{x,o\}$ and $w$ from $\{x,y\}$.
Then $u=\pi(z)$ is the number of $z_i$ equal to $x$.
When we change $w$ from $x$ to $y$, the first component of the result
does not change. Since the first argument has first component $1$,
we have $e=0$ and $\eta$ changes by $1$. Thus, the change in the second
component is
\[
 \mathbf g(1)+\mathbf g(1+u)+\mathbf g(1)+\mathbf g(u)
 =\mathbf g(1+u)+\mathbf g(u).
\]
In coordinate $h-1$ this change is $1$ exactly when $u=b-1$, since
$\mathbf g(v)^{h-1}=1$ precisely for $v=b$ in $\mathbb Z_{2b}$.
However, we need equality in all coordinates for $u<b-1$.
Let us cancel the other changes by summing over subsets of $[b-1]$.

For $S\subseteq[b-1]$ let $\mathfrak F_S$ denote $\mathfrak F$ with every $z_i$ for
$i\notin S$ replaced by $o$. Put
\[
 \mathfrak H_S=\mathfrak m\bigl(\mathfrak F_S(z_1,\dots,z_{b-1},w),
                      \mathfrak F_S(z_1,\dots,z_{b-1},x),o\bigr).
\]
On the indicated choices of the arguments both inner values have the
same first component. Hence $\mathfrak H_S$ has first component zero and its
second component is the sum of their second components.
Combine all $\mathfrak H_S$ by the operation $\circ$, which on elements with
first component zero just adds the second components.
The resulting polynomial is $o$ if $w=x$, and also if some $z_i=o$,
since the summands for $S$ and $S\cup\{i\}$ with $i\notin S$ cancel.
If all $z_i=x$ and $w=y$, its coordinate $h-1$ is $1$, since only
$S=[b-1]$ contributes to it. Thus changing $w$ affects the result for exactly one choice of
$z_1,\dots,z_{b-1}$.
Fixing any number of the $z_i$ to $x$ gives the same violation for
every smaller arity at least two.
\end{proof}

\begin{lem}[Lemma~\ref{LEMIntroLowerBoundSymmetric}]
Suppose $h\ge 2$ and $n=4^h$. Then there exists an idempotent
supernilpotent Maltsev algebra $\mathbf A$ with $|A|=n$ such that
for every $N\in\mathbb N$ and every $k<\sqrt n/2$ the algebra $\mathbf A$
admits only finitely many $(\mathbb Z_N,k)$-symmetric term operations.
\end{lem}

\begin{proof}
Take $\mathbf A=\mathbf B_h$. By Lemma~\ref{LEMExampleProperties}
it is supernilpotent and Maltsev, hence also idempotent since its only
basic operation is $\mathfrak m$. We have $\sqrt n/2=2^{h-1}$.
For $k\ge 1$ the result follows from Theorem~\ref{THMLowerBoundExample},
since there are only finitely many operations of bounded arity on a
finite set. For $k=0$ every such operation is constant, while every
term operation is idempotent and $|A|>1$.
\end{proof}

\subsubsection{Adding and removing the palette}

The difficulty with palette tuples is that we need a block filled with
$x$ and a block filled with $y$. Applying $\sigma$ interchanges the
values of these two blocks. Let us show how supernilpotency allows us
to remove the blocks that we used to obtain a palette tuple.

\begin{lem}\label{LEMAppRemovePalette}
Suppose $\mathbf A$ is a finite $d$-supernilpotent algebra, $d\ge 1$,
and $\mathfrak t$ is a palette weakly $(\mathbb Z_N,k)$-symmetric
term operation with at least $d|A|+1$ nonempty blocks.
Then we can replace the word in any one block by any
$(\mathbb Z_N,k)$-equivalent word of the same length containing
exactly the same letters, without changing the value of $\mathfrak t$,
even if the tuple is not a palette tuple.
\end{lem}

\begin{proof}
Fix the block in which we want to replace $\mathbf u$ by $\mathbf v$,
and fix the contents of all other blocks arbitrarily. Choose $d$
disjoint groups of $|A|$ other blocks each. For every group we have
two choices. Either we fill its blocks by the elements of $A$, one
constant block for each element, or we keep the original contents.

Whenever we use the first choice in at least one group, both tuples
are palette tuples. Hence $\mathfrak t$ has the same value for
$\mathbf u$ and $\mathbf v$. We have obtained $2^d-1$ equalities.
Take the block in which we replace $\mathbf u$ by $\mathbf v$
as the last group of arguments and fix all unused arguments.
By the observation above we get the remaining equality as well.
This is precisely the equality for the original contents of all
the other blocks.
\end{proof}

\begin{lem}[Lemma~\ref{LEMIntroLowerBound}]
Suppose $h\ge 2$ and $n=4^h$. Then there exist an idempotent
supernilpotent Maltsev algebra $\mathbf A$ with $|A|=n$ and
$M\in\mathbb N$ such that for all $N\in\mathbb N$, $k<\sqrt n/2$,
and $m,\ell\ge M$ the algebra $\mathbf A$ has no
$(\underbrace{\overline{mN+1},\dots,\overline{mN+1}}_{\ell})$-palette
weakly $(\mathbb Z_N,k)$-symmetric term operation.
\end{lem}

\begin{proof}
Take $\mathbf A=\mathbf B_h$ and choose $d\ge 1$ such that $\mathbf A$
is $d$-supernilpotent. Put $k_0=2^{h-1}-1$, take $R$ from
Lemma~\ref{LEMAppNoOdd} for $k_0$, and put $M=\max(R,dn+1)$.

Suppose that $\mathfrak t$ is such a term operation. Fix any one block
and substitute $o$ for all arguments outside this block. Denote the
resulting operation by $\mathfrak f$. Since $\sigma(o)=o$, $\mathfrak f$ commutes with
$\sigma$. Moreover, since $\pi(o)=0$, the coefficients of $\mathfrak f$ in the
first component are exactly the coefficients of $\mathfrak t$ in the
chosen block.

Suppose $\mathbf c\in\{x,y,o\}^{mN+1}$ and
$\mathbf c\longsim{\mathbb Z,k_0}\sigma(\mathbf c)$.
Since $k_0\ge 1$, the two words contain the same letters and they are
$(\mathbb Z_N,k)$-equivalent. By Lemma~\ref{LEMAppRemovePalette},
$\mathfrak f(\mathbf c)=\mathfrak f(\sigma(\mathbf c))$. Thus, by
Lemma~\ref{LEMAppNoOdd} all coefficients in this block are even.
Since we could choose any block, all the coefficients of $\mathfrak t$
are even, contradicting Lemma~\ref{LEMExampleProperties}(3).
\end{proof}

\end{document}